\documentclass{lmcs}
\usepackage[
  style=alphabetic,
  url=true,
  doi=true,
  maxbibnames=99,
]{biblatex}

\newif\ifshowappendix
\showappendixtrue

\usepackage[T1]{fontenc}
\usepackage{graphicx}

\usepackage{listings}
\usepackage{xcolor}

\definecolor{cornellCarnelian}{HTML}{B31B1B}
\definecolor{cornellDarkGray}{HTML}{222222}
\definecolor{cornellWhite}{HTML}{FFFFFF}
\definecolor{cornellLightGray}{HTML}{F7F7F7}
\definecolor{cornellDarkWarmGray}{HTML}{A2998B}
\definecolor{cornellSeaGray}{HTML}{9FAD9F}
\definecolor{cornellLinkBlue}{HTML}{006699}
\definecolor{cornellGreenGraphic}{HTML}{6EB43F}
\definecolor{cornellGreenText}{HTML}{4B7B2B}
\definecolor{cornellGreenLargeText}{HTML}{578E32}
\definecolor{cornellOrangeGraphic}{HTML}{F8981D}
\definecolor{cornellOrangeLargeText}{HTML}{D47500}
\definecolor{cornellRedGraphic}{HTML}{EF4035}
\definecolor{cornellRedText}{HTML}{DF1E12}
\definecolor{cornellNavy}{HTML}{073949}

\lstdefinelanguage{whiledt}{
  mathescape=true,
  morekeywords=[1]{while,if,then,else,do,skip},
  morekeywords=[2]{true,false,dt},
  comment=[l]{//},
  morecomment = [s]{/*}{*/},
  commentstyle=\color{cornellDarkWarmGray},
  sensitive, %
  keepspaces=true,
  showstringspaces=false,
  breaklines=true,breakatwhitespace=true,
  basewidth={0.6em,0.45em},
}

\lstdefinestyle{color-inline}{
  basicstyle=\sffamily\color{cornellDarkGray},
  keywordstyle=[1]{\sffamily\bfseries\color{cornellCarnelian}},
  keywordstyle=[2]{\sffamily\color{cornellCarnelian}},
  commentstyle=\color{cornellDarkWarmGray},
  basewidth=0.3em,
}

\lstdefinestyle{color-listing}{
  basicstyle=\ttfamily\footnotesize\color{cornellDarkGray},
  keywordstyle=[1]{\ttfamily\bfseries\color{cornellCarnelian}},
  keywordstyle=[2]{\ttfamily\color{cornellCarnelian}},
  commentstyle=\color{cornellDarkWarmGray},
  basewidth={0.6em,0.45em},
}

\lstdefinestyle{black-inline}{
  basicstyle=\sffamily\color{cornellDarkGray},
  keywordstyle=[1]{\sffamily\bfseries\color{cornellDarkGray}},
  keywordstyle=[2]{\sffamily\color{cornellDarkGray}},
  commentstyle=\color{cornellDarkWarmGray},
  basewidth=0.3em,
}

\lstdefinestyle{black-listing}{
  basicstyle=\small\ttfamily\color{cornellDarkGray},
  keywordstyle=[1]{\ttfamily\bfseries\color{cornellDarkGray}},
  keywordstyle=[2]{\ttfamily\color{cornellDarkGray}},
  commentstyle=\color{cornellDarkWarmGray},
  basewidth={0.6em,0.45em},
}

\usepackage{letltxmacro}
\newcommand*{\SavedLstInline}{}
\LetLtxMacro\SavedLstInline\lstinline
\DeclareRobustCommand*{\lstinline}{%
  \ifmmode
    \let\SavedBGroup\bgroup
    \def\bgroup{%
      \let\bgroup\SavedBGroup
      \hbox\bgroup
    }%
  \fi
  \SavedLstInline
}
\newcommand\zlstinline{\let\par\endgraf\lstinline}
\usepackage{fancybox}

\usepackage{amsmath}
\usepackage{amssymb}
\usepackage{amsthm} %

\usepackage{multicol}
\usepackage[inline]{enumitem}
\usepackage{xspace}
\usepackage{mathtools}
\usepackage{stmaryrd}
\usepackage{./vendor/quiver}
\usepackage{proof}
\usepackage{nicefrac}
\usepackage{listings}
\usepackage{mathpartir}
\makeatletter
\DeclareDocumentCommand \inferrule { s O {} m m o }{%
  \IfBooleanTF{#1}%
  {\mpr@inferstar*[#2]{#3}{#4}}%
  {\mpr@inferrule[#2]{#3}{#4}}%
  \IfValueT{#5}{\my@name@inferrule{#5}}%
}
\NewDocumentCommand \my@name@inferrule { m }{%
  \def\@currentlabelname{\carnelian{#1}}%
}
\newcommand{\rulealias}[2]{\def\@currentlabelname{\carnelian{#1}}\label{#2}}
\makeatother
\usepackage{float}

\usepackage{xr-hyper}
\usepackage{hyperref}
\hypersetup{
  colorlinks=true,
  allcolors=cornellCarnelian,
}
\usepackage{textcase}
\usepackage{cleveref}
\crefname{appendix}{appendix}{appendices}
\crefalias{prop}{proposition}
\crefalias{thm}{theorem}
\crefalias{lem}{lemma}
\crefalias{cor}{corollary}
\crefalias{rem}{remark}

\usepackage{subcaption}
\usepackage{wrapfig}

\usepackage[T1]{fontenc}

\usepackage{booktabs}
\usepackage{longtable}

\usepackage{scalerel}

\usepackage{bm}

\usepackage{color}
\usepackage{marginnote}
\usepackage{todonotes}
\todostyle{todo}{
  textcolor=cornellCarnelian,
  backgroundcolor=white,
  linecolor=cornellCarnelian,
  bordercolor=cornellCarnelian,
}
\todostyle{question}{
  textcolor=cornellLinkBlue,
  backgroundcolor=white,
  linecolor=cornellLinkBlue,
  bordercolor=cornellLinkBlue,
}
\let\oldtodo\todo
\makeatletter
\newskip\@todoskip
\newcommand{\@inlinetodo}[1]{%
  \begingroup
  \tikzexternaldisable
  \oldtodo[todo,inline]{#1}%
  \endgroup
}
\renewcommand{\todo}[1]{%
  \ifhmode
  \@todoskip=\lastskip\unskip
  \vadjust{\vbox{\hsize=\linewidth\@inlinetodo{#1}}}%
  \hskip\@todoskip\ignorespaces
  \else
  \@inlinetodo{#1}%
  \fi
}
\makeatother

\usepackage{tabularx}
\usepackage{makecell}

\usepackage{adjustbox}

\usepackage{pgfplots}
\usepackage{pgfplotstable}
\usepgfplotslibrary{statistics}
\pgfplotsset{compat=1.18}
\usetikzlibrary{arrows.meta}
\usepackage[american]{circuitikz}
\usepgfplotslibrary{external}
\ifnum\pdfshellescape=1 \fi
\tikzset{external/system call={pdflatex \tikzexternalcheckshellescape
-interaction=batchmode -jobname "\image" "\texsource"}}
\AddToHook{env/tikzcd/before}{\tikzexternaldisable}
\AddToHook{env/tikzcd/after}{\tikzexternalenable}

\usepackage{siunitx}
\AtBeginDocument{\let\oldnameref\nameref
\renewcommand*{\nameref}[1]{\mbox{\oldnameref{#1}}}}


\newcommand{\textdt}[1]{\text{{#1}\textsuperscript{\textsf{\textup{dt}}}\!}\xspace}
\newcommand{\whiledt}{\texorpdfstring{\textdt{\textsf{While}}}{While-dt}}
\newcommand{\hoaredt}{\textdt{\textsf{Hoare}}}
\newcommand{\sprocdt}{\textdt{\textsf{SProc}}}
\newcommand{\gcltldt}{\texorpdfstring{\textdt{\textsf{GCLTL}}}{GCLTL-dt}}
\newcommand{\nse}{{^\bullet\!}}

\newcommand{\sh}{\operatorname{sh}}
\newcommand{\abs}[1]{{\left\lvert {#1} \right\rvert}}

\newcommand{\pow}{\operatorname{\mathcal P}}

\newcommand{\R}{{\mathbf{R}}}
\newcommand{\N}{{\mathbf{N}}}

\newcommand{\X}{{\mathbf{X}}}

\newcommand{\Z}{{\mathbf{Z}}}
\newcommand{\I}{{\mathfrak{I}}}
\newcommand{\ep}{{\varepsilon}}
\newcommand{\modal}[1]{\operatorname{\mathsf{{#1}}}}

\newcommand{\modalf}{\modal{F}}
\newcommand{\modalg}{\modal{G}}

\newcommand{\modalu}{\modal{U}}
\newcommand{\modalr}{\modal{R}}

\newcommand{\modalm}{\modal{M}}

\newcommand{\modalnseg}{\modal{\nse G}}
\newcommand{\modalnsem}{\modal{\nse M}}
\newcommand\allbold[1]{{\boldmath\textbf{#1}}}

\newcommand{\cltl}{\textsf{CLTL}\xspace}
\newcommand{\gcltl}{\textsf{GCLTL}\xspace}
\newcommand{\mitl}{\textsf{MITL}\xspace}
\newcommand{\mtl}{\textsf{MTL}\xspace}
\newcommand{\stl}{\textsf{STL}\xspace}

\newcommand{\dt}{{\textsf{dt}}\xspace}

\newcommand{\pluseq}{\mathrel{+}=}

\newcommand{\sm}{\operatorname{sm}}

\newcommand{\ceil}[1]{{\left\lceil{#1}\right\rceil}}
\newcommand{\floor}[1]{{\left\lfloor{#1}\right\rfloor}}
\newcommand{\norm}[1]{{\left\|{#1}\right\|}}

\DeclareMathOperator*{\argmax}{arg\,max}

\DeclareMathOperator*{\wpred}{\textsf{wp}}
\DeclareMathOperator*{\clamp}{\textsf{clamp}}

\newcommand{\Var}{{\textsf{Var}}\xspace}
\newcommand{\Cont}{{\textsf{Cont}}\xspace}
\newcommand{\Fml}{\textsf{Fml}\xspace}

\newcommand{\vDashc}{\vDash_{\text{c}}}
\newcommand{\vDashd}{\vDash_{\text{d}}}

\newcommand{\den}[1]{\ensuremath{\left\llbracket #1 \right\rrbracket}}
\newcommand{\hatden}[1]{%
  \ensuremath{%
    \smash{\widehat{\left\llbracket #1 \right\rrbracket}}%
    \vphantom{\left\llbracket #1 \right\rrbracket}%
  }%
}

\DeclarePairedDelimiterX{\curlybar}[1]{\{}{\}}{\!\delimsize|#1\delimsize|\!}

\DeclarePairedDelimiterX{\parenbar}[1]{(}{)}{\!\delimsize|#1\delimsize|\!}

\newcommand{\hoare}[3]{\ensuremath{\left\{ #1 \right\} #2 \left\{ #3 \right\}}}

\newcommand{\Tr}{\operatorname{\mathsf{Tr}}}
\newcommand{\CTr}[2]{{\den{ #2 }_{c\mid #1 }}}
\newcommand{\DTr}[1]{{\den{ #1 }_d}}

\providecommand\inv[1]{#1\raisebox{1.15ex}{$\scriptscriptstyle-\!1$}}

\providecommand{\cal}{\mathcal}

\newcommand{\dL}{\text{\upshape\textsf{d{\kern-0.05em}L}}\xspace}
\newcommand{\dTL}{\text{\upshape\textsf{d{\kern-0.05em}TL}}\xspace}
\newcommand{\dTLtwo}{\text{\upshape\textsf{d{\kern-0.05em}TL}$^2$}\xspace}

\newcommand{\psubsection}[2]{
\subsection{(Section~\ref{#1}) Proof of Theorem~\ref{#2}}}

\def\mclimits_#1{\limits_{\mathclap{#1}}}
\def\mclim_#1{\lim_{\mathclap{#1}}}

\newcommand{\Open}{{\textsf{Open}}\xspace}
\newcommand{\Clsd}{{\textsf{Clsd}}\xspace}
\newcommand{\LExp}{\textsf{LExp}\xspace}
\newcommand{\AExp}{\textsf{AExp}\xspace}
\newcommand{\BExp}{\textsf{BExp}\xspace}
\newcommand{\Cmd}{\textsf{Cmd}\xspace}
\newcommand{\Prog}{\textsf{Prog}\xspace}

\newcommand{\interior}[1]{%
  {\kern0pt#1}^{\mathrm{o}}%
}
\newcommand{\closure}[1]{%
  {\kern0pt#1}^{\mathrm{c}}%
}
\newcommand{\exterior}[1]{%
  {\kern0pt#1}^{\mathrm{e}}%
}

\DeclareMathOperator*{\Limsup}{Limsup}

\DeclareMathOperator{\sgn}{\textsf{sgn}}

\DeclareRobustCommand{\carnelian}[1]{\textcolor{cornellCarnelian}{#1}}
\newcommand{\rulename}[1]{{\normalfont\textsc{#1}}\xspace}
\newcommand{\ruleskip}{\rulename{Skip}}
\newcommand{\ruleassign}{\rulename{Assign}}
\newcommand{\ruleseq}{\rulename{Seq}}
\newcommand{\ruleif}{\rulename{If}}
\newcommand{\rulehconseq}{\rulename{Conseq}}
\newcommand{\ruleglobal}{\rulename{Global}}

\newcommand{\rulemonotonic}{{\normalfont\textsc{Monotonic}}\smash{$_{\bowtie}$}\xspace}
\newcommand{\rulemonotonicle}{{\normalfont\textsc{Monotonic}}\smash{$_{\leq}$}\xspace}
\newcommand{\rulemonotonicge}{{\normalfont\textsc{Monotonic}}\smash{$_{\geq}$}\xspace}
\newcommand{\rulemrelease}{\rulename{M-Release}}
\newcommand{\ruleconseq}{\rulename{Conseq}}
\newcommand{\ruleinit}{\rulename{Init}}
\newcommand{\rulecombine}{\rulename{Combine}}
\newcommand{\ruleconserve}{\rulename{Conserve}}
\newcommand{\ruleand}{\rulename{And}}
\newcommand{\rulelor}{\rulename{L-Or}}
\newcommand{\ruleror}{\rulename{R-Or}}

\input{./theorem.tex}

\setlist[enumerate,1]{label={(\arabic*)}}

\usepackage{color}

\keywords{program verification, continuous-time systems, nonstandard
  analysis, Hoare logic, temporal logic, hybrid systems, loop invariants,
ranking functions}

\begin{document}
\title{%
  A~Nonstandard~Temporal~Logic
  for~Continuous-Time~Verification
}

\author[K.~Imada]{Kei Imada\lmcsorcid{0009-0004-4763-0656}}[a]
\author[K.~Watanabe]{Kazuki Watanabe\lmcsorcid{0000-0002-4167-3370}}[b,c]
\author[K.~Suenaga]{Kohei Suenaga\lmcsorcid{0000-0002-7466-8789}}[d]
\author[J.~Hsu]{Justin Hsu\lmcsorcid{0000-0002-8953-7060}}[a]

\address{Cornell University, Ithaca, NY, USA}
\address{National Institute of Informatics, Tokyo, Japan}
\address{The Graduate University for Advanced Studies (SOKENDAI), Japan}
\address{Kyoto University, Kyoto, Japan}

\begin{abstract}
  Programming language researchers have developed a wide array of
  tools to reason
  about temporal properties of programs, but it remains unclear how to apply
  these discrete techniques to continuous-time systems.
  To bridge this gap, we propose a verification method for temporal
  properties of
  continuous-time systems by reduction to verification for standard,
  discrete-time programs.

  To demonstrate our approach, we first define a continuous-time trace semantics
  for an imperative language \whiledt based on \emph{nonstandard analysis}: our
  continuous-time semantics is obtained by \emph{smoothing} the discrete-time
  semantics, where the timestep is taken to be an infinitesimal quantity.
  To justify our semantics, we show that the continuous semantics of
  straight-line programs agrees with solutions of corresponding ordinary
  differential equations; we also develop sufficient logical conditions for the
  semantics of \whiledt programs to be independent from the choice of
  infinitesimal timestep.
  Then, we present a Hoare-style logic that uses loop invariants and ranking
  functions to verify temporal properties of continuous-time programs.
  We establish soundness through a key preservation theorem showing that a broad
  class of temporal properties that hold on discrete-time traces automatically
  hold on the smoothed continuous-time traces.
  To demonstrate our verification approach, we establish temporal properties of
  nine example continuous-time systems modeled in \whiledt, and develop a
  prototype implementation for automatically checking safety and liveness
  properties of \whiledt programs.
\end{abstract}
\maketitle
\section{Introduction}\label{sec:intro}
Hybrid systems, which combine both discrete and continuous dynamics, play an
important role in modeling controllers for physical systems.
For example, consider a train with position $x$ moving at a constant velocity
$v$ towards a barrier at position $m$.
When the train is within a safety distance $s$ from the barrier, it starts
decelerating at a constant deceleration $b$.
We may model the train's behavior with the following hybrid transition
system~\cite{ACHH93}:
\begin{equation}
  \label{eq:train-intro}
  \begin{tikzcd}{\text{start} }
    & {\dot x=v} & {
      \begin{array}
        {r@{\:}c@{\:}l}
        \dot x= & v, \\
        \dot v= & -b
      \end{array}
    } & {\text{done.}}
    \arrow[from=1-1, to=1-2]
    \arrow["{x > m - s}", from=1-2, to=1-3]
    \arrow["{v\leq 0}", from=1-3, to=1-4]
  \end{tikzcd}
\end{equation}
Using this model, we may be interested in verifying temporal properties of our
system.
For example, we may want to guarantee that the train stops ($v\leq0$) before
reaching the barrier $m$, assuming suitable starting conditions.
We may also want to guarantee that the traces of the train position and velocity
are monotonic in time.

Researchers in programming languages have developed a vast toolbox for temporal
verification of standard, discrete-time programs~(e.g.,~\cite{P77,CES86,V96a}),
but it is not obvious how to apply these methods to verify continuous-time
properties.
The main challenge is the fundamental difference between discrete and
continuous models of time.
In discrete-time traces, time is typically modeled with the natural numbers:
the program state can change whenever one unit of time passes, and otherwise
remains constant.
In contrast, in continuous-time traces, time is modeled with the real numbers.
Since there is no least positive real number, the program state can change
between times that are arbitrarily close.

To address this problem, our key insight is that \textit{continuous-time traces
can be modeled as discrete-time traces with infinitesimal timesteps}.
To make this perspective precise, we draw on the tools of nonstandard analysis
(NSA), a rigorous logical system developed by Abraham Robinson in the 1960s for
reasoning about infinitesimal numbers.
Using NSA, we can bridge the gap from discrete to continuous time by starting
from the discrete-time semantics with the timestep taken to be an
\emph{infinitesimal} number, and then applying a \emph{smoothing} operation to
obtain our continuous-time semantics.

More powerfully, not only can we define a continuous-time semantics, we can
also \emph{reduce} temporal verification of continuous-time systems to that of
discrete-time programs.
In more detail, we identify a broad class of temporal properties that are
preserved under our smoothing operation---if they hold on discrete-time traces
then they automatically hold on continuous-time traces.
Using this \emph{smoothing principle}, we develop verification methods that can
establish temporal properties of continuous-time systems while reasoning about
them as if they were discrete-time programs.

To demonstrate our strategy, we present
\begin{enumerate*}
\item a continuous-time trace semantics of a fragment of \whiledt~\cite{SH11},
  an imperative programming language for hybrid systems;
\item a proof system for temporal properties of our semantics; and
\item a theorem showing that our proof system is sound for continuous time.
\end{enumerate*}
Our approach has several benefits.
First, the continuous-time system is modeled as an imperative program and our
proof system resembles standard Hoare logic.
Second, we can directly apply tools and solvers from standard program
verification to prove continuous-time properties.

\paragraph*{Prior Work: \whiledt}

Suenaga and Hasuo were the first to use NSA to model hybrid systems with a
\textsf{While} language, \whiledt, with the added constant $\dt$ representing
an infinitesimal quantity.
For example, the following code $c_\text{intro}$ models the train example
\eqref{eq:train-intro}:
\begin{center}
  \begin{tabular}{c}
    \begin{lstlisting}[style=color-listing]
while (v > 0) {if (x > m - s) {v += -b * dt}; x += v * dt}\end{lstlisting}
  \end{tabular}
\end{center}
The code mixes the discrete control of when to start decelerating and the
continuous-time dynamics of the movement.
However, they did not define a continuous-time trace semantics and so it is not
possible to verify temporal properties about their programs.

\paragraph*{Continuous-Time Trace Semantics}
To define a continuous-time trace semantics of \whiledt programs, we start with
the standard discrete-time trace semantics and define a \emph{smoothing}
operation that constructs a continuous-time trace from a family of
discrete-time traces indexed by the timestep; it adapts the standardization map
of Beauxis and Mimram~\cite{BM11} to program traces, together with a
requirement guaranteeing that the result is total and continuous.
Since this operation involves concepts from NSA, it is not immediate whether
the resulting semantics is reasonable for continuous-time systems.

We justify our semantics based on an approach inspired by Benveniste, Caillaud
et al.~\cite{BBC+12,BCE+17,BBC+18,BCM20,BCM22}, who defined the semantics of
hybrid systems using NSA.
First, we prove that the continuous-time traces of straight-line programs are
the unique solutions to corresponding ordinary differential equations.
Second, for more general programs, we identify logical conditions that
guarantee that the resulting \whiledt traces do not depend on the specific
choice of infinitesimal assigned to \dt.
Our conditions are entailments between first-order logical formulas, and can be
checked by standard solvers like Z3~\cite{MB08}.
Our result is the first to show natural conditions under which a
continuous-time semantics for \whiledt does not depend on the choice of
infinitesimal timestep.
Under these conditions, our continuous-time semantics defined via NSA is
intrinsic; this kind of result may be useful to justify future program
semantics based on NSA.

\paragraph*{Proof System}
Next, we develop a proof system to verify temporal properties of \whiledt
programs.
Our system is a Hoare-like logic for programs and uses standard ideas in
program verification, such as loop invariants and ranking functions.
In this way, our proof system can establish continuous-time temporal properties
of \whiledt programs, while only using typical reasoning from standard program
verification.
We demonstrate our proof system on several examples, and develop a prototype
tool based on Z3~\cite{MB08} to automatically check the validity of loop
invariants and ranking functions.

\paragraph*{Soundness Theorem}
Finally, we establish soundness of our program logic by \emph{reducing} it to
soundness for discrete-time traces instead of proving soundness directly.
To demonstrate this generic strategy, we abstract away from programs and define
two semantics for our temporal logic: one for discrete-time traces and one for
continuous-time traces.
We then establish a novel \emph{smoothing principle}: any property in our
fragment of temporal logic holding on the discrete-time trace also holds on the
smoothed continuous-time trace.
Thus, soundness of our proof system for continuous-time \whiledt follows
immediately from soundness of the Hoare-style logic for standard imperative
programs, which is straightforward.

\paragraph*{Zeno Behavior}
Hybrid systems can switch between different dynamics infinitely often in finite
time, a phenomenon known as \emph{Zeno behavior}~\cite{ZJL+01}.
The standard semantics of hybrid systems~\cite{ACHH93,H00,JP14} do not define
executions past the \emph{Zeno time}, the time by which infinitely many
transitions have occurred, so logics over these semantics cannot express or
verify behavior after Zeno time.
In contrast, our continuous-time traces of \whiledt programs are defined for
all time by the program model itself, so our proof rules can prove properties
past Zeno time.

\paragraph*{Outline}
After reviewing nonstandard analysis in \Cref{sec:nsa}, we present our
contributions:
\begin{enumerate}[leftmargin=2em]
  \item a target temporal logic equipped with both a discrete-time and a
    continuous-time semantics in \Cref{sec:cltl}.
    We define a smoothing operation to construct continuous-time traces from
    discrete-time traces, and show that our temporal properties are preserved
    under smoothing;
  \item a continuous-time trace semantics for \whiledt
    in \Cref{sec:whiledt-trace} and a Hoare-style proof system to verify
    temporal properties of \whiledt programs, along with a proof of
    soundness in \Cref{sec:temporal-whiledt};
  \item sufficient logical conditions for \whiledt programs to have a
    continuous-time semantics that is independent from the choice of
    infinitesimal timestep in \Cref{sec:ii-traces}; we call this result
    \emph{infinitesimal independence};
  \item a demonstration of our proof system on 28 properties of nine example
    \whiledt programs that model continuous-time systems.
    We model six classical dynamical and hybrid systems in
    \Cref{sec:examples}.
    In \Cref{sec:adv-examples}, we model three systems whose behavior existing
    program logics cannot express directly: sliding motion along a switching
    surface, and two Zeno systems that we verify past the Zeno time; and
  \item a prototype implementation for automatically verifying continuous-time
    temporal properties (\Cref{sec:implementation}). We use off-the-shelf tools
    such as SMT solvers to prove continuous-time trace properties of hybrid
    systems.
\end{enumerate}
We survey related work in \Cref{sec:rw} and conclude in \Cref{sec:conc}.

\section{Preliminaries} \label{sec:nsa}

To fix terminology, we review basic concepts from nonstandard analysis,
following the presentation of nonstandard analysis from Henson~\cite{ACH97}.
We will assume notions from basic topology, like open and closed sets,
compactness, and continuity~(e.g., \cite{R12,M20}).

\paragraph*{Nonstandard Analysis}
Nonstandard analysis (NSA) is a mathematical framework that extends any set
$\X$ to another set $\nse\X$ while preserving first-order properties.
More precisely, for every set $\X$ and natural number
$n\geq1$, NSA assigns a subset $\nse A\subseteq(\nse\X)^n$ for every subset
$A\subseteq \X^n$, such that the mapping preserves
\begin{enumerate*}[label=(\arabic*)]
\item boolean set operations;
\item basic diagonals;
\item Cartesian products; and
\item projections.
\end{enumerate*}

Using the definition, we can show that for every $a\in\X$, $\nse(\{a\})=\{\nse
a\}$ for some $\nse a\in\nse\X$; we call such elements $\nse a$ \emph{standard}
elements (of $\nse\X$).
We can also show that every relation $R\subseteq\X^n$ corresponds to a relation
$\nse R\subseteq\nse\X^n$.
Furthermore, every function $f:A\to B$ where $A\subseteq\X^m$ and
$B\subseteq\X^n$ corresponds to a function $\nse f:\nse A\to\nse B$ via
$\Gamma_{\nse f}=\nse(\Gamma_f)$, where the graph $\Gamma_f \subseteq A \times
B$ is the relation $(a, f(a))$.

\paragraph*{Infinitesimals}
We can satisfy the above requirements trivially by taking $\nse\X=\X$ and $\nse
a=a$, but the power of NSA comes when $\nse\X$ has \emph{nonstandard elements},
which are not the image of elements in the original set $\X$.
Most work on NSA uses a particular extension defined using a nonprincipal
ultrafilter on $\N$ (see, e.g., \cite{G12, ACH97, R96}).
The details are not important for our purposes, but a key property of this
extension is that for the real numbers $\R$, the set $\nse\R$ includes
\textit{positive infinitesimals} $\ep\in\I^+$, which are positive quantities
that are smaller than any standard positive number $r\in\R^+$, that is, $\nse
0(\nse\!\!<)\ep(\nse\!\!<)\nse r$ for all $r\in\R^+$.
We will use $\I^+\subseteq\nse\R^+$ to denote the set of positive
infinitesimals.
Dually, there are also \textit{unlimited} numbers in $\nse\R$, for instance
$\omega=\tfrac{1}\ep$, which are larger than any standard positive number: $\nse
r(\nse\!\!<)\omega$ for all $r\in\R$.

\paragraph*{Transfer Principle}
So far, there is little connection between a set $\X$ and its nonstandard
extension $\nse\X$.
A key result in NSA is that nonstandard extensions preserve first-order
properties, which allows us to \emph{transfer} standard definitions and
properties to their nonstandard counterparts.
A bit more formally, we can interpret every first-order formula $\varphi$ over
$\X$ as a subset $\den{\varphi}\subseteq \X^n$ by interpreting the usual
logical connectives and quantifiers as operations on sets;
for instance, $\neg$ is interpreted as the complement,
$\land$ as the intersection, $\lor$ as the union, and $\exists$ as the
projection excluding the quantified variable, and so on, and by interpreting
relation symbols as sets.
For example, the formula $\varphi_1\triangleq 0 < x$ over $\R$ will have
$\den{\varphi_1}=(0,\infty)$.

For every first-order formula $\varphi$ over $\X$, we can define another
formula $\nse\varphi$ over $\nse \X$ by slightly modifying the syntax of
$\varphi$.
Conjunctions, disjunctions, and quantifiers are preserved while every constant
$a$ is replaced with $\nse a$, variable $x$ with a nonstandard variable $X$ over
$\nse\R$, subset $A$ with $\nse A$, function $f$ with $\nse f$, and relation $R$
with $\nse R$.
For example, $\nse\varphi_1=\nse[0<x]=\nse 0(\nse\!<)X$, and the standard
formula $\varphi_2\triangleq\forall x\in\R\,\exists n\in\N\,[x<n]$
corresponds to
the formula $\nse\varphi_2=\forall X\in\nse\R\,\exists
N\in\nse\N\,[X(\nse\!<)N]$.

The \textit{transfer principle} states that any first-order formula $\varphi$
is valid in $\X$ if and only if $\nse\varphi$ is valid in $\nse\X$.
Furthermore, if $\varphi$ has a free variable and $\den{\varphi}$ is the set of
elements in $\X$ that satisfy $\varphi$, then $\nse\den{\varphi}$ is equal to
$\den{\nse\varphi}$ as subsets of $\nse\X$.
Thus in some sense, all theorems from standard mathematics continue to hold
when they talk about nonstandard analogues of standard concepts and
definitions.

For example, $\varphi\triangleq\exists n\in\N\,[r<n]$, where $r$ ranges over
$\R$, corresponds to the nonstandard formula $\nse\varphi=\exists
N\in\nse\N\,[R(\nse\!<)N]$.
We know that $\den{\varphi}$ contains all $r\in\R$ that are less than some
$n\in\N$, i.e., $\den{\varphi}=\R$.
Then by the transfer principle we have
$\den{\nse\varphi}=\nse\den{\varphi}=\nse\R$, so any $R\in\nse\R$ is less than
some $N\in\nse\N$, as we expect for the standard naturals and reals.

Conversely, if $r\in\R$ in $\varphi$ is a constant, then $\nse\varphi=\exists
N\in\nse\N\,[\nse r(\nse\!<)N]$.
This statement is valid: letting $\nse\ceil{-}:\nse\R\to\nse\N$ be
the transfer of
the standard ceiling function, we can take $N=\nse\ceil{\omega}\in\nse\N$, an
unlimited number.
Therefore, by the transfer principle $\varphi$ is valid.
Thus, there is always a natural number larger than $r\in\R$.
While this (standard) fact is trivial, some standard theorems can be easier to
prove for the nonstandard structure than for the standard one.

\paragraph*{Nonstandard Metric Spaces and Shadows}
Nonstandard extensions enable converting an element $a \in \X$ to an element
$\nse a \in \nse\X$, but going in the reverse direction requires more care.
The primary tool is the \emph{shadow} operation, which we recall for metric
spaces.

When we apply NSA to a metric space $(\X,d)$, NSA assigns a function $\nse
d:\nse\X\times\nse\X\to\nse\R$ to the metric $d:\X\times\X\to\R$.
We think of $(\nse\X,\nse d)$ as a \textit{nonstandard} metric space satisfying
the metric space axioms, except the distance $\nse d$ can take on nonstandard
values.
We say that two nonstandard points $P,Q\in\nse \X$ are \textit{infinitely
close}, denoted $P\simeq Q$, if $\nse d(P,Q)$ is a positive infinitesimal or 0.

We say that $P\in\nse\X$ has a \emph{shadow} $p\in\X$, denoted $\sh(P)$, if
$P\simeq\nse p$.
If it exists, the shadow is unique.
For example, the shadow of an infinitesimal $\ep$ is $0$ since $\ep$ is
arbitrarily close to $0$.
Not all nonstandard points have shadows.
For instance, the unlimited number $\omega$ does not have a shadow in $\R$
since there is no standard number that is infinitely close to an unlimited
number.

In addition, we say that $P\in\nse\X$ is \textit{limited} if there exists a
standard point $p\in\X$ and $r\in\R$ such that $\nse d(P,\nse p)<\nse r$.
We will work with \emph{proper metric spaces}, or metric spaces where every
closed and bounded set is compact; examples include $\R$ with the usual
distance, or $\R^n$ for finite $n$ with any norm.
In such metric spaces, any nonstandard limited point $P\in\nse\X$ has a shadow
$\sh(P)$ in $\X$~\cite[Theorem 6.6.1]{DD95}.

\section{Continuous LTL}\label{sec:cltl}

To specify our temporal properties, we introduce Continuous LTL (\cltl), a
fragment of metric interval temporal logic (\mitl)~\cite{AFH96}.
We equip this logic with two semantics, one for discrete-time traces and
another for continuous-time traces, and show that properties holding on a
discrete-time trace continue to hold on the continuous-time trace obtained by
\emph{smoothing} the discrete-time trace.

For the rest of the section, let $\Cont$ be a finite set of variables, where
each $i\in\Cont$ ranges over a proper metric space $X_i$, and let $\dt$ be a
special variable not in $\Cont$ that ranges over $\R^{\geq 0}$ with the usual
Euclidean metric.
Let $\Sigma$ be the set of valuations $\sigma$ over \Cont, i.e.,
$\Sigma\cong\prod_{i\in\Cont}X_i$ endowed with the product topology induced by
the metrics.
Let $\R^{\geq 0}\times\Sigma$ be endowed with the product topology induced by
the maximum metric
$L_\infty((\ep,\sigma),(\ep',\sigma'))=\max\{\abs{\ep-\ep'},d_\Sigma(\sigma,\sigma')\}$.
By abuse of notation, we use the symbol $\ep$ both for standard values in
$\R^{\geq 0}$ and for positive infinitesimals in $\I^+$; which one is meant will
be clear from context.

\subsection[CLTL AP: Topological Formulas]{\cltl AP: Topological
Formulas}\label{subsec:topological-formulas}

We first introduce the atomic propositions for our temporal logic: formulas
that describe a single state of a trace.
To motivate these formulas, our discrete-time traces will consist of
nonstandard states $\sigma\in\nse\Sigma$, i.e., assignments from each variable
$i\in\Cont$ to a nonstandard element $v_i\in\nse X_i$.
To construct a standard, continuous-time trace, the smoothing operation will
apply the shadowing operation to $\sigma$.
In order to ensure that atomic formulas valid on discrete-time traces continue
to hold on the smoothed traces, we want formulas $\varphi$ to be interpreted as
sets of states $\den{\varphi}\subseteq\R^{\geq0}\times\Sigma$ such that:
\begin{equation}
  (\ep,\sigma)\in\nse\den{\varphi}
  \text{ implies }(0,\sh(\sigma))\in\den{\varphi}
  \text{ for all }\ep\in\I^+
  \!\text{ and limited }\sigma\in\nse\Sigma.
  \label{eq:shadow-preservation}
\end{equation}
Suenaga et al.~\cite{SSH13} showed that topological closedness is a sufficient
requirement for the case where formulas do not depend on \dt.
We extend this result to the case where formulas depend on \dt.
To characterize formulas preserved under shadowing, we use a result of NSA
relating the topology with the shadow operation:
\begin{restatable}{thm}{thm:closed-implies-sharp}\label{thm:closed-implies-sharp}
  Let $\Sigma$ have a proper metric, and $A\subseteq\R^{\geq0}\times\Sigma$.
  Suppose $A$ is closed in $\R^{\geq0}\times\Sigma$.
  Then,
  \begin{equation*}
    (\ep,\sigma)\in\nse A
    \text{ implies }(0,\sh(\sigma))\in A
    \text{ for all }\ep\in\I^+
    \!\text{ and limited }\sigma\in\nse\Sigma.
  \end{equation*}
\end{restatable}
Therefore, the formulas $\varphi$ such that $\den{\varphi}$ is closed in
$\R^{\geq 0}\times\Sigma$ satisfy property~\eqref{eq:shadow-preservation}.

\begin{figure}[t]
  \begin{equation*}
    \begin{array}
      {r@{\;}c@{\;}l}
      T/G   & \ni & \displaystyle\tau_\alpha/\gamma_\alpha \Coloneqq{}
      \text{open/closed (resp.) subsets of }\R^{\geq
      0}\times\smash{\textstyle\prod_{i\in\alpha}} X_i \\
      \Open & \ni & O\Coloneqq{}
      \tau_\alpha(x_\alpha)\mid\neg C\mid O\lor O\mid O\land O\mid
      \exists x_i\in
      X_i[O]\quad(x_i\in\Cont)
      \\
      \Clsd & \ni & C\Coloneqq{}
      \gamma_\alpha(x_\alpha)\mid\neg O\mid C\lor C\mid C\land C \mid\exists
      x_i\in\kappa_i[C]\quad(x_i\in\Cont,\den{\kappa_i}\subseteq
      X_i\text{ compact})            \\
      &     & \phantom{C\Coloneqq{}}\mid\forall x_i\in X_i[C]\quad(x_i\in\Cont)
    \end{array}
  \end{equation*}
  \caption{Topological formulas syntax}
  \label{fig:tc-formulas-syntax}
\end{figure}

To make it easier to define atomic formulas that are interpreted as closed
sets, we consider the syntax in \Cref{fig:tc-formulas-syntax}.
Let $\alpha$ be a subset of variables from \Cont.
Each symbol $\tau_\alpha$ and $\gamma_\alpha$ represents an open and a closed
set in $\R^{\geq 0}\times\prod_{i\in\alpha}X_i$, respectively.
Formally, the logic is parametrized by sets of symbols $T$, $G$, and $K$, where
each symbol $\tau_\alpha\in T$ represents an open subset of $\R^{\geq
0}\times\prod_{i\in\alpha}X_i$ and each $\gamma_\alpha\in G$ a closed subset.
The semantics of topological formulas is standard: see \Cref{apx:cltl} for the
definition.
As expected, \Open contains formulas interpreted as open sets, while \Clsd
contains formulas interpreted as closed sets.

\begin{restatable}{thm}{thm:tp-formulas-are-topologically-closed}\label{thm:tp-formulas-are-topologically-closed}
  Let $O\in\Open$ be a topological formula.
  Then $\den{O}$ is open in $\R^{\geq 0}\times\Sigma$.
  Similarly, if $C\in\Clsd$, then $\den{C}$ is closed in $\R^{\geq
  0}\times\Sigma$.
\end{restatable}

By~\Cref{thm:tp-formulas-are-topologically-closed,thm:closed-implies-sharp},
topologically closed formulas are preserved under shadows.

\begin{restatable}{cor}{cor:tp-closed-formulas-shadow-preservation}\label{cor:tp-closed-formulas-shadow-preservation}
  Let $\varphi\in\Clsd$.
  Then, for all limited $\sigma\in\nse\Sigma$ and $\ep\in\I^+$,
  \begin{equation*}
    (\ep,\sigma)\in\den{\nse\varphi}\text{ implies
    }(0,\sh(\sigma))\in\den{\varphi}.
  \end{equation*}
\end{restatable}

Note that the other direction does not hold.
For example, let $\sigma=\{x\mapsto\ep\}$ for an infinitesimal $\ep\in\I^+$ and
$\varphi\triangleq x\leq 0$.
Then $\den{\varphi}=\R^{\geq 0}\times(-\infty,0]$ is closed,
$\sh(\sigma)=\{x\mapsto0\}$, and $\sh(\sigma),0\vDash\varphi$ for any
$\ep\in\I^+$, but $\sigma,\ep\nvDash\nse\varphi$.
But \cref{cor:tp-closed-formulas-shadow-preservation} will be sufficient for
our purposes: thinking of $\sigma$ as a state in the discrete-time trace with
infinitesimal timesteps, and $\sh(\sigma)$ as the corresponding standard state
in the continuous-time trace, the implication shows that state formulas valid
in discrete time continue to be valid in continuous time.

\subsection{\cltl Syntax}

With our atomic propositions set, we define our target temporal logic, called
\emph{continuous linear temporal logic (\cltl)}, which is a fragment of metric
interval temporal logic~\cite{AFH96,RV18}.
Its atomic propositions are topologically closed formulas and intervals are
restricted to indexed closed intervals.
Formally, an \emph{indexed closed interval} $I$ has type $\R^{\geq
0}\to\pow(\R^{\geq 0})$---where $\pow$ is the power set operation---such that
there exist functions $\alpha,\beta:\R^{\geq 0}\to\R^{\geq 0}$ where (1)
$I(\ep)=[\alpha(\ep),\beta(\ep)]$ for all $\ep\in\R^{\geq 0}$ or
$I(\ep)=[\alpha(\ep),\infty)$ for all $\ep\in\R^{\geq 0}$, (2) $\alpha$ and
$\beta$ are right-continuous at $0$, and (3) $\alpha(0)<\beta(0)$.
Intuitively, given a timestep $\ep$, $I(\ep)\subseteq\R^{\geq 0}$ is an
interval: either $[t_1,t_2]$, or $[t,\infty)$, for
$t_1,t_2,t\in\R^{\geq 0}$ where $t_1\leq t_2$.
We call an indexed closed interval \emph{bounded} if
$\den{I}(\ep)=[\alpha(\ep),\beta(\ep)]$ for all $\ep\in\R^{\geq 0}$ for some
$\alpha,\beta:\R^{\geq 0}\to\R^{\geq 0}$.
\begin{defi}[\cltl Syntax]
  \label{def:cltl-syntax}
  The \allbold{continuous linear temporal formulas over $\Cont$} are
  the formulas
  in \cltl, where $C$ is the set of topologically closed formulas over $\Cont$
  (\Cref{fig:tc-formulas-syntax}):
  \begin{align*}
    \cltl\ni{}\Phi \Coloneqq{} &
    C
    \mid\modalg_{I}\Phi
    \mid\Phi_1\modalm_{I}\Phi_2\quad(\den{I}\text{ bounded})
    \mid\Phi_1\lor\Phi_2
    \mid\Phi_1\land\Phi_2
    \mid\forall x_i[\Phi]\quad(x_i\in\Cont),
  \end{align*}
  where $\den{I}:\R^{\geq 0}\to\pow(\R^{\geq 0})$ is an indexed closed
  interval.
\end{defi}

We do not allow negation and implication because negated topologically closed
formulas are not necessarily interpreted as closed sets.
We allow universal quantification over variables, since intersections of closed
sets are closed; it is straightforward to allow existential quantification over
compact sets as in \Cref{fig:tc-formulas-syntax}.

Our logic includes two standard temporal modalities for safety and liveness:
the \textit{globally} modality $\modalg_{I}\Phi$ specifies that $\Phi$ holds
over all time points in the indexed closed interval $I$, while the
\textit{mighty-release} modality $\Phi_1\modalm_{I}\Phi_2$ specifies that
$\Phi_2$ holds until (and including) when $\Phi_1$ holds, which must happen at
some time in $I$.

\subsection{\cltl Semantics}
We provide two semantics to \cltl: one for discrete time, and another for
continuous time.

\subsubsection{Discrete Semantics}
To capture the idea of a continuous-time trace being obtained from a
discrete-time trace with infinitesimal timesteps, our discrete-time semantics
will consider \emph{families} of discrete-time traces, indexed by a strictly
positive \emph{timestep} $\ep \in \R$.
We represent a discrete-time trace as $\tau:\R^+\to\N\to\Sigma$ where (1)
$\tau(\ep,0)$ is constant for all $\ep\in\R^+$ and (2) $\tau(\ep):\N\to\Sigma$
is a discrete trace with timestep $\ep$.
The discrete-time semantics of \cltl resembles that of \mitl, differing only in
the presence of the new timestep variable and interval semantics akin to metric
interval temporal logic for the liveness operator $\modalm_I$.

\begin{figure}[t]
  \centering
  \begin{equation*}
    \begin{array}
      {r@{\;}c@{\;}l@{\;}c@{}l}
      \tau,n,\ep        & \vDashd                              & C
      & \text{if }                           &
      \tau(\ep,n)\in\hatden{C}(\ep),
      \\
      \tau,n,\ep        & \vDashd
      & \modalg_{I}\Phi                      &
      \text{if }        & \text{for all }
      n_f\in\N\cap\bigl(n+\frac{\den{I}(\ep)}{\ep}\bigr),\,
      \tau,n_f,\ep\vDashd\Phi,
      \\
      \tau,n,\ep        & \vDashd
      & \displaystyle\Phi_1\modalm_{I}\Phi_2 & \text{if } &
      \text{there exists
      }n_f\in\N\cap\bigl(n+\frac{\den{I}(\ep)}{\ep}\bigr)\!\text{ such that
      }\tau,n_f,\ep\vDashd\Phi_1,
      \\
      &
      &                                      &            &
      \text{and }\tau,n_f',\ep\vDashd\Phi_2
      \text{ for all }n_f' \in\N\cap[n, n_f],
      \\
      \tau,n,\ep        & \vDashd                              &
      \Phi_1\land\Phi_2 & \text{if }                           &
      \tau,n,\ep\vDashd\Phi_1\text{ and }\tau,n,\ep\vDashd\Phi_2,             \\
      \tau,n,\ep        & \vDashd                              &
      \Phi_1\lor\Phi_2  & \text{if }                           &
      \tau,n,\ep\vDashd\Phi_1\text{ or }\tau,n,\ep\vDashd\Phi_2, \\
      \tau,n,\ep & \vDashd &
      \forall x_i[\Phi] & \text{if } &
      \tau,n,\ep\vDashd\Phi[v/x_i]\text{ for all }v\in X_i.
    \end{array}
  \end{equation*}
  \caption{\cltl discrete-time semantics}\label{fig:cltl-discrete-semantics}
\end{figure}

Formally, \Cref{fig:cltl-discrete-semantics} defines the semantics of \cltl
formulas on discrete traces with variable \emph{positive} timesteps.
For the base case of topologically closed formulas, the atomic formula is read
at the timestep $\ep$.
Given a subset $A\subseteq\R^{\geq 0}\times\Sigma$, denote $\hat{A}:\R^{\geq
0}\to\pow(\Sigma)$ as the function that maps $\ep\in\R^{\geq 0}$ to the set of
$\sigma$ in $\Sigma$ such that $(\ep,\sigma)\in A$, i.e.,
$\hat{A}(\ep)\triangleq\{\sigma:(\ep,\sigma)\in A\}$.
The modalities $\modalg$ and $\modalm$ are similar to \mitl, except for two
differences.
First, the intervals are indexed by the timestep $\ep$, so we use
$\den{I}(\ep)$ as the time interval.
Second, the variable $\ep$ represents the timestep and $n$ represents the number
of steps taken with timestep $\ep$, so the time at step $n$ is $\ep \cdot n$.
This means the number of ticks taken within a time interval $\den{I}(\ep)$ is
$\tfrac{\den{I}(\ep)}{\ep}$;
we use this quantity to define the semantics of the liveness operator.
The semantics for $\land$, $\lor$, and $\forall$ are entirely standard.
We denote $\Phi[v/x_i]$ as $\Phi$ with the value $v$ substituted for $x_i$;
$\Phi[v/x_i]$ is a \cltl formula because
$\den{C[v/x_i]}=\{(\ep,\sigma):(\ep,\sigma[x_i\mapsto v])\in\den{C}\}$ is a
continuous preimage of the closed set $\den{C}$.

\subsubsection{Continuous Semantics}
\begin{figure}[t]
  \centering
  \begin{equation*}
    \begin{array}
      {r@{\;}c@{\;}l@{\;}c@{}l}
      \tau,t                               & \vDashc    & C
      & \text{if } & \tau(t)\in\hatden{C}
      (0),
      \\
      \tau,t                               & \vDashc    &
      \modalg_{I}\Phi                                               &
      \text{if } & \text{for all }
      t_f\in(t+\den{I}(0)),\,\tau,t_f\vDashc\Phi,
      \\
      \tau,t                               & \vDashc    &
      \displaystyle\Phi_1\modalm_{I}\Phi_2 & \text{if } & \text{there exists
      }t_f\in(t+\den{I}(0))\text{ such that }\tau,t_f\vDashc\Phi_1,
      \\
      &            &
      &            &
      \text{and }\tau,t_f'\vDashc\Phi_2 \text{ for all }t_f' \in [t,
      t_f],
      \\
      \tau,t
      & \vDashc    & \Phi_1\land\Phi_2
      & \text{if } & \tau,t\vDashc\Phi_1\text{ and
      }\tau,t\vDashc\Phi_2, \\
      \tau,t                               & \vDashc    &
      \Phi_1\lor\Phi_2                                              &
      \text{if } &
      \tau,t\vDashc\Phi_1\text{ or }\tau,t\vDashc\Phi_2, \\
      \tau,t & \vDashc &
      \forall x_i[\Phi] &
      \text{if } &
      \tau,t\vDashc\Phi[v/x_i]\text{ for all }v\in X_i.
    \end{array}
  \end{equation*}
  \caption{\cltl continuous-time semantics}\label{fig:cltl-continuous-semantics}
\end{figure}

Continuous-time traces are functions $\tau:\R^{\geq 0}\to\Sigma$.
\Cref{fig:cltl-continuous-semantics} presents the continuous-time semantics,
which is again nearly identical to that of \mitl.
The atomic formulas are read at timestep $0$.
The semantics of temporal operators is based on the time $t$: unlike our
discrete-time traces---which are indexed by the number of ticks $n$ and the
timestep $\ep$---continuous-time traces have a single measure of time $t$.

\subsection{Smoothing Operation}\label{subsec:smoothing}

To connect the discrete-time and continuous-time semantics, we define a
\emph{smoothing operation} which takes a family of discrete-time traces and
constructs a continuous-time trace.
Our definition is inspired by Beauxis and Mimram~\cite{BM11}.
\begin{defi}[$\ep$-Smoothing]
  \label{def:smoothing}
  Let $\tau:\R^+\to\N\to\Sigma$ be a discrete trace.
  Let $\ep\in\I^+$ be a positive infinitesimal.
  An \allbold{$\ep$-smoothed trace} $\sm_\ep(\tau):\R^{\geq
  0}\rightharpoonup\Sigma$ is defined by
  \begin{align*}
    t\mapsto\sh\left(\nse\tau\left(\ep,\floor{\frac{\nse t}\ep}\right)\right).
  \end{align*}
\end{defi}
We walk through this definition, working from the inside out.
Intuitively, for a discrete-time trace $\tau:\R^+\to\N\to\Sigma$, if each step
takes time $\ep$, then $\tau(\ep, n)\in\Sigma$ is the state at step $n$.
Therefore at time $t\in\R^{\geq 0}$, the discrete-time trace has taken
$\floor{\tfrac{t}{\ep}}\in\N$ steps.
Similarly, at time $t \in\R^{\geq 0}$, the nonstandard trace
$\nse\tau:\nse\R^+\to\nse\N\to\nse\Sigma$ has taken $\floor{\tfrac{\nse
t}{\ep}}\in\nse\N$ steps, where $\floor{\cdot}:\nse\R\to\nse\N$ is the
nonstandard counterpart of the standard floor function.
Thus, at time $t$, the nonstandard state is $\nse\tau(\ep,\floor{\nse{t} /
\ep})$.
Finally, to define the standard state at time $t$, we take the shadow.

Note that $\sm_\ep(\tau)$ is partial only because the shadow operation $\sh$ is
partial---for instance, the nonstandard state $\nse\tau(\ep,\floor{\nse{t} /
\ep})$ might assign unlimited values to variables.
To guarantee totality, we can use the following notion from nonstandard
analysis.

\begin{defi}[$\ep$-S-continuous Discrete-Time Trace]
  \label{def:ep-s-continuous-discrete-trace}
  Let $\ep\in\I^+$.
  We say that for $N\in\nse\N$, a discrete-time trace $\tau:\R^+\to\N\to\Sigma$
  is \allbold{$\ep$-S-continuous at $N$} if for all $M\in\nse\N$, $\ep
  M\simeq\ep N\text{ implies } \nse\tau(\ep,M)\simeq\nse\tau(\ep,N).
  $
  We call $\tau$ \allbold{$\ep$-S-continuous} if $\tau$ is $\ep$-S-continuous at
  all $N\in\nse\N$ where $\ep N$ is limited.
\end{defi}

In nonstandard analysis, S-continuity~\cite{DD95,R96,ACH97,G12} captures the
idea that infinitesimal perturbations of the inputs result in infinitesimal
changes in the output.
It turns out that this property also ensures that the smoothed trace is total
and continuous.

\begin{restatable}{thm}{thm:total-smoothing}\label{thm:total-smoothing}
  Let $\ep\in\I^+$ and $\tau:\R^+\to\N\to\Sigma$ be an $\ep$-S-continuous
  discrete-time trace.
  Then $\sm_\ep(\tau):\R^{\geq 0}\to\Sigma$ is total and continuous.
\end{restatable}

Although it is not clear how to establish $\ep$-S-continuity at this point, we
will show reasonable sufficient conditions when traces are generated by
programs later in \Cref{sec:whiledt-trace}.

\subsection{Preservation Theorem: Smoothing Principle}%
\label{subsec:smoothing-principle}

We are now ready to show that if a discrete trace satisfies a temporal \cltl
formula, then its smoothed trace does too.
Intuitively, if a discrete-time trace $\tau$ satisfies a \cltl formula $\Phi$
\emph{for all sufficiently small} standard timesteps $\ep$, then with the
transfer principle, the nonstandard discrete-time trace $\nse\tau$ satisfies
$\nse\Phi$ with an \emph{infinitesimal} timestep $\ep$.
Then, using \Cref{cor:tp-closed-formulas-shadow-preservation} as the base case,
we can show that the smoothed continuous-time trace $\sm_\ep(\tau)$ satisfies
the formula $\Phi$.
We write:
\begin{equation*}
  \begin{array}
    {r@{\;}c@{\;}l@{\;}l}
    \tau\vDashd & \Phi & \text{if } & \text{there exists }c>0\text{
    such that for all }0<\ep<c,\,\tau,0,\ep\vDashd\Phi;\text{ and} \\
    \tau\vDashc & \Phi & \text{if } & \tau,0\vDashc\Phi.
  \end{array}
\end{equation*}
\begin{restatable}[Smoothing
  Principle]{thm}{thm:smoothing-principle}\label{thm:smoothing-principle}
  Let $\Phi\in\cltl$.
  Let $\tau:\R^+\to\N\to\Sigma$ be a discrete-time trace.
  Then for all $\ep\in\I^+$ such that $\tau$ is $\ep$-S-continuous,
  $\tau\vDashd\Phi\text{ implies }\sm_\ep(\tau)\vDashc\Phi$.
\end{restatable}
\begin{proof}[Proof Sketch]
  By definition, $\tau\vDashd\Phi$ means
  $\forall\ep\in(0,c)\,[\tau,0,\ep\vDashd\Phi]$ for
  some standard $c\in\R^+$.
  Then by transfer, $\forall\cal E\in(\nse 0,\nse c)\,[\nse\tau,\nse 0,\cal
  E(\nse\!\vDashd)\nse\Phi]$.
  Since $c\in\R^+$ is standard, any positive infinitesimal
  $\ep\in\I^+$ satisfies
  $\ep\in(\nse0,\nse c)$, so it suffices to show that
  $\nse\tau,\nse0,\ep(\nse\!\vDashd)\nse\Phi$ implies
  $\sm_\ep(\tau),0\vDashc\Phi$.
  By induction on the form of $\Phi$.

  The base case of the induction uses that the atomic propositions
  $C$ are closed
  (\Cref{thm:tp-formulas-are-topologically-closed}), which means that they are
  preserved under shadowing (\Cref{thm:closed-implies-sharp}).
  The modal cases also need to match continuous times with discrete ticks;
  otherwise the inductive step is done through definitions from
  \Cref{fig:cltl-discrete-semantics,fig:cltl-continuous-semantics} and NSA.
\end{proof}

Thus, \cltl formulas are preserved under smoothing.

\section{\whiledt
Trace Semantics}\label{sec:whiledt-trace}

The results in the previous section show that we can establish a temporal
property of a continuous-time trace by verifying the same temporal property on
discrete-time traces.
To make a step towards program verification, we define discrete-time and
continuous-time trace semantics for a simple imperative language and then prove
a version of the smoothing principle for program traces.

\begin{figure}[t]
  \centering
  \begin{equation*}
    \begin{array}
      {r@{\;}c@{\;}l@{\;}r@{\;}l}
      \LExp & \ni
      & f                                                      & \Coloneqq
      & x\ {\scriptstyle(x\in\Cont)}\mid
      r\ {\scriptstyle(r\in\R)}\mid\dt\mid r\cdot f\ {\scriptstyle(r\in\R)}\mid
      L(f_1,\ldots,f_n)\ {\scriptstyle (L\subseteq R)}
      \\
      \AExp & \ni
      & a                                                      & \Coloneqq
      & x\ {\scriptstyle(x\in \Var)}\mid f
      \mid R(a_1,\ldots,a_n)\ {\scriptstyle(\den{R}:\R^n\to\R)}
      \\
      \BExp & \ni
      & b                                                      & \Coloneqq
      & \lstinline|true|\mid \lstinline|false|\mid  \neg b\mid
      b_1\land b_2\mid a_1 < a_2
      \\
      \Cmd  & \ni
      & p                                                      & \Coloneqq
      & \lstinline|skip|\mid p_1;p_2
      \mid \lstinline|if $b$ then $p_1$ else $p_2$|\mid x\coloneq
      a\ {\scriptstyle
      (x\in\Var\setminus\Cont)}
      \\
      &
      &                                                        &
      & \mid x\pluseq f\cdot\dt\ {\scriptstyle (x\in\Cont)} \\
      \Prog & \ni
      & w                                                      & \Coloneqq
      & \lstinline|while $b$ do $p$|
    \end{array}
  \end{equation*}
  \caption{Continuous \whiledt syntax}\label{fig:continuous-whiledt-syntax}
\end{figure}

\subsection[While-dt Fragment Syntax]{\whiledt Fragment
Syntax}\label{subsec:whiledt-syntax}

\Cref{fig:continuous-whiledt-syntax} defines the syntax of Continuous \whiledt:
a language with an added infinitesimal timestep \dt.
We extend the continuous variables $\Cont$ of \Cref{sec:cltl} to a finite set
of variables $\Var\supseteq\Cont$.
The non-continuous variables in $\Var\setminus\Cont$ can jump discretely (e.g.,
integers).
Our smoothing principle relies on proper metric spaces (\Cref{sec:cltl}), so we
fix the usual Euclidean (absolute) distance as our metric on $\R$; we write $|x
- y|$ for the distance between two real numbers.

Our language distinguishes a class $\LExp$ of \emph{Lipschitz} expressions,
which will be important when modifying continuous variables.
Formally, given a metric space $(\X,d_x)$, a Lipschitz continuous function
$f_x:\X\to\R$ has a constant $c\in\R$ such that for all $x_1,x_2\in\X$,
$|f_x(x_1)-f_x(x_2)|\leq c\cdot d_x(x_1,x_2)$.
For example, identities $x$ and constant-valued functions $r$ are Lipschitz
continuous.

To ensure that Lipschitz expressions are Lipschitz continuous, we require
operations $L : \R^n \to \R$ in \LExp to be Lipschitz continuous with respect
to the $L_\infty$ maximum metric on $\R^n$:
$L_\infty(\vec{x},\vec{y})=\max_{1\leq i\leq n}\abs{x_i-y_i}$.
For instance, we support operations such as addition and subtraction, and
$\sin$ and $\cos$.
Lipschitz expressions cannot use a general binary multiplication operator
because multiplication is not Lipschitz continuous.
However, we allow multiplication by a constant $r\cdot f$ where $r\in\R$ and
$f$ is a Lipschitz expression.
Otherwise, the arithmetic expressions (\AExp) and boolean expressions (\BExp)
are entirely standard.

The syntax of \whiledt command bodies (\Cmd) is similar to standard, loop-free
While commands, and each Continuous \whiledt program (\Prog) is a single loop.
The main difference compared to standard While programs is that the assignment
command is restricted to non-continuous variables, while continuous variables
can only be modified via the command $x\pluseq f\cdot\dt$, which increments a
continuous variable $x$ by a Lipschitz expression $f$ times the special
variable $\dt$.
This restriction will guarantee the S-continuity of the discrete-time trace
semantics of our programs---which will ensure that the smoothed,
continuous-time traces are total---by limiting the rate of change at each
timestep for continuous variables;
we make this argument formal later in \Cref{thm:whiledt-trace-s-continuity}.

\begin{figure}[t]
  \centering
  \begin{mathpar}
    \den{x}(\ep,\sigma)\triangleq\sigma[x]\and
    \den{r}(\ep,\sigma)\triangleq r\and
    \den{\dt}(\ep,\sigma)\triangleq\ep\and
    \den{R(a_1,\ldots,a_n)}(\ep,\sigma)\triangleq\den{R}(\den{a_1}(\ep,\sigma),\ldots,\den{a_n}(\ep,\sigma))\and
    \den{\zlstinline|true|}(\ep,\sigma)\triangleq\top\and
    \den{\zlstinline|false|}(\ep,\sigma)\triangleq\bot\and
    \den{B(b_1,\ldots,b_n)}(\ep,\sigma)\triangleq\den{B}(\den{b_1}(\ep,\sigma),\ldots,\den{b_n}(\ep,\sigma))
  \end{mathpar}
  \caption{Continuous \whiledt expression
  semantics}\label{fig:whiledt-arithmetic-semantics}
\end{figure}

\subsection{Trace Semantics}\label{subsec:whiledt-trace-semantics}

To give the trace semantics of our \whiledt fragment, we first define the
denotational semantics of arithmetic (and Lipschitz) expressions in
\Cref{fig:whiledt-arithmetic-semantics}.
Let $\Sigma_\Var$ and $\Sigma_\Cont$ be the sets of valuations over $\Var$ and
$\Cont$, respectively; $\Sigma_\Cont$ is the state space $\Sigma$ of
\Cref{sec:cltl}.
For the rest of the paper, $\Sigma$ denotes $\Sigma_\Var$.
The denotation of an arithmetic expression $a$ is a function $\den{a}:\R^{\geq
0}\to\Sigma_\Var\to\R$ that takes in a timestep $\ep\in\R^{\geq 0}$ and a
valuation $\sigma\in\Sigma_\Var$, and returns a value in $\R$.
We use the timestep $\ep$ only to replace the variable \dt.
We write $B=\{\neg,\land,\ldots\}$ for boolean operations.

\begin{figure}[t]
  \centering
  \begin{mathpar}
    \den{\zlstinline|skip|}(\ep,\sigma)\triangleq\sigma\and
    \den{p_1;p_2}(\ep,\sigma)\triangleq\den{p_2}(\ep,\den{p_1}(\ep,\sigma))\and
    \den{\zlstinline|if\ $b$ then\ $p_1$ else\ $p_2$|}(\ep,\sigma)\triangleq
    \begin{cases}
      \den{p_1}(\ep,\sigma) & \text{if }\den{b}(\ep,\sigma)=\top, \\
      \den{p_2}(\ep,\sigma) & \text{if }\den{b}(\ep,\sigma)=\bot
    \end{cases}
    \and
    \den{x\pluseq
    f\cdot\dt}(\ep,\sigma)\triangleq\sigma[\sigma[x]+\ep\cdot\den{f}(\ep,\sigma)/x]\and
    \den{x\coloneq a}(\ep,\sigma)\triangleq\sigma[\den{a}(\ep,\sigma)/x]\and
  \end{mathpar}
  \caption{Continuous \whiledt command
  semantics}\label{fig:whiledt-command-semantics}
\end{figure}

\Cref{fig:whiledt-command-semantics} gives the semantics
$\den{p}:\R^+\to\Sigma_\Var\to\Sigma_\Var$ of a command $p\in\Cmd$.
Most of this semantics is standard, except for the new command $x\pluseq
f\cdot\dt$, for which we define the semantics as incrementing $x$ by
$f\cdot\dt$.
With the command semantics defined, we can now give the trace semantics of
\whiledt programs.
We first give the discrete-time trace semantics.

\begin{defi}[Discrete-Time \whiledt Trace]
  \label{def:whiledt-trace-semantics}
  Let $w\triangleq\lstinline|while $b$ do $p$|$ be a Continuous
  \whiledt program.
  Then the \allbold{full discrete-time program trace of $w$} is a function
  $\Tr_w:\Sigma_\Var\to\R^+\to\N\to\Sigma_\Var$ defined inductively as
  $\Tr_w(\sigma_0,\ep,0)\triangleq\sigma_0$ and
  \begin{equation*}
    \Tr_w(\sigma_0,\ep,n+1)\triangleq
    \begin{cases}
      \den{p}(\ep,\Tr_w(\sigma_0,\ep,n)) & \text{if
      }\den{b}(\ep,\Tr_w(\sigma_0,\ep,n))=\top, \\
      \Tr_w(\sigma_0,\ep,n)              & \text{otherwise.}
    \end{cases}
  \end{equation*}
  The \allbold{S-continuous discrete-time program trace of $w$} is a function
  $\DTr{w}:\Sigma_\Var\to\R^+\to\N\to\Sigma_\Cont$ defined as
  $\DTr{w}(\sigma_0,\ep,n)\triangleq\pi_\Cont(\Tr_w(\sigma_0,\ep,n))$, where
  $\pi_\Cont:\Sigma_\Var\to\Sigma_\Cont$ projects to continuous variables.
\end{defi}

Using the discrete-time semantics, we define the continuous-time semantics of
\whiledt programs by applying the smoothing operation in \Cref{def:smoothing}
to program traces with initial states.

\begin{defi}[$\ep$-Smoothed Continuous-Time \whiledt Trace]
  \label{def:program-smoothing}
  Let $w$ be a Continuous \whiledt program.
  Let $\ep\in\I^+$.
  The \allbold{$\ep$-smoothed continuous-time trace of $w$} is the function
  $\CTr{\ep}{w}:\Sigma_\Var\to\R^{\geq0}\to\Sigma_\Cont$ defined as
  $\CTr{\ep}{w}(\sigma_0)\triangleq\sm_\ep(\DTr{w}(\sigma_0))$ for all
  $\sigma_0\in\Sigma_\Var$, where $\sm_\ep$ is the smoothing operation from
  \Cref{def:smoothing}.
\end{defi}

We treat $\CTr{\ep}{w}$ as the continuous-time semantics of the program $w$; we
emphasize that this semantics \emph{depends on the choice of infinitesimal
timestep $\ep$}.
This dependence is odd---we are using infinitesimals as a tool to define our
standard semantics, and, intuitively, the choice of infinitesimal should not
matter.
We return to this issue in \Cref{sec:ii-traces}.

The discrete-time trace $\DTr{w}(\sigma_0)$ is guaranteed to be
$\ep$-S-continuous for all positive infinitesimals $\ep\in\I^+$.

\begin{restatable}[$\ep$-S-Continuous \whiledt
  Trace]{thm}{thm:whiledt-trace-s-continuity}\label{thm:whiledt-trace-s-continuity}
  Let $w$ be a Continuous \whiledt program.
  Then $\DTr{w}(\sigma_0):\R^+\to\N\to\Sigma_\Cont$ is
  $\ep$-S-continuous for all
  $\sigma_0\in\Sigma_\Var$ and positive infinitesimals $\ep\in\I^+$.
\end{restatable}

Therefore, by \Cref{thm:total-smoothing}, the trace semantics of every \whiledt
program is total and continuous for all initial states $\sigma_0\in\Sigma_\Var$
and infinitesimal timesteps $\ep\in\I^+$.

\begin{restatable}{cor}{cor:whiledt-continuous-trace-totality}\label{cor:whiledt-continuous-trace-totality}
  Let $w$ be a Continuous \whiledt program.
  Then for all infinitesimals $\ep\in\I^+$,
  $\CTr{\ep}{w}(\sigma_0):\R^{\geq0}\to\Sigma_\Cont$ is a total continuous
  function for all $\sigma_0\in\Sigma_\Var$.
\end{restatable}

\paragraph*{Traces are Solutions of Ordinary Differential
  Equations (ODEs)
}
Since our semantics in \Cref{def:program-smoothing} involves NSA, it is not
obvious that our continuous-time semantics is natural.
We justify our semantics by connecting it to ODEs, a well-studied semantics of
hybrid systems, by adapting a result called \emph{stroboscopy} from nonstandard
analysis, following~\cite{ACH97,S07,L04,LS06,DR97,S95}.
Our approach is inspired by Benveniste, Caillaud et
al.~\cite{BBC+18,BBC+12,BCM20,BCM22}.
We assume each continuous variable in $\Cont$ is over $\R$ with the usual
metric;
$\Sigma_\Cont$ is the Euclidean normed vector space $\R^d$, where $d$ is the
number of continuous variables in $\Cont$.
Intuitively, traces of \whiledt programs are solutions of ODEs constructed from
the program.
\begin{restatable}[\whiledt
  Stroboscopy]{thm}{thm:whiledt-stroboscopy-lemma}\label{thm:whiledt-stroboscopy-lemma}
  Let $n\leq d$, and let $x_i\in\Cont$ be distinct variables for
  $i=0,\ldots,n-1$.
  Let $s\in\Cmd$ be $s\triangleq x_0\pluseq f_0\cdot\dt;\cdots;x_{n-1}\pluseq
  f_{n-1}\cdot\dt$, or $s\triangleq\lstinline|skip|$ if $n=0$.
  Let $w\triangleq\lstinline|while true do\ $s$|$.
  Let $\sigma_0\in\Sigma_\Var$.
  Let $f:\R^d\to\R^d$ be such that
  $f(\sigma)=(\den{f_0}(0,\sigma),\ldots,\den{f_{n-1}}(0,\sigma),0,\ldots,0)$,
  substituting \dt with 0.
  Then for all $\ep\in\I^+$, $\CTr{\ep}{w}(\sigma_0):\R^{\geq 0}\to\R^d$ is a
  solution to the initial value problem
  \begin{equation*}
    \frac{d\rho}{dt}=f(\rho(t)),\qquad\rho(0)=\pi_\Cont(\sigma_0),
  \end{equation*}
  and the solution is unique.
  Note that the ODE does not depend on $\ep$.
\end{restatable}
\begin{proof}[Proof Sketch]
  We apply a basic theorem relating the Riemann integral to the nonstandard
  Riemann sum with infinitesimally fine partitions on $\R^d$ (see \cite[Theorem
    8.9]{ACH97}, \cite[Chapter 9.2]{G12}, and \cite[Theorem
  3.5.2]{R96}) to show that
  $\smash{\nse\left(\int_0^tf(\rho(s))ds\right)}\simeq\ep\sum_{i=0}^{N-1}\nse
  f(\sigma_i)$.
  We then show that for any $t\in\R^{\geq 0}$ and $N\in\nse\N$ such that $\nse
  t\simeq\ep N$, we have $\sigma_N-\sigma_0\simeq\ep\sum_{i=0}^{N-1}\nse
  f(\sigma_i)$, and so $\sh(\sigma_N)=\rho(0)+\smash{\int_0^t}f(\rho(s))ds$,
  which is the solution to the initial value problem at time $t$.
  Since $f$ is Lipschitz continuous, the Picard--Lindel\"{o}f theorem ensures
  the uniqueness of the solution (see \Cref{thm:stroboscopy}).
\end{proof}

Therefore, for simple branch-free \whiledt programs that modify continuous
variables, the smoothed trace corresponds to the unique solution of an ODE
constructed from the program.
We consider more general \whiledt programs in \Cref{sec:ii-traces}.

\subsection[Guarded CLTL]{Guarded \cltl}\label{subsec:guarded-cltl}

Like many program properties, temporal properties often require some
precondition to hold.
Specifications in full \mitl can use implication to encode initial conditions,
but \cltl does not support general implication because implication is not
necessarily interpreted as a closed set.
However, a restricted form of implication satisfies our topological conditions
and can encode an initial condition.

\begin{defi}[\gcltl Syntax]
  \label{def:gcltl-syntax}
  The \allbold{guarded CLTL formulas over $\Sigma_\Var$} are the formulas in
  \gcltl:
  \begin{equation*}
    \begin{array}
      {r@{\;}c@{\;}l@{\;}r@{\;}l}
      \text{ICond} & \ni & \varphi & \Coloneqq & \text{first-order
      logic formula over }\Sigma_\Var, \\
      \gcltl       & \ni & \Psi    & \Coloneqq &
      \varphi\to\Phi\mid\Psi_1\land\Psi_2.
    \end{array}
  \end{equation*}
\end{defi}

Assuming that each guard $\varphi$ is interpreted as an arbitrary subset
$\den{\varphi}\subseteq\Sigma_\Var$, the discrete-time $(\dagger = d)$ and
continuous-time $(\dagger = c)$ semantics of \gcltl are straightforward.
\begin{equation*}
  \begin{array}
    {r@{\;}c@{\;}l@{\;}l@{\;}l}
    \tau & \vDash_\dagger   & \varphi\to\Phi    & \text{if} &
    \text{for all }\sigma_0\in\Sigma_\Var,\,\sigma_0\in\den{\varphi}\text{
    implies } \tau(\sigma_0)\vDash_{\dagger}\Phi\text{; and} \\
    \tau & \vDash_{\dagger} & \Psi_1\land\Psi_2 & \text{if} &
    \tau\vDash_{\dagger}\Psi_1\text{ and }\tau\vDash_{\dagger}\Psi_2.
  \end{array}
\end{equation*}
The smoothing principle (\Cref{thm:smoothing-principle}) extends to \gcltl
formulas and program traces.

\begin{restatable}[Program Trace Smoothing
  Principle]{thm}{thm:program-smoothing-principle}\label{thm:program-smoothing-principle}
  Let $\Psi\in\gcltl$.
  Let $\ep\in\I^+$ and $\tau:\Sigma_\Var\to\R^+\to\N\to\Sigma_\Cont$ be an
  $\ep$-S-continuous discrete-time program trace.
  Then
  \begin{equation*}
    \tau\vDashd\Psi\text{ implies }\sm_\ep(\tau)\vDashc\Psi.
  \end{equation*}
\end{restatable}

\begin{proof}[Proof Sketch]
  By induction on the form of $\Psi$.
  The base case is $\varphi\to\Phi$, which is equivalent to
  $\neg\varphi\lor\Phi$.
  Specifically, we show that both (1) $\neg\varphi$ and (2) $\Phi$ are preserved
  under the smoothing operation.
  To prove (1), we show that
  $\sm_\ep(\tau(\sigma_0))(0)=\sh(\nse\tau(\sigma_0,\ep,0))=\pi_\Cont(\sigma_0)$,
  noting that $\neg\varphi$ depends only on the initial state.
  To show (2), we apply the smoothing principle (\Cref{thm:smoothing-principle})
  to each discrete-time trace $\tau(\sigma_0):\R^+\to\N\to\Sigma_\Cont$ for all
  $\sigma_0\in\den{\varphi}$.
  The inductive case is straightforward, since the semantics of $\land$ is
  preserved under smoothing.
\end{proof}

In other words, \gcltl properties of \whiledt discrete-time program traces are
preserved by the smoothing operation, and automatically hold on the
continuous-time trace semantics.

\section{Verifying
Temporal Properties with \whiledt}\label{sec:temporal-whiledt}

Now that we have reduced verifying continuous-time \gcltl properties to
verifying discrete-time \gcltl properties, we design an extension of Hoare
logic to verify the discrete-time properties.
Our proof rules use typical program verification concepts, such as loop
invariants and ranking functions.

\subsection{State Assertion}\label{subsec:state-assertion}

We use the following syntax to define the state assertions of \whiledt
programs.
A \whiledt State Assertion is a first-order logic formula $\varphi$ in \Fml,
with the universal quantifier $\forall$ allowed to range over any kind of
subset $\Pi_i\subseteq X_i$.
\begin{equation*}
  \begin{array}
    {r@{\;}c@{\;}l@{\;}r@{\;}l}
    \Fml & \ni & \varphi & \Coloneqq &
    \top\mid\bot\mid\varphi\land\varphi\mid\neg\varphi\mid
    R(a_1,\ldots,a_n)\ {\scriptstyle (R\in\{<,\leq,\ldots\})}
    \mid\forall
    x_i\in\Pi_i[\varphi]\ {\scriptstyle(x_i\in\Var,\Pi_i\subseteq X_i)}
  \end{array}
\end{equation*}
The arithmetic expressions $a_i$ are the same as in \whiledt.
Since we have negation, $\lor$, $\exists$, and $\rightarrow$ can be encoded
using $\land$, $\neg$, and $\forall$.

\begin{figure}[t]
  \centering
  \begin{equation*}
    \begin{array}
      {r@{\;}c@{\;}l@{\;}r@{\;}l}
      \sigma,\ep & \vDash    &
      \top \text{ always},
      \\
      \sigma,\ep & \vDash    & \bot \text{ never},
      \\
      \sigma,\ep & \vDash    &
      \varphi_1\land \varphi_2
      & \text{if} &
      \sigma,\ep\vDash\varphi_1\text{ and }\sigma,\ep\vDash\varphi_2,         \\
      \sigma,\ep & \vDash    & \neg\varphi
      & \text{if} &
      \sigma,\ep\nvDash\varphi,                                               \\
      \sigma,\ep & \vDash    & R(a_1,\ldots,a_n)
      & \text{if} &
      \den{R}(\den{a_1}(\ep,\sigma),\ldots,\den{a_n}(\ep,\sigma)),            \\
      \sigma,\ep & \vDash    & \forall
      x_i\in\Pi_i[\varphi]
      & \text{if} & \text{for all
      }v_i\in\Pi_i,\sigma[v_i/x_i],\ep\vDash\varphi.
    \end{array}
  \end{equation*}
  \caption{\whiledt state assertion
  semantics}\label{fig:state-assertion-semantics}
\end{figure}

\Cref{fig:state-assertion-semantics} defines when a \whiledt assertion
$\varphi$ is valid in program state $\sigma$ and timestep $\ep$, written
$\sigma,\ep\vDash\varphi$, by induction on the structure of $\varphi$.
The semantics depends on the timestep $\ep$ since $\dt$ may appear in
arithmetic expressions.

We write $\sigma\vDash\varphi$ if there exists a standard positive $c\in\R^+$
such that $\sigma,\ep\vDash\varphi$ for all $\ep\in(0,c)$.
A first-order logic formula $\varphi$ is \emph{valid}, written $\vDash\varphi$,
if there exists $c\in\R^+$ such that for all $\ep\in(0,c)$ and for all
$\sigma\in\Sigma_\Var$, we have $\sigma,\ep\vDash\varphi$.

\subsection[Hoare Triple]{Hoare Triple}\label{subsec:hoare-triple}
Our Hoare triple has the form $\hoare{\varphi}{p}{\psi}$ where $\varphi$ and
$\psi$ are \whiledt assertions and $p$ is a \whiledt command.
A Hoare triple is \textit{valid}, written $\vDash\hoare{\varphi}{p}{\psi}$, if
there exists $c\in\R^+$ such that
\begin{equation*}
  \sigma,\ep\vDash\varphi\text{ implies }
  \den{p}(\ep,\sigma),\ep\vDash\psi
  \text{ for all }\ep\in(0,c)
  \text{ and }\sigma\in\Sigma_\Var.
\end{equation*}

We note that our definition of validity differs slightly from \cite{SH11}, who
chose a specific infinitesimal $\ep\in\I^+$ as the denotation of \dt and
defined their \textdt{Hoare} triple validity in the nonstandard state space
$\nse\Sigma$ as $\vDash\hoare{\varphi}{p}{\psi}$ if for all
$\sigma\in\nse\Sigma$, $\sigma\vDash\nse\varphi$ implies
$\nse\den{p}(\sigma)\vDash\nse\psi$.
We instead keep our denotations and our notion of validity in the standard
spaces $\R^+$ and $\Sigma_\Var$;
we discuss this choice further in \Cref{sec:rw}.

\begin{figure}[t]
  \centering
  \begin{mathpar}
    \inferrule*[right=\ruleskip]{ }{%
      \vdash\hoare{\varphi}{\zlstinline|skip|}{\varphi}
    }[\ruleskip]\label{rule:skip}\quad
    \inferrule*[right=\ruleassign]{ }{%
      \vdash\hoare{\varphi[a/x]}{x\coloneq a}{\varphi}
    }[\ruleassign]\label{rule:assign}\quad
    \inferrule*[right=\ruleseq]{%
      \hoare{\varphi}{p_1}{\phi}\quad
      \hoare{\phi}{p_2}{\psi}
    }{%
      \vdash\hoare{\varphi}{p_1;p_2}{\psi}
    }[\ruleseq]\label{rule:seq}
    \\
    \inferrule*[right=\ruleif]{%
      \hoare{\varphi\land b}{p_1}{\psi}\quad
      \hoare{\varphi\land\neg b}{p_2}{\psi}
    }{%
      \vdash\hoare{\varphi}{\zlstinline|if\ $b$ then\ $p_1$ else\ $p_2$|}{\psi}
    }[\ruleif]\label{rule:if}\quad
    \inferrule*[right=\rulehconseq]{%
      \vDash \varphi\to \varphi'\quad
      \hoare{\varphi'}{p}{\psi'}\quad
      \vDash \psi'\to \psi
    }{%
      \vdash\hoare{\varphi}{p}{\psi}
    }[\rulehconseq]\label{rule:hconseq}
  \end{mathpar}
  \caption{\whiledt command proof
  rules~\cite{SH11}}\label{fig:whiledt-command-proof-rules}
\end{figure}

The proof rules for the Hoare triples are given in
\Cref{fig:whiledt-command-proof-rules}.
These are identical to the standard rules from Hoare logic, and are sound for
our notion of validity.
We also apply \nameref{rule:assign} to a continuous update $x\pluseq
f\cdot\dt$, read as $x\coloneq x+f\cdot\dt$: both commands denote
$\sigma\mapsto\sigma[\sigma[x]+\ep\cdot\den{f}(\ep,\sigma)/x]$, so the rule
gives $\vdash\hoare{\varphi[(x+f\cdot\dt)/x]}{x\pluseq f\cdot\dt}{\varphi}$.

\begin{restatable}[Soundness]{thm}{thm:hoare-logic-soundness}\label{thm:hoare-logic-soundness}
  If $\vdash\hoare{\varphi}{p}{\psi}$, then $\vDash\hoare{\varphi}{p}{\psi}$.
\end{restatable}

\subsection[GCLTL-dt Assertion]{\gcltldt
Assertion}\label{subsec:temporal-assertion}

To define temporal properties of \whiledt programs, we instantiate the results
in \Cref{sec:cltl} to fit our \whiledt state assertions by taking
$T\ni\tau\Coloneqq a_1<a_2$ and $G\ni\gamma\Coloneqq a_1\leq a_2$, where
$a_i\in\AExp$ are continuous, as the open and closed topological atomic formulas
in \Cref{fig:tc-formulas-syntax}, respectively.
We call an arithmetic expression $a\in\AExp$ \emph{continuous} if it mentions
only variables from \Cont and possibly \dt, and contains operators $R$ with
continuous denotations $\den{R}:\R^n\to\R$. %
Here, $a_1$ and $a_2$ are arithmetic expressions from \whiledt;
note that equality can be encoded as a
topologically closed formula $a_1\leq a_2\land a_2\leq a_1$.
These atomic formulas satisfy the required topological properties.

\begin{restatable}{thm}{thm:whiledt-assertion-topology}\label{thm:whiledt-assertion-topology}
  The subsets $\den{\tau},\den{\gamma}\subseteq\R^{\geq0}\times\Sigma_\Var$ are
  respectively open and closed subsets in the topology induced by their metrics.
\end{restatable}

\subsection[GCLTL-dt Proof Rules]{\gcltldt Proof Rules}
\label{subsec:gcltldt}
We can now state temporal properties of \whiledt programs.
For instance, the formula $[0\leq x\leq 1]\to\modalg_{[0,\infty)}[0\leq x\leq
1]$ states that if the continuous variable $x$ starts between 0 and 1, then $x$
will always remain between 0 and 1 throughout the program.

\begin{figure*}[t]
  \centering
  \begin{mathpar}
    \inferrule*[right=\ruleglobal]{%
      \vdash\hoare{\varphi\land b}{p}{\varphi}\quad
      \vDash\varphi\to C
    }{%
      \hbox{\zlstinline|while\ $b$ do\ $p$|}\vdash\varphi\to\modalg_{[0,\infty)}
    C[0/\dt]}[\ruleglobal]\label{rule:global}\quad
    \inferrule*[right=\ruleinit]{%
      \vDash\varphi\to C[0/\dt]
    }{%
      w\vdash\varphi\to C
    }[\ruleinit]\label{rule:init}\\
    \inferrule*[right={\renewcommand{\arraystretch}{0.8}%
        \begin{tabular}[c]{@{}c@{}}\rulemonotonic\\[0em]
          {\tiny$({\bowtie}\in\{\leq,\geq\})$}
    \end{tabular}}]{%
      \vdash\hoare{\varphi\land b\land a_1=z_1\land a_2=z_2}{p}
      {\varphi\land a_1-z_1\bowtie z_2\cdot\dt}\\
      a_1,a_2\text{ continuous}\quad
      \vDash a_2[0/\dt]\bowtie 0\quad
      z_1,z_2,z\text{ fresh}
    }{
      \hbox{\zlstinline|while\ $b$ do\ $p$|}\vdash\varphi\to
      \modalg_{[0,\infty)}\bigl(\forall z[z\bowtie a_1[0/\dt]\lor
      \modalg_{[0,\infty)}(a_1[0/\dt]\bowtie z)]\bigr)
    }[\rulemonotonic]\label{rule:monotonic}%
    \rulealias{\rulemonotonicle}{rule:monotonic-le}%
    \rulealias{\rulemonotonicge}{rule:monotonic-ge}\\
    \inferrule*[right={\renewcommand{\arraystretch}{0.8}%
        \begin{tabular}[c]{@{}c@{}}\ruleconserve\\[0em]
          {\tiny$(\text{derived})$}
    \end{tabular}}]{%
      \vdash\hoare{\varphi\land b\land a_1=z_1\land a_2=z_2}{p}
      {\varphi\land\abs{a_1-z_1}\leq z_2\cdot\dt}\\
      a_1,a_2\text{ continuous}\quad
      \vDash a_2[0/\dt]=0\quad
      z_0,z_1,z_2\text{ fresh}
    }{%
      \hbox{\zlstinline|while\ $b$ do\ $p$|}\vdash(\varphi\land b\land z_0=a_1)
      \to\modalg_{[0,\infty)}(a_1[0/\dt]=z_0)
    }[\ruleconserve]\label{rule:conserve}\\
    \inferrule*[right=\rulemrelease]{%
      \vdash\hoare{\psi\land b\land d=z}{p}{\psi\land d\leq z-\dt}\quad
      z\text{ fresh}\\
      \vDash\varphi\to\psi\quad
      \vDash\varphi_0\to d_0[0/\dt]>0\quad
      d\text{ continuous}\\
      \vDash(\psi\land b)\to d\geq 0\quad
      \vDash(\psi\land\neg b)\to C_1\quad
      \vDash\psi\to C_2
    }{%
      \hbox{\zlstinline|while\ $b$ do\ $p$|}\vdash\varphi\to
      C_1[0/\dt]\modalm_{\left[0,d_0[0/\dt]\right]}\,C_2[0/\dt]%
    }[\rulemrelease]\label{rule:mrelease} \\
    \inferrule*[right=\ruleconseq]{%
      \vDash \varphi\to\varphi'\quad
      w\vdash\varphi'\to\Phi'\quad
      \vDash \Phi'\to\Phi
    }{%
      w\vdash\varphi\to\Phi
    }[\ruleconseq]\label{rule:conseq}\quad
    \inferrule*[right=\rulecombine]{%
      w\vdash(\varphi_1\to\Phi_1)\land(\varphi_2\to\Phi_2)
    }{%
      w\vdash(\varphi_1\land\varphi_2)\to(\Phi_1\land\Phi_2)
    }[\rulecombine]\label{rule:combine}\\
    \inferrule*[right=\ruleand]{
      w\vdash \Psi_1\quad
      w\vdash \Psi_2
    }{ w\vdash\Psi_1\land\Psi_2 }[\ruleand]\label{rule:and}\quad
    \inferrule*[right=\rulelor]{ w\vdash \varphi\to\Phi_1}{
    w\vdash\varphi\to\Phi_1\lor\Phi_2 }[\rulelor]\label{rule:lor}\quad
    \inferrule*[right=\ruleror]{ w\vdash \varphi\to\Phi_2 }{
    w\vdash\varphi\to\Phi_1\lor\Phi_2 }[\ruleror]\label{rule:ror}
  \end{mathpar}
  \caption{\gcltldt proof rules}\label{fig:whiledt-temporal-proof-rules}
\end{figure*}

To prove these temporal properties, we develop a set of proof rules for
temporal assertions, presented in \Cref{fig:whiledt-temporal-proof-rules}.
Safety properties in While programs can be verified using \textit{loop
invariants}, which we capture in rule \nameref{rule:global}: if the initial
condition $\varphi$ is preserved by every loop iteration and implies a
topologically closed formula $C$, then
the program satisfies the \gcltl formula $\varphi\to\modalg_{[0,\infty)}
C[0/\dt]$ under the continuous-time semantics; we write $\varphi[0/\dt]$ to
indicate the formula $\varphi$ with timestep \dt replaced by 0.
Note that the loop invariant $\varphi$ itself is not required to be
topologically closed.

However, loop invariants can be overly rigid:
for example, a quantity such as the energy of a model of an oscillator may
change by a tiny amount at each timestep and still be conserved at all times of
the continuous-time trace.
Rules \nameref{rule:monotonic-le} and \nameref{rule:monotonic-ge}
handle such \emph{approximate} invariants and prove
that a quantity never increases (or never decreases) along the continuous-time
trace.
For ${\bowtie}\triangleq{\leq}$, the premise bounds the change of $a_1$ in one
iteration by $a_2\cdot\dt$, where $a_2[0/\dt]\leq 0$; $a_2$ may be positive for
$\dt>0$, as long as it is at most $0$ in the limit.
The conclusion
$\modalg_{[0,\infty)}\bigl(\forall z[a_1[0/\dt]\geq z\lor
\modalg_{[0,\infty)}(a_1[0/\dt]\leq z)]\bigr)$ states that, at every time and
for every value $z$, either $a_1$ is at least $z$ now or it is at most $z$ from
then on (see \Cref{fig:cltl-continuous-semantics}); this holds exactly when
$a_1[0/\dt]$ is non-increasing.
For ${\bowtie}\triangleq{\geq}$, the rule proves that a quantity
never decreases.
Using both directions, a quantity that is neither increasing nor decreasing is
conserved with the derived rule \nameref{rule:conserve}; in \Cref{sec:examples}
we verify energy conservation with this rule.

Our rules for proving liveness properties are inspired by methods for verifying
termination, where a standard method is to find a nonnegative \textit{ranking
function} that decreases by at least a fixed amount in each loop iteration.
We adapt this idea to rule \nameref{rule:mrelease}, which adds a ranking
function $d$ to rule \nameref{rule:global} and requires that each loop body
execution decrements $d$ by at least \dt.
The initial condition $\varphi$ must imply the loop invariant $\psi$ and make
the ranking function positive; $\psi$ only needs $d\geq 0$ under the guard.
We require a lower bound for the decrement to ensure the loop terminates in
finite time.
The assertion $C_2$ holds as long as the loop executes, and $C_1$ holds at
least once afterwards.
The loop terminates within the time interval $[0,d_0[0/\dt]]$; we write
$d_0$ for the ranking function $d$ with all variable occurrences replaced
with logical variables representing initial values, and similarly $\varphi_0$
for $\varphi$.
We require $d$ to be continuous, so that the termination time bound
converges to $d_0[0/\dt]$ as $\dt$ approaches 0.
In rule \nameref{rule:conseq}, $\vDash\varphi\to\varphi'$ is validity of state
assertions, and $\vDash\Phi'\to\Phi$ means that every continuous-time trace
$\tau$ with $\tau\vDashc\Phi'$ also satisfies $\tau\vDashc\Phi$.
Rule \nameref{rule:init} uses that the smoothed trace starts at the
initial state:
$\CTr{\ep}{w}(\sigma_0)(0)=\pi_\Cont(\sigma_0)$.
Rules \nameref{rule:and}, \nameref{rule:combine}, \nameref{rule:lor},
and \nameref{rule:ror} are straightforward.

Given a \whiledt program $w$, we write $w\vDash\Psi$ if
$\CTr{\ep}{w}\vDashc\Psi$ for all infinitesimals $\ep\in\I^+$.
As expected, our proof system is sound.
\begin{restatable}[Soundness]{thm}{thm:temporal-soundness}\label{thm:temporal-soundness}
  If $w\vdash\Psi$, then $w\vDash\Psi$.
\end{restatable}
\begin{proof}[Proof Sketch]
  By induction on the proof tree.
  Most of the rules follow directly from the \gcltldt and \whiledt trace
  definitions.
  One exception is rule \nameref{rule:monotonic}.
  We use our assumptions to show that one step of the program increases $a_1$ by
  at most $\ep\cdot\nse\den{a_2}(\ep,\sigma)$ (for ${\bowtie}\triangleq{\leq}$),
  where $\nse\den{a_2}(\ep,\sigma)$ is at most infinitesimal whenever
  $\pi_\Cont(\sigma)$ is limited, since $a_2$ is continuous and $a_2[0/\dt]\leq
  0$.
  Summing over the steps between two limited times, as in
  \Cref{thm:whiledt-trace-s-continuity}, $a_1$ increases by at most an
  infinitesimal amount.
  Finally, we use the continuity of $a_1$ to transfer this to the smoothed
  continuous-time trace: $a_1[0/\dt]$ never increases.
\end{proof}

\section{Infinitesimally
Independent Programs}\label{sec:ii-traces}

\begin{wrapfigure}[9]{r}{0.27\linewidth}
  \centering
  \includegraphics{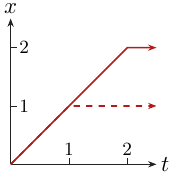}
  \caption{Two traces}
  \label{fig:ii-example}
\end{wrapfigure}

Although the choice of timestep does not affect the validity of a target
\gcltldt property, our trace semantics depends on the choice of infinitesimal,
as mentioned in \Cref{subsec:whiledt-trace-semantics}.
We examine this dependence in an example.

\begin{exa}
  \label{ex:ii-example}
  Consider \lstinline|while ($x$ != 1 && $x$ < 2) {$x$ += dt}| started from
  $x=0$, which
  increments a variable $x$ by the timestep \dt until the loop guard is false.
  Although this program always terminates, the eventual value of $x$ depends on
  the choice of timestep \dt: intuitively, if \dt is of the form
  $\tfrac{1}{n}$ for
  some unlimited integer $n$, then the final value of $x$ is $1$.
  Otherwise, the final value of $x$ lies in $[2,2+\dt)$, so that the
  continuous-time trace flattens at exactly $2$.
  \Cref{fig:ii-example} shows the continuous-time traces for these
  two cases: the
  dashed trace if $\dt=\tfrac{1}{n}$, and the solid trace otherwise.
\end{exa}

While this dependence is not a problem for the soundness of our logic, it may
look a bit strange: we are using nonstandard analysis as a tool to define the
\emph{standard} continuous-time semantics of our programs, and intuitively, the
choice of infinitesimal should not matter---indeed, we have no reason to prefer
one choice over another.
At the same time, programs that depend on the choice of infinitesimal might be
somewhat pathological---for instance, the example program would not exhibit
this dependence if we changed the guard to be $x < 1$ instead of $x \neq 1$.

We previously showed (\Cref{thm:whiledt-stroboscopy-lemma}) that the semantics
of Continuous \whiledt programs with straight-line commands and single
assignments corresponds to the unique solution of an ordinary differential
equation (ODE).
In this section, we show that such programs have semantics independent from the
choice of infinitesimal;
then, we generalize this result to all straight-line commands;
finally, we build up to a sufficient logical condition for the semantics of
branching \whiledt programs to be independent from the choice of infinitesimal.

\subsection{Programs Without Branching}
\label{subsec:stroboscopy}

We showed that the smoothed trace of a program with a straight-line loop body
with single assignments is the unique solution of an ODE in
\Cref{subsec:whiledt-trace-semantics} (\Cref{thm:whiledt-stroboscopy-lemma}).
Since the ODE does not mention the timestep $\ep$, the semantics of these
programs is independent from the choice of infinitesimal.
With a bit more work, we can extend this result to arbitrary straight-line loop
bodies $s\in\Cmd$.
We take the same setup as \Cref{thm:whiledt-stroboscopy-lemma}, i.e., we assume
each continuous variable in $\Cont$ is over $\R$ with the usual metric;
$\Sigma_\Cont$ is the Euclidean normed vector space $\R^d$, where $d$ is the
number of continuous variables in $\Cont$.

\begin{restatable}[Generalized \whiledt
  Stroboscopy]{thm}{thm:whiledt-stroboscopy}\label{thm:whiledt-stroboscopy}
  Let $s\in\Cmd$ be a straight-line command and $\sigma_0\in\Sigma_\Var$ be
  some initial state.
  Suppose $w\triangleq\lstinline|while true do\ $s$|$.
  Then for all $\ep\in\I^+$, $\CTr{\ep}{w}(\sigma_0)$ is the unique solution to
  an initial value problem (IVP) that does not depend on $\ep$.
\end{restatable}

Hence, a Continuous \whiledt program without branching admits a unique trace,
independent from the choice of infinitesimal timestep.

\begin{restatable}{cor}{cor:no-branching-ii}\label{cor:no-branching-ii}
  Let $s\in\Cmd$ be a straight-line command.
  Suppose $w\triangleq\lstinline|while true do\ $s$|$.
  Let $\sigma_0\in\Sigma_\Var$.
  Then for all positive infinitesimals $\ep_1,\ep_2\in\I^+$,
  $\CTr{\ep_1}{w}(\sigma_0)=\CTr{\ep_2}{w}(\sigma_0)$.
\end{restatable}

\subsection{Programs With Branching}%
\label{subsec:infinitesimal-independence}
Now we consider Continuous \whiledt programs with branching.
To simplify our discussion, we consider an equivalent syntax of Continuous
\whiledt called \emph{Switched Continuous \whiledt}.
Specifically, we restrict to programs of the form
\begin{center}
  \small
  \lstinline|while true do (if $b_1$ then $s_1$ else if $b_2$ then $s_2\cdots$ else if $b_{n-1}$ then $s_{n-1}$ else $s_n$)|.
\end{center}
The loop body is a switch statement mapping each state $\sigma$
deterministically to a straight-line command $s\in\Cmd$ that executes in a
single iteration.
We assume that switch case guards partition the state space: the denotations
$\den{b_i}\subseteq\R^{\geq 0}\times\Sigma$ are pairwise disjoint.

Intuitively, the continuous-time trace while the guard $b_i$ is satisfied is
the same as that of $w_i\triangleq\lstinline|while true do $s_i$|$.
Thus, as shown in the picture below, we can partition the trace of $w$ into a
series of partial traces, each corresponding to one branch $w_i$.
By \Cref{cor:no-branching-ii}, the partial trace of $w$ while $w_i$ is
executing---i.e., while $b_i$ remains true---does not depend on the choice of
timestep.
\begin{center}
  \includegraphics{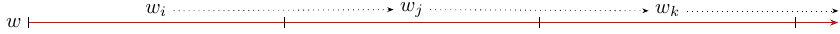}
\end{center}

The problem is when the program trace transitions between branches, for
example, when we switch from $w_i$ to $w_j$ in the above picture.
There are two possible issues.
First, the timestep may affect the termination time of $w_i$, as in
\Cref{ex:ii-example}.
Furthermore, when $w_i$ terminates, the timestep may affect which successor
branch ($w_j$ or $w_k$) is taken.
To avoid these dependencies, we introduce a variant of ranking functions and a
logical requirement using loop invariants to guarantee the following are
independent from the choice of timestep: (1) the branch termination time; and
(2) the choice of successor branches.

\paragraph*{Exact Termination}
Ranking functions only provide an upper bound on termination.
To ensure a branch terminates at the same time for all timesteps, we need a
stronger condition.

\begin{restatable}[Exact ranking
  function]{defi}{def:exact-ranking-function}\label{def:exact-ranking-function}
  Let $b\in\BExp$.
  Let $s\in\Cmd$ be a straight-line command.
  Let $\varphi$ be a formula over $\Sigma$ such that $\varphi$ is an
  invariant of
  $s$ guarded by $b$: $\vDash\hoare{\varphi\land b}{s}{\varphi}$.
  We say that $d\in\AExp$ with $\den{d}:\R^{\geq 0}\to\Sigma\to\R$ is an
  \allbold{exact ranking function supported by $\varphi$ for $s$ guarded by
  $b$} if
  \begin{enumerate}[label=(\alph*)]
    \item \emph{Stopping time at zero:}
      $\lim_{\delta\to0^+}\den{d}(\delta,\sigma)=\den{d}(0,\sigma)$ for all
      $\sigma,\ep\vDash\varphi\land b$;
    \item \emph{Exact stopping time:}
      $\vDash(\varphi\land(d>0))\leftrightarrow(\varphi\land b)$;
    \item \emph{Exact decrease:}
      $\vDash\hoare{\varphi\land b\land z=d}{s}{d=z-\dt}$; and
    \item \emph{Branch-local continuity:} there exist $c\in\R^+$ and
      a continuous $g:\R^{\geq0}\times\Sigma_\Cont\to\R$ such that
      $\den{d}(\delta,\sigma)=g(\delta,\pi_\Cont(\sigma))$ for all
      $\sigma,\ep\vDash\varphi\land b$ and $\delta\in(0,c)$.
  \end{enumerate}
\end{restatable}

Intuitively, an exact ranking function acts like a timer that precisely
measures how long a branch takes to terminate.
Condition (a) ensures that the stopping time, $\den{d}(0,\sigma)$, is the limit
of the timers as $\dt$ approaches zero, and hence independent from the timestep.
Condition (b) requires that the exact ranking function is positive \emph{if
and only if} the guard is satisfied.
Condition (c) guarantees that the function decreases \emph{exactly by the
timestep} in each iteration.
Condition (d) ensures that, on states that satisfy the branch guard, it agrees
with a function $g$ that is continuous in \dt and the continuous variables;
discrete variables may still be read when $\varphi\land b$ specifies them as
constant.

\paragraph*{Infinitesimal Independence}

The existence of an exact ranking function supported by $\varphi$ ensures
that the termination time of a branch is independent from the timestep, as long
as the branch begins in an initial state satisfying $\varphi$.
To guarantee the uniqueness of the overall continuous-time trace, we provide a
logical requirement ensuring that the targets of branch transitions are
independent from the timestep.

To fix notation, let $d_i$ be an exact ranking function supported by
$\varphi_i$ for $s_i$ guarded by $b_i$ for $1\leq i\leq n$.
Intuitively, when $s_i$ terminates, we know that the invariant $\varphi_i$
holds, and the guard $b_i$ is false.
It then suffices to ensure that for each branch $1\leq i\leq n$, there exists a
successor branch $1\leq j\leq n$ such that $\varphi_i$ and $\neg b_i$ imply
$\varphi_j$ and $b_j$.
This requirement is restrictive: each switch case $s_i$ guarded by $b_i$ must
terminate and transition to a unique successor branch.
\Cref{apx:ii-nonterminating} relaxes it to allow switch cases that do not
terminate.

We are now ready to provide the logical requirement for Switched Continuous
\whiledt programs to have continuous-time traces independent from the choice of
timestep.

\begin{restatable}[Infinitesimal independence
  witness]{defi}{def:ii-restrictive}\label{def:ii-restrictive}
  Let $w\triangleq\lstinline|while true do\ $s$|$ where
  \begin{equation*}
    s\triangleq\lstinline|if\ $b_1$ then\ $s_1$ else if\ $b_2$ then\ $s_2\cdots$ else if\ $b_{n-1}$ then\ $s_{n-1}$ else\ $s_n$|.
  \end{equation*}
  We call $\Phi\triangleq\{\varphi_i:1\leq i\leq n\}$ an \allbold{infinitesimal
  independence witness} for $w$ if the denotations $\den{b_i}$ are pairwise
  disjoint and for all $1\leq i\leq n$:
  \begin{enumerate}[label=(\alph*)]
    \item \emph{Exact termination}: $\vDash\hoare{\varphi_i\land
      b_i}{s_i}{\varphi_i}$ and there exists an exact ranking function $d_i$
      supported by $\varphi_i$ for $s_i$ guarded by $b_i$;
    \item \emph{Unique successor branches}:
      there exists $1\leq j\leq n$ such that
      $\vDash(\varphi_i\land\neg b_i)\to(\varphi_j\land b_j)$;
    \item \emph{Transition to positive or zero timers}: either
      $\vDash(\varphi_i\land\neg b_i)\to d_j[0/\dt]>r_i$ for some
      $r_i\in\R^+$, or
      $\vDash(\varphi_i\land\neg b_i)\to d_j[0/\dt]=0$; and
    \item \emph{Progress}: if $\vDash(\varphi_i\land\neg b_i)\to(d_j[0/\dt]=0)$
      and $\vDash(\varphi_j\land\neg b_j)\to(\varphi_k\land b_k)$, then
      $\vDash(\varphi_j\land\neg b_j)\to(d_k[0/\dt]>r_j')$ for some
      $r_j'\in\R^+$.
  \end{enumerate}
\end{restatable}

Intuitively, the exact ranking function $d_i$ in (a) ensures the switch case
$s_i$ guarded by $b_i$ terminates at the same time for all infinitesimal
timestep choices.
The branch-local continuity of $d_i$ (\Cref{def:exact-ranking-function} (d))
ensures that the branch termination time is not sensitive to infinitesimally
small changes in the start state.
The requirement (b) ensures that once the program exits the case $s_i$ guarded
by $b_i$, the program must begin the case $s_j$ guarded by $b_j$; we fix one
such $j$ for each $i$, and since the guards $b_i$ are mutually exclusive, at an
actual exit state, branch $j$ is the one the program runs next.
Finally, conditions (c) and (d) ensure the program does not get stuck in a loop
of branches that each terminate in an infinitesimal amount of time.

\Cref{apx:ii-traces} gives an example of an infinitesimally
independent Continuous
\whiledt program.
Finally, we show that infinitesimal independence is a sufficient condition for
programs to have continuous-time traces that are independent from the choice of
timestep.

\begin{restatable}[Infinitesimal
  Independence]{thm}{thm:infinitesimal-independence}\label{thm:infinitesimal-independence}
  Let $w\in\Prog$ be a Switched Continuous \whiledt program with straight-line
  commands $s_i\in\Cmd$ guarded by $b_i\in\BExp$ for $1\leq i\leq n$.
  Suppose $\Phi$ is an infinitesimal independence witness for $w$.
  Let $\sigma_0\in\Sigma_\Var$ be such that
  $\sigma_0\vDash\varphi_i\land b_i$ for some $\varphi_i\in\Phi$.
  Then for all positive infinitesimals $\ep_1,\ep_2\in\I^+$,
  $\CTr{\ep_1}{w}(\sigma_0)=\CTr{\ep_2}{w}(\sigma_0)$.
\end{restatable}
\begin{proof}[Proof Sketch]
  We first generalize \Cref{cor:no-branching-ii} to allow nonstandard, limited
  start states.
  With this generalization, we prove that when the program is executing a single
  branch, the continuous-time trace does not depend on the choice of timestep.
  This means it suffices to show that (1) branches transition at the same time
  and (2) the transition is independent from the choice of timestep.
  Condition (1) is ensured by the branch-local continuity of exact ranking
  functions.
  Condition (2) is ensured by the requirement from
  \Cref{def:ii-restrictive} that
  for all $i$ there exists a $j$ such that $\vDash(\varphi_i\land\neg
  b_i)\to(\varphi_j\land b_j)$.
\end{proof}

The full proof is detailed in Appendix~\ref{apx:infinitesimal-independence}.
Hence, the continuous-time semantics of infinitesimally independent programs
does not depend on the timestep.

\section{Example Continuous-Time Systems Verified in Continuous
\whiledt}\label{sec:examples}
To illustrate how our program logic can model and verify continuous-time
systems, we present six example systems, each modeled as a \whiledt program.
For each system, we state target properties and verify them, highlighting the
key proof rules and insights involved.

\begin{figure*}[t]
  \centering
  \begin{center}
    \begin{tabular}{c}
      \begin{lstlisting}[style=color-listing]
cont v, z, time, t_decel;
while (v > 0) {
  time += dt; timer += dt;
  if (decel) {t_decel += dt; v += -b * dt};
  z += v * dt;
  if (timer >= ep) {timer := 0; if (m - s < z) {decel := true}}
}\end{lstlisting}
    \end{tabular}
  \end{center}
  \caption{$w_\textsf{train}$}
  \label{fig:train-control}
\end{figure*}
\subsection{Train Control}\label{subsec:train}
\begin{exa}[Train control~\cite{SH11}]\label{ex:train-control}
  A train with position $z$ moves at a constant velocity $v$.
  Every $\texttt{ep}$ seconds, the train checks whether it is within a safety
  distance $s$ from the end of the track at $m$, at which point it starts decelerating
  at a constant deceleration $b$.
\end{exa}

\Cref{fig:train-control} shows a \whiledt program $w_\textsf{train}$ that models
the train control system.
The continuous variable \texttt{time} represents the global time of the system,
and \texttt{t\_decel} represents the total time the train has been
decelerating.
The boolean variable \texttt{decel} represents the deceleration state of the
train, and \texttt{v} represents the velocity of the train.
The variable \texttt{timer} is the time since the last check of the safety
distance and \texttt{ep} is the predetermined time taken between checks.
We do not treat \texttt{timer} as a continuous variable since it resets to zero
at every safety distance check.

\subsubsection*{Safety}
Our target property is that the train never crashes into the end of the
track, given the train starts far enough behind:
\begin{equation*}
  \begin{array}
    {r@{\;}c@{\;}l}
    \Psi&\triangleq&\varphi\to\modalg_{[0,\infty)}[z\leq
    m]\text{, where}\\
    \varphi & \triangleq &
    \neg\texttt{decel}\land
    \texttt{timer} = 0\land
    t_{\text{decel}} = 0\land
    z<m-s                                       \\
    &            & \land
    v\cdot\texttt{ep} +
    \frac{v^{2}}{b}+\left(\frac{v}{b} + 2 v +
    2+\dt\right)\cdot\dt\leq s\\
    &&\land v>0\land b>0\land s>0\land \texttt{ep}>0\land b\cdot\dt\leq 1.
  \end{array}
\end{equation*}
Let $p_\textsf{train}$ be the loop body of $w_\textsf{train}$.
Denote $\Var_0\triangleq\{x_0:x\in\Var\}$ as the \emph{initial value
variables}, which remain constant throughout the program, and let
$\varphi[\Var_0/\Var]$ denote the formula $\varphi$ with all variable
occurrences replaced with logical variables representing initial values.
Then by Hoare logic we can show $p_{\textsf{train}}$ satisfies the invariant
$\psi$ defined as
\begin{equation*}
  \begin{array}{cc}
    \begin{array}
      [t]
      {r@{\;}c@{\;}l}
      \psi&\triangleq&\varphi[\Var_0/\Var]\land\psi_t\land\psi_0\land\psi_1\text{,
      where}\\
      \psi_t & \triangleq & s > 0\land b > 0\land
      \texttt{ep}>0\land b\cdot\dt\leq 1 \\
      \psi_0            & \triangleq & \neg\texttt{decel}\to\psi_{\text{off}},
      \qquad\psi_1 \triangleq \texttt{decel}\to\psi_{\text{on}}
      \\
      \psi_{\text{off}} & \triangleq & \texttt{timer}\in[0,\texttt{ep} + \dt]
      \land t_{\text{decel}} = 0\land v = v_0
      \\
      &            & \land z\in[z_0, m - s + v_0\cdot\texttt{timer}]
      \\
      \psi_{\text{on}}  & \triangleq & v\in[-b \cdot \dt, v_0]\land v =
      v_0 - bt_{\text{decel}}
      \land t_{\text{decel}} \leq \frac{v_0}{b} + \dt
      \\
      &            & \land z \leq m - s +v_0\cdot\texttt{ep}+2 \cdot
      v_0 \cdot \dt
      +v_0t_{\text{decel}}
      \\
      &            & \phantom{\land z \leq}- 0.5bt_{\text{decel}}^2
      +0.5bt_{\text{decel}} \cdot \dt.
    \end{array}
  \end{array}
\end{equation*}
Intuitively, $\psi_t$ describes quantities that must be positive, such as the
polling interval \texttt{ep}, the deceleration $b$, and the safety distance
$s$.
The formula $\psi_0$ describes bounds on the train position $z$ when the train
is not decelerating, and $\psi_1$ describes bounds on the train's position when
it is decelerating.
With some algebra, we have $\vDash\psi\to z\leq m$, so with rule
\nameref{rule:global}:
\begin{equation*}
  w_\textsf{train}\vDash\Psi.
\end{equation*}
Thus if we start in a state
satisfying the initial condition in $\Psi$, the train never
crashes into the end of the track.

\subsubsection*{Liveness}
Denote $\modalf_I\Phi\triangleq\Phi\modalm_I\top$.
Our target property is that the train eventually stops:
\begin{equation*}
  \begin{array}{r@{\;}l}
    \Psi\triangleq&\varphi\to\modalf_{[0,d_0[0/\dt]]}[v\leq0]\text{,
    where}\\
    \varphi\triangleq& z < m - s\land \neg\texttt{decel}\land
    t_{\text{decel}} = 0\land \texttt{timer} = 0\land \texttt{time} = 0\\
    &\land v>0\land b>0\land s>0\land \texttt{ep}>0.
  \end{array}
\end{equation*}
We can prove this liveness property using the ranking function
\begin{equation*}
  d\triangleq\frac{m-s-z_0}{v_0}+\texttt{ep}+\frac{v_0}{b}+2\cdot\texttt{dt}-\texttt{time},
\end{equation*}
where the subscript $0$ denotes the initial value of the variable.
Intuitively, a ranking function must decrement by at least \dt every loop
iteration.
Since time itself increments by \dt every iteration, $-\texttt{time}$ satisfies
this condition.
Ranking functions must also be well-founded, that is, bounded from below by
zero when the loop condition is satisfied.
We can achieve this with an upper bound on the total time it takes for the
train to stop:
\begin{equation*}
  \texttt{time}\leq\frac{m-s-z_0}{v_0}+\texttt{ep}+\frac{v_0}{b}+2\cdot\dt.
\end{equation*}
For the invariant, take $\psi$ defined as
\begin{equation*}
  \begin{array}{cc}
    \begin{array}
      [t]
      {r@{\;}c@{\;}l}
      \psi&\triangleq&\varphi[\Var_0/\Var]\land\psi_t\land\psi_0\land\psi_1\text{,
      where}\\
      \psi_0            & \triangleq & \neg\texttt{decel}\to\psi_{\text{off}},
      \qquad\psi_1            \triangleq
      \texttt{decel}\to\psi_{\text{on}}
      \\
      \psi_{\text{off}} & \triangleq & \texttt{timer}\in[0,\texttt{ep} + \dt]
      \land \texttt{time}\in[0, \frac{m-s-z_0}{v_0} +
      \texttt{timer}]                                               \\
      &            & \land z_0 \leq z\land z = z_0 + v_0 \cdot \texttt{time}
      \land v = v_0\land t_{\text{decel}} = 0
      \\
      \psi_{\text{on}}  & \triangleq & t_{\text{decel}}+\frac{m - s -
      z_0}{v_0} \leq \texttt{time}
      \land\texttt{time} \leq t_{\text{decel}} + \frac{m - s - z_0}{v_0}
      + \texttt{ep} + 2 \cdot \dt                         \\
      &            & \land v \leq v_0 - bt_{\text{decel}}\land
      t_{\text{decel}} \leq \frac{v_0}{b} + \dt.
    \end{array}
  \end{array}
\end{equation*}

In contrast to the safety property invariant, which bounds the train position
$z$, the liveness property invariant bounds the system execution time,
\texttt{time}, to ensure our decreasing function stays positive.
The precondition $\varphi$ implies $\psi$ once $b\cdot\dt\leq 1$: initially
$\texttt{time}=\texttt{timer}=0$, $z=z_0$, $v=v_0$, and $\psi_1$ holds
vacuously; and $d_0[0/\dt]>0$ since $z_0<m-s$ and $v_0,b,\texttt{ep}>0$.
Then, since $\vDash(\psi\land\neg(v>0))\to v\leq 0$, we can use rule
\nameref{rule:mrelease} to conclude
\begin{equation*}
  w_\textsf{train}\vDash\Psi.
\end{equation*}
Thus if the train has a positive initial velocity, it eventually halts.

\begin{figure}[t]
  \centering
  \begin{tabular}{c}
    \begin{lstlisting}[style=color-listing]
cont temp;
while (true) {
  if (heat) {temp += kh * (Th - temp) * dt}
  else {temp += kc * (Ta - temp) * dt};
  if (temp >= H) {heat := false}
  else if (temp <= L) {heat := true};
}\end{lstlisting}
  \end{tabular}
  \caption{$w_\textsf{heater}$}
  \label{fig:heater}
\end{figure}

\subsection{Heater}\label{subsec:heater}
The heater shows the two basic proof patterns: a loop invariant for safety and a
ranking function for liveness.

\begin{exa}[Heater~\cite{BBC+18}]
  \label{ex:heater}
  A heater warms a tank of water in a room with ambient temperature $T_a$.
  Turned on, the heater would bring the water to temperature $T_h>T_a$.
  Following Newton's law of heating and cooling, the temperature
  \texttt{temp} changes at a rate proportional to the difference of the
  temperatures: $\dot{\texttt{temp}}=k_h(T_h-\texttt{temp})$ while the heater is
  on and $\dot{\texttt{temp}}=k_c(T_a-\texttt{temp})$ while it is off.
  The rate constants $k_h,k_c>0$ specify how quickly the water heats up and
  cools down.
  A thermostat switches the heater off when \texttt{temp} reaches the upper
  threshold $H$ and on when it drops to the lower threshold $L$, with $T_a\leq
  L<H\leq T_h$.
\end{exa}

\Cref{fig:heater} shows a \whiledt program $w_\textsf{heater}$ for this system.
The flag \texttt{heat} records whether the heater is on and is not
continuous.
Each iteration first lets the temperature flow for one step: towards
$T_h$ at rate $k_h$ if the heater is on, and towards
$T_a$ at rate $k_c$ if it is off.
Then the thermostat reacts to the new temperature, switching the heater off at
or above $H$ and on at or below $L$.
Between the thresholds, the heater keeps its current state, so the temperature
cycles between $L$ and $H$.

\subsubsection*{Safety 1}

Our target property is that the temperature stays between $T_a$ and $T_h$:
\begin{equation*}
  \Psi
  \triangleq(T_a\leq\texttt{temp}\leq T_h)\to
  \modalg_{[0,\infty)}(T_a\leq\texttt{temp}\leq T_h).
\end{equation*}
We can show with Hoare logic that the following property is a loop invariant:
\begin{equation*}
  \psi\triangleq T_a\leq\texttt{temp}\leq T_h.
\end{equation*}
When the heater is on, one step of the loop updates the temperature to
\begin{equation*}
  \texttt{temp}+k_h(T_h-\texttt{temp})\dt
  =(1-k_h\dt)\texttt{temp}+k_h\dt\cdot T_h.
\end{equation*}
When \dt is small enough ($\dt\leq\min(\tfrac{1}{k_h},\tfrac{1}{k_c})$), this
expression is a weighted average of \texttt{temp} and $T_h$.
Hence, when the heater is on, the temperature stays at most $T_h$.
Similarly, the temperature stays at least $T_a$ while the heater is off.
So the temperature stays in the interval $[T_a,T_h]$, and Hoare logic shows
that $\psi$ is a loop invariant.
Taking $C\triangleq\psi$, with rule \nameref{rule:global}, we can show
\begin{equation*}
  w_\textsf{heater}\vDash\Psi.
\end{equation*}
Thus the temperature never leaves $[T_a,T_h]$, whatever the thresholds.
Rule \nameref{rule:global} only needs a loop invariant, and ours is independent
from the thermostat, so the proof covers every threshold and switching pattern.

\subsubsection*{Liveness}

Suppose $H < T_h$ and let $w_\textsf{heat}$ be the heating phase alone:
\begin{equation*}
  w_\textsf{heat}\triangleq\lstinline|while (temp < H) {temp += kh * (Th - temp) * dt}|.
\end{equation*}
Our target property is that the temperature reaches $H$ in bounded time,
never exceeding $T_h$:
\begin{equation*}
  \Psi
  \triangleq(\texttt{temp}<H<T_h\land k_h>0)\to
  (\texttt{temp}\geq H)\modalm_{[0,d_0[0/\dt]]}(\texttt{temp}\leq T_h).
\end{equation*}
We take the loop invariant and the ranking function
\begin{equation*}
  \psi\triangleq\texttt{temp}\leq T_h\land H<T_h\land k_h>0,\qquad
  d\triangleq\frac{H-\texttt{temp}}{k_h(T_h-H)}.
\end{equation*}
While $\texttt{temp}<H$, one step raises \texttt{temp} by
$k_h(T_h-\texttt{temp})\dt\geq k_h(T_h-H)\dt$, so $d$ drops by at least $\dt$,
and $d\geq 0$ under the loop guard.
On exit, $\texttt{temp}\geq H$.
So with rule \nameref{rule:mrelease}, we can show
\begin{equation*}
  w_\textsf{heat}\vDash\Psi.
\end{equation*}
Thus the heater brings the water to $H$ within
$\tfrac{H-\texttt{temp}_0}{k_h(T_h-H)}$ time units.
Rule \nameref{rule:mrelease} only needs a ranking function that decreases by at
least \dt in every loop iteration; although the temperature approaches $T_h$
exponentially, we can still find such a ranking function.

\subsubsection*{Safety 2}

Our target property is that the temperature stays between $L$ and $H$:
\begin{equation*}
  \begin{array}{r@{\;}c@{\;}l}
    \Psi & \triangleq & (L\leq\texttt{temp}\leq H
      \land(H\leq\texttt{temp}\to\neg\texttt{heat})
    \land(\texttt{temp}\leq L\to\texttt{heat})) \\
    & & {}\to\modalg_{[0,\infty)}(L\leq\texttt{temp}\leq H).
  \end{array}
\end{equation*}
With $\alpha\triangleq k_c(T_h-T_a)$ and $\beta\triangleq k_h(T_h-T_a)$, the
loop invariant is
\begin{equation*}
  \begin{array}{r@{\;}c@{\;}l}
    \psi
    & \triangleq & T_a\leq\texttt{temp}\leq T_h
    \land L-\alpha\dt\leq\texttt{temp}\leq H+\beta\dt \\
    & & {}\land(H\leq\texttt{temp}\to\neg\texttt{heat})
    \land(\texttt{temp}\leq L\to\texttt{heat}).
  \end{array}
\end{equation*}
The thermostat checks the thresholds only after each step, so \texttt{temp} can
overshoot $H$ or $L$ by one step.
Taking $C\triangleq L-\alpha\dt\leq\texttt{temp}\leq H+\beta\dt$, we have
$\vDash\psi\to C$, and $C[0/\dt]$ is $L\leq\texttt{temp}\leq H$.
So with rule \nameref{rule:global}, we can show
\begin{equation*}
  w_\textsf{heater}\vDash\Psi.
\end{equation*}
Thus the overshoot vanishes in continuous time, and the temperature stays
between the thresholds.

\begin{figure*}[t]
  \centering
  \begin{minipage}[b]{0.4\linewidth}
    \centering
    \begin{tabular}{c}
      \begin{lstlisting}[style=color-listing]
cont x, dx;
while (true) {
  dx += -(k / m) * x * dt;
  dx += -(c / m) * dx * dt;
  x += dx * dt;
}\end{lstlisting}
    \end{tabular}
    \caption{$w_\textsf{spring}$}
    \label{fig:harmonic-oscillator}
  \end{minipage}\hfill
  \begin{minipage}[b]{0.5\linewidth}
    \centering
    \begin{tabular}{c}
      \begin{lstlisting}[style=color-listing]
cont theta, omega;
while (true) {
  omega += -kappa * sin(theta) * dt;
  omega += -gamma * omega * dt;
  theta += omega * dt;
}\end{lstlisting}
    \end{tabular}
    \caption{$w_\textsf{pend}$}
    \label{fig:pendulum}
  \end{minipage}
\end{figure*}
\subsection{Oscillating Systems}\label{subsec:oscillator}
We call a system \emph{oscillating} if it has periodic behavior, i.e., has a
component that moves back and forth around a central equilibrium point.  One
example of an oscillating system is the spring-mass system.

\begin{exa}[Spring-mass system]
  \label{ex:spring}
  A mass $m$ oscillates with spring constant $k$ and damping constant $c$.
  The position of the oscillator $x$ is given by the equation
  $m\ddot{x}=-kx-c\dot{x}$.
\end{exa}

\Cref{fig:harmonic-oscillator} shows a \whiledt program
$w_\textsf{spring}$ that
models the damped spring-mass system.
The continuous variables $x$ and \texttt{dx} represent the position and
velocity of the oscillator respectively.
The variable $k>0$ is the spring constant, which is a positive constant that
determines the stiffness of the spring, and $m>0$ is the mass of the oscillating
object.
The variable $c>0$ is the damping coefficient, which is a positive constant
that determines the strength of the damping force.
Another example of an oscillating system is a pendulum.

\begin{exa}[Pendulum]
  \label{ex:pendulum}
  A pendulum of length $l$ with a bob of mass $m$ and damping coefficient
  $c$ follows $\ddot\theta=-\kappa\sin\theta-\gamma\dot\theta$, where
  $\kappa\triangleq\tfrac{g}{l}$ and $\gamma\triangleq\tfrac{c}{m}$.
\end{exa}

\Cref{fig:pendulum} shows a \whiledt program $w_\textsf{pend}$ that models the
pendulum.
The continuous variables $\theta$ and $\omega$ represent the angle and angular
velocity of the pendulum respectively.
The variable $\kappa>0$ is the pendulum constant, which determines the
stiffness of the pendulum, and $\gamma>0$ is the damping coefficient, which
determines the strength of the damping force.
As opposed to the spring-mass system that moves along a fixed line, the
pendulum swings in a circular motion, as shown by the $\sin(\theta)$ term in
the increment to $\omega$.

\subsubsection*{Monotone energy}
The total energy of the spring-mass system is given by
$E\triangleq0.5m\dot{x}^2+0.5kx^2$.
Our target property for the spring-mass system $w_\textsf{spring}$ is that the
energy is non-increasing:
\begin{equation*}
  \Psi_\textsf{spring}
  \triangleq
  \top\to
  \modalg_{[0,\infty)}(\forall z[z\leq E\lor
  \modalg_{[0,\infty)}(E\leq z)]).
\end{equation*}
We can use rule \nameref{rule:monotonic-le} to prove this property.
Let $p_\textsf{spring}$ be the loop body of $w_\textsf{spring}$.
With Hoare logic we can show
\begin{gather*}
  \vdash\hoare{a_1=z_1\land a_2=z_2}{p_\textsf{spring}}
  {a_1-z_1\leq z_2\cdot\dt}\text{, where}\\
  \begin{array}{r@{\;}c@{\;}l}
    a_1 & \triangleq & 0.5\cdot m\cdot\texttt{dx}^2+0.5\cdot k\cdot x^2,\\
    a_2 & \triangleq & -c v_1^2+\dt\cdot\bigl(\frac{c^2}{2m}v_1^2
      -\frac{k^2}{2m}x^2-\frac{kc}{m}x\cdot\texttt{dx}
    +\frac{k^2c}{m^2}x^2\dt+\frac{k}{2}v_1^2(1-\frac{c}{m}\dt)^2\bigr),
    \text{ and}\\
    v_1 & \triangleq & \texttt{dx}-\frac{k}{m}x\cdot\dt.
  \end{array}
\end{gather*}
We can show that $a_1$ is updated every loop iteration by exactly
$a_2\cdot\dt$.
Both $a_1$ and $a_2$ are continuous, and
$a_2[0/\dt]=-c\cdot\texttt{dx}^2\leq 0$, so
with rule \nameref{rule:monotonic-le},
\begin{equation*}
  w_\textsf{spring}\vDash\Psi_\textsf{spring}.
\end{equation*}
Thus the energy of the damped oscillator never increases.

We also show that the total energy of the pendulum,
$E\triangleq(\tfrac{1}{2})\omega^2+\kappa(1-\cos\theta)$, is non-increasing:
\begin{equation*}
  \Psi_\textsf{pend}
  \triangleq
  \top\to
  \modalg_{[0,\infty)}(\forall z[z\leq E\lor
  \modalg_{[0,\infty)}(E\leq z)]).
\end{equation*}
Let $p_\textsf{pend}$ be the loop body of $w_\textsf{pend}$.
Hoare logic shows
\begin{equation*}
  \vdash\hoare{a_1=z_1\land a_2=z_2}{p_\textsf{pend}}{a_1-z_1\leq z_2\cdot\dt},
\end{equation*}
where
\begin{equation*}
  \begin{array}{r@{\;}c@{\;}l}
    a_1 & \triangleq & \frac{1}{2}\omega^2+\kappa(1-\cos\theta),\\
    a_2 & \triangleq &
    \dt\cdot\bigl(\frac{\kappa^2}{2}\sin^2\theta+\frac{\kappa}{2} w_1^2
    +\kappa\gamma\abs{w_1}\bigr)\text{, and}\\
    w_1 & \triangleq & \omega-\kappa\sin\theta\cdot\dt,
  \end{array}
\end{equation*}
using the trigonometric inequality
$\abs{\cos\theta-\cos(\theta+h)-h\sin\theta}\leq\tfrac{h^2}{2}$ and the step
bound $\dt\leq\tfrac{1}{\gamma}$.
Both $a_1$ and $a_2$ are continuous, and $a_2[0/\dt]=0\leq 0$, so with rule
\nameref{rule:monotonic-le},
\begin{equation*}
  w_\textsf{pend}\vDash\Psi_\textsf{pend}.
\end{equation*}
Thus the energy of the pendulum never increases.
In particular, we can show $\cos\theta\geq 1-\tfrac{E_0}{\kappa}$ at all times.
If $E_0<2\kappa$, then $\cos\theta>-1$, so $-\pi<\theta<\pi$, i.e., the
pendulum never swings over the top.

\subsubsection*{Bounded pendulum speed}

Our target property is that the pendulum's speed stays bounded by its initial
energy:
\begin{equation*}
  \Psi
  \triangleq(E_0=E)\to\modalg_{[0,\infty)}(\omega^2\leq 2E_0).
\end{equation*}
Rules \nameref{rule:conseq}, \nameref{rule:init}, \nameref{rule:and}, and
\nameref{rule:combine} add $E_0=E$ at time $0$ to the conclusion of the
monotone energy property:
\begin{equation*}
  w_\textsf{pend}\vDash
  (E_0=E)\to
  ((E_0=E)\land\modalg_{[0,\infty)}(\forall z[z\leq E\lor
  \modalg_{[0,\infty)}(E\leq z)])).
\end{equation*}
The conclusion then implies $E\leq E_0$ at all times, so with
\nameref{rule:conseq},
\begin{equation*}
  w_\textsf{pend}\vDash
  (E_0=E)\to
  \modalg_{[0,\infty)}(E\leq E_0).
\end{equation*}
Since $0.5\omega^2\leq E$, with another application of \nameref{rule:conseq},
\begin{equation*}
  w_\textsf{pend}\vDash\Psi.
\end{equation*}
Thus the pendulum never swings faster than its initial energy allows.

\subsubsection*{Energy conservation}
Suppose $c=0$ for $w_\textsf{spring}$, i.e., the damping coefficient is zero.
Energy conservation for simple harmonic oscillators implies that the energy
$E\triangleq0.5m\dot{x}^2+0.5kx^2$ is constant, where $\dot x$ represents the
variable $\texttt{dx}$ in $w_\textsf{spring}$.
Given the initial energy $E_0$, we can model this property using a \gcltldt
safety formula
\begin{equation*}
  \Psi
  \triangleq(c=0\land E_0=E)\to\modalg_{[0,\infty)}(E=E_0).
\end{equation*}
However, it is not clear how to apply rule \nameref{rule:global} because the
conserved quantity may fluctuate infinitesimally for any timestep $\dt$.
Instead, we use the derived rule \nameref{rule:conserve}.
Let $\varphi\triangleq c=0$.
Hoare logic shows
\begin{equation*}
  \vdash\hoare{\varphi\land a_1=z_1\land
  a_2=z_2}{p_\textsf{spring}}{\varphi\land\abs{a_1-z_1}\leq
  z_2\cdot\dt},
\end{equation*}
where
\begin{equation*}
  a_1
  =0.5\cdot m\cdot\texttt{dx}^2+0.5\cdot k\cdot x^2
  \quad\text{and}\quad
  a_2
  =\dt\cdot\abs{\frac{
      k \left( k^{2} x^{2}\cdot \dt^{2}
        - 2 k m x\cdot\texttt{dx}\cdot\dt + m^{2}\cdot\texttt{dx}^{2} - k m
      x^{2}\right)
  }{2 m^{2}}}.
\end{equation*}
Both $a_1$ and $a_2$ are continuous, and $a_2[0/\dt]=0$, so with rule
\nameref{rule:conserve}, we can show
\begin{equation*}
  w_\textsf{spring}\vDash\Psi.
\end{equation*}
Thus, the energy of the harmonic oscillator is conserved continuously in time.
One step of the program does not conserve the energy, but changes it by
$O(\dt^2)$, which vanishes faster than \dt.
Rule \nameref{rule:conserve} turns such approximate invariants into exact
properties of the continuous-time trace.

We use the derived rule \nameref{rule:conserve} to show that the energy of the
pendulum, given by $E\triangleq0.5\omega^2+\kappa(1-\cos\theta)$, is
conserved in the absence of damping.
With the loop invariant $\varphi\triangleq\gamma=0$, the same calculation from
the monotonicity property gives
$\abs{E'-E}\leq a_2\cdot\dt$ with
$a_2\triangleq\dt\cdot((\tfrac{\kappa^2}{2})\sin^2\theta
+(\tfrac{\kappa}{2})(\omega-\kappa\sin\theta\,\dt)^2)$, and so with the derived
rule \nameref{rule:conserve}:
\begin{equation*}
  w_\textsf{pend}\vDash(\gamma=0\land E_0=E)
  \to\modalg_{[0,\infty)}(E=E_0).
\end{equation*}
Thus, the energy of the pendulum is conserved exactly.

\subsubsection*{Looping pendulum}

Without damping, our target property is that a pendulum with enough energy to
pass the top keeps looping and never stops:
\begin{equation*}
  \Psi
  \triangleq(\gamma=0\land E_0=E)\to
  \modalg_{[0,\infty)}(\omega^2\geq 2E_0-4\kappa).
\end{equation*}
The total energy is conserved, as shown above, so $E=E_0$ at all times.
Since $\kappa(1-\cos\theta)\leq 2\kappa$, rule \nameref{rule:conseq} gives
\begin{equation*}
  w_\textsf{pend}\vDash\Psi.
\end{equation*}
Thus if $E_0>2\kappa$, the angular velocity $\omega$ never reaches $0$, and the
pendulum keeps looping over the top.
This lower bound needs the energy to be conserved, hence we assume no damping.

\begin{figure}[t]
  \centering
  \begin{tabular}{c}
    \begin{lstlisting}[style=color-listing]
cont S, I, R;
while (true) {
  R += gamma * I * dt;
  S += -beta * clamp(S,0,N) * clamp(I,0,N) * dt;
  I += (beta * clamp(S,0,N) * clamp(I,0,N) - gamma * I) * dt;
}\end{lstlisting}
  \end{tabular}
  \caption{$w_\textsf{sir}$}
  \label{fig:sir}
\end{figure}

\subsection{Epidemic}\label{subsec:sir}
Verifying the SIR model of an epidemic requires combining properties proved
separately.
The SIR model is only locally Lipschitz, so we clamp our variables to ensure
the program model updates continuous variables by a globally Lipschitz
function.

\begin{exa}[Kermack--McKendrick~\cite{H00a}]
  \label{ex:sir}
  A population $N$ is split into susceptibles $S$, infected $I$, and
  recovered $R$.
  Susceptibles meet infected individuals and become infected at rate $\beta
  SI$, and infected individuals recover at rate $\gamma I$: $\dot S=-\beta SI$,
  $\dot I=\beta SI-\gamma I$, $\dot R=\gamma I$, with infection rate $\beta>0$
  and recovery rate $\gamma>0$.
\end{exa}

\Cref{fig:sir} shows a \whiledt program $w_\textsf{sir}$ for this system.
The product $SI$ is not Lipschitz, so the program clamps both factors with
$\clamp(x,0,N)\triangleq\max(0,\min(x,N))$, since the population of each
category is at least $0$ and at most the total population $N$.
Let
\begin{equation*}
  \rho\triangleq\tfrac{\gamma}{\beta}
  \quad\text{and}
  \quad\varphi_\textsf{box}\triangleq 0\leq S\land 0\leq I\land 0\leq R\land
  S+I+R\leq N.
\end{equation*}
For $\dt\leq\min(\tfrac{1}{\beta N},\tfrac{1}{\gamma})$, Hoare logic shows that
$\varphi_\textsf{box}$ is a loop invariant: with the order of updates $R$, $S$,
$I$, the quantity $S+I+R$ decreases by $\beta^2SI^2\dt^2\geq 0$ every
iteration.
When $\varphi_\textsf{box}$ is true, one loop iteration updates $S$ by $-\beta
SI\dt\leq 0$ and $R$ by $\gamma I\dt\geq 0$, so rules
\nameref{rule:monotonic-le} and \nameref{rule:monotonic-ge} with $a_2\triangleq
0$ show that $S$ never increases and $R$ never decreases.
We can also show that the total population $S+I+R$ is conserved:
\begin{equation*}
  w_\textsf{sir}\vDash\Psi_\textsf{pop}
  \quad\text{where}\quad
  \Psi_\textsf{pop}\triangleq
  (\varphi_\textsf{box}\land N_0=S+I+R)\to\modalg_{[0,\infty)}(S+I+R=N_0),
\end{equation*}
with the loop invariant $\varphi_\textsf{box}$, $a_1\triangleq S+I+R$, and
$a_2\triangleq\beta^2SI^2\dt$, by rule \nameref{rule:conserve}.

\subsubsection*{Susceptible--recovered invariant}
Our target property is that the product $W\triangleq S\cdot
\exp(\tfrac{R}{\rho})$
is conserved:
\begin{equation*}
  \Psi_\textsf{inv}\triangleq
  (\varphi_\textsf{box}\land W_0=W)
  \to\modalg_{[0,\infty)}(W=W_0).
\end{equation*}
One loop iteration multiplies $W$ by $(1-x)e^x\in[1-x^2,1]$ where
$x\triangleq\beta I\dt$ for small enough \dt such that $\beta I\dt\leq 1$.
So with the loop invariant $\varphi_\textsf{box}$, $a_1\triangleq W$, and
$a_2\triangleq W\beta^2I^2\dt$, rule \nameref{rule:conserve} gives
\begin{equation*}
  w_\textsf{sir}\vDash\Psi_\textsf{inv}.
\end{equation*}
Thus, the product $W=S\cdot \exp(\tfrac{R}{\rho})$ is conserved.

\subsubsection*{Susceptible--recovered relation}

Our target property is a relation between $S$ and $R$:
\begin{equation*}
  \begin{array}{r@{\;}c@{\;}l}
    \Psi & \triangleq &
    (\varphi_\textsf{box}\land S_0=S\land R_0=R)\to
    \modalg_{[0,\infty)}(S=S_0\exp(-\tfrac{R-R_0}{\rho})).
  \end{array}
\end{equation*}
Taking $W_0\triangleq S_0\exp(\tfrac{R_0}{\rho})$, and since
$\exp(\tfrac{R}{\rho})>0$,
$W=W_0$ is equivalent to $S=S_0\exp(-\tfrac{R-R_0}{\rho})$, so rule
\nameref{rule:conseq} gives
\begin{equation*}
  w_\textsf{sir}\vDash\Psi.
\end{equation*}
Thus the number of susceptibles decreases exponentially with respect to how
many people have recovered so far.

\subsubsection*{Threshold}

Our target property is that no epidemic occurs below the threshold:
\begin{equation*}
  \Psi
  \triangleq(\varphi_\textsf{box}\land\beta S\leq\gamma)\to
  \modalg_{[0,\infty)}(\forall z[z\leq I\lor\modalg_{[0,\infty)}(I\leq z)]).
\end{equation*}
We use rule \nameref{rule:monotonic-le} with the loop invariant
\begin{equation*}
  \psi\triangleq\varphi_\textsf{box}\land\beta S\leq\gamma
\end{equation*}
and $a_1\triangleq I$, $a_2\triangleq 0$.
We showed that $S$ never increases, so $\beta S\leq\gamma$ holds at each step,
and then one step changes $I$ by $(\beta S'-\gamma)I\dt\leq 0$, where $S'$ is
the updated value.
So we can show
\begin{equation*}
  w_\textsf{sir}\vDash\Psi.
\end{equation*}
Thus if $\tfrac{\beta S_0}{\gamma}\leq 1$, the number of infected individuals
never grows.

\subsubsection*{Peak}

Our target property is a bound on the peak of the epidemic:
\begin{equation*}
  \Psi
  \triangleq(\varphi_\textsf{box}\land N_0=S+I+R\land W_0=W\land W_0>0)
  \to\modalg_{[0,\infty)}\bigl(I\leq N_0-\rho-\rho\ln(\tfrac{W_0}{\rho})\bigr).
\end{equation*}
By $\Psi_\textsf{pop}$ and $\Psi_\textsf{inv}$, $I=N_0-S-R$ and
$R=\rho\ln(\tfrac{W_0}{S})$ at all times.
Since $\ln y\leq y-1$,
$S+\rho\ln(\tfrac{W_0}{S})\geq\rho+\rho\ln(\tfrac{W_0}{\rho})$.
So rules \nameref{rule:and}, \nameref{rule:combine}, and \nameref{rule:conseq}
give
\begin{equation*}
  w_\textsf{sir}\vDash\Psi.
\end{equation*}
Thus, starting with $R=0$, the number of infected individuals never exceeds
$I_0+S_0-\rho-\rho\ln(\tfrac{S_0}{\rho})$.

\begin{figure}[t]
  \centering
  \begin{tabular}{c}
    \begin{lstlisting}[style=color-listing]
cont t, Lk, c;
while (true) {
  t += dt; x := x + dt;
  if (leak) {Lk += dt; c += -30 * dt};
  if (!leak && c < 30) {c += dt};
  if (leak && (x >= 1 || stop(t, Lk, c))) {leak := false; x := 0};
  if (!leak && x >= 30 && start(t, Lk, c)) {leak := true; x := 0};
}\end{lstlisting}
  \end{tabular}
  \caption{$w_\textsf{burner}$}
  \label{fig:burner}
\end{figure}

\subsection{Gas Burner}\label{subsec:burner}
We show that we can still verify properties even when the program depends on
uninterpreted functions.

\begin{exa}[Leaking gas burner~\cite{ZHR91}]
  \label{ex:burner}
  A gas burner alternates between leaking unlit gas, when its flame goes out
  while the gas valve is open, and not leaking.
  The total leak time grows at rate $1$ during a leak and stays constant
  otherwise.
  The burner's controller is unspecified, except that it stops every leak
  within $1$ second and waits at least $30$ seconds before the next leak may
  start.
\end{exa}

\Cref{fig:burner} shows a \whiledt program $w_\textsf{burner}$ that models the
leaking gas burner.
The continuous variable \texttt{t} is the time and the variable \texttt{x} is
the time spent in the current leak or non-leaking state.
The variable \texttt{Lk} accumulates the total time spent leaking so far and the
flag \texttt{leak} records whether the burner is leaking.
The predicates \texttt{start} and \texttt{stop} are arbitrary expressions in
our language and may depend on the program state.
A leak stops after $1$ second or when \texttt{stop} holds, and a new leak may
start once the gas has not leaked for $30$ seconds and \texttt{start} holds.

Our main target property is from \cite{ZHR91}: the burner leaks for at most
$\tfrac{1}{20}$ of any interval of length at least $60$ seconds.
For verification, we add a ghost credit $c$ that drains at rate $30$ during a
leak and refills at rate $1$ during a gap.
Intuitively, $c$ measures how many seconds the burner can afford to
leak before violating our target property.
We can show our property with a bound on the leak time in any time interval
and a bound on $c$.

\subsubsection*{Leak time bound}
We show a bound on the leak time in every time interval.
Let $t',\texttt{Lk}',c'$ be the values of $t,\texttt{Lk},c$ at some previous
time, respectively.
Then $t-t'$ is the time passed since $t'$, $\texttt{Lk}-\texttt{Lk}'$ is the
leak time since $t'$, and $c'-c$ is the credit spent since $t'$.
Our target property is that the leak time in any time interval is at most
$\tfrac{1}{31}$ of the time interval length plus the credit spent:
\begin{equation*}
  \begin{array}{@{}r@{\;}l@{}}
    \Psi_\texttt{Lk}\triangleq
    \top\to&\modalg_{[0,\infty)}(\forall t'\,\forall\texttt{Lk}'\,\forall c'[
        (t\leq t'\lor\texttt{Lk}'\leq\texttt{Lk}\lor c'\leq c)\\
        &\quad\lor\modalg_{[0,\infty)}(\texttt{Lk}-\texttt{Lk}'\leq
        \tfrac{1}{31}((t-t')+(c'-c)))
    ]).
  \end{array}
\end{equation*}
Let $A\triangleq c+30\cdot\texttt{Lk}-(t-\texttt{Lk})$, the current credit plus
the credit spent minus the credit earned.
We can use rule \nameref{rule:monotonic-le} with the loop invariant
$\psi\triangleq\top$, $a_1\triangleq A$, and $a_2\triangleq 0$ to show that $A$
never increases:
\begin{equation*}
  w_\textsf{burner}\vDash\top\to\modalg_{[0,\infty)}(\forall z[z\leq A
  \lor\modalg_{[0,\infty)}(A\leq z)]).
\end{equation*}
We use \nameref{rule:conseq} to replace $z$ with
$c'+30\cdot\texttt{Lk}'-(t'-\texttt{Lk}')$:
\begin{equation*}
  \begin{array}{@{}r@{\;}l@{}}
    w_\textsf{burner}\vDash
    \top\to&\modalg_{[0,\infty)}(\forall c'\,\forall\texttt{Lk}'\,\forall t'[\,
        c'+30\cdot\texttt{Lk}'-(t'-\texttt{Lk}')\leq
        c+30\cdot\texttt{Lk}-(t-\texttt{Lk})\\
        &\quad\lor\modalg_{[0,\infty)}(
          c+30\cdot\texttt{Lk}-(t-\texttt{Lk})\leq
    c'+30\cdot\texttt{Lk}'-(t'-\texttt{Lk}'))]).
  \end{array}
\end{equation*}
Then with some algebra, we can show
\begin{equation*}
  w_\textsf{burner}\vDash\Psi_\texttt{Lk}.
\end{equation*}
Thus we have shown a bound on the leak time in any time interval.

\subsubsection*{Credit bound}

Our target property is that the credit stays in $[0,30]$:
\begin{equation*}
  \textstyle\Psi_c
  \triangleq(\neg\texttt{leak}\land x=0\land c=0\land t=0)\to
  \modalg_{[0,\infty)}(0\leq c\leq 30).
\end{equation*}
We can relate the credit $c$ to the timer $x$ that measures how long the burner
has been leaking or not leaking since the last switch.
A leak lasts at most $1$ second, so the credit $c$ drains at most $30$ per
leak.
After a leak is stopped, the credit $c$ refills at rate $1$ per second, and the
next leak cannot start until $30$ seconds have passed.
Therefore, when the next leak starts, the credit $c$ must be full at $30$.
Thus we can show the following is a loop invariant:
\begin{equation*}
  \begin{array}{r@{\;}c@{\;}l}
    \psi & \triangleq &
    (\texttt{leak}\to c+30x\geq 30-(t-x-30)\cdot\dt\land 0\leq x<1\land t-x\geq
    30) \\
    & & {}\land(\neg\texttt{leak}\to
    c\geq\min(30,x)-(t-x)\cdot\dt\land 0\leq x\land t-x\geq 0) \\
    & & {}\land c\leq 30+\dt.
  \end{array}
\end{equation*}
Taking $C\triangleq -\dt\cdot t\leq c\leq 30+\dt$, we have $\vDash\psi\to C$,
and $C[0/\dt]$ is $0\leq c\leq 30$.
So with rule \nameref{rule:global}, we can show
\begin{equation*}
  w_\textsf{burner}\vDash\Psi_c.
\end{equation*}
Thus the credit never runs out and never overflows.

\subsubsection*{Target property}

Zhou, Hoare, and Ravn specify and prove that every observation interval of
length at least $60$ leaks for at most a twentieth of it with Duration
Calculus~\cite{ZHR91}: $\Box(L\geq 60\to 20\int\texttt{leak}\leq L)$.
Our logic has no integrals, but we can model the quantity $\int\texttt{leak}$
with the variable \texttt{Lk}, so our target property can be written as
\begin{equation*}
  \begin{array}{r@{\;}l}
    \Psi\triangleq
    &(\neg\texttt{leak}\land\texttt{Lk}=0\land x=0\land c=0\land t=0)\\
    &\to
    \modalg_{[0,\infty)}\forall t'\,\forall
    \texttt{Lk}'[\,\texttt{Lk}'\leq\texttt{Lk}\lor t\leq t'\lor
      \modalg_{[0,\infty)}(t-t'<60\lor20(\texttt{Lk}-\texttt{Lk}')\leq
    t-t')].
  \end{array}
\end{equation*}
By combining $\Psi_\texttt{Lk}$ and $\Psi_c$ with rules \nameref{rule:and} and
\nameref{rule:combine}, we can show
\begin{equation*}
  \begin{array}{@{}r@{\;}l@{}}
    w_\textsf{burner}\vDash
    &(\neg\texttt{leak}\land\texttt{Lk}=0\land x=0\land c=0\land t=0)\\
    &\to(\modalg_{[0,\infty)}(\forall t'\,\forall\texttt{Lk}'\,\forall c'[
          t\leq t'\lor\texttt{Lk}'\leq\texttt{Lk}\lor c'\leq c\\
          &\phantom{\to}\quad\lor\modalg_{[0,\infty)}(\texttt{Lk}-\texttt{Lk}'\leq
          \tfrac{1}{31}((t-t')+(c'-c)))
      ])\\
    &\phantom{\to}\land\modalg_{[0,\infty)}(0\leq c\leq 30)).
  \end{array}
\end{equation*}
Since $0\leq c\leq 30$ at all times, let $c'\triangleq31$.
Then the test $c'\leq c$ is false, so with \nameref{rule:conseq}, we can show
\begin{equation*}
  \begin{array}{@{}r@{\;}l@{}}
    w_\textsf{burner}\vDash
    &(\neg\texttt{leak}\land\texttt{Lk}=0\land x=0\land c=0\land t=0)\\
    &\to\modalg_{[0,\infty)}(\forall t'\,\forall\texttt{Lk}'[
        t\leq t'\lor\texttt{Lk}'\leq\texttt{Lk}
        \lor\modalg_{[0,\infty)}(\texttt{Lk}-\texttt{Lk}'\leq
        \tfrac{1}{31}((t-t')+(31-c)))
    ]).
  \end{array}
\end{equation*}
We know $\texttt{Lk}-\texttt{Lk}'\leq\tfrac{1}{31}((t-t')+(31-c))
\leq\tfrac{1}{31}(t-t')+1$.
Then assuming $t-t'\geq60$, we can show
$20(\texttt{Lk}-\texttt{Lk}')\leq\tfrac{20}{31}(t-t')+20\leq t-t'$.
So with rule \nameref{rule:conseq} we can show
\begin{equation*}
  w_\textsf{burner}\vDash\Psi.
\end{equation*}
Thus the burner meets the leak requirement.
The program branches on the unspecified predicates $\texttt{start}$ and
$\texttt{stop}$, so our proof covers every controller behavior expressible
in our language.

\begin{figure}
  \centering
  \begin{subfigure}[b]{0.44\linewidth}
    \begin{center}
      \includegraphics{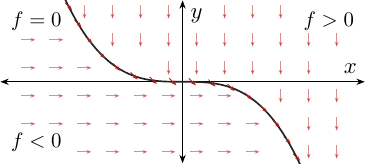}
    \end{center}
    \caption{Phase space projected to the $x$-$y$ plane}
    \label{fig:filippov-phase}
  \end{subfigure}
  \hfill
  \begin{subfigure}[b]{0.53\linewidth}
    \begin{center}
      \begin{tabular}{c}
        \begin{lstlisting}[style=color-listing]
cont x, y, z;
while (x < 1) {
  f := x * x * x + y;
  if (f > 0) {y += -dt; z += dt;}
  else if (f < 0) {x += dt; z += -dt;}
  else {x += 0.5 * dt; y += -0.5 * dt;}
}\end{lstlisting}
      \end{tabular}
    \end{center}
    \caption{Program $w_\textsf{fdi}$}
    \label{fig:filippov-program}
  \end{subfigure}
  \caption{Filippov's differential inclusion}
  \label{fig:filippov}
\end{figure}

\section{Advanced Examples}\label{sec:adv-examples}
To demonstrate the power of our proof system, we consider three examples that
are either not straightforward to model in prior work, or where our semantics
shows novel properties.

\subsection{Sliding Motion}\label{subsec:filippov}
\emph{Sliding motion}~\cite{U92,F88} occurs when two different dynamics on the two
sides of a surface cause a particle to stay on the surface and move in a
direction that neither dynamics specifies.

\begin{exa}[Sliding motion]
  \label{ex:filippov}
  A particle at position $(x,y,z)$ is driven towards the surface $f\triangleq
  x^3+y=0$ from either side: when $f>0$ it moves negative in $y$
  and positive in
  $z$, and when $f<0$ it moves positive in $x$ and negative in $z$.
  The particle moves according to the differential equation
  \begin{equation*}
    \frac{dx}{dt}= \frac{1 - \sgn(x^3+y)}{2},
    \quad\frac{dy}{dt}= -\frac{1 + \sgn(x^3+y)}{2},
    \quad\text{and}
    \quad\frac{dz}{dt}= \sgn(x^3+y),
  \end{equation*}
  where $\sgn(x)$ is the sign of $x$: $1$ if $x>0$, $0$ if $x=0$, and $-1$ if
  $x<0$.
\end{exa}

\Cref{fig:filippov-phase} shows the phase space of Filippov's differential
inclusion for the particle projected to the $x$-$y$ plane.
The solid line is the curve $f\triangleq x^3+y=0$, and the arrows
represent the
velocity of the particle in the phase space: the particle moves
downwards above
$f$, to the right below $f$, and to the bottom right on $f$.
When the dynamics of a particle on both sides of a surface point towards the
surface, the particle slides along the surface by chattering infinitely fast
between the two sides.

\Cref{fig:filippov-program} shows a \whiledt program $w_\textsf{fdi}$
that models
Filippov's differential inclusion.
The variables $x$, $y$, and $z$ track the coordinates of the particle and $f$
tracks the value of $x^3+y$.
If $f>0$, the particle moves down in $y$ and $z$ accumulates $\dt$; if $f<0$,
the particle moves right in $x$ and $z$ accumulates $-\dt$.
Otherwise, the particle moves diagonally to the right and down in $x$ and $y$,
and the $z$-coordinate stays constant.
Existing logics with smooth differential equations can model the chattering
motion by computing the sliding dynamics by hand~\cite{TP21b}.
In contrast, our logic can show the sliding dynamics from loop invariants and a
ranking function.

\subsubsection*{Conservation}

Our target property is the conservation of the quantity $x+y+z$:
\begin{equation*}
  \Psi\triangleq
  (x<1\land x+y+z=c_0)\to\modalg_{[0,\infty)}(x+y+z=c_0).
\end{equation*}
Let $p_\textsf{fdi}$ be the loop body of $w_\textsf{fdi}$.
By Hoare logic we can show $p_\textsf{fdi}$ satisfies the invariant
$x+y+z=c_0$, since every branch of $p_\textsf{fdi}$ transitions to
a state that
satisfies the invariant.
We can then show by rule \nameref{rule:global} that
\begin{equation*}
  w_\textsf{fdi}\vDash\Psi.
\end{equation*}
Thus, the quantity $x+y+z$ is conserved across all time.
This conservation law follows from a simple loop invariant on the program, so
we can verify it without solving the discontinuous differential equation by
hand.

\subsubsection*{Sliding motion}

A key property is that if the particle starts on the surface, it stays on the
surface.
We can model this property using the \gcltldt formula
\begin{equation*}
  \Psi
  \triangleq(x<1\land x^3+y=0)\to\modalg_{[0,\infty)}(x^3+y=0).
\end{equation*}
By Hoare logic, for small enough \dt ($\dt<1$), we can show that
$p_\textsf{fdi}$ satisfies the invariant
\begin{equation*}
  x_0\leq x
  \land-(3A^2+3A+1)\dt\leq x^3+y\leq (3A^2+3A+1)\dt
  \quad\text{where}\quad
  A\triangleq\max(\abs{x_0},1),
\end{equation*}
where $x_0$ is the initial value of $x$.
Then rule \nameref{rule:global}  with $C\triangleq -(3A^2+3A+1)\dt\leq x^3+y\leq
(3A^2+3A+1)\dt$, so that $C[0/\dt]$ is $x^3+y=0$, allows us to conclude that
\begin{equation*}
  w_\textsf{fdi}\vDash\Psi.
\end{equation*}
Thus, the particle always stays on the surface.

\subsubsection*{Liveness}
The sliding particle moves along the surface towards the positive
$x$-direction.
Our target property is that a sliding particle with $x<1$ reaches $x=1$ in
finite time:
\begin{equation*}
  \Psi
  \triangleq
  (x<1\land x^3+y=0)
  \to
  \modalf_{[0,y_0-x_0+2]}(x=1).
\end{equation*}
We can prove this property with the ranking function
\begin{equation*}
  d\triangleq 2+y-x+\dt,
\end{equation*}
which is continuous, supported by the loop invariant
\begin{equation*}
  -\dt\leq x^3+y\land x\leq 1+\dt.
\end{equation*}
The precondition implies this invariant, and
$d_0[0/\dt]=2+y_0-x_0=2-x_0^3-x_0>0$ because $x_0<1$.
Then, with rule \nameref{rule:mrelease} and $C_1\triangleq1\leq
x\leq1+\dt$, we can show
\begin{equation*}
  w_\textsf{fdi}\vDash\Psi.
\end{equation*}
Thus the $x$-coordinate of the particle reaches 1 in finite time.

\begin{figure*}[t]
  \centering
  \begin{minipage}[b]{0.42\linewidth}
    \centering
    \begin{tabular}{c}
      \begin{lstlisting}[style=color-listing]
cont x, y, t;
while (true) {
  if (q) {
    x += (w - vx) * dt;
    y += -vy * dt;
  } else {
    x += -vx * dt;
    y += (w - vy) * dt;
  }
  t += dt;
  if (x <= rx) {q := true}
  else if (y <= ry) {q := false}
}\end{lstlisting}
    \end{tabular}
    \caption{$w_\textsf{tank}$}
    \label{fig:two-tank}
  \end{minipage}\hfill
  \begin{minipage}[b]{0.57\linewidth}
    \centering
    \includegraphics{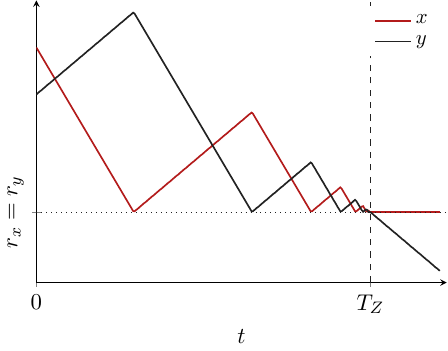}
    \captionsetup{margin=0pt}
    \caption{A possible trace of $w_\textsf{tank}$}
    \label{fig:tank-trace}
  \end{minipage}
\end{figure*}

\subsection{Zeno Tanks}\label{subsec:two-tank}
A Zeno system switches infinitely often in finite time.
Zhang, Johansson, Lygeros, and Sastry modeled Zeno behavior using two tanks of
water~\cite{ZJL+01}.

\begin{exa}[Two tanks~\cite{ZJL+01}]
  \label{ex:two-tank}
  Tank $X$ and tank $Y$, with respective levels $x$ and $y$, drain at constant
  rates $v_x$ and $v_y$, and an inflow $w$ goes to one tank at a time.
  A controller switches the inflow to a tank when its level drops to its
  threshold, $r_x$ or $r_y$.
  If $\max(v_x,v_y)<w<v_x+v_y$, the controller switches infinitely often before
  the Zeno time
  \begin{equation*}
    T_Z\triangleq\frac{x_0+y_0-r_x-r_y}{v_x+v_y-w},
  \end{equation*}
  where $x_0$ and $y_0$ are the initial levels.
\end{exa}

\Cref{fig:two-tank} shows a \whiledt program $w_\textsf{tank}$ for this system.
The flag $q$ records which tank gets the inflow.
Time $t$ records how many seconds have passed.
As the levels approach their thresholds, the controller switches faster and
faster, and switches infinitely often before $T_Z$.
Our semantics guarantees a total trace on $\R^{\geq 0}$, so the trace continues
past $T_Z$.

\Cref{fig:tank-trace} shows a possible trace of $w_\textsf{tank}$ when
$v_x=v_y<w<v_x+v_y$ and $r_x=r_y$.
The inflow switches faster as both levels approach their thresholds;
after the Zeno time $T_Z$, tank $X$ level stays at $r_x$ while tank $Y$ level
keeps decreasing.
This is expected because we check the guard $x\leq r_x$ before $y\leq r_y$ in
the program, so the inflow goes to tank $X$ whenever both levels are below
their thresholds.
If the guards were checked in the opposite order, tank $Y$ level would stay at
$r_y$ after $T_Z$ while tank $X$ level keeps decreasing.

\subsubsection*{Safety}

Let $v\triangleq v_x+v_y-w>0$ be the rate at which the total volume drains.
Our target property is that the total volume decreases at rate $v$:
\begin{equation*}
  \Psi_\textsf{tank}
  \triangleq(x+y+v\cdot t=z_0)\to
  \modalg_{[0,\infty)}(x+y+v\cdot t=z_0).
\end{equation*}
Every iteration changes $x+y$ by exactly $-v\cdot\dt$ and $t$ by $\dt$,
whichever tank gets the inflow.
So with the loop invariant $\top$, $a_1\triangleq x+y+v\cdot t$, and
$a_2\triangleq 0$, rule \nameref{rule:conserve} gives
\begin{equation*}
  w_\textsf{tank}\vDash\Psi_\textsf{tank}.
\end{equation*}
Thus the tanks lose volume at rate $v$, even past infinitely many switches.

\subsubsection*{Liveness}
Let $w_\textsf{tank}'$ be $w_\textsf{tank}$ with loop guard $x+y>r_x+r_y$.
Our target property is that the total volume reaches $r_x+r_y$ by the Zeno
time:
\begin{equation*}
  \Psi
  \triangleq(x+y>r_x+r_y)\to
  \modalf_{[0,d_0[0/\dt]]}(x+y\leq r_x+r_y).
\end{equation*}
We take the loop invariant $\top$ and the ranking function
\begin{equation*}
  d\triangleq\frac{x+y-r_x-r_y}{v}.
\end{equation*}
The ranking function $d$ decreases by exactly $\dt$ per iteration and is
nonnegative under the loop guard; on exit, $x+y\leq r_x+r_y$.
So with rule \nameref{rule:mrelease}, we can show
\begin{equation*}
  w_\textsf{tank}'\vDash\Psi,
\end{equation*}
where $d_0[0/\dt]=T_Z$.
Thus the total volume reaches $r_x+r_y$ by the Zeno time.
Both hybrid automata models~\cite{ZJL+01} and differential temporal dynamic
logic~\cite{P10a} can prove $x\geq r_x$ and $y\geq r_y$ when both tank levels
start above their thresholds.
However, both models define trace semantics that cannot reach the Zeno time
$T_Z$.
In contrast, our continuous-time trace semantics reaches and continues past
$T_Z$.

\subsubsection*{Beyond Zeno time}

We prove properties about the tanks after the Zeno time $T_Z$.
Our target property is that level $x$ is at least $m\triangleq\min(x_0,r_x)$,
even after $T_Z$:
\begin{equation*}
  \Psi_\textsf{floor}
  \triangleq(m\leq x\land(x\leq r_x\to q))\to
  \modalg_{[0,\infty)}(m\leq x).
\end{equation*}
We can show this property with the loop invariant:
\begin{equation*}
  \psi_\textsf{floor}\triangleq m-v_x\dt\leq x\land(x\leq r_x\to q).
\end{equation*}
Whenever $x\leq r_x$, the inflow goes to tank $X$, whose level increases since
$w>v_x$; above $r_x$ its level can drop by at most $v_x\dt$ in one step.
Taking $C\triangleq m-v_x\dt\leq x$, we have $\vDash\psi_\textsf{floor}\to C$,
and $C[0/\dt]$ is $m\leq x$.
So with rule \nameref{rule:global}, we can show
\begin{equation*}
  w_\textsf{tank}\vDash\Psi_\textsf{floor}.
\end{equation*}
Thus the tank $X$ level stays at least $m$ forever.
Our trace semantics is defined for all time, so $\Psi_\textsf{floor}$ also
covers the time after $T_Z$.

Our next target property is an upper bound on level $y$ that decreases at rate
$v$, even after the Zeno time $T_Z$:
\begin{equation*}
  \Psi_\textsf{drain}
  \triangleq(m\leq x\land(x\leq r_x\to q)\land
  x+y+v\cdot t=z_0)\to\modalg_{[0,\infty)}(y\leq z_0-m-v\cdot t).
\end{equation*}
We use rules \nameref{rule:and} and \nameref{rule:combine} to combine
$\Psi_\textsf{floor}$ and $\Psi_\textsf{tank}$ to obtain
\begin{equation*}
  w_\textsf{tank}\vDash(m\leq x\land(x\leq r_x\to q)\land
  x+y+v\cdot t=z_0)\to
  \modalg_{[0,\infty)}(m\leq x\land
  x+y+v\cdot t=z_0).
\end{equation*}
Since $m\leq x$ and $x+y+v\cdot t=z_0$ imply $y\leq z_0-m-v\cdot t$, rule
\nameref{rule:conseq} gives
\begin{equation*}
  w_\textsf{tank}\vDash\Psi_\textsf{drain}.
\end{equation*}
Thus, tank $Y$ keeps draining at rate $v$ after the Zeno time.

\begin{figure*}[t]
  \centering
  \begin{minipage}[b]{0.6\linewidth}
    \centering
    \begin{tabular}{c}
      \begin{lstlisting}[style=color-listing, basicstyle=\ttfamily\scriptsize\color{cornellDarkGray}]
cont x1, x2;
while (x2 < -rho) {
  if (x1 <= 0) {
    if (sgn(x1) * sin(theta)
        + sgn(x2) * cos(theta) >= 0) {
      x1 += (-ve_lo + vp_lo * cos(theta)) * dt;
      x2 += vp_lo * sin(theta) * dt;
    } else {
      x1 += (-ve_lo + vp_hi * cos(theta)) * dt;
      x2 += vp_hi * sin(theta) * dt;
    };
  } else {
    if (sgn(x1) * sin(theta)
        + sgn(x2) * cos(theta) >= 0) {
      x1 += (-ve_hi + vp_lo * cos(theta)) * dt;
      x2 += vp_lo * sin(theta) * dt;
    } else {
      x1 += (-ve_hi + vp_hi * cos(theta)) * dt;
      x2 += vp_hi * sin(theta) * dt;
    };
  };
}\end{lstlisting}
    \end{tabular}
    \caption{$w_\textsf{conflict}$}
    \label{fig:conflict}
  \end{minipage}\hfill
  \begin{minipage}[b]{0.38\linewidth}
    \centering
    \includegraphics{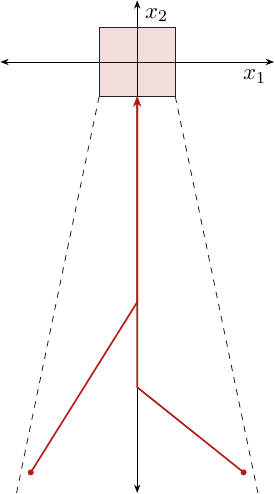}
    \captionsetup{margin=0pt, justification=raggedright}
    \caption{Two traces of $w_\textsf{conflict}$}
    \label{fig:conflict-trace}
  \end{minipage}
\end{figure*}

\subsection{Plane Collision}\label{subsec:conflict}
Zhang, Johansson, Lygeros, and Sastry modeled a two-dimensional plane conflict
resolution problem~\cite{ZJL+01}.
Every execution of their hybrid automaton model avoids collision, only because
executions from some initial states are Zeno: hybrid automata traces are
undefined past the Zeno time.
They note that an implementation of their solution would most likely cause a
collision through sliding motion.
Our trace semantics continues past the Zeno time and we prove that the two
planes collide.

\begin{exa}[{Plane conflict resolution~\cite[Example 2]{ZJL+01}}]
  \label{ex:conflict}
  Two planes, the evader and the pursuer, fly at the same altitude.
  Let the evader be the origin and the pursuer be at $(x_1,x_2)$.
  The pursuer moves relative to the evader with $\dot{x}_1=-v_e+v_p\cos\theta$
  and $\dot{x}_2=v_p\sin\theta$, where $v_e\in[\underline v_e,\overline v_e]$ is
  the speed of the evader, $v_p\in[\underline v_p,\overline v_p]$ that of the
  pursuer, and $\theta$ is their constant relative heading.
  With the switching strategies of~\cite{ZJL+01}, the evader flies at
  $\underline v_e$ when $x_1\leq 0$ and at $\overline v_e$ otherwise, and the
  pursuer flies at $\underline v_p$ when $F(x)\geq 0$ and at $\overline v_p$
  otherwise, where
  $F(x)\triangleq\operatorname{sgn}x_1\sin\theta+\operatorname{sgn}x_2\cos\theta$.
\end{exa}
\Cref{fig:conflict} shows a \whiledt program $w_\textsf{conflict}$ that models
a deterministic version of the hybrid automata from~\cite[Example 2]{ZJL+01}.
The outer conditional switches the speed of the evader, and the inner one the
pursuer.
We take $0<\theta<\tfrac{\pi}{2}$, $0\leq\underline v_e\leq\overline v_e$,
$0\leq\underline v_p\leq\overline v_p$, $\underline v_e < \underline
v_p\cos\theta$, $\overline v_p\cos\theta < \overline v_e$, and start $x_2<0$.
When $x_1\leq0$, the pursuer is to the left of the evader: the evader slows
down to $\underline v_e$, so the pursuer drifts towards the line $x_1=0$.
Likewise, when $x_1>0$, the pursuer is to the right of the evader and drifts
towards $x_1=0$.

\Cref{fig:conflict-trace} shows two possible pursuer traces of
$w_\textsf{conflict}$.
Each pursuer starting in the cone bounded by the two dashed lines moves towards
the line $x_1=0$ and slides along the line into the unsafe shaded region.
Let
\begin{equation*}
  \beta\triangleq\min(\underline v_p\cos\theta-\underline v_e,\;
  \overline v_e-\overline v_p\cos\theta)
  \quad\text{and}\quad
  k\triangleq\frac{\beta}{\overline v_p\sin\theta}.
\end{equation*}
The cone is defined by $\abs{x_1}\leq\rho+k(-\rho-x_2)$, where $\rho>0$ is the
half-width of the unsafe region.
The pursuer moves towards $x_1=0$ at rate at least $\beta$, and towards the
positive $x_2$-direction at rate at most $\overline v_p\sin\theta$, so
the pursuer moves towards $x_1=0$ by at least $k$ every time the pursuer's
$x_2$-coordinate increases by $1$.

\subsubsection*{Collision}
Our target property is that the planes come within $\rho$ of each other:
\begin{equation*}
  \begin{array}{r@{\;}l}
    \Psi\triangleq&
    (x_2<-\rho\land\abs{x_1}\leq\rho+k(-\rho-x_2))\\
    &\to
    \bigl(\abs{x_1}\leq\rho\land x_2=-\rho\bigr)
    \modalm_{[0,d_0[0/\dt]]}\bigl(\abs{x_1}\leq\rho+k(-\rho-x_2)\bigr).
  \end{array}
\end{equation*}
We take the loop invariant and the ranking function
\begin{equation*}
  \psi\triangleq\abs{x_1}\leq\rho+k(-\rho-x_2)\land
  x_2<-\rho+\overline v_p\sin\theta\cdot\dt,
  \quad\text{and}\quad
  d\triangleq-\frac{\rho+x_2}{\underline v_p\sin\theta}.
\end{equation*}
On either side of $x_1=0$, $\abs{x_1}$ decreases at rate at least $\beta$,
while $\rho+k(-\rho-x_2)$ decreases at rate at most $\beta$.
Within one step of $x_1=0$, $\abs{x_1}$ stays below $\rho$.
Every branch has $\dot x_2\geq\underline v_p\sin\theta$, so $d$ decreases by at
least $\dt$ per iteration, and $d>0$ under the loop guard $x_2<-\rho$.
On exit, $x_2\geq-\rho$, so $\psi$ gives
\begin{equation*}
  C_1\triangleq\abs{x_1}\leq\rho\land
  -\rho\leq x_2\leq-\rho+\overline v_p\sin\theta\cdot\dt,
\end{equation*}
and $C_1[0/\dt]$ is $\abs{x_1}\leq\rho\land x_2=-\rho$.
So with rule \nameref{rule:mrelease}, for $\dt<\tfrac{\rho}{\overline
v_e+\overline v_p}$, we can show
\begin{equation*}
  w_\textsf{conflict}\vDash\Psi.
\end{equation*}
Hence, for every $\rho>0$ the pursuer reaches the shaded unsafe region before
time $d_0[0/\dt]$, i.e., the pursuer moves arbitrarily close to the origin in
finite time.
Thus, the pursuer collides with the evader.
Zhang, Johansson, Lygeros, and Sastry anticipated this collision
informally~\cite{ZJL+01}, but their hybrid automaton could not express it.
We prove the collision formally with our rules.

\section{Implementation}\label{sec:implementation}
To verify safety and liveness properties of \whiledt programs, we developed a
series of prototype implementations in the OCaml programming language in about
3000 lines of code.
Our tool checks invariants, ranking functions, monotone or conserved
quantities, and infinitesimal independence by reducing the premises of our
proof rules to SMT queries.
Our implementation can also synthesize invariants and ranking functions.
Our implementation, available through our
\href{https://doi.org/10.5281/zenodo.23068050}{\emph{\textcolor{cornellCarnelian}{Zenodo
repository}}}, is described in \Cref{apx:implementation}.

\paragraph*{Evaluation}
We ran our implementation on the example properties detailed in
\Cref{sec:examples,sec:adv-examples} on an Amazon EC2 r5.2xlarge instance
running Ubuntu 26.04 LTS (amd64) on an Intel Xeon Platinum 8259CL (Cascade
Lake) at 2.5GHz with 8 vCPUs and 64GB of RAM.

\begin{table}[t]
  \centering
  \small
  \caption{Proof rules, query size, and CPU time per property proved}
  \label{tab:benchmark-props}
  {\scriptsize G: \nameref{rule:global}, MR: \nameref{rule:mrelease},
    M$_{\bowtie}$: \nameref{rule:monotonic} ($\bowtie\in\{\leq,\geq\}$),
    Cs: \nameref{rule:conserve},\\
    I: \nameref{rule:init}, A: \nameref{rule:and},
  Cb: \nameref{rule:combine}, C: \nameref{rule:conseq}\par}
  \pgfplotstableread{data/props_table.dat}\propsdata
  \pgfplotstablegetrowsof{\propsdata}%
  \edef\propslast{\the\numexpr\pgfplotsretval-1\relax}%
  \newtoks\propsbody
  \newcommand{\propsappend}[1]{\global\propsbody\expandafter{\the\propsbody#1}}%
  \newcommand{\propscell}[2]{%
    \pgfplotstablegetelem{#1}{#2}\of\propsdata
  \expandafter\propsappend\expandafter{\pgfplotsretval}}%
  \def\propsproved{proved}%
  \newcommand{\propstime}[2]{%
    \pgfplotstablegetelem{#1}{#2_status}\of\propsdata
    \edef\propsstatus{\pgfplotsretval}%
    \ifx\propsstatus\propsproved \propscell{#1}{#2_median}%
  \else \propsappend{{timeout}}\fi}%
  \global\propsbody{}%
  \let\propsprev\relax
  \pgfplotsforeachungrouped \r in {0,...,\propslast}{%
    \pgfplotstablegetelem{\r}{example}\of\propsdata
    \let\propsex\pgfplotsretval
    \ifnum\r=0 \else\ifx\propsex\propsprev\else
    \propsappend{\addlinespace}%
    \fi\fi
    \ifx\propsex\propsprev\else
    \expandafter\propsappend\expandafter{\propsex}%
    \fi
    \let\propsprev\propsex
    \propsappend{&}\propscell{\r}{property}%
    \propsappend{&}\propscell{\r}{rules}%
    \propsappend{&}\propscell{\r}{num_exprs}%
    \propsappend{&}\propstime{\r}{z3}%
    \propsappend{&}\propstime{\r}{cvc5}%
  \propsappend{\\}}%
  \begin{tabular}{@{}lllr
    S[table-format=5.4]S[table-format=5.4]@{}}
    \toprule
    Example & Property & Rules & Exprs
    & {Z3 (ms)} & {cvc5 (ms)} \\
    \midrule
    \the\propsbody
    \bottomrule
  \end{tabular}
\end{table}

\Cref{tab:benchmark-props} shows the results of verifying temporal properties
with Z3~\cite{MB08} and cvc5~\cite{BBB+22}.
We record the rules used in the verification, the number of distinct subterms
in the SMT2 queries (Z3's \texttt{num-exprs} statistic), and the median CPU
time taken to verify the temporal properties across ten trials, with a timeout
of 10 minutes per trial.
Solver Z3 proves all 28 properties, and cvc5 times out on 8 of them.
Of the 20 properties both solvers can prove, Z3 is faster on 16, often by
orders of magnitude, e.g., \SI{18}{\ms} versus \SI{48}{\s} for the liveness of
$w_\textsf{heater}$.
Solver cvc5 is faster on the other 4, by at most a factor of about 5; all but
one of the 4 take Z3 under \SI{50}{\ms}.
The exception, the collision property of $w_\textsf{conflict}$, takes Z3
\SI{33}{\s} and cvc5 \SI{7}{\s}.
It is future work to characterize the classes of continuous-time properties
each solver is better suited to verify.

Our tool has four synthesizers.
Synthesizer \emph{Spacer} solves invariant queries as constrained Horn clauses
with Z3's Spacer engine~\cite{KGC+13,KGC16}.
Synthesizers \emph{SyGuS/cvc5} and \emph{SyGuS/Z3} solve invariants and ranking
functions as syntax-guided synthesis problems~\cite{ABJ+13}, with cvc5 alone or
with cvc5 proposing candidates and Z3 finding counterexamples.
Finally, synthesizer \emph{Template} finds ranking functions with integer
coefficients by template-based CEGIS~\cite{CS01,PR04,STB+06}.
The details of our synthesizers are described in \Cref{apx:implementation}.

\Cref{tab:benchmark-synth} shows the results of synthesizing invariants and
ranking functions.
For each ingredient, we record the fastest synthesizer that succeeded, the CPU
time it took, and the number of distinct subterms in the synthesized
expression, with a timeout of 30 minutes per run.
We also record the CPU time taken to verify the synthesized ingredient with Z3
and cvc5, with a timeout of 10 minutes per run.
Of the 18 ingredients we attempted, our tool synthesized 4.
Two of the four take under a second; the liveness invariant of $w_\textsf{fdi}$
takes SyGuS/Z3 about 10 minutes and that of $w_\textsf{tank}$ about 1.5
seconds.
\Cref{tab:benchmark-synth-instance} in \Cref{apx:implementation} repeats the
synthesis on an instance of the examples, with every constant and logical
variable fixed to a number satisfying the specification's assumptions.
On these instances, our tool synthesizes 13 out of the 18 ingredients, most taking
under a second.
It is future work to make our tool synthesize more ingredients.

\begin{table}[t]
  \centering
  \small
  \caption{Synthesis of invariants and ranking functions}
  \label{tab:benchmark-synth}
  \pgfplotstableread{data/synth_table.dat}\synthdata
  \pgfplotstablegetrowsof{\synthdata}%
  \edef\synthlast{\the\numexpr\pgfplotsretval-1\relax}%
  \newtoks\synthbody
  \newcommand{\synthappend}[1]{\global\synthbody\expandafter{\the\synthbody#1}}%
  \def\synthnan{nan}%
  \newcommand{\synthcell}[2]{%
    \pgfplotstablegetelem{#1}{#2}\of\synthdata
    \let\synthval\pgfplotsretval
    \ifx\synthval\synthnan\else
    \expandafter\synthappend\expandafter{\synthval}%
  \fi}%
  \newcommand{\synthvcell}[2]{%
    \pgfplotstablegetelem{#1}{#2}\of\synthdata
    \let\synthval\pgfplotsretval
    \ifx\synthval\synthnan
    \synthappend{{timeout}}%
    \else
    \expandafter\synthappend\expandafter{\synthval}%
  \fi}%
  \global\synthbody{}%
  \let\synthprev\relax
  \pgfplotsforeachungrouped \r in {0,...,\synthlast}{%
    \pgfplotstablegetelem{\r}{example}\of\synthdata
    \let\synthex\pgfplotsretval
    \ifnum\r=0 \else\ifx\synthex\synthprev\else
    \synthappend{\addlinespace}%
    \fi\fi
    \ifx\synthex\synthprev\else
    \expandafter\synthappend\expandafter{\synthex}%
    \fi
    \let\synthprev\synthex
    \synthappend{&}\synthcell{\r}{ingredient}%
    \synthappend{&}\synthcell{\r}{synthesizer}%
    \synthappend{&}\synthcell{\r}{time}%
    \synthappend{&}\synthcell{\r}{num_exprs}%
    \synthappend{&}\synthvcell{\r}{verify_z3}%
    \synthappend{&}\synthvcell{\r}{verify_cvc5}%
  \synthappend{\\}}%
  \begin{tabular}{@{}lllS[table-format=6.2]rS[table-format=2.3]S[table-format=3.3]@{}}
    \toprule
    & & & & & \multicolumn{2}{c}{Verification time} \\
    \cmidrule(l){6-7}
    Example & Ingredient & Synthesizer & {Time (ms)} & Exprs & {Z3
    (ms)} & {cvc5 (ms)} \\
    \midrule
    \the\synthbody
    \bottomrule
  \end{tabular}
\end{table}

\section{Related Work}\label{sec:rw}
Our work touches on nonstandard analysis, deductive verification for hybrid
systems, and automated analysis for hybrid systems.
We briefly consider each of these areas in turn.

\paragraph*{Systems Based on Nonstandard Analysis (NSA)}

Our smoothing operation (\Cref{def:smoothing}) is inspired by Beauxis and
Mimram~\cite{BM11}, who modeled existing continuous-time streams with
discrete-time streams with an infinitesimal timestep and recovered
continuous-time streams with a standardization map~\cite[\S2.3]{BM11}; our
smoothing operation applies the same construction to continuous-time
program traces.
Beauxis and Mimram do not provide a criterion that guarantees totality and
continuity of the resulting stream, nor do they provide a sound program logic
for temporal verification.

Our work is an extension of \whiledt~\cite{SH11,HS12} by Suenaga
and Hasuo, who
were the first to use NSA to model hybrid systems with a \textsf{While}
language.
They do not define a continuous-time trace semantics, so it is not possible to
state or verify temporal properties about their programs.
Instead, Suenaga and Hasuo develop a \emph{sectionwise execution} semantics,
which progressively approximates the output state of the program
given an input
state; their semantics also involves program stores with nonstandard values
(e.g., hyperreals), unlike our semantics, which involves only standard states.

To define their semantics, Suenaga and Hasuo work with a specific model of NSA
(the ultrapower $\R^\N/\mathcal{F}$ with \dt fixed to the infinitesimal
$\omega^{-1}=[(1,\tfrac{1}{2},\tfrac{1}{3},\ldots)]$).
In contrast, our development does not depend on a specific choice of
nonstandard extension (or on a specific choice of ultrafilter), so our results
hold in any NSA model.
Our approach aligns with the usual practice of using NSA as a proof technique
for standard properties---in this view, the choice of model should not affect
the validity of a target property.

Our temporal analysis is also inspired by \sprocdt, a functional,
stream-processing language with a nonstandard semantics by Suenaga et
al.~\cite{SSH13}.
In contrast to our target language, the language \sprocdt is pure and does not
support mutation.
Suenaga et al.~develop a refinement type system to reason about safety of the
original signals, but leave the verification of liveness properties as future
work.
Suenaga et al.~also define a smoothing map from nonstandard traces to
continuous signals, but its result may be nonstandard or undefined, and their
soundness theorem assumes the program is already known to model a
given signal.
In contrast, our smoothing operation constructs standard, total, continuous
traces from the program itself, and we develop a proof system for verifying
continuous-time safety and liveness properties.
Suenaga et al.~also mention that topological closedness is
sufficient for their
preservation theorem on assertions that do not depend on \dt.
Our smoothing principle extends this result to assertions that depend on \dt.

The semantics of \whiledt and \sprocdt are not guaranteed to be finite for all
time: nonstandard states can become unlimited.
In contrast, our \whiledt fragment ensures that all continuous
variables remain
finite for all time.
Furthermore, their semantics fixes an infinitesimal timestep \dt and can
depend on this choice.
In contrast, we allow any positive infinitesimal timestep, and
develop concrete
sufficient conditions ensuring \emph{infinitesimal independence}, i.e., that
the continuous-time semantics does not depend on the choice of timestep.
Our results show that our semantics is intrinsic in some sense---irrelevant
choices from nonstandard analysis do not affect our definitions.

NSA was used to model hybrid systems before \whiledt and \sprocdt: Iwasaki et
al.~\cite{IFS+95} with constraint programs over nonstandard time, Bliudze and
Krob~\cite{BK09} with Turing-machine-like systems, and Rust~\cite{R05} with
abstract state machines that increment time by an infinitesimal \dt.
None of them constructs standard continuous-time traces from nonstandard
discrete-time traces with temporal preservation guarantees, or gives
invariant/ranking-function rules for liveness.

Finally, works by Benveniste et al.~\cite{BBC+12,BCE+17,BBC+18,BCM20,BCM22}
also use NSA as a technique to define the semantics of hybrid systems.
Their work targets hybrid system modelers~\cite{BBC+12,BBC+18} and
\emph{multimode differential algebraic equations} (mDAEs)---generalizations of
differential equations with mode switching~\cite{BCE+17,BCM20,BCM22}---rather
than imperative programs.
Benveniste et al.~give conditions under which the standardization of their
nonstandard semantics does not depend on the infinitesimal step~\cite[Theorem
1]{BBC+12}, analogous to our infinitesimal independence, and extend this
analysis to mDAEs with structural analysis~\cite{BCE+17,BCM20}.
However, their goal is a mathematical foundation for compiling and simulating
hybrid system models, and they do not provide a proof system for temporal
verification.

\paragraph*{Deductive Proof Systems}
Differential dynamic logic (\dL) is the most well-developed deductive
verification method for hybrid
systems~\cite{PQ08,FMQVP15,P10a,P10b,P08b,TP21}.
It has been implemented in the KeYmaera~\cite{PQ08} and KeYmaera
X~\cite{FMQVP15} tools, and has been used to verify properties of
train control
systems~\cite{KMP22,MGB+17,PQ08b}, autonomous
vehicles~\cite{LMPD21,LPN11}, and
more~\cite{AHJ20,AJ19,JGK+17,JGK+15a,JGK+15b,BTT+19,MGVP17,KRPK13}.
Unlike our approach, these works model continuous dynamics using differential
equations, and hybrid programs have a nondeterministic transition
semantics~\cite{P10a}; in contrast, our continuous-time semantics is
deterministic.

While \dL was originally designed for relational properties,
subsequent systems
\dTL and \dTLtwo~\cite{P07a,JP14} also support temporal reasoning.
The logic \dTL~\cite{P07a} reasons about continuous evolutions through
closed-form, first-order definable solutions of differential equations; the
logic \dTLtwo~\cite{JP14} reduces temporal properties of
differential equations
to non-temporal \dL formulas that are then proved with \dL's rules for
differential equations, e.g., differential invariants~\cite{P10b} and, for
liveness, differential variants~\cite{P10b,TP21}.
In both cases, the user supplies solutions or certificates specific to
differential equations, in addition to the loop invariants and ranking
functions for discrete transitions.
In contrast, continuous dynamics in \whiledt are loops over \dt, so we only
require loop invariants and ranking functions to prove temporal properties
of both discrete and continuous dynamics.
The logics \dTL and \dTLtwo also adopt a super-dense model of
time~\cite{P07a}:
a trace is a sequence of continuous evolutions and discrete jumps, so several
states can occur at the same time point.
Our continuous-time traces are instead functions from dense time $\R^{\geq 0}$
to states, matching the usual semantics of continuous-time temporal
logics such
as \mitl~\cite{AFH96} and \stl~\cite{MN04}; in exchange, our continuous
variables cannot jump.

Techniques based on \dL encode programs as modalities within the
specification,
in the style of dynamic logics.
In contrast, our approach clearly separates programs, drawn from
\whiledt, from
temporal specifications, drawn from our temporal logic \gcltldt.

\paragraph*{Modeling and Verifying Zeno Behavior}

Zhang, Johansson, Lygeros, and Sastry define Zeno executions of hybrid
automata, which take infinitely many discrete transitions in finite time, and
characterize the states they approach at the Zeno time~\cite{ZJL+01}.
Since an execution of a hybrid automaton is a sequence of flows and
transitions, a Zeno execution never reaches the Zeno time; they note that
verification and controller synthesis methods therefore assume non-Zeno
executions.
Traces of hybrid programs also never reach the Zeno time; their trace
semantics are sequences of continuous flows and discrete steps~\cite{JP14}.
Tan and Platzer leave the detection of Zeno behavior in switched systems out of
scope~\cite{TP21b}.
Ames, Zheng, Gregg, and Sastry continue executions past the Zeno point, so that
simulations can proceed: at the Zeno point, the system switches to a dynamical
system with holonomic constraints derived from the unilateral
ones~\cite{AZG+06}.
For chattering Zeno behavior, they note that the execution should slide along
the switching surface, as in Filippov's solutions~\cite{F88}.

Nonstandard semantics of hybrid systems face the same issue: Benveniste,
Bourke, Caillaud, and Pouzet obtain a semantics over all times only after
assuming the absence of Zeno behavior~\cite{BBC+12}.
Hasuo and Suenaga observed that \whiledt~\cite{SH11} may be suited to Zeno
behavior and modeled a bouncing ball~\cite{HS12}.
Our continuous-time traces are defined for all times, so our temporal logic and
proof rules also apply past the Zeno time.
Unlike completed hybrid systems~\cite{AZG+06}, the behavior past the Zeno time
follows from the program model itself, for any \whiledt program, without
constructing post-Zeno dynamics.
We verify properties past the Zeno time of two systems that Zhang, Johansson,
Lygeros, and Sastry use as examples (\Cref{ex:two-tank,ex:conflict}).

\paragraph*{Other Hybrid System Verification Methods}
There is a wide variety of analysis methods for hybrid systems, which we are
not able to survey here.
Possibly the most well-developed methods are \emph{flowpipe
methods}~\cite{FDC+11,CAS13,GP17}, which discretize time and incrementally
approximate reachable sets.
These methods support numerous state-of-the-art tools, such as
SpaceEx~\cite{FDC+11} and Flow$^*$~\cite{CAS13};
properties of such systems are often specified
in continuous-time temporal logics like
\mtl~\cite{K90} and \stl~\cite{MN04}.
Like \dL, these methods analyze continuous-time systems with differential
equations.

Flowpipe methods resemble abstract interpretation in that they compute
\emph{approximations} of reachable sets as global witnesses of temporal
properties.
These approximations are computed incrementally over discrete timesteps, so
they become less precise over longer periods of time.
In contrast, our approach uses loop invariants and ranking functions as
witnesses to verify safety and liveness properties of exact traces of
continuous-time systems.
Our witnesses are also \emph{local}---they only need to be checked once over
all timesteps---making our approach scalable to unbounded time periods.

\section{Conclusion}
\label{sec:conc}

We proposed a program verification method for temporal properties of
continuous-time systems by reducing the problem to temporal verification of
standard discrete-time programs.
Our continuous-time semantics is defined by a smoothing operation, which takes
the discrete-time trace semantics and treats the timestep as an infinitesimal
quantity in the sense of nonstandard analysis.
We developed a temporal logic where all formulas that hold on discrete-time
traces automatically hold on the smoothed continuous-time traces.
This result allowed us to prove the soundness of a program logic for \whiledt
that uses program verification concepts like loop invariants and ranking
functions to verify temporal properties of continuous-time systems,
by reducing
it to soundness for discrete-time programs.
Our work paves the way for future efforts to adapt program
verification methods
to continuous time.
In particular, we plan to support probabilistic sampling to model continuous
stochastic systems with programs.
We hope that our work serves as a strong foundation for further adapting
discrete verification techniques to prove properties of continuous-time
systems.

\newpage
\printbibliography[segment=0]

\ifshowappendix

\newpage
\onecolumn
\appendix
\newrefsegment %
\allowdisplaybreaks

\section{\texorpdfstring{\Cref{sec:cltl}}{Section
3}}\label[appendix]{apx:cltl}
\begin{figure}[h]
  \centering
  \begin{equation*}
    \begin{array}
      {r@{\;}c@{\;}l@{\;}c@{}l}
      \sigma,\ep               & \vDash
      &
      \varphi_\alpha(x_\alpha) & \text{ if }
      & (\ep,\sigma[x_\alpha])\in\den{\varphi_\alpha}
      \\
      \sigma,\ep               & \vDash
      & \neg \varphi
      & \text{ if }
      & \sigma,\ep\nvDash \varphi
      \\
      \sigma,\ep               & \vDash
      & \varphi\lor \psi
      & \text{ if }
      & \sigma,\ep\vDash\varphi\text{ or
      }\sigma,\ep\vDash \psi
      \\
      \sigma,\ep               & \vDash
      & \varphi\land \psi
      & \text{ if }
      & \sigma,\ep\vDash\varphi\text{ and
      }\sigma,\ep\vDash \psi
      \\
      \sigma,\ep               & \vDash
      & \exists x_i\in
      X_i[\varphi]             & \text{ if }
      & \sigma[v_i/x_i],\ep\vDash \varphi
      \text{ for some }v_i\in\den{X_i}
      \\
      \sigma,\ep               & \vDash
      & \exists
      x_i\in\kappa_i[\varphi]  & \text{ if }
      & \sigma[v_i/x_i],\ep\vDash \varphi
      \text{ for some }v_i\in\den{\kappa_i}
      \\
      \sigma,\ep               & \vDash
      & \forall x_i\in X_i
      [C] & \text{ if }
      & \sigma[v_i/x_i],\ep\vDash C
      \text{ for all }v_i\in\den{X_i}.
    \end{array}
  \end{equation*}
  \caption{\cltl atomic proposition
  semantics}\label{fig:cltl-ap-semantics}
\end{figure}

\Cref{fig:cltl-ap-semantics} defines when the
formula $\sigma,\ep\vDash\varphi$
is valid, where $\varphi$ is a topological formula,
$\sigma\triangleq\{x_1\mapsto
v_1;\ldots;x_k\mapsto v_k\}$ is a valuation for
$v_i\in X_i$, and $\ep\in\R^{\geq 0}$ is a timestep.
We denote by $\sigma[x_\alpha]$ the tuple of values $\sigma$ assigns to the
variables in $\alpha\subseteq\Cont$.
We define $\sigma[v_i/x_i]$ as the valuation that assigns $v_i$ to $x_i$ and
$v_j$ to $x_j$ for $j\neq i$.
Given a symbol $\tau_\alpha$ and a tuple of variables $x_\alpha$ ranging over
$X_i$ for each $i\in\alpha$, we write $\sigma,\ep\vDash\tau_\alpha(x_\alpha)$
iff $(\ep,\sigma[x_\alpha])$ is in the underlying set
$\den{\tau_\alpha}\subseteq\R^{\geq 0}\times\prod_{i\in\alpha}X_i$, and
similarly for $\gamma_\alpha(x_\alpha)$.
Negation, disjunction, conjunction, and quantifier semantics are standard.
Let $\den{\varphi}$ be the set of all pairs $(\ep,\sigma)$ such that
$\sigma,\ep\vDash\varphi$.

\begin{restatable}{rem}{rem:until-modality}\label{rem:until-modality}
  For those familiar with temporal logic, the \textit{finally} operator
  $\modalf_{I}\Phi$ can be encoded by the mighty-release operator
  $\modalf_{I}\Phi = \Phi\modalm_{I}\top$.
  The \textit{release} operator $\Phi_1\modalr_{I}\Phi_2$ can also
  be encoded as
  the disjunction of the globally operator and the mighty-release
  operator, that
  is,
  $\Phi_1\modalr_{I}\Phi_2=(\Phi_1\modalm_{I}\Phi_2)\lor(\modalg_I\Phi_2)$.
  We do not support the \emph{Until} modality $\Phi_1\modalu\Phi_2$, which
  specifies that a property $\Phi_1$ must hold up until---but not
  including---when another property $\Phi_2$ becomes true.
  The problem is that states that are infinitesimally close in time in the
  discrete-time trace may be mapped to the same state in continuous time.
  For instance, suppose $\varphi$ and $\psi$ are two assertions that
  are mutually
  exclusive (e.g., $x \leq 0$ and $x\geq 1$).
  Then a discrete-time trace with an infinitesimal timestep $\ep$ can satisfy
  $\varphi\modalu\psi$.
  \begin{equation*}
    \begin{array}{c}
      0 \\
      \varphi
    \end{array}
    \longrightarrow
    \begin{array}{c}
      \ep \\
      \varphi
    \end{array}
    \longrightarrow\cdots\longrightarrow
    \begin{array}{c}
      t-\ep \\
      \varphi
    \end{array}
    \longrightarrow
    \begin{array}{c}
      t \\
      \psi
    \end{array}
  \end{equation*}
  Since $t-\ep$ is infinitely close to $t$, it is not clear which of the two
  mutually exclusive assertions $\varphi$ or $\psi$ should hold at
  time $t$ when
  we smooth this trace into a continuous-time trace.
\end{restatable}
\begin{rem}
  \label{rem:ep-dependence}
  We note that
  \Cref{def:smoothing,def:ep-s-continuous-discrete-trace} depend on
  the infinitesimal $\ep\in\I^+$.
  This may look a bit strange, because there is no canonical way to make this
  choice;
  thus, the choice of infinitesimal should not
  matter when we use smoothing to
  define a standard, continuous-time trace.
  We return to this point in \Cref{sec:ii-traces}.
\end{rem}

\section{\texorpdfstring{\Cref{sec:temporal-whiledt}}{Section
5}}\label[appendix]{apx:temporal-whiledt}
\begin{rem}
  In general, $\sigma\vDash\varphi$ for every $\sigma\in \Sigma_\Var$ does not
  imply $\vDash\varphi$, while the converse direction always holds.
  A counterexample is $\varphi = \dt<e^x$.
  Indeed, for all $\sigma\in\Sigma_\Var$, $\sigma\vDash \dt<e^x$ if we let
  $c\triangleq e^{\sigma[x]}$, but $\nvDash \dt<e^x$ because for all positive
  $\ep\in\R^+$, there exists an $x\in\R$ such that $e^x<\ep$.
\end{rem}

\section{\texorpdfstring{\Cref{sec:ii-traces}}{Section
6}}\label[appendix]{apx:ii-traces}
\begin{figure}
  \begin{center}
    \begin{minipage}[b][][b]{0.5\linewidth}
      \begin{center}
        \begin{tabular}{c}
          \begin{lstlisting}[style=color-listing]
while (true) {
  if (a && x < 1) {x += dt}
  else if (a)
    {x += dt; a := false}
  else if (x > 0) {x += -dt}
  else {x += -dt; a := true}
}\end{lstlisting}
        \end{tabular}
      \end{center}
      \caption{Oscillator}
      \label{fig:oscillator}
    \end{minipage}
    \qquad
    \begin{minipage}[b][][b]{0.4\linewidth}
      \centering
      \begin{center}
        \raisebox{2.7pt}{\resizebox{!}{78.6pt}{%
            \includegraphics{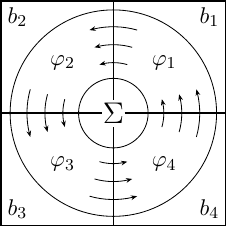}}}
      \end{center}
      \captionsetup{margin=0pt}
      \caption{State space $\Sigma$}
      \label{fig:ii-state-space}
    \end{minipage}
  \end{center}
\end{figure}

\begin{restatable}{exa}{ex:ii-oscillator}\label{ex:ii-oscillator}
  \Cref{fig:oscillator} models a point $x$
  oscillating linearly between 0 and 1.
  The program has four switch cases $s_i$ guarded by $b_i$:
  \begin{equation*}
    \begin{array}
      {@{}r@{\;}c@{\;}l@{\lstinline|\ then\ |}r@{\;}c@{\;}l@{}}
      \lstinline|if\ |b_1 & \triangleq & a\land x < 1
      & s_1        & \triangleq        & x\pluseq\dt,
      \\
      \lstinline|if\ |b_2 & \triangleq & a\land x \geq 1
      & s_2        & \triangleq        &
      x\pluseq\dt;a\coloneq\lstinline|false|,                             \\
      \lstinline|if\ |b_3 & \triangleq & \neg a\land x > 0
      & s_3        & \triangleq        &
      x\pluseq-\dt,\text{ and }
      \\
      \lstinline|if\ |b_4 & \triangleq & \neg
      a\land x \leq 0
      & s_4        & \triangleq        &
      x\pluseq-\dt;a\coloneq\lstinline|true|.
    \end{array}
  \end{equation*}
\end{restatable}
For each case, we define an exact ranking function $d_i$ supported by
$\varphi_i$:
\begin{equation*}
  \begin{array}
    {@{}r@{\;}c@{\;}l@{\text{ supported by
    }}r@{\;}c@{\;}l@{}}
    d_1       & \triangleq & [a]\cdot(1-x)    &
    \varphi_1 & \triangleq &
    a\land x < 1+\dt,                           \\
    d_2       & \triangleq & [a]\cdot\dt      &
    \varphi_2 & \triangleq &
    1\leq x,                                    \\
    d_3       & \triangleq & [\neg a]\cdot x  &
    \varphi_3 & \triangleq & \neg
    a\land-\dt<x,\text{ and }
    \\
    d_4       & \triangleq & [\neg a]\cdot\dt &
    \varphi_4 & \triangleq & x\leq 0.
  \end{array}
\end{equation*}
The $[b]$ operator is the Iverson bracket~\cite{K62}---modified to support the
logical timestep variable \dt---with semantics $\den{[b]}:\R^{\geq
0}\to\Sigma\to\R$
defined as $\den{[b]}(\ep,\sigma)=1$ if $\sigma,\ep\vDash b$ and 0 otherwise.
Although the Iverson brackets make each $\den{d_i}$ discontinuous,
$\varphi_i\land b_i$ fixes the mode flag $a$, so on the states of branch $i$
each $d_i$ agrees with a continuous function of \dt and $x$, as required by
condition (d) of \Cref{def:exact-ranking-function}: $g_1(\delta,x)=1-x$,
$g_2(\delta,x)=\delta$, $g_3(\delta,x)=x$, and $g_4(\delta,x)=\delta$.

Intuitively, branch $s_1$ transitions to branch $s_2$, branch $s_2$ to $s_3$,
branch $s_3$ to $s_4$, and branch $s_4$ to $s_1$.
\Cref{fig:ii-state-space} illustrates how the
given definitions satisfy the
requirements of \Cref{def:ii-restrictive}.
Since no guard mentions \dt, we draw each guard as the set of states that
satisfy it: the top right square is $b_1$, top left $b_2$, bottom left $b_3$,
and bottom right $b_4$.
In each $b_i$ square, the dynamics of the program follow the straight-line
command $s_i$.
The truth set of $\varphi_i\land b_i$ in $\Sigma$ defines a subset of the
$b_i$ square for which the exact ranking function determines the time it
takes for the program to switch to another branch, i.e., to reach a boundary
between two squares.
The arrows indicate that once the program exits the case $s_i$ guarded by
$b_i$, it must transition to case $s_j$ guarded by $b_j$, where $j\equiv
i+1\mod 4$.

\subsection{Nonterminating Switch Cases}\label[appendix]{apx:ii-nonterminating}
\Cref{def:ii-restrictive} requires every switch case to terminate.
We relax this by giving each switch case $s_i$ guarded by $b_i$ a
\emph{nontermination invariant} $\psi_i$ with
$\vDash\hoare{\psi_i\land b_i}{s_i}{\psi_i\land b_i}$: once the program is in
$\psi_i\land b_i$, it runs $s_i$ forever.
Since the continuous-time trace only reads the states at limited model time, it
suffices that the guard holds at those states; so we also accept a quantity that
is approximately monotone, as in rule \nameref{rule:monotonic}, and keeps the
guard true for a standard margin.
We also relax condition (d) of \Cref{def:exact-ranking-function}: the proof
of \Cref{thm:infinitesimal-independence} uses it only at the state where a
branch starts, so it suffices that (d) holds on an \emph{entry invariant}
$\eta_i$ that holds whenever branch $i$ starts.

\begin{defi}[Generalized infinitesimal independence witness]
  \label{def:ii-general}
  Let $w$ be as in \Cref{def:ii-restrictive}.
  We call $(\Phi,\Psi,H)$, with $\Phi\triangleq\{\varphi_i:1\leq i\leq n\}$,
  $\Psi\triangleq\{\psi_i:1\leq i\leq n\}$, and $H\triangleq\{\eta_i:1\leq
  i\leq n\}$, a \allbold{generalized infinitesimal independence witness} for
  $w$ if the denotations $\den{b_i}$ are pairwise disjoint and for all $1\leq
  i\leq n$:
  \begin{enumerate}[label=(\alph*)]
    \item \emph{Exact termination}:
      $\vDash\hoare{\varphi_i\land b_i}{s_i}{\varphi_i}$ and some $d_i$
      satisfies conditions (a)--(c) of \Cref{def:exact-ranking-function}
      for $\varphi_i$, $s_i$, and $b_i$, and condition (d) for all
      $\sigma,\ep\vDash\eta_i\land b_i$;
    \item \emph{Nontermination}: either
      $\vDash\hoare{\psi_i\land b_i}{s_i}{\psi_i\land b_i}$, and we let
      $\hat\psi_i\triangleq\psi_i$; or there are continuous
      $a_i,a_{2,i}\in\AExp$
      with $\vDash a_{2,i}[0/\dt]=0$ and constants $c_i<c_i'$ such that
      $\vdash\hoare{\psi_i\land b_i\land a_i=z_1\land a_{2,i}=z_2}{s_i}
      {\psi_i\land a_i-z_1\leq z_2\cdot\dt}$ and
      $\vDash(\psi_i\land a_i\leq c_i')\to b_i$, and we let
      $\hat\psi_i\triangleq\psi_i\land a_i\leq c_i$;
    \item \emph{Unique successor branches}: there exist $1\leq j\leq n$ and
      $\theta_j\in\{\varphi_j,\hat\psi_j\}$ such that
      $\vDash(\varphi_i\land\neg b_i)\to(\theta_j\land b_j)$, and
      $\vDash(\varphi_i\land\neg b_i)\to\eta_j$ if $\theta_j=\varphi_j$;
    \item \emph{Transition to positive or zero timers}: if $\theta_j=\varphi_j$,
      condition (c) of \Cref{def:ii-restrictive} holds for $i$; and
    \item \emph{Progress}: if $\theta_j=\varphi_j$ and $\theta_k=\varphi_k$ for
      the successor $k$ of $j$, condition (d) of \Cref{def:ii-restrictive}
      holds for $i$.
  \end{enumerate}
\end{defi}

Every infinitesimal independence witness $\Phi$ gives the generalized witness
$(\Phi,\{\bot\},\Phi)$, i.e., $\psi_i\triangleq\bot$ and
$\eta_i\triangleq\varphi_i$.
Entry invariants cover branches that end when a discrete timer reaches a
threshold: for \lstinline|t := t + dt; if (t >= T) {t := 0; $\dots$}|, the
timer $d\triangleq T-t$ is not a function of the continuous state, but
$t=0$ when the branch starts, so (d) holds on $\eta\triangleq(t=0)$.
The premises in the second case of (b) are those of rule
\nameref{rule:monotonic}, so a derivation of \nameref{rule:monotonic} for a
quantity whose sublevel sets lie inside the guard is a certificate.

\begin{thm}\label{thm:ii-general}
  Let $w\in\Prog$ be a Switched Continuous \whiledt program with straight-line
  commands $s_i\in\Cmd$ guarded by $b_i\in\BExp$ for $1\leq i\leq n$.
  Suppose $(\Phi,\Psi,H)$ is a generalized infinitesimal independence witness
  for $w$.
  Let $\sigma_0\in\Sigma_\Var$ be such that
  $\sigma_0\vDash\varphi_i\land\eta_i\land b_i$ or
  $\sigma_0\vDash\hat\psi_i\land b_i$ for some $1\leq i\leq n$.
  Then for all positive infinitesimals $\ep_1,\ep_2\in\I^+$,
  $\CTr{\ep_1}{w}(\sigma_0)=\CTr{\ep_2}{w}(\sigma_0)$.
\end{thm}
\begin{proof}[Proof Sketch]
  We follow the proof of \Cref{thm:infinitesimal-independence} and cut the
  trace into segments, one per visited branch.
  Once the trace enters $\hat\psi_j\land b_j$, it runs $s_j$ for all limited
  model time (forever in the first case of (b)); we cut this
  run into segments of $\ceil{\tfrac{1}{\ep}}$ steps, each covering model time
  $\simeq 1$.
  Each such segment stays in branch $j$, so by
  \Cref{prop:infinitely-close-traces} its start states under $\ep_1$ and
  $\ep_2$ are infinitely close.
  In the second case of (b), the soundness proof of \nameref{rule:monotonic}
  shows that, measured from the first entry (where $a_j\leq c_j$), $a_j$ grows
  by at most an infinitesimal over any prefix of limited model time, so
  $a_j\leq c_j'$ and hence $b_j$ hold at every such step, which is all this
  argument uses.
  Segments of exact termination are handled as before; condition (d) is used
  only at their start states, which satisfy the entry invariant.
  Segments of nontermination cover model time $\simeq 1$, so the segment start
  times diverge if conditions (d) and (e) hold for transitions into $\Phi$.
\end{proof}

In particular, \lstinline|while $b$ do $s$| with a straight-line $s$ has the
same trace as \lstinline|while true do (if $b$ then $s$ else skip)|, whose
second switch case never terminates, with $\psi_2\triangleq\top$.
So \Cref{thm:ii-general} applies to loops whose body has an exact ranking
function (the loop exits), a nontermination invariant (the guard never fails),
or a drift certificate (the guard does not fail at limited model time).

\section{\texorpdfstring{\Cref{sec:implementation}}{Section
9}}\label[appendix]{apx:implementation}
For the rest of the section, let
$w\triangleq\lstinline|while $b$ do $p$|$.
\paragraph*{Invariant}\label{subsec:invariant}
Our implementation takes in $w$ and a \gcltldt atomic
proposition $\psi$ and
calculates whether the Hoare triple $\hoare{\psi\land
b}{p}{\psi}$ is valid,
using standard predicate transformer semantics~\cite{D75}.
Specifically, we encode $\psi$ in SMT2 and ask solvers such as
Z3~\cite{MB08}
and cvc5~\cite{BBB+22} to find a counterexample program state proving the
negation of $(\psi\land b)\to \wpred(p,\psi)$, where
$\wpred(p,\psi)$ is the
weakest precondition of $p$ with respect to $\psi$.
We note that even though our assertions mention $\dt$, representing an
infinitesimal quantity, the transfer principle implies that for checking
entailments we can simply treat $\dt$ as a sufficiently small
positive standard
real number.
Thus, we can reuse existing verification methods and solvers with no
changes---a key benefit of our nonstandard approach.

\paragraph*{Termination}\label{subsec:termination}
The implementation takes in an additional expression $d$, and
verifies that $d$
is a ranking function for $w$, that is, $\vDash\hoare{\psi\land b\land
d=z}{p}{d\leq z-\dt}$ and $\vDash(\psi\land b)\to d\geq 0$.
Again, when checking entailments, we can treat $\dt$ as a standard
real number.

\paragraph*{Monotone and Conserved
Quantities}\label{subsec:monotone-and-conserve}
The implementation takes in $w$, an assertion $\varphi$, and two arithmetic
expressions $a_1$ and $a_2$, and checks the premises of
rules~\nameref{rule:monotonic-le} and \nameref{rule:monotonic-ge}: that
$\hoare{\varphi\land b\land a_1=z_1\land a_2=z_2}{p}{\varphi\land
a_1-z_1\bowtie z_2\cdot\dt}$ is valid for fresh $z_1$ and $z_2$, and that
$\vDash a_2[0/\dt]\bowtie 0$, for ${\bowtie}\in\{\leq,\geq\}$.
The side condition that $a_1$ and $a_2$ are continuous is checked syntactically
during the construction of the query to the SMT solver.
As for invariants, it computes $\wpred(p,\varphi\land a_1-z_1\bowtie
z_2\cdot\dt)$ and asks the solver for a counterexample to
$(\varphi\land b\land a_1=z_1\land a_2=z_2)\to\wpred(p,\varphi\land
a_1-z_1\bowtie z_2\cdot\dt)$; the second premise does not mention $p$ and is
a single entailment.
For rule~\nameref{rule:conserve}, the implementation checks both directions in
one query, with the postcondition $\varphi\land\abs{a_1-z_1}\leq z_2\cdot\dt$
and the side condition $\vDash a_2[0/\dt]=0$.
Since constants are fixed reals satisfying the specification's assumptions, our
implementation checks the rule premises on $a_2[0/\dt]$ only for states that
satisfy the conjuncts of $\varphi$ that mention only constants.

Many of our quantities use transcendental functions such as $\exp$ and
$\sin$, which we declare as uninterpreted functions; before calling the
solver, the implementation adds true facts about the functions, such as $\exp
a>0$ and $\exp(a+b)=\exp a\cdot\exp b$, for the terms that occur in the query.
These facts come from a fixed set of lemma schemas that we wrote by hand,
once for each function, and are instantiated automatically.

\paragraph*{Infinitesimal Independence}\label{subsec:ii-impl}
The implementation takes in a Switched Continuous \whiledt program
$\lstinline|while true do $s$|$ as in \Cref{def:ii-restrictive}, with
branches $s_i$ guarded by $b_i$, and a candidate generalized infinitesimal
independence witness (\Cref{def:ii-general}).
It checks conditions (a) to (e) of \Cref{def:ii-general} and the pairwise
disjointness of the guards $\den{b_i}$ in one query, whose unsatisfiability
proves the premises of \Cref{thm:ii-general}.

Each condition is an entailment or a Hoare triple over straight-line commands,
which we check through weakest preconditions as above.
Condition (a) is checked like a ranking function, but with the exact decrease
$d_i=z-\dt$ of \Cref{def:exact-ranking-function}.
For condition (b), our implementation supports the first case,
$\vDash\hoare{\psi_i\land b_i}{s_i}{\psi_i\land b_i}$, which all our examples
use.

\paragraph*{Synthesis}\label{subsec:synthesis-impl}
Our implementation can also synthesize (1) invariants and (2) ranking functions
instead of taking them from the user.

\emph{Invariants.}
Given $w$, an initial condition $\varphi$, and a
property $C$, our tool searches for an invariant $\psi$ such that
$\vDash\varphi\to\psi$, $\vDash\hoare{\psi\land b}{p}{\psi}$, and $\vDash\psi\to
C$, i.e., the premises of rule~\nameref{rule:global}.
For a liveness property with a given ranking function $d$, our tool searches
for an invariant $\psi$ that satisfies the premises of
rule~\nameref{rule:mrelease} that mention $\psi$: $\vDash\varphi\to\psi$,
$\psi$ supports $d$, $\vDash(\psi\land\neg b)\to C_1$, and $\vDash\psi\to C_2$.

Our tool generates the queries either as constrained Horn clauses, solved by
Z3's Spacer engine~\cite{KGC+13,KGC16}, or as a syntax-guided synthesis (SyGuS)
problem~\cite{ABJ+13}.
A SyGuS problem is solved by cvc5 alone or by a cvc5--Z3 hybrid
counterexample-guided loop where cvc5 proposes candidates and Z3 finds
counterexamples.

\emph{Ranking functions.}
Rule \nameref{rule:mrelease} requires a loop
invariant $\psi$ to support a ranking function $d$.
Given an invariant $\psi$, our tool searches for a ranking function $d$ such
that $\vDash\hoare{\psi\land b\land d=z}{p}{d\leq z-\dt}$ and $\vDash(\psi\land
b)\to d\geq 0$.
Our tool synthesizes ranking functions either as a SyGuS problem solved as
above, or by template-based synthesis~\cite{CS01,PR04}: the tool fixes $d = c_0
+ c_\dt\dt + \sum_x c_x x$ with unknown integer coefficients $c_i\in\Z$ and,
since the loop body is nonlinear, finds them with counterexample-guided
inductive synthesis (CEGIS)~\cite{STB+06} in which Z3 alternately proposes
coefficients and searches for a counterexample state.

We treat $\dt$ as a variable, and a synthesized solution may mention \dt.
The SyGuS grammars are built only from the program and the property: the
program variables, the terms that the program computes or compares, the terms
that the property mentions, and small integer constants.
Every synthesized invariant and ranking function is checked again with the
verification tools described above.

\paragraph*{CPU time per trial}
\Cref{fig:benchmark-results} plots the CPU times of all trials for the
properties of \Cref{tab:benchmark-props}.

\begin{figure}[t]
  \centering
  \small
  \pgfplotstableread{data/props_table.dat}\benchdata
  \def\benchxmin{0.5}%
  \def\benchxmax{1e5}%
  \def\benchtoshift{0.75cm}%
  \pgfplotstablegetrowsof{\benchdata}%
  \edef\benchrows{\pgfplotsretval}%
  \edef\benchlast{\the\numexpr\benchrows-1\relax}%
  \newlength{\benchnamewidth}%
  \newlength{\benchtmpwidth}%
  \newcommand{\benchname}[1]{%
    \pgfplotstablegetelem{#1}{example}\of\benchdata
    \let\benchex\pgfplotsretval
    \pgfplotstablegetelem{#1}{property}\of\benchdata
  \benchex{} \pgfplotsretval}%
  \pgfplotsforeachungrouped \r in {0,...,\benchlast}{%
    \settowidth{\benchtmpwidth}{\benchname{\r}}%
    \ifdim\benchtmpwidth>\benchnamewidth
    \global\benchnamewidth=\benchtmpwidth
  \fi}%
  \addtolength{\benchnamewidth}{0.5em}%
  \newcommand{\benchrow}[1]{\makebox[\benchnamewidth][l]{#1}}
  \newcommand{\benchlabel}[1]{\benchrow{\benchname{#1}}}
  \pgfplotsset{
    bench z3/.style={draw=cornellDarkGray, fill=cornellDarkGray,
    fill opacity=0.35},
    bench cvc5/.style={draw=cornellCarnelian, fill=cornellCarnelian,
    fill opacity=0.35},
  }
  \def\benchproved{proved}%
  \def\benchtimeout{timeout}%
  \newcommand{\benchbox}[2]{%
    \pgfplotstablegetelem{#2}{#1_status}\of\benchdata
    \edef\benchstatus{\pgfplotsretval}%
    \ifx\benchstatus\benchproved
    \pgfplotstablegetelem{#2}{#1_min}\of\benchdata
    \edef\benchlw{\pgfplotsretval}%
    \pgfplotstablegetelem{#2}{#1_q1}\of\benchdata
    \edef\benchlq{\pgfplotsretval}%
    \pgfplotstablegetelem{#2}{#1_median}\of\benchdata
    \edef\benchmed{\pgfplotsretval}%
    \pgfplotstablegetelem{#2}{#1_q3}\of\benchdata
    \edef\benchuq{\pgfplotsretval}%
    \pgfplotstablegetelem{#2}{#1_max}\of\benchdata
    \edef\benchuw{\pgfplotsretval}%
    \edef\benchcmd{\noexpand\addplot[bench #1, boxplot prepared={
          lower whisker=\benchlw, lower quartile=\benchlq,
          median=\benchmed, upper quartile=\benchuq,
          upper whisker=\benchuw,
      draw position=\the\numexpr#2+1\relax}]
    coordinates {};}%
    \benchcmd
    \else\ifx\benchstatus\benchtimeout
    \edef\benchcmd{\noexpand\addplot[bench #1, only marks,
        mark=x, mark size=2.5pt, thick,
      every mark/.append style={xshift=\benchtoshift}]
    coordinates {(\benchxmax,\the\numexpr#2+1\relax)};}%
    \benchcmd
  \fi\fi}
  \includegraphics{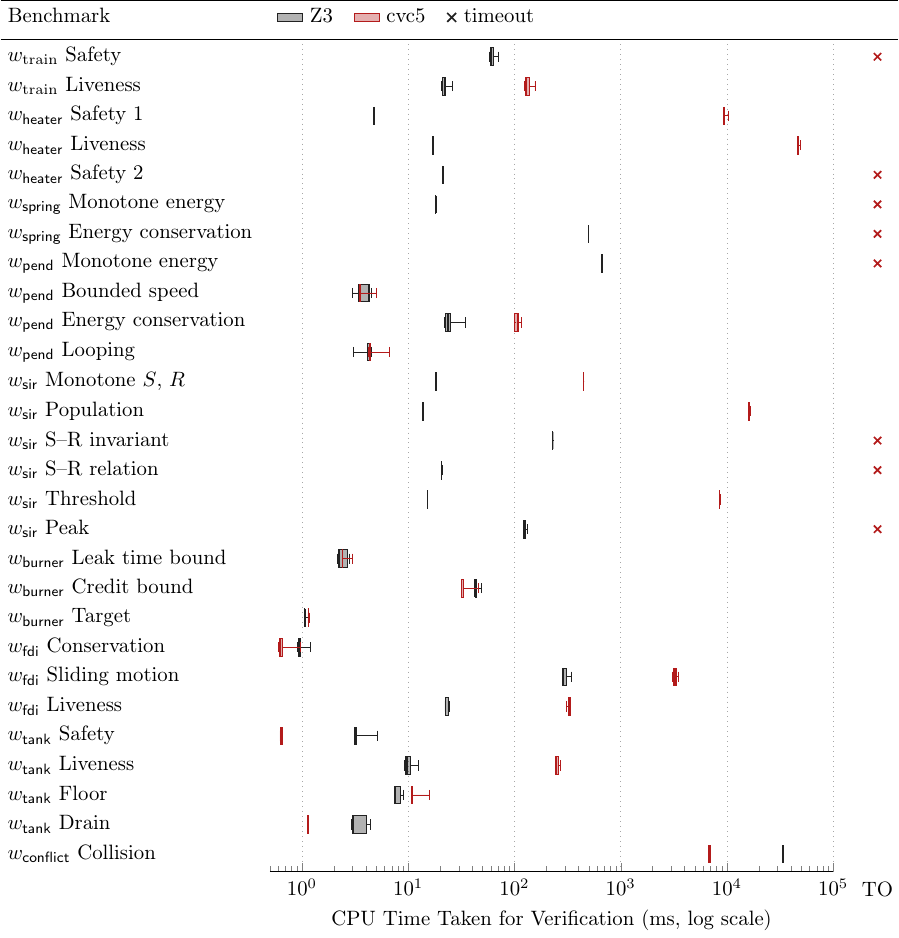}
  \caption{CPU time taken per property}
  \label{fig:benchmark-results}
\end{figure}

\paragraph*{Synthesis on instances}
\Cref{tab:benchmark-synth-instance} shows the synthesis results on instances
of the examples, with every constant and logical variable fixed to a number
satisfying the specification's assumptions.

\begin{table}[t]
  \centering
  \small
  \caption{Synthesis of ingredients on instances of the examples}
  \label{tab:benchmark-synth-instance}
  \pgfplotstableread{data/synth_table_instance.dat}\instdata
  \pgfplotstablegetrowsof{\instdata}%
  \edef\instlast{\the\numexpr\pgfplotsretval-1\relax}%
  \newtoks\instbody
  \newcommand{\instappend}[1]{\global\instbody\expandafter{\the\instbody#1}}%
  \def\instnan{nan}%
  \newcommand{\instcell}[2]{%
    \pgfplotstablegetelem{#1}{#2}\of\instdata
    \let\instval\pgfplotsretval
    \ifx\instval\instnan\else
    \expandafter\instappend\expandafter{\instval}%
  \fi}%
  \newcommand{\instvcell}[2]{%
    \pgfplotstablegetelem{#1}{synthesizer}\of\instdata
    \let\instsyn\pgfplotsretval
    \pgfplotstablegetelem{#1}{#2}\of\instdata
    \let\instval\pgfplotsretval
    \ifx\instval\instnan
    \ifx\instsyn\instnan\else\instappend{{timeout}}\fi
    \else
    \expandafter\instappend\expandafter{\instval}%
  \fi}%
  \global\instbody{}%
  \let\instprev\relax
  \pgfplotsforeachungrouped \r in {0,...,\instlast}{%
    \pgfplotstablegetelem{\r}{example}\of\instdata
    \let\instex\pgfplotsretval
    \ifnum\r=0 \else\ifx\instex\instprev\else
    \instappend{\addlinespace}%
    \fi\fi
    \ifx\instex\instprev\else
    \expandafter\instappend\expandafter{\instex}%
    \fi
    \let\instprev\instex
    \instappend{&}\instcell{\r}{ingredient}%
    \instappend{&}\instcell{\r}{synthesizer}%
    \instappend{&}\instcell{\r}{time}%
    \instappend{&}\instcell{\r}{num_exprs}%
    \instappend{&}\instvcell{\r}{verify_z3}%
    \instappend{&}\instvcell{\r}{verify_cvc5}%
  \instappend{\\}}%
  \begin{tabular}{@{}lllS[table-format=6.3]rS[table-format=2.4]S[table-format=5.4]@{}}
    \toprule
    & & & & & \multicolumn{2}{c}{Verification time} \\
    \cmidrule(l){6-7}
    Example & Ingredient & Synthesizer & {Time (ms)} & Exprs & {Z3
    (ms)} & {cvc5 (ms)} \\
    \midrule
    \the\instbody
    \bottomrule
  \end{tabular}
\end{table}

\section{\texorpdfstring{\Cref{sec:rw}}{Section
10}}\label[appendix]{apx:rw}
\Cref{tab:comparison} compares our approach with the hybrid system
verification methods discussed in \Cref{sec:rw}.

\begin{table}[!t]
  \centering
  \rotatebox{90}{
    \begin{minipage}{.9\textheight}
      \centering
      \footnotesize
      \begin{tabularx}
        {\linewidth}{@{}
          >{\raggedright\arraybackslash}p{.11\linewidth}
          >{\centering\arraybackslash\hsize=1.05\hsize}
          X >{\centering\arraybackslash\hsize=.85\hsize}X
          >{\centering\arraybackslash\hsize=.9\hsize}X
          >{\centering\arraybackslash\hsize=1.05\hsize}X
          >{\centering\arraybackslash\hsize=.95\hsize}X
        >{\centering\arraybackslash\hsize=1.2\hsize}X@{}}
        \toprule                                          & \gcltldt
        &
        \hoaredt~\cite{SH11}                              & \sprocdt
        \cite{SSH13}                                       &
        Multimode differential algebraic
        equations \cite{BBC+12,BCE+17,BBC+18,BCM20,BCM22} &
        Flowpipe methods
        \cite{FDC+11,CAS13,GP17}                          &
        Differential dynamic logic
        \cite{PQ08,FMQVP15,P10a,P10b,P08b,TP21}
        \\
        \midrule Discrete dynamics modeled
        with                                              & Programs
        & Programs                                           &
        Programs                                             & Mode
        guards \par (synchronous
        programs~\cite{BBC+18})                           & Control
        modes of hybrid automata                            &
        Programs
        \\
        \midrule Continuous evolutions modeled with       & Programs
        & Programs                                           &
        Programs                                             &
        Differential algebraic equations                  &
        Differential equations                                      &
        Differential
        equations
        \\
        \midrule Program semantics is                     &
        Deterministic; \par independent
        from \dt\par with infinitesimal independence      &
        Deterministic for fixed \dt;
        \par depends on choice of \dt                     &
        Deterministic for fixed \dt; \par depends on
        choice of \dt                                     &
        Deterministic with structural analysis \par of mode changes &
        Nondeterministic                                  &
        Nondeterministic
        \\
        \midrule Temporal specification language
        & \gcltldt \par on continuous variables
        & N/A                                                &
        Refinement types \par on
        individual streams                                & N/A
        & \mtl/\stl on all variables~\cite{ROH+16}           &
        Differential temporal dynamic logic \par on all variables
        \\
        \midrule Safety
        analysis                                          & Loop
        invariants \par as local witnesses                     & N/A
        & Invariant types \par
        as local witnesses                                & N/A
        & Overapproximate reachable sets as global witnesses &
        Loop invariants and differential invariants as local
        witnesses \cite{P08b,P10b}
        \\
        \midrule Liveness analysis                        & Ranking
        functions \par as local witnesses                   & N/A
        & N/A
        & N/A                                                &
        Over-/Underapproximate \par reachable sets as global
        witnesses~\cite{GP17}                             & Ranking
        functions and differential variants as local
        witnesses \cite{P10b,TP21}
        \\
        \bottomrule
      \end{tabularx}
      \caption{Comparison of
      hybrid system verification methods}\label{tab:comparison}
    \end{minipage}
  }
\end{table}

\section{Benefits of Nonstandard Analysis}\label{apx:why-nsa}

Now that we have shown how to prove continuous-time trace properties using
well-known programming language methods, a reader may wonder
why we chose to
use nonstandard analysis (NSA) to formalize our results.
Here we point out where NSA helps us
\begin{enumerate*}
\item make definitions;
\item prove theorems; and
\item port verification tools
\end{enumerate*}
from discrete time to continuous time.

\paragraph*{Definitions}
NSA allows us to rigorously formalize definitions relying on
infinitesimals,
providing a straightforward way to define continuous-time semantics
of discrete
programs.
The smoothed program trace (\Cref{def:program-smoothing}) uses
the smoothing
operation (\Cref{def:smoothing}), which defines a
continuous-time trace from a
discrete-time trace using infinitesimals.
To guarantee the continuous-time trace is total and continuous, we
also require
a notion of continuity using infinitesimals for the discrete-time trace
(\Cref{def:ep-s-continuous-discrete-trace}).
We are not aware of a theorem from standard analysis that we can adapt to
define our smoothing operation and the criteria for totality
and continuity.

\paragraph*{Theorems}
NSA also allows us to easily prove preservation theorems from discrete to
continuous time, essential for establishing soundness of our proof system.
The smoothing principle (\Cref{thm:smoothing-principle}), derived
from a result
from NSA (\Cref{thm:closed-implies-sharp}), shows that certain temporal
properties are preserved across the smoothing operation.
We apply the principle to prove that temporal properties of discrete-time
\whiledt traces are preserved in the continuous-time semantics
(\Cref{thm:program-smoothing-principle}).
The preservation theorem for programs is a key step in proving the
soundness of
our \gcltldt proof system (\Cref{fig:whiledt-temporal-proof-rules} and
\Cref{thm:temporal-soundness}).
NSA provides a clear and concise argument for preservation
theorems, showing
that discrete-time reasoning is sufficient to verify
continuous-time traces.

\paragraph*{Verification Tools}
NSA helps us reuse existing discrete-time verification tools to
prove temporal
properties of continuous-time systems, without the need to
develop specialized
continuous-time verification tools.
In \Cref{apx:implementation}, we use predicate transformer
semantics~\cite{D75}
to construct entailments over states that contain \dt---an infinitesimal
quantity---which serve as witnesses for our Hoare triples
(\Cref{subsec:hoare-triple}).
We then use SMT solvers such as Z3~\cite{MB08} and
cvc5~\cite{BBB+22} to prove
properties of standard states for all sufficiently small \dt.
By NSA's transfer principle, these properties automatically hold for
nonstandard states, which may contain infinitesimals.

\section{Proofs}\label[appendix]{apx:proofs}

\psubsection{subsec:topological-formulas}{thm:closed-implies-sharp}

\begin{restatable}[{\cite[Theorem
  4.3.4]{R96}}]{lemC}{thm:closed-set-preservation}\label{thm:closed-set-preservation}
  Let $\Sigma$ be a metric space, and $A\subseteq \Sigma$.
  Then $\sh(\nse A)\subseteq\Sigma$ is the closure of $A$ in the
  topology induced
  by the metric.
\end{restatable}

\getkeytheorem{thm:closed-implies-sharp}
\begin{proof}
  By \Cref{prop:closed-graphs-suffices-kuratowski}, since
  $A\subseteq\R^{\geq
  0}\times\Sigma$ is closed, $\Limsup_{t\to0^+}\hat
  A(t)\subseteq\hat A(0)$.
  Then by \Cref{thm:thm-closed-iff-sharp-indexed}, the conclusion
  of the theorem
  holds.
\end{proof}
For reference, topological closedness has the following equivalent
characterizations in terms of shadows.
\begin{restatable}{lem}{lem:closed-iff-sharp-lemma}\label{lem:closed-iff-sharp-lemma}
  Let $A\subseteq \X$ where $\X$ is endowed with a proper metric.
  Then the following are equivalent:
  (1) $A$ is closed;
  (2) $\sh(\nse A)\subseteq A$;
  (3) for all limited $a\in\nse A$, $\sh(a)\in A$; and
  (4) for all limited $a\in\nse A$, $\nse \sh(a)\in\nse A$.
\end{restatable}
\begin{proof}
  (3)$\iff$(4) is a straightforward application of the transfer
  principle to the
  formula $\sh(a)\in A$.
  We show (1)$\implies$(2)$\implies$(1) and (2)$\implies$(3)$\implies$(2).
  \\
  (1)$\implies$(2): By \cite[Theorem 4.3.4]{R96}
  $\sh(\nse A)$ is the
  closure of $A$.
  Since $A$ is closed, $\sh(\nse A)\subseteq A$.
  \\
  (2)$\implies$(1): Since $\sh(\nse a)=a$ for all
  $a\in A$, we know
  $A\subseteq\sh(\nse A)$.
  Then with (2) we have $A=\sh(\nse A)$.
  Then by \cite[Theorem 4.3.4]{R96} $\sh(\nse A)$ is the
  closure of $A$ and is
  thus closed.
  \\
  (2)$\implies$(3): Let $a\in \nse A$ be limited.
  We show that $\sh(a)\in A$.
  Since $a$ is limited, $\sh(a)$ exists.
  Furthermore, since $a\in\nse A$, we know $\sh(a)\in\sh(\nse A)$.
  We know $\sh(\nse b)=b$ for all $b\in A$ so $A\subseteq\sh(\nse A)$.
  With (2) we know $A=\sh(\nse A)$, so we have $\sh(a)\in A$.
  \\
  (3)$\implies$(2): Let $a\in \sh(\nse A)$.
  Then there exists a limited $a'\in\nse A$ such that $a=\sh(a')$.
  Then by (3) we have $a=\sh(a')\in A$.
\end{proof}
\begin{rem}
  This can be generalized to any Hausdorff space.
\end{rem}

\begin{restatable}[Painlev\'{e}--Kuratowski Upper Right
  Limit]{defi}{def:kuratowski-limit}\label{def:kuratowski-limit}
  Let $(X,d)$ be a metric space.
  Let $f:\R^{\geq 0}\to \pow(X)$ be a function.
  Then the \emph{Kuratowski upper right limit of
  $f$ at $0$} is
  \begin{equation*}
    \Limsup_{t\to 0^+} f(t)
    \triangleq\{x\in X\mid\liminf_{t\to 0^+}
    d(x,f(t))=0\}\subseteq X,
  \end{equation*}
  where
  \begin{equation*}
    \liminf_{t\to 0^+}g(t)
    \triangleq\sup_{c>0}\inf_{t\in(0,c)}g(t)
    \text{ and }
    d(x,A)\triangleq\inf_{a\in
    A}d(x,a),\,d(x,\varnothing)\triangleq\infty.
  \end{equation*}
\end{restatable}

For $A\subseteq\R^{\geq0}\times\Sigma$, define $\hat{A}:\R^{\geq
0}\to\pow(\Sigma)$ as $\hat
A(\ep)\triangleq\{\sigma\in\Sigma:(\ep,\sigma)\in
A\}$.

\begin{restatable}{thm}{thm:thm-closed-iff-sharp-indexed}\label{thm:thm-closed-iff-sharp-indexed}
  Let $\Sigma$ have a proper metric, and $\R^{\geq 0}$ the usual Euclidean
  metric.
  Then, for all $A\subseteq\R^{\geq0}\times\Sigma$, we have
  \begin{center}
    \begin{tabular}{r}
      $[(\ep,\sigma)\in\nse A$
        implies $(0,\sh(\sigma))\in A$
        for all limited $\sigma\in\nse\Sigma$
      and $\ep\in\I^+]$ \\
      if and only if
      $\Limsup_{t\to0^+}\hat A(t)\subseteq\hat A(0)$.
    \end{tabular}
  \end{center}
\end{restatable}
\begin{proof}
  We show both directions.
  Let $A\subseteq\R^{\geq0}\times\Sigma$.

  $(\Leftarrow)$: Suppose $\Limsup_{t\to0^+}\hat
  A(t)\subseteq\hat A(0)$.
  Let $\sigma\in\nse\Sigma$ be limited.
  Let $\ep\in\I^+$.
  Suppose $(\ep,\sigma)\in\nse A$.
  We show $(0,\sh(\sigma))\in A$.
  It suffices to show $\sh(\sigma)\in\Limsup_{t\to0^+}\hat A(t)$.
  Let $c,\delta\in\R^+$.
  Consider
  \begin{equation*}
    S_{c,\delta} \triangleq\{(t,y)\in\R^{\geq0}\times\Sigma:
    0<t<c,(t,y)\in A,d(\sh(\sigma),y)<\delta\}.
  \end{equation*}
  By transfer,
  \begin{equation*}
    \nse
    S_{c,\delta}=\{(T,Y)\in\nse\R^{\geq0}\times\nse\Sigma:
      0<T<\nse c,(T,Y)\in\nse A,\nse
    d(\nse\sh(\sigma),Y)<\nse\delta\}.
  \end{equation*}
  Since $(\ep,\sigma)\in\nse A$, $0<\ep<\nse c$, and $\nse
  d(\nse\sh(\sigma),\sigma)$ is infinitesimal, we have
  $(\ep,\sigma)\in\nse
  S_{c,\delta}$.
  By transfer, $S_{c,\delta}$ is nonempty.
  Since $c,\delta\in\R^+$ are arbitrary, $S_{c,\delta}$ is
  nonempty for all
  $c,\delta\in\R^+$.
  Then for all $c,\delta>0$, there exists $t\in(0,c)$ such that
  $d(\sh(\sigma),\hat A(t))\leq\delta$.
  Therefore, $\liminf_{t\to0^+}d(\sh(\sigma),\hat A(t))=0$.
  Therefore, $\sh(\sigma)\in\Limsup_{t\to0^+}\hat A(t)$.

  $(\Rightarrow)$: Assume the premise.
  Let $x\in\Limsup_{t\to0^+}\hat A(t)$.
  We show $x\in\hat A(0)$.
  By \Cref{def:kuratowski-limit}, for each
  $n\in\N\setminus\{0\}$, there exist
  $t(n)\in(0,\tfrac{1}{n})$ and $y(n)\in\hat A(t(n))$ such that
  $d(x,y(n))<\tfrac{1}{n}$.
  Then, the following sentence is true:
  \begin{equation*}
    \forall
    n\in\N\setminus\{0\}\,[0<t(n)<\tfrac{1}{n},(t(n),y(n))\in
    A,d(x,y(n))<\tfrac{1}{n}].
  \end{equation*}
  By transfer,
  \begin{equation*}
    \forall N\in\nse\N\setminus\{0\}\,
    [0<\nse t(N)<\tfrac{1}{N},
      (\nse t(N),\nse y(N))\in\nse A,
    \nse d(\nse x,\nse y(N))<\tfrac{1}{N}].
  \end{equation*}
  Fix $N\in\nse\N$ unlimited, which means $0<\nse t(N)<\tfrac{1}{N}$ is
  infinitesimal.
  Since $\nse d(\nse x,\nse y(N))$ is infinitesimal, $\nse
  y(N)\simeq\nse x$.
  Then since $(\nse t(N),\nse y(N))\in\nse A$ and $\nse y(N)$ is
  limited, by our
  assumption, $(0,x)=(0,\sh(\nse x))=(0,\sh(\nse y(N)))\in A$.
  Therefore, $x\in\hat A(0)$.
\end{proof}

We show that closed graphs suffice to satisfy the Kuratowski
limit property.

\begin{restatable}{prop}{prop:closed-graphs-suffices-kuratowski}\label{prop:closed-graphs-suffices-kuratowski}
  Let $A\subseteq\R^{\geq0}\times\Sigma$ be closed.
  Then $\Limsup_{t\to0^+}\hat A(t)\subseteq\hat A(0)$.
\end{restatable}
\begin{proof}
  Let $x\in\Limsup_{t\to0^+}\hat A(t)$.
  We show $x\in\hat A(0)$.
  By \Cref{def:kuratowski-limit}, for each
  $n\in\N\setminus\{0\}$, there exist
  $t(n)\in(0,\tfrac{1}{n})$ and $y(n)\in\hat A(t(n))$ such that
  $d(x,y(n))<\tfrac{1}{n}$.
  Then, $(t(n),y(n))$ is a sequence in $\R^{\geq 0}\times\Sigma$.
  Since $y(n)\in\hat A(t(n))$, we have $(t(n),y(n))\in A$ for every $n$.
  Since $0<t(n)<\tfrac{1}{n}$ and $d(x,y(n))<\tfrac{1}{n}$, we have
  $\lim_{n\to\infty}t(n)=0$ and $\lim_{n\to\infty}y(n)=x$, so
  $\lim_{n\to\infty}(t(n),y(n))=(0,x)$ in the product metric.
  Since $A$ is closed and contains every $(t(n),y(n))$, it contains
  the limit, so
  $(0,x)\in A$.
  Therefore $x\in\hat A(0)$.
\end{proof}

\psubsection{subsec:topological-formulas}{thm:tp-formulas-are-topologically-closed}

\getkeytheorem{thm:tp-formulas-are-topologically-closed}
\begin{proof}[Proof Sketch]
  By induction on the structure of $O$ and $C$.
  We use standard topological facts to drive the proof.
  The base cases are
  $\den{\tau_\alpha(x_\alpha)}=\{(\ep,\sigma)\in\R^{\geq0}\times\Sigma:(\ep,\sigma[x_\alpha])\in\den{\tau_\alpha}\}$
  and
  $\den{\gamma_\alpha(x_\alpha)}=\{(\ep,\sigma)\in\R^{\geq0}\times\Sigma:(\ep,\sigma[x_\alpha])\in\den{\gamma_\alpha}\}$,
  which are respectively open and closed.

  The inductive cases for $\lor$ and $\land$ use the fact that
  finite unions and
  intersections preserve openness and closedness.
  Negation reduces to the complement of an open/closed set
  being closed/open.
  The existential quantifier can be encoded as a projection that omits the
  quantified variable in \Cont, and we use the fact that (1)
  closed subsets of
  compact sets are compact; and (2) a projection map
  $\pi:X\times Y\to X$ is a
  closed map if $Y$ is compact.
  Note in the definition of $C$ that the existential quantifier is
  over compact
  subsets.
  Since projection maps are open, in $O$ we allow existential
  quantification over
  all $X_i$.
  The universal quantifier can be encoded as an arbitrary
  intersection and uses
  the fact that arbitrary intersections of closed sets are closed.
\end{proof}
\begin{proof}
  By induction on the structure of $\varphi$.
  The base cases are straightforward by definition.

  Most of the inductive steps are straightforward.
  We show the tricky cases for universal and existential quantifiers.
  Given $i\in\Cont$, let $\pi_{\neq i}$ be the projection that
  \textit{omits the
  $i$-th coordinate}.
  Note that $\dt\notin\Cont$.

  Write $B$ for the space of the remaining coordinates, so that
  $\pi_{\neq i}:B\times X_i\to B$.
  Since the quantified variable is still a coordinate of the valuation
  space, $\den{\exists x_i\in S[\varphi]}=\pi_{\neq
  i}^{-1}(\pi_{\neq i}(\den{\varphi}\cap(B\times S)))$ for $S\subseteq X_i$.

  Let $\varphi\in\Open$ such that $\den{\varphi}$ is topologically open.
  Since projection maps are open maps, $\pi_{\neq i}(\den{\varphi})$ is open,
  and since $\pi_{\neq i}$ is continuous, $\den{\exists x_i\in
  X_i[\varphi]}$ is topologically open.

  Now let $\varphi\in\Clsd$ such that $\den{\varphi}$ is
  topologically closed,
  and $\kappa_i\subseteq X_i$ a compact set.
  Then $\den{\exists x_i\in \kappa_i[\varphi]}=\pi_{\neq i}^{-1}(\pi_{\neq
  i}(\den{\varphi}\cap(B\times\kappa_i)))$.
  The set $\den{\varphi}\cap(B\times\kappa_i)$ is closed in $B\times\kappa_i$.
  Since $\kappa_i$ is compact, the projection $B\times\kappa_i\to B$ is a
  closed map, so $\pi_{\neq i}(\den{\varphi}\cap(B\times\kappa_i))$ is closed.
  Since $\pi_{\neq i}$ is continuous, $\den{\exists x_i\in \kappa_i[\varphi]}$
  is topologically closed.

  Finally, $\den{\forall x_i\in X_i[\varphi]}=\den{\neg\exists x_i\in
  X_i[\neg\varphi]}=\den{\exists x_i\in X_i[\neg\varphi]}^c={(\pi_{\neq
  i}^{-1}(\pi_{\neq i}(\den{\varphi}^c)))}^c$ where $S^c$ denotes the
  complement of $S$.
  Since $\den{\varphi}$ is closed, $\den{\varphi}^c$ is open.
  By the open case, $\pi_{\neq i}^{-1}(\pi_{\neq i}(\den{\varphi}^c))$ is open,
  so its complement is closed.
\end{proof}
\begin{rem}
  For this theorem, $X_i$ in \Cref{fig:tc-formulas-syntax} can be
  generalized to
  any Hausdorff space.
\end{rem}

\psubsection{subsec:smoothing}{thm:total-smoothing}

\begin{thmC}[{\cite[Theorem 1.3.1]{DD95}}]
  \label{thm:continuous-shadow}
  Let $X,Y$ be metric spaces.
  Let $D\subseteq\nse X$.
  Let $F:D\to \nse Y$.
  Then $F$ is S-continuous if and only if there
  is a standard continuous
  function $\sh(F):D'\to Y$ for a $D'\subseteq
  X$ such that
  \begin{enumerate}[label=(\alph*)]
    \item for any $(A,F(A))$ nearstandard in
      $X\times Y$, $\sh(A)\in D'$; and
    \item for any $a\in D'$ and any $A\in D$,
      if $A\simeq \nse a$
      then $F(A)\simeq\nse\left(\sh(F)(a)\right)$.
  \end{enumerate}
\end{thmC}

\begin{thmC}[{\cite{ACH97} (Internal Definition Principle)}]
  \label{thm:idp}
  Let $\varphi(x,x_1,\ldots,\,x_m,\,y_1,\ldots,\,y_n)$ be a formula over
  $(X,\pow(X))$ such that $x,x_1,\ldots,\,x_m$ are free
  variables in $X$ and
  $y_1,\ldots,\,y_n$ range over $\pow(X)$.
  Let $a_1,\ldots,\,a_m\in\nse X$ and $A_1,\ldots,\,A_n\in\nse\pow(X)$.
  Then $\den{\nse\varphi(x,\,a_1,\ldots,\,a_m,\,A_1,\ldots,\,A_n)}$
  is internal.
\end{thmC}
\begin{prop}
  \label{prop:limited-forall-limited}
  Let $X$ be a proper metric space.
  Let $D\subseteq\nse X$ such that $\sh(D)$ is path-connected.
  Let $R$ be a metric space.
  Let $F:D\to \nse R$ be internal and S-continuous.
  Let $A_0\in D$ such that $A_0$ and $F(A_0)$ are limited.
  Then $F(A)$ is limited for all limited $A\in D$.
\end{prop}
\begin{proof}
  Straightforward generalization of \cite[Proposition 2.13,
  Chapter 6]{ACH97}.
\end{proof}

\getkeytheorem{thm:total-smoothing}
\begin{proof}[Proof Sketch]
  Denote $\ep\nse\N=\{\ep N:N\in\nse\N\}$.
  We first show that $\sm_\ep(\tau)=\sh(F)$ where
  $F:\ep\nse\N\to\nse\Sigma,\,\ep
  N\mapsto\nse\tau(\ep,N)$.
  We then rely on the fact that an S-continuous nonstandard function
  $F:\ep\nse\N\to\nse\Sigma$ has a total shadow $\sh(F):\R^{\geq
  0}\to\Sigma$ if
  $F(\ep N)\in\nse\Sigma$ is limited for some limited $\ep
  N\in\ep\nse\N$~\cite[Theorem 1.3.1]{DD95}.
  Since every discrete-time trace starts from a standard state
  $\sigma_0\in\Sigma$, $F(0)=\sigma_0$ is limited, and therefore,
  $\sm_\ep(\tau)=\sh(F)$ is total and continuous.
\end{proof}
\begin{proof}
  Let $\ep\in\I^+$ be the infinitesimal used in the construction of
  $\sm_\ep(\tau)$.
  Let $\ep\nse\N=\{\ep N:N\in\nse\N\}$.
  Let $F:\ep\nse\N\to\nse\Sigma$ such that $\ep N\mapsto \nse\tau(\ep,N)$.
  We find that $F$ is internal since its graph $\Gamma_F$,
  characterized with
  $(X,Y)\in\Gamma_F\leftrightarrow\exists N\in\nse\N\,[X=\ep N\land
    Y=\nse\tau(\ep,
  N)]$, is internal by \Cref{thm:idp}.
  We find that $F$ is also S-continuous from the
  $\ep$-S-continuity of $\tau$.
  Then by \Cref{thm:continuous-shadow}, a continuous function
  $\sh(F):S\to\Sigma$
  exists for some $S\subseteq\sh(\ep\nse\N)=\R^{\geq 0}$.

  Since $\sh(\ep\nse\N)=\R^{\geq 0}$ is path-connected, $F(X)$ is
  limited for all
  limited $X\in\ep\nse\N$ by \Cref{prop:limited-forall-limited}.
  Since $\Sigma$ is proper, $F(X)$ has a shadow for all limited
  $X\in\ep\nse\N$.
  Therefore, $S=\R^{\geq 0}$ and $\sh(F)$ is a total function from
  $\R^{\geq 0}$.

  Now it suffices to show $\sm_\ep(\tau)=\sh(F)$.
  Let $t\in\R^{\geq 0}$.
  Then since $\abs{\floor{x}-x}\leq 1$ for all $x$, $\ep\floor{\tfrac{\nse
  t}\ep}\simeq\ep\left(\tfrac{\nse t}\ep\right)=\nse t$.
  This means by \Cref{thm:continuous-shadow}, the S-continuity of $F$,
  $\ep$-S-continuity of $\tau$, and properties of $\sh(F)$,
  $\nse\left(\sm_\ep(\tau)(t)\right)=\nse\sh(\nse\tau(\ep,\floor{\tfrac{\nse
  t}\ep}))\simeq\nse\tau(\ep,\floor{\tfrac{\nse t}\ep})=F(\ep\floor{\tfrac{\nse
  t}\ep})\simeq \nse\left(\sh(F)(t)\right)$.
  Therefore $\sm_\ep(\tau)(t)=\sh(\nse\left(\sh(F)(t)\right))=\sh(F)(t)$.
\end{proof}

\psubsection{subsec:smoothing-principle}{thm:smoothing-principle}

\begin{restatable}{prop}{prop:simeq-floor}\label{prop:simeq-floor}
  If $\ep N$ is limited, $\nse\sh(\ep N) \simeq \ep(\floor{\tfrac{\nse\sh(\ep
  N)}{\ep}})$ for any $\ep \in \I^+, N \in \nse \N$.
\end{restatable}
\begin{proof}
  Let us write $M$ for $\floor{\tfrac{\nse\sh(\ep N)}{\ep}}$.
  By definition, $\tfrac{\nse\sh(\ep N)}{\ep} < M + 1$;
  therefore, $\nse\sh(\ep N) - \ep M < \ep$; therefore,
  $\nse\sh(\ep N) \simeq \ep M$ as required.
\end{proof}

\begin{prop}
  \label{prop:indexed-interval-has-element}
  Let $\ep\in\I^+$.
  Let $I:\R^{\geq 0}\to\pow(\R^{\geq 0})$ be an indexed closed
  interval, i.e.,
  there exist functions $\alpha,\beta:\R^{\geq 0}\to\R^{\geq
  0}$ such that (1)
  $I(\ep)=[\alpha(\ep),\beta(\ep)]$ or $[\alpha(\ep),\infty)$, (2)
  $\alpha,\beta$
  are right-continuous at $0$, and (3) $\alpha(0)<\beta(0)$.
  Let $N\in\nse\N$ such that $\ep N$ is limited.
  Let $t\in\sh(\ep N)+I(0)$.
  Then there exists $N'$ such that $\ep N'\simeq\nse t$ and $\ep
  N'\in\ep N+\nse
  I(\ep)$.
\end{prop}
\begin{proof}
  By definition of the shadow, $\nse\sh(\ep N)\simeq\ep N$.
  Write $r\triangleq t-\sh(\ep N)$, so that $r\in I(0)$ and $\nse
  t=\nse\sh(\ep
  N)+\nse r\simeq\ep N+\nse r$.
  Since $\alpha$ and $\beta$ are right-continuous at $0$,
  \Cref{cor:right-limit}
  gives $\nse\alpha(\ep)\simeq\nse\alpha(0)$ and
  $\nse\beta(\ep)\simeq\nse\beta(0)$.
  Then
  $\nse\beta(\ep)-\nse\alpha(\ep)\simeq\nse\beta(0)-\nse\alpha(0)>0$, so
  $\nse\beta(\ep)-\nse\alpha(\ep)>2\ep$.

  First we find a point of $\nse I(\ep)$ infinitely close to $\nse r$.
  Let
  \begin{equation*}
    T\triangleq
    \begin{cases}
      \min\{\max\{\nse
      r,\nse\alpha(\ep)\},\nse\beta(\ep)\}
      & \text{if }
      I(\ep)=[\alpha(\ep),\beta(\ep)],                               \\
      \max\{\nse r,\nse\alpha(\ep)\} & \text{if
      }I(\ep)=[\alpha(\ep),\infty),
    \end{cases}
  \end{equation*}
  so that $T\in\nse
  I(\ep)$ by construction.
  We show $T\simeq\nse r$.
  If $\nse r\in\nse I(\ep)$ then $T=\nse r$.
  If $\nse r<\nse\alpha(\ep)$ then $T=\nse\alpha(\ep)$, and since
  $r\in I(0)$ we
  have $\nse(\alpha(0))\leq\nse
  r<\nse\alpha(\ep)\simeq\nse(\alpha(0))$, so
  $\abs{T-\nse r}$ is infinitesimal.
  If $\nse r>\nse\beta(\ep)$, then $\abs{T-\nse r}$ is infinitesimal
  by symmetry.

  If $I(\ep)=[\alpha(\ep),\infty)$, or if $T\leq\nse\beta(\ep)-\ep$, let
  $K\triangleq\ceil{\tfrac{T}{\ep}}$.
  Then $T\leq\ep K\leq T+\ep$, so $\nse\alpha(\ep)\leq T\leq\ep K$, and in
  the bounded case also $\ep K\leq T+\ep\leq\nse\beta(\ep)$.

  Otherwise $T>\nse\beta(\ep)-\ep$.
  Let $K\triangleq\floor{\tfrac{T}{\ep}}$.
  Then $T-\ep\leq\ep K\leq T$, so
  $\nse\alpha(\ep)<\nse\beta(\ep)-2\ep<T-\ep\leq\ep K\leq
  T\leq\nse\beta(\ep)$.

  By exhaustion, $\ep K\in\nse I(\ep)$ and $\ep K\simeq T\simeq\nse r$.
  Also $\nse r\geq\nse(\alpha(0))\geq 0$, so $T\geq 0$ and $K\in\nse\N$.

  Let $N'\triangleq N+K$.
  Then $\ep N'-\ep N=\ep K\in\nse I(\ep)$, i.e., $\ep N'\in\ep
  N+\nse I(\ep)$,
  and $\ep N'=\ep N+\ep K\simeq\ep N+\nse r\simeq\nse t$.
\end{proof}

\begin{prop}
  \label{prop:indexed-interval-has-shadow}
  Let $\ep\in\I^+$.
  Let $I:\R^{\geq 0}\to\pow(\R^{\geq 0})$ be an indexed closed
  interval such that
  $\Limsup_{\delta\to0^+}I(\delta)\subseteq I(0)$ and every
  $T\in\nse I(\ep)$ is
  nonnegative and limited.
  Let $N,N_f\in\nse\N$ such that $\ep N$ is limited and $\ep
  N_f\in\ep N+\nse
  I(\ep)$.
  Then $\ep N_f$ is limited and $\sh(\ep N_f)\in\sh(\ep N)+I(0)$.
\end{prop}
\begin{proof}
  Let $A\triangleq\{(\delta,x)\in\R^{\geq0}\times\R:x\in I(\delta)\}$.
  Then $\hat A=I$.
  Then by transfer, $T\in\nse I(\ep)$ if and only if
  $(\ep,T)\in\nse A$, for all
  $T\in\nse\R$.

  Let $T\triangleq\ep N_f-\ep N$.
  Then $T\in\nse I(\ep)$ by assumption.
  By assumption, $T$ is nonnegative and limited, so $\ep N_f=\ep N+T$
  is limited.
  Also, $\sh(\ep N_f)=\sh(\ep N)+\sh(T)$.

  We show $\sh(T)\in I(0)$.
  Since $\hat A=I$, by assumption,
  $\Limsup_{\delta\to0^+}I(\delta)\subseteq
  I(0)$, so $\Limsup_{\delta\to0^+}\hat A(\delta)\subseteq\hat A(0)$.
  Since $\R$ is a proper metric space, by
  \Cref{thm:thm-closed-iff-sharp-indexed}, since
  $(\ep,T)\in\nse A$ with $T$
  limited and $\ep\in\I^+$, we have $(0,\sh(T))\in A$, i.e.,
  $\sh(T)\in I(0)$.

  Thus, $\sh(\ep N_f)=\sh(\ep N)+\sh(T)\in\sh(\ep N)+I(0)$.
\end{proof}

\begin{restatable}{prop}{prop:indexed-intervals-are-good}\label{prop:indexed-intervals-are-good}
  Let $I$ be an indexed closed interval.
  Let $\ep\in\I^+$.
  Then $\Limsup_{\delta\to0^+}I(\delta)\subseteq I(0)$, and
  every $T\in\nse
  I(\ep)$ is nonnegative.
  If moreover $I$ is bounded, then every $T\in\nse I(\ep)$ is limited.
\end{restatable}
\begin{proof}
  Let $x\in\Limsup_{\delta\to0^+}I(\delta)$.
  Then there are sequences $t_n\in\R^{\geq 0}$ and $y_n\in
  I(t_n)\subseteq\R^{\geq 0}$ such that $t_n\to0^+$ and $y_n\to x$.
  Since $\alpha(t_n)\leq y_n$ and $\alpha$ is right-continuous
  at $0$, we have
  $\alpha(0)=\lim_n\alpha(t_n)\leq x$; in the bounded case
  $y_n\leq\beta(t_n)$
  gives $x\leq\beta(0)$ likewise.
  Hence $x\in I(0)$.

  Let $T\in\nse I(\ep)$.
  Then $\nse\alpha(\ep)\leq T$, and $\nse\alpha(\ep)\geq 0$ by transfer of
  $\alpha:\R^{\geq 0}\to\R^{\geq 0}$, so $T\geq 0$.
  If $I$ is bounded then $T\leq\nse\beta(\ep)$, and
  $\nse\beta(\ep)\simeq\nse(\beta(0))$ by \Cref{cor:right-limit}, so
  $\nse\beta(\ep)$ is limited, and hence so is $T$.
\end{proof}

\begin{prop}
  \label{prop:interval-has-element}
  Let $\ep\in\I^+$.
  Let $I\subseteq[0,\infty)$ be a nonempty non-singleton closed
  bounded interval.
  Let $N\in\nse\N$ such that $\ep N$ is limited.
  Let $t\in\sh(\ep N)+I$.
  Then there exists $N'$ such that $\ep N'\simeq\nse t$ and $\ep
  N'\in\ep N+\nse
  I$.
\end{prop}
\begin{proof}
  By transfer, $\nse t\in\nse\sh(\ep N)+\nse I$.
  We know that $\nse\sh(\ep N)\simeq\ep N$.
  Then there exists $T\in\ep N+\nse I$ such that $\nse t\simeq T$.
  By assumption, $I=[a,b]$ for some $a,b\in\R$ such that $a<b$.
  Then $T\in[\nse a+\ep N,\nse b+\ep N]$.

  If $T\in[\nse a+\ep N,\nse b+\ep N-\ep]$, then
  $\ep\ceil{\tfrac{T}{\ep}}\simeq T$ and
  $T\leq\ep\ceil{\tfrac{T}{\ep}}$, so $\ep\ceil{\tfrac{T}{\ep}}\in\ep
  N+\nse I$ because
  $a<b$;
  therefore
  $N'=\ceil{\tfrac{T}{\ep}}$ is a suitable choice.

  If $T\in(\nse b+\ep N-\ep,\nse b+\ep N]$, then
  $\ep\floor{\tfrac{T}{\ep}}\simeq
  T$ and $\ep\floor{\tfrac{T}{\ep}}\leq T$, so
  $\ep\floor{\tfrac{T}{\ep}}\in\ep N+\nse
  I$ because $a<b$;
  therefore $N'=\floor{\tfrac{T}{\ep}}$ is a suitable choice.
\end{proof}

\begin{prop}
  \label{prop:temp}
  Let $\tau:\R^+\to\N\to\Sigma$ be an $\ep$-S-continuous
  discrete-time trace,
  $\ep\in\I^+$, and $N\in\nse\N$ with $\ep N$ limited.
  Let $J\subseteq\nse\R^{\geq 0}$ be an internal interval where
  every element
  $x\in J$ is limited, and let $I\subseteq\R^{\geq 0}$ be such
  that $\sh(\ep
  N+J)\subseteq\sh(\ep N)+I$.

  Suppose (1) for all $N_f\in\nse\N$ with $\ep N_f$ limited,
  $\nse\tau,N_f,\ep\vDashd\nse\Phi_1$ implies $\sm_\ep(\tau),\sh(\ep
  N_f)\vDashc\Phi_1$ and (2) likewise for $\Phi_2$.

  Let there exist $N_f$ with $\ep N_f\in\ep N+J$,
  $\nse\tau,N_f,\ep\vDashd\nse\Phi_1$, and
  $\nse\tau,N_f',\ep\vDashd\nse\Phi_2$
  for all $N_f'\in[N,N_f]$.

  Then $\sm_\ep(\tau),\sh(\ep N)\vDashc\Phi_1\modalm_{I}\Phi_2$.
\end{prop}
\begin{proof}
  Since $\ep N_f\in\ep N+J$, $\ep N$ is limited and every
  element of $J$ is
  limited, $\ep N_f$ is limited, so $t\triangleq\sh(\ep N_f)$ exists.
  By assumption, $\sh(\ep N+J)\subseteq\sh(\ep N)+I$, so
  $t\in\sh(\ep N)+I$.
  By assumption (1), $\nse\tau,N_f,\ep\vDashd\nse\Phi_1$ implies
  $\sm_\ep(\tau),t\vDashc\Phi_1$.

  Now let $t'\in[\sh(\ep N),t]=[\sh(\ep N),\sh(\ep N_f)]$.
  If $t'=t$, then $N_f\in[N,N_f]$, so
  $\nse\tau,N_f,\ep\vDashd\nse\Phi_2$ by
  assumption and $\sm_\ep(\tau),t\vDashc\Phi_2$ by assumption.
  If $t'=\sh(\ep N)$, then $N\in[N,N_f]$, so
  $\nse\tau,N,\ep\vDashd\nse\Phi_2$
  and $\sm_\ep(\tau),\sh(\ep N)\vDashc\Phi_2$.
  Otherwise $\sh(\ep N)<t'<t$, so $[0,t-\sh(\ep N)]$ is a nonempty
  non-singleton
  closed interval and $t'\in\sh(\ep N)+[0,t-\sh(\ep N)]$.
  By \Cref{prop:interval-has-element} there exists $N'\in\nse\N$ with $\ep
  N'\simeq\nse t'$.
  Since $\ep N\simeq\nse\sh(\ep N)$, $\ep N'\simeq\nse t'$, $\ep
  N_f\simeq\nse\sh(\ep N_f)$, and $\sh(\ep N)<t'<\sh(\ep N_f)$,
  we have $N\leq
  N'\leq N_f$.
  Then $\nse\tau,N',\ep\vDashd\nse\Phi_2$ by assumption, and
  $\sm_\ep(\tau),t'\vDashc\Phi_2$ by assumption.

  Therefore there exists $t\in\sh(\ep N)+I$ with
  $\sm_\ep(\tau),t\vDashc\Phi_1$,
  and $\sm_\ep(\tau),t'\vDashc\Phi_2$ for all $t'\in[\sh(\ep N),t]$.
  Therefore by definition $\sm_\ep(\tau),\sh(\ep
  N)\vDashc\Phi_1\modalm_I\Phi_2$.
\end{proof}

\begin{restatable}{prop}{prop:shadow-preservation}\label{prop:shadow-preservation}
  Let $\tau:\R^+\to\N\to\Sigma$ be an $\ep$-S-continuous
  discrete-time trace for
  $\ep\in\I^+$.
  Let $\Phi\in\cltl$.
  Let $N\in\nse\N$ such that $\ep N$ is limited.
  Then $\nse\tau,N,\ep\vDashd\nse\Phi$ implies $\sm_\ep(\tau),\sh(\ep
  N)\vDashc\Phi$.
\end{restatable}
\begin{proof}
  By abuse of notation, write $\vDash$ for $\nse\vDash$ and
  omit the semantic
  bracket $\den{-}$ for indexed intervals $I$.
  By induction on the number of connectives, modalities, and
  quantifiers in $\Phi$; substituting a value for a variable does not
  change this number.

  \paragraph*{Base case}
  Let $\Phi=C$.
  Then by definition of $(\nse\vDashd)$ we have
  $\nse\tau(\ep,N)\in\nse\hatden{C}(\ep)$, i.e.,
  $(\ep,\nse\tau(\ep,N))\in\nse\den{C}$ by transfer of the definition of
  $\hatden{C}$.
  Let $M\triangleq\floor{\tfrac{\nse\sh(\ep N)}{\ep}}$.
  By \Cref{prop:simeq-floor}, $\ep N\simeq\nse\sh(\ep
  N)\simeq\ep M$, and so
  $\nse\tau(\ep,N)\simeq\nse\tau(\ep,M)$ since $\tau$ is
  $\ep$-S-continuous.
  Since $\sm_\ep(\tau)$ is total (\Cref{thm:total-smoothing}),
  $\nse\tau(\ep,M)$
  is limited; hence so is $\nse\tau(\ep,N)$, and
  $\sh(\nse\tau(\ep,N))=\sh(\nse\tau(\ep,M))$.
  Since $\den{C}\subseteq\R^{\geq 0}\times\Sigma$ is closed,
  $(\ep,\nse\tau(\ep,N))\in\nse\den{C}$, $\nse\tau(\ep,N)$ is limited, and
  $\ep\in\I^+$, \Cref{thm:closed-implies-sharp} gives
  $(0,\sh(\nse\tau(\ep,N)))\in\den{C}$, i.e.,
  $\sh(\nse\tau(\ep,M))\in\hatden{C}(0)$.
  By \Cref{def:smoothing}, $\sm_\ep(\tau)(\sh(\ep
  N))=\sh(\nse\tau(\ep,M))$, so
  $\sm_\ep(\tau)(\sh(\ep N))\in\hatden{C}(0)$.
  Therefore $\sm_\ep(\tau),\sh(\ep N)\vDashc C$ by
  \Cref{fig:cltl-continuous-semantics}.

  \paragraph*{Inductive hypothesis}
  Suppose $\nse\tau,N,\ep\vDashd\nse\Psi$ implies $\sm_\ep(\tau),\sh(\ep
  N)\vDashc\Psi$ for every formula $\Psi$ smaller than $\Phi$
  and every $N$;
  in particular for $\Phi_1$, $\Phi_2$, and $\Phi_1[v/x_i]$ for every
  $v\in X_i$.

  \paragraph*{Case $\Phi\triangleq\modalg_I\Phi_1$}
  Then $\nse\Phi\triangleq\modalnseg_{I}\nse\Phi_1$.
  Then by definition, for all $N_f\in\nse\N$, if $N_f\in N+\tfrac{\nse
  I(\ep)}{\ep}$,
  we have $\nse\tau,N_f,\ep\vDashd\nse\Phi_1$.
  Let $t\in\sh(\ep N)+I(0)$.
  Note that $0\leq x$ for all $x\in I(0)$.
  By \Cref{prop:indexed-interval-has-element}, there exists
  $N'\in\nse\N$ such
  that $\ep N'\simeq\nse t$ and $\ep N'\in\ep N+\nse I(\ep)$.
  Let $T=\ep N'$.
  Then $\nse t\simeq\ep N'=T$.
  Since $T\in\ep N+\nse I(\ep)$ and $\tfrac{T}{\ep}\in\nse\N$, we know
  by assumption
  that $\nse\tau,\tfrac{T}{\ep},\ep\vDashd\nse\Phi_1$.
  Then by the inductive hypothesis,
  $\sm_\ep(\tau),\sh(\ep\cdot\tfrac{T}{\ep})\vDashc\Phi_1$, and since
  $\ep\cdot\tfrac{T}{\ep}=T\simeq\nse t$, we have
  $\sm_\ep(\tau),t\vDashc\Phi_1$.
  Therefore for all $t\in\sh(\ep N)+I(0)$, $\sm_\ep(\tau),t\vDashc\Phi_1$.
  Therefore by definition $\sm_\ep(\tau),\sh(\ep
  N)\vDashc\modalg_I\Phi_1$.

  \paragraph*{Case $\Phi\triangleq\Phi_1\modalm_I\Phi_2$}
  Then $\nse\Phi\triangleq\nse\Phi_1\modalnsem_I\nse\Phi_2$.
  Then by definition there exists $N_f\in N+\tfrac{\nse
  I(\ep)}{\ep}$ such that
  $\nse\tau,N_f,\ep\vDashd\nse\Phi_1$ and for all
  $N_f'\in\nse\N$ such that
  $N_f'\in[N,N_f]$, we have $\nse\tau,N_f',\ep\vDashd\nse\Phi_2$.

  Then $\ep N_f\in(\ep N+\nse I(\ep))$.
  Since $I$ is a bounded indexed closed interval, by
  \Cref{prop:indexed-intervals-are-good,prop:indexed-interval-has-shadow},
  $\ep
  N_f$ is limited and $\sh(\ep N_f)\in\sh(\ep N)+I(0)$.
  Also, by the inductive hypothesis,
  $\nse\tau,N_f,\ep\vDashd\nse\Phi_1$ implies
  $\sm_\ep(\tau),\sh(\ep N_f)\vDashc\Phi_1$.
  Therefore, there exists a $t=\sh(\ep N_f)\in\sh(\ep N)+I(0)$ such that
  $\sm_\ep(\tau),\sh(\ep N_f)\vDashc\Phi_1$.

  Now let $t'\in[\sh(\ep N), t]$.
  By the proof of  \Cref{prop:temp} with $J\triangleq\nse I(\ep)$ and
  $I\triangleq I(0)$, we have $\sm_\ep(\tau),t'\vDashc\Phi_2$.

  Therefore, there exists a $t\in\sh(\ep N)+I(0)$ such that
  $\sm_\ep(\tau),t\vDashc\Phi_1$, and for all $t'\in[\sh(\ep N),t]$,
  $\sm_\ep(\tau),t'\vDashc\Phi_2$.
  Therefore by definition $\sm_\ep(\tau),\sh(\ep
  N)\vDashc\Phi_1\modalm_I\Phi_2$.

  \paragraph*{Case $\Phi\triangleq\Phi_1\land\Phi_2$}
  Then $\nse\Phi\triangleq\nse\Phi_1\land\nse\Phi_2$.
  Then $\nse\tau,N,\ep\vDashd\nse\Phi_1$ and
  $\nse\tau,N,\ep\vDashd\nse\Phi_2$.
  Then by our inductive hypotheses, $\sm_{\ep}(\tau),\sh(\ep
  N)\vDashc\Phi_1$ and
  $\sm_{\ep}(\tau),\sh(\ep N)\vDashc\Phi_2$.
  Therefore by definition, $\sm_\ep(\tau),\sh(\ep
  N)\vDashc\Phi_1\land\Phi_2$.

  \paragraph*{Case $\Phi\triangleq\Phi_1\lor\Phi_2$}
  Then similarly to the $\Phi\triangleq\Phi_1\land\Phi_2$ case,
  $\sm_{\ep}(\tau),\sh(\ep N)\vDashc\Phi_1\lor\Phi_2$.

  \paragraph*{Case $\Phi\triangleq\forall x_i[\Phi_1]$}
  Then $\nse\Phi\triangleq\forall x_i[\nse\Phi_1]$, so
  $\nse\tau,N,\ep\vDashd\nse\Phi_1[v'/x_i]$ for all $v'\in\nse X_i$.
  Let $v\in X_i$.
  Taking $v'\triangleq\nse v$ and using $\nse\Phi_1[\nse
  v/x_i]=\nse(\Phi_1[v/x_i])$,
  we have $\nse\tau,N,\ep\vDashd\nse(\Phi_1[v/x_i])$, so by the inductive
  hypothesis $\sm_\ep(\tau),\sh(\ep N)\vDashc\Phi_1[v/x_i]$.
  Since $v$ was arbitrary, $\sm_\ep(\tau),\sh(\ep N)\vDashc\forall
  x_i[\Phi_1]$.

  Therefore $\nse\tau,N,\ep\vDashd\nse\Phi$ implies $\sm_\ep(\tau),\sh(\ep
  N)\vDashc\Phi$.
\end{proof}

\getkeytheorem{thm:smoothing-principle}
\begin{proof}[Proof Sketch]
  We show a more general theorem that
  $\nse\tau,N,\ep\vDashd\nse\Phi$
  implies $\sm_\ep(\tau),\sh(\ep N)\vDashc\Phi$
  by induction on the
  form of $\Phi$.
  If this holds and $\tau\vDashd\Phi$, then, by definition, there exists a
  positive standard $c \in\R^+$ such that
  $\forall\ep'\in(0,c)\,[\tau,0,\ep'\vDashd\Phi]$.
  Then, by the transfer principle, $\forall\ep'\in(\nse0,\nse
  c)\,[\nse\tau,\nse0,\ep'\vDashd\nse\Phi]$.
  Since $\ep \in \I^+\subseteq(\nse0,\nse c)$, we have
  $\nse\tau,\nse0,\ep\vDashd\nse\Phi$, implying
  $\sm_\ep(\tau),0\vDashc\Phi$ by
  our general theorem.
  Then by definition, $\sm_\ep(\tau)\vDashc\Phi$.

  The base case for this general theorem uses that the atomic
  propositions $C$
  are closed (\Cref{thm:tp-formulas-are-topologically-closed}),
  which means that
  they are preserved under shadowing (\Cref{thm:closed-implies-sharp}).
  The modal cases also need to match continuous times with discrete ticks;
  otherwise the inductive step is done through definitions from
  \Cref{fig:cltl-continuous-semantics} and NSA.
\end{proof}
\begin{proof}
  First relabel the constant $\ep$ as $\ep_0$ to avoid clashes.
  Extend the definition of $\vDash$ to $(\nse\vDash)$.
  Since the definitions are first-order, we can directly extend the
  definitions
  of $\vDash$ to $(\nse\vDash)$.
  The validity relation $(\nse\vDash)$ has the following definition for
  $S\in\nse\Sigma$ over first-order formulas over $\nse\Sigma$.
  Note that for our purposes we only consider nonstandard extensions
  of subsets,
  but we can extend the definitions to internal
  open/closed/compact subsets.
  \begin{align*}
    & \tau_\alpha, \gamma_\alpha \triangleq{}
    \text{open/closed (resp.) subsets of
    }\R^{\geq 0}\times\prod_{i\in\alpha}X_i
    \\
    & O\triangleq{}
    \nse\tau_\alpha(x_\alpha)\mid\neg
    C\mid O\lor O\mid O\land O\mid \exists
    x_i\in\nse X_i[O]
    \\
    & C\triangleq{}
    \nse\gamma_\alpha(x_\alpha)\mid\neg
    O\mid C\lor C\mid C\land C\mid \exists
    x_i\in\nse\kappa_i[C]\quad(\den{\kappa_i}\subseteq
    X_i\text{ compact})                                     \\
    & \phantom{C\triangleq{}}\mid\forall x_i\in\nse X_i[C]
  \end{align*}
  \begin{align*}
    (\cal E,S)(\nse\vDash){}
    &
    \nse\mu_\alpha(x_\alpha) &
    \text{ iff }             &
    (\cal
    E,S[x_\alpha])\in\nse\den{\mu_\alpha}\ {\scriptstyle
      (\text{for
    }\mu=\tau,\gamma)}
    \\
    (\cal E,S)(\nse\vDash){} & \neg P
    & \text{ iff
    }     & (\cal E,S)(\nse\nvDash) P
    \\
    (\cal E,S)(\nse\vDash){} & P\lor Q
    & \text{ iff
    }     & (\cal E,S)(\nse\vDash) P\text{ or
    }(\cal E,S)(\nse\vDash) Q
    \\
    (\cal E,S)(\nse\vDash){} & P\land Q
    & \text{ iff
    }     & (\cal E,S)(\nse\vDash)
    P\text{ and }(\cal E,S)(\nse\vDash) Q
    \\
    (\cal E,S)(\nse\vDash){} & \exists
    x_i\in\nse\mu_i[
    P]     & \text{ iff }   & \text{there exists
    }v_i\in\nse\den{\mu_i}
    \\
    &                &                                           &
    \text{such that }(\cal E,S[v_i/x_i])(\nse\vDash)
    P\ {\scriptstyle (\text{for
    }\mu=X,\kappa)}
    \\
    (\cal E,S)(\nse\vDash){} & \forall x_i\in
    \nse X_i [C]        & \text{
    iff }        & \text{for all }v_i\in\nse\den{X_i}\text{,
    }(\cal E,S[v_i/x_i])(\nse\vDash) C.
  \end{align*}
  Let $I$ be a symbol with denotation an indexed closed interval
  $\den{I}:\R^{\geq 0}\to\pow(\R^{\geq 0})$.
  Transfer the definition of $\vDashd$ to $(\nse\vDashd)$, which has
  the following
  definition for $\cal T\in\nse(\R^+\to\N\to\Sigma)$,
  $N\in\nse\N$, and $\cal
  E\in\nse\R^+$ (in particular, for all $\cal E\in\I^+$), over
  \cltl formulas
  over $\nse\Sigma$:
  \begin{align*}
    \Phi \triangleq{} &
    C\mid\modalnseg_I\Phi\mid\Phi_1\modalnsem_I\Phi_2\mid\Phi_1\lor\Phi_2\mid\Phi_1\land\Phi_2
  \end{align*}
  \begin{align*}
    \cal T,N,\cal E(\nse\vDashd){}        & \nse C
    & \text{iff }
    & \cal T(\cal E,N)\in\nse\hatden{C}(\cal E)
    \\
    \cal T,N,\cal E(\nse\vDashd){}        &
    (\modalnseg_I)\Phi
    &
    \text{iff }                           &
    \text{for all }
    N_f\in N+\frac{\nse\den{I}(\cal E)}{\cal E},\,\cal T,N_f,\cal
    E(\nse\vDashd)\Phi
    \\
    \cal T,N,\cal E(\nse\vDashd){}        &
    \Phi_1\left(\modalnsem_I\right)\Phi_2 & \text{iff }
    & \text{there exists
    }N_f\in N+\frac{\nse\den{I}(\cal E)}{\cal E}
    \\
    &                                           &
    & \text{such that }\cal
    T,N_f,\cal E(\nse\vDashd)\Phi_1
    \\
    &                                           &
    & \text{and }\cal T,N_f',\cal
    E(\nse\vDashd)\Phi_2 \text{ for all }N_f' \in [N, N_f]
    \\
    \cal T,N,\cal
    E(\nse\vDashd){}                      & \Phi_1\land\Phi_2
    & \text{iff }                                  & \cal T,N,\cal
    E(\nse\vDashd)\Phi_1\text{ and }\cal T,N,\cal
    E(\nse\vDashd)\Phi_2
    \\
    \cal
    T,N,\cal E(\nse\vDashd){}             & \Phi_1\lor\Phi_2
    & \text{iff }                                  & \cal T,N,\cal
    E(\nse\vDashd)\Phi_1\text{ or }\cal T,N,\cal E(\nse\vDashd)\Phi_2.
  \end{align*}

  Let $\tau$ be an ${\ep_0}$-S-continuous discrete-time trace, where
  $\ep_0\in\I^+$ is an infinitesimal.
  Suppose $\tau\vDashd\Phi$.
  Then by definition, there exists a $c>0$ such that for all $0<\ep<c$,
  $\tau,0,\ep\vDashd\Phi$.
  Since the definition of $\vDashd$ is
  first-order, we apply
  the transfer
  principle to find that
  \begin{equation*}[\forall \ep\in(0,c)\,
    [\tau,0,\ep\vDashd\Phi]]
    \text{ iff }[\forall\ep\in(\nse 0,\nse c)\,
    [\nse\tau,\nse 0,\ep(\nse\vDashd)\nse\Phi]].
  \end{equation*}
  Since $\ep_0\in(\nse 0,\nse c)$, this means that $\nse\tau,\nse
  0,\ep_0(\nse\vDashd)\nse\Phi$.
  For simplicity, denote $\nse\tau,\nse 0,\ep_0(\nse\vDashd)\nse\Phi$ as
  $\nse\tau,\nse 0,\ep_0\vDashd\nse\Phi$.

  Let $N\in\nse\N$ such that $\ep_0 N$ is limited, i.e., $\sh(\ep_0
  N)$ exists.
  Then by \Cref{prop:shadow-preservation},
  $\nse\tau,N,\ep_0\vDashd\nse\Phi$
  implies $\sm_{\ep_0}(\tau),\sh(\ep_0 N)\vDashc\Phi$.
  We showed previously that
  $\nse\tau,\nse0,\ep_0\vDashd\nse\Phi$ by transfer.
  Then by our proposition we know that $\sm_{\ep_0}(\tau),0\vDashc\Phi$.
  Then by definition $\sm_{\ep_0}(\tau)\vDashc\Phi$.
\end{proof}

\psubsection{subsec:whiledt-trace-semantics}{thm:whiledt-trace-s-continuity}

\begin{restatable}{prop}{prop:cmd-lipschitz-bound}\label{prop:cmd-lipschitz-bound}
  Let $p\in\Cmd$.
  Then there exists
  $f_p:\R^+\to\Sigma\to\R^\Cont$ such that for all
  $\ep\in\R^+$ and $\sigma\in\Sigma$,
  \begin{equation*}
    \pi_\Cont(\den{p}(\ep,\sigma))=\pi_\Cont(\sigma)+\ep\cdot
    f_p(\ep,\sigma).
  \end{equation*}
  Also, there exist $C,L:\R^+\to\R^{\geq 0}$ such that
  $\lim_{\ep\to0^+}C(\ep)$ and
  $\lim_{\ep\to0^+}L(\ep)$ exist, and for all
  $\ep\in\R^+$ and $\sigma\in\Sigma$,
  \begin{equation*}
    \norm{f_p(\ep,\sigma)}\leq
    C(\ep)+L(\ep)\cdot\norm{\pi_\Cont(\sigma)}.
  \end{equation*}
\end{restatable}
\begin{proof}
  By induction on the structure of $p$.

  \paragraph*{Base Cases}

  \paragraph*{Case $p\triangleq\textsf{skip}$}
  Let $f_p(\ep,\sigma)\triangleq\vec 0$, $C(\ep)\triangleq0$, and
  $L(\ep)\triangleq0$.
  Then $\lim_{\ep\to0^+}C(\ep)=0$ and $\lim_{\ep\to0^+}L(\ep)=0$.
  Let $\ep\in\R^+$ and $\sigma\in\Sigma$.
  Then
  \begin{equation*}
    \pi_\Cont(\den{p}(\ep,\sigma))
    =\pi_\Cont(\sigma)+\ep\cdot 0
    =\pi_\Cont(\sigma)+\ep\cdot f_p(\ep,\sigma).
  \end{equation*}
  Also,
  \begin{equation*}
    \norm{f_p(\ep,\sigma)}
    =0
    \leq0+0\cdot\norm{\pi_\Cont(\sigma)}
    =C(\ep)+L(\ep)\cdot\norm{\pi_\Cont(\sigma)}.
  \end{equation*}

  \paragraph*{Case $p\triangleq x\coloneq a$}
  Then $x\notin\Cont$.
  Let $f_p(\ep,\sigma)\triangleq\vec 0$, $C(\ep)\triangleq0$, and
  $L(\ep)\triangleq0$.
  Then $\lim_{\ep\to0^+}C(\ep)=0$ and $\lim_{\ep\to0^+}L(\ep)=0$.
  Let $\ep\in\R^+$ and $\sigma\in\Sigma$.
  Then
  \begin{equation*}
    \pi_\Cont(\den{p}(\ep,\sigma))
    =\pi_\Cont(\sigma)+\ep\cdot 0
    =\pi_\Cont(\sigma)+\ep\cdot f_p(\ep,\sigma).
  \end{equation*}
  Also,
  \begin{equation*}
    \norm{f_p(\ep,\sigma)}
    =0
    \leq0+0\cdot\norm{\pi_\Cont(\sigma)}
    =C(\ep)+L(\ep)\cdot\norm{\pi_\Cont(\sigma)}.
  \end{equation*}

  \paragraph*{Case $p\triangleq x\pluseq f\cdot\dt$}
  Then $x\in\Cont$.
  Let $f_p(\ep,\sigma)\triangleq\den{f}(\ep,\sigma)\cdot\vec
  e_x$, where $\vec
  e_x$ is the unit vector for variable $x$.
  Let $C(\ep)\triangleq\abs{\den{f}(\ep,0)}$ and let
  $L(\ep)\triangleq F$ be
  the Lipschitz
  constant of $\den{f}$ with respect to the second argument from
  \Cref{prop:lexp-ep-continuous-sigma-lipschitz}.
  Since $\lim_{\ep\to0^+}\den{f}(\ep,0)$ exists by
  \Cref{prop:lexp-ep-limit}, we
  know $\lim_{\ep\to0^+}C(\ep)$ exists.
  Also, $\lim_{\ep\to0^+}L(\ep)=F$.

  Let $\ep\in \R^+$ and $\sigma\in\Sigma$.
  Then
  \begin{equation*}
    \pi_\Cont(\den{p}(\ep,\sigma))
    =\pi_\Cont(\sigma)+\ep\cdot(\den{f}(\ep,\sigma)\cdot\vec
    e_x)
    =\pi_\Cont(\sigma)+\ep\cdot f_p(\ep,\sigma).
  \end{equation*}
  Also,
  \begin{align*}
    \abs{\den{f}(\ep,\sigma)}-C(\ep)
    ={}    &
    \abs{\den{f}(\ep,\sigma)}-\abs{\den{f}(\ep,0)} \\
    \leq{} &
    \abs{\den{f}(\ep,\sigma)-\den{f}(\ep,0)}       \\
    \leq{} & F\cdot d(\pi_\Cont(\sigma),0)
    \\
    ={}    & L(\ep)\cdot\norm{\pi_\Cont(\sigma)}.
  \end{align*}
  And so
  \begin{equation*}
    \abs{\den{f}(\ep,\sigma)}
    \leq C(\ep)+L(\ep)\cdot\norm{\pi_\Cont(\sigma)}.
  \end{equation*}
  Therefore,
  \begin{equation*}
    \norm{f_p(\ep,\sigma)}
    =\norm{\den{f}(\ep,\sigma)\cdot\vec e_x}
    =\abs{\den{f}(\ep,\sigma)}
    \leq C(\ep)+L(\ep)\cdot\norm{\pi_\Cont(\sigma)}.
  \end{equation*}

  \paragraph*{Inductive Step}
  Let $p_1,p_2\in\Cmd$.
  Let $f_i:\R^+\to\Sigma\to\R^\Cont$,
  $C_i:\R^+\to\R^{\geq 0}$, and
  $L_i:\R^+\to\R^{\geq 0}$ for $i=1,2$ such
  that $\lim_{\ep\to0^+}C_i(\ep)$ and
  $\lim_{\ep\to0^+}L_i(\ep)$ exist, and for all
  $\ep\in\R^+$ and $\sigma\in\Sigma$,
  \begin{equation*}
    \pi_\Cont(\den{p_i}(\ep,\sigma))
    =\pi_\Cont(\sigma)+\ep\cdot f_i(\ep,\sigma),
  \end{equation*}
  and
  \begin{equation*}
    \norm{f_i(\ep,\sigma)}
    \leq C_i(\ep)+L_i(\ep)\cdot\norm{\pi_\Cont(\sigma)}.
  \end{equation*}

  \paragraph*{Case $p\triangleq p_1;p_2$}
  Let
  \begin{equation*}
    f_p(\ep,\sigma)\triangleq
    f_1(\ep,\sigma)+f_2(\ep,\den{p_1}(\ep,\sigma)).
  \end{equation*}
  Let
  \begin{equation*}
    C(\ep)\triangleq C_1(\ep)+C_2(\ep)+\ep
    C_1(\ep)L_2(\ep),
  \end{equation*}
  and
  \begin{equation*}
    L(\ep)\triangleq L_1(\ep)+L_2(\ep)+\ep L_1(\ep)L_2(\ep).
  \end{equation*}
  Since $\lim_{\ep\to0^+}C_i(\ep)$ and $\lim_{\ep\to0^+}L_i(\ep)$
  exist for $i=1,2$, we
  know that $\lim_{\ep\to0^+}C(\ep)$ and $\lim_{\ep\to0^+}L(\ep)$ exist.
  Let $\ep\in\R^+$ and $\sigma\in\Sigma$.
  Then
  \begin{align*}
    \pi_\Cont(\den{p}(\ep,\sigma))
    ={} & \pi_\Cont(\den{p_2}(\ep,\den{p_1}(\ep,\sigma)))
    \\
    ={} & \pi_\Cont(\den{p_1}(\ep,\sigma))+\ep\cdot
    f_2(\ep,\den{p_1}(\ep,\sigma))                        \\
    ={} & \pi_\Cont(\sigma)+\ep\cdot
    f_1(\ep,\sigma)+\ep\cdot
    f_2(\ep,\den{p_1}(\ep,\sigma))                        \\
    ={} & \pi_\Cont(\sigma)+\ep\cdot f_p(\ep,\sigma).
  \end{align*}
  Also,
  \begin{align*}
    \norm{f_p(\ep,\sigma)}
    ={}    &
    \norm{f_1(\ep,\sigma)+f_2(\ep,\den{p_1}(\ep,\sigma))}
    \\
    \leq{} &
    \norm{f_1(\ep,\sigma)}+\norm{f_2(\ep,\den{p_1}(\ep,\sigma))}
    \\
    \leq{} &
    C_1(\ep)+L_1(\ep)\cdot\norm{\pi_\Cont(\sigma)}
    \\
    &
    +C_2(\ep)+L_2(\ep)\cdot\norm{\pi_\Cont(\den{p_1}(\ep,\sigma))}
    \\
    ={}    &
    C_1(\ep)+L_1(\ep)\cdot\norm{\pi_\Cont(\sigma)}
    \\
    &
    +C_2(\ep)+L_2(\ep)\cdot\norm{\pi_\Cont(\sigma)+\ep\cdot
    f_1(\ep,\sigma)}
    \\
    \leq{} &
    C_1(\ep)+L_1(\ep)\cdot\norm{\pi_\Cont(\sigma)}
    \\
    &
    +C_2(\ep)+L_2(\ep)\cdot\left(\norm{\pi_\Cont(\sigma)}+\ep\cdot\norm{f_1(\ep,\sigma)}\right)
    \\
    \leq{} &
    C_1(\ep)+L_1(\ep)\cdot\norm{\pi_\Cont(\sigma)}
    \\
    &
    +C_2(\ep)+L_2(\ep)\cdot\left(\norm{\pi_\Cont(\sigma)}+\ep\cdot\left(C_1(\ep)+L_1(\ep)\cdot\norm{\pi_\Cont(\sigma)}\right)\right)
    \\
    ={}    & (C_1(\ep)+C_2(\ep)+\ep C_1(\ep)L_2(\ep))
    \\
    & +(L_1(\ep)+L_2(\ep)+\ep L_1(\ep)L_2(\ep))
    \cdot\norm{\pi_\Cont(\sigma)}
    \\
    ={}    & C(\ep)+L(\ep)\cdot\norm{\pi_\Cont(\sigma)}.
  \end{align*}

  \paragraph*{Case $p\triangleq \textsf{if }b\textsf{ then
  }p_1\textsf{ else }p_2$}
  Let
  \begin{equation*}
    f_p(\ep,\sigma)\triangleq
    \begin{cases}
      f_1(\ep,\sigma) & \text{if }
      \den{b}(\ep,\sigma)=\top            \\
      f_2(\ep,\sigma) & \text{otherwise.}
    \end{cases}
  \end{equation*}
  Let
  \begin{mathpar}
    C(\ep)\triangleq \max\{C_1(\ep),C_2(\ep)\}\and
    L(\ep)\triangleq \max\{L_1(\ep),L_2(\ep)\}.
  \end{mathpar}
  Then
  \begin{mathpar}
    \lim_{\ep\to0^+}
    C(\ep)=\max\{\lim_{\ep\to0^+}C_1(\ep),\lim_{\ep\to0^+}C_2(\ep)\}\and
    \lim_{\ep\to0^+}
    L(\ep)=\max\{\lim_{\ep\to0^+}L_1(\ep),\lim_{\ep\to0^+}L_2(\ep)\}.
  \end{mathpar}
  Let $\ep\in\R^+$ and $\sigma\in\Sigma$.
  Then
  \begin{align*}
    \pi_\Cont(\den{p}(\ep,\sigma))
    ={} &
    \begin{cases}
      \pi_\Cont(\den{p_1}(\ep,\sigma)) & \text{if }
      \den{b}(\ep,\sigma)=\top
      \\
      \pi_\Cont(\den{p_2}(\ep,\sigma)) & \text{otherwise}
    \end{cases}
    \\
    ={} & \pi_\Cont(\sigma)+\ep\cdot f_p(\ep,\sigma).
  \end{align*}
  Also,
  \begin{align*}
    \norm{f_p(\ep,\sigma)}
    ={}    &
    \begin{cases}
      \norm{f_1(\ep,\sigma)} & \text{if }
      \den{b}(\ep,\sigma)=\top                  \\
      \norm{f_2(\ep,\sigma)} & \text{otherwise}
    \end{cases}
    \\
    \leq{} &
    \max\{\norm{f_1(\ep,\sigma)},\norm{f_2(\ep,\sigma)}\}
    \\
    \leq{} &
    \max\{C_1(\ep)+L_1(\ep)\cdot\norm{\pi_\Cont(\sigma)},C_2(\ep)+L_2(\ep)\cdot\norm{\pi_\Cont(\sigma)}\}
    \\
    \leq{} &
    \max\{C_1(\ep),C_2(\ep)\}+\max\{L_1(\ep),L_2(\ep)\}\cdot\norm{\pi_\Cont(\sigma)}
    \\
    ={}    & C(\ep)+L(\ep)\cdot\norm{\pi_\Cont(\sigma)}.
    \qedhere
  \end{align*}
\end{proof}

Note that we can choose larger functions $C$ and $L$ if needed to simplify
later arguments where we want to avoid dealing with the case
where they might
be zero.
\begin{restatable}{cor}{cor:cmd-lipschitz-positive-bound}\label{cor:cmd-lipschitz-positive-bound}
  Assume the setup in \Cref{prop:cmd-lipschitz-bound}.
  Then there exist $C',L':\R^+\to\R^+$ such that
  $\lim_{\ep\to0^+}C'(\ep)$ and
  $\lim_{\ep\to0^+}L'(\ep)$ exist in
  $\R^+$, and for all
  $\ep\in\R^+$ and $\sigma\in\Sigma$,
  \begin{equation*}
    \norm{f_p(\ep,\sigma)}\leq
    C'(\ep)+L'(\ep)\cdot\norm{\pi_\Cont(\sigma)}.
  \end{equation*}
\end{restatable}
\begin{proof}
  Let $C'(\ep)=\max\{1,C(\ep)\}$ and $L'(\ep)=\max\{1,L(\ep)\}$.
  Then $\lim_{\ep\to0^+}C'(\ep)$ and $\lim_{\ep\to0^+}L'(\ep)$
  exist in $\R^+$.
  Also, for all $\ep\in\R^+$ and $\sigma\in\Sigma$,
  \begin{equation*}
    \norm{f_p(\ep,\sigma)}
    \leq C(\ep)+L(\ep)\cdot\norm{\pi_\Cont(\sigma)}
    \leq C'(\ep)+L'(\ep)\cdot\norm{\pi_\Cont(\sigma)}.
    \qedhere
  \end{equation*}
\end{proof}

\begin{restatable}{prop}{prop:cmd-linear-bound}\label{prop:cmd-linear-bound}
  Let $p\in\Cmd$.
  Let $C,L:\R^+\to\R^{\geq 0}$ be from
  \Cref{prop:cmd-lipschitz-bound,cor:cmd-lipschitz-positive-bound}.
  Then for all $\ep\in\R^+$ and $\sigma\in\Sigma$,
  \begin{equation*}
    \norm{\pi_\Cont(\den{p}(\ep,\sigma))}
    \leq(1+\ep
    L(\ep))\cdot\norm{\pi_\Cont(\sigma)}+\ep C(\ep).
  \end{equation*}
\end{restatable}
\begin{proof}
  We find that
  \begin{align*}
    \norm{\pi_\Cont(\den{p}(\ep,\sigma))}
    ={}    & \norm{\pi_\Cont(\sigma)+\ep\cdot
    f_p(\ep,\sigma)}
    \\
    \leq{} & \norm{\pi_\Cont(\sigma)}+\norm{\ep\cdot
    f_p(\ep,\sigma)} \\
    ={}    &
    \norm{\pi_\Cont(\sigma)}+\ep\cdot\norm{f_p(\ep,\sigma)}
    \\
    \leq{} &
    \norm{\pi_\Cont(\sigma)}+\ep\cdot(C(\ep)+L(\ep)\cdot\norm{\pi_\Cont(\sigma)})
    \\
    \leq{} & (1+\ep
    L(\ep))\cdot\norm{\pi_\Cont(\sigma)}+\ep C(\ep).
    \qedhere
  \end{align*}
\end{proof}
\begin{restatable}{prop}{prop:cmd-exp-bound}\label{prop:cmd-exp-bound}
  Let $p\in\Cmd$.
  Let $\sigma_0\in\Sigma$.
  Let $\tau:\R^+\to\N\to\Sigma$ such that
  \begin{mathpar}
    \tau(\ep,0)=\sigma_0 \and
    \tau(\ep,n+1)=\den{p}(\ep,\tau(\ep,n)).
  \end{mathpar}
  Let $C,L:\R^+\to\R^+$ be the functions $C',L'$ from
  \Cref{cor:cmd-lipschitz-positive-bound}.
  Then for all $\ep\in\R^+$ and $n\in\N$,
  \begin{equation*}
    \norm{\pi_\Cont(\tau(\ep,n))}
    \leq \frac{C(\ep)}{L(\ep)}(\exp(\ep nL(\ep))-1)
    + \exp(\ep nL(\ep))\cdot\norm{\pi_\Cont(\sigma_0)}.
  \end{equation*}
\end{restatable}
\begin{proof}
  From \Cref{prop:cmd-linear-bound}, we have
  \begin{align*}
    \norm{\pi_\Cont(\tau(\ep,n+1))}
    ={}    &
    \norm{\pi_\Cont(\den{p}(\ep,\tau(\ep,n)))}
    \\
    \leq{} & (1+\ep
    L(\ep))\cdot\norm{\pi_\Cont(\tau(\ep,n))}+\ep C(\ep).
  \end{align*}

  By induction on $n$, we show
  \begin{equation*}
    \norm{\pi_\Cont(\tau(\ep,n))}
    \leq \frac{C(\ep)}{L(\ep)}((1+\ep L(\ep))^n-1)
    + (1+\ep L(\ep))^n\cdot\norm{\pi_\Cont(\sigma_0)}.
  \end{equation*}
  When $n=0$,
  \begin{align*}
    \norm{\pi_\Cont(\tau(\ep,0))}
    ={} & \norm{\pi_\Cont(\sigma_0)}                \\
    ={} & \frac{C(\ep)}{L(\ep)}((1+\ep L(\ep))^0-1)
    + (1+\ep L(\ep))^0\cdot\norm{\pi_\Cont(\sigma_0)}.
  \end{align*}

  Assume that
  \begin{equation*}
    \norm{\pi_\Cont(\tau(\ep,n))}
    \leq \frac{C(\ep)}{L(\ep)}((1+\ep L(\ep))^n-1)
    + (1+\ep L(\ep))^n\cdot\norm{\pi_\Cont(\sigma_0)}.
  \end{equation*}
  Then
  \begin{align*}
    & \norm{\pi_\Cont(\tau(\ep,n+1))}
    \\
    \leq{} & (1+\ep
    L(\ep))\cdot\norm{\pi_\Cont(\tau(\ep,n))}+\ep
    C(\ep)                                                          \\
    \leq{} & (1+\ep L(\ep))\cdot
    \left(
      \frac{C(\ep)}{L(\ep)}((1+\ep L(\ep))^n-1)
      + (1+\ep L(\ep))^n\cdot\norm{\pi_\Cont(\sigma_0)}
    \right)
    +\ep C(\ep)
    \\
    ={}    & \frac{C(\ep)}{L(\ep)}((1+\ep L(\ep))^{n+1}-1)
    + (1+\ep L(\ep))^{n+1}\cdot\norm{\pi_\Cont(\sigma_0)}.
  \end{align*}
  Therefore, for all $n\in\N$,
  \begin{equation*}
    \norm{\pi_\Cont(\tau(\ep,n))}
    \leq \frac{C(\ep)}{L(\ep)}((1+\ep L(\ep))^n-1)
    + (1+\ep L(\ep))^n\cdot\norm{\pi_\Cont(\sigma_0)}.
  \end{equation*}
  Since $(1+\ep L(\ep))^n\leq\exp(\ep L(\ep) n)$, we have
  \begin{equation*}
    \norm{\pi_\Cont(\tau(\ep,n))}
    \leq \frac{C(\ep)}{L(\ep)}(\exp(\ep nL(\ep))-1)
    + \exp(\ep nL(\ep))\cdot\norm{\pi_\Cont(\sigma_0)}.
    \qedhere
  \end{equation*}
\end{proof}

\begin{restatable}{prop}{prop:limited-state}\label{prop:limited-state}
  Let $p\in\Cmd$.
  Let $\sigma_0\in\Sigma$.
  Let $\tau:\R^+\to\N\to\Sigma$ such that
  \begin{mathpar}
    \tau(\ep,0)=\sigma_0 \and
    \tau(\ep,n+1)=\den{p}(\ep,\tau(\ep,n)).
  \end{mathpar}
  Let $\ep\in\I^+$ be a positive infinitesimal.
  Then for all $N\in\nse\N$ such that $\ep N$ is limited,
  $\pi_\Cont(\nse\tau(\ep,N))$ is limited.
\end{restatable}
\begin{proof}
  Let $C,L:\R^+\to\R^+$ be the functions $C',L'$ from
  \Cref{cor:cmd-lipschitz-positive-bound}.
  Since $\lim_{\ep\to0^+}C(\ep)$ and $\lim_{\ep\to0^+}L(\ep)$ exist
  in $\R^+$, we
  know that $\nse C(\ep)\simeq\nse(\lim_{\ep\to0^+}C(\ep))$ and $\nse
  L(\ep)\simeq\nse(\lim_{\ep\to0^+}L(\ep))$ by \Cref{cor:right-limit}.
  Then $\nse C(\ep)$ and $\nse L(\ep)$ are appreciable (limited and not
  infinitesimal).

  Let $N\in\nse\N$ such that $\ep N$ is limited.
  Then by transfer of \Cref{prop:cmd-exp-bound}, we have
  \begin{equation*}
    \norm{\pi_\Cont(\nse\tau(\ep,N))}
    \leq \frac{\nse C(\ep)}{\nse
    L(\ep)}(\exp(\ep N\nse L(\ep))-1)
    + \exp(\ep N\nse
    L(\ep))\cdot\norm{\pi_\Cont(\nse\sigma_0)}.
  \end{equation*}
  Since $\nse C(\ep)$ and $\nse L(\ep)$ are appreciable,
  $\tfrac{\nse C(\ep)}{\nse
  L(\ep)}$ is also appreciable.
  Since $\ep N$ is limited and $\nse L(\ep)$ is limited, $\ep
  N\nse L(\ep)$ is
  limited.
  Then since $\exp$ is continuous, we have that $\exp(\ep N\nse
  L(\ep))$ is
  limited.
  Therefore
  \begin{align*}
    \frac{\nse C(\ep)}{\nse L(\ep)}(\exp(\ep
    N\nse L(\ep))-1)
    + \exp(\ep N\nse
    L(\ep))\cdot\norm{\pi_\Cont(\nse\sigma_0)}
  \end{align*}
  is limited, and so $\pi_\Cont(\nse\tau(\ep,N))$ is limited.
\end{proof}

\begin{prop}
  \label{prop:chebyshev-product-equivalence}
  Let $(X_i,d_i)$ be metric spaces for $i=1,\ldots,n$.
  Let $X=\prod_{i=1}^nX_i$.
  Let $(X,d_X)$ be a metric space with the maximum metric $d_X$.
  Let $d_p$ be the $p$-product metric on $X$.
  Then $d_X$ and $d_p$ are bi-Lipschitz equivalent.
\end{prop}
\begin{proof}
  We show that $d_X$ and $d_p$ are bi-Lipschitz equivalent.
  Let $\vec x\in X$ such that $\vec x=(x_1,\ldots,x_n)$ for
  $x_i\in X_i$ for
  $1\leq i\leq n$.
  It suffices to show there exist
  $\alpha,\beta\in\R^+$ such that for all $\vec
  y\in X$,
  \begin{equation*}
    \alpha d_X(\vec x,\vec y)\leq d_p(\vec
    x,\vec y)\leq \beta d_X(\vec
    x, \vec y).
  \end{equation*}
  Let $\alpha=1$ and $\beta=n^{\tfrac{1}{p}}$.
  Let $j=\argmax_{1\leq i\leq n}d_i(x_i,y_i)$.
  Then
  \begin{align*}
    \alpha d_X(\vec x,\vec y)={} & d_X(\vec x,\vec y)
    \\
    ={}                          &
    {\left({d_j(x_j,y_j)}^p\right)}^{\tfrac{1}{p}}
    \\
    \leq{}                       &
    {\left(\sum_{i=1}^n{d_i(x_i,y_i)}^p\right)}^{\tfrac{1}{p}}
    \\
    ={}                          & d_p(\vec x,\vec y)
    \\
    \leq{}                       &
    {\left(n{d_j(x_j,y_j)}^p\right)}^{\tfrac{1}{p}}
    \\
    ={}                          &
    n^{\tfrac{1}{p}}{d_j(x_j,y_j)}
    \\
    ={}                          &
    n^{\tfrac{1}{p}}d_X(\vec x,\vec y)
    \\
    ={}                          & \beta
    d_X(\vec x,\vec y).\qedhere
  \end{align*}
\end{proof}

\begin{prop}
  \label{prop:chebyshev-lipschitz}
  Let $\R$ have a metric $d_R$.
  Let $(X,d)$ be a metric space.
  Let $f_i:X\to\R$ be Lipschitz continuous with constant $c_i$ for
  $i=1,\ldots,n$.
  Let $g:\R^n\to \R$ be Lipschitz continuous with constant $c_g$
  where $\R^n$ is
  endowed with the maximum metric ($L_\infty$ norm) $d_g$.
  Then $f:X\to\R,\,x\mapsto g(f_1(x),\ldots,f_n(x))$ is Lipschitz
  continuous with
  constant $c=c_g\max_{1\leq i\leq n}c_i$.
\end{prop}
\begin{proof}
  Let $x,y\in X$.
  Then
  \begin{align*}
    d_R(f(x),f(y))={} &
    d_R(g(f_1(x),\ldots,f_n(x)),g(f_1(y),\ldots,f_n(y)))
    \\
    \leq{}            &
    c_gd_g((f_1(x),\ldots,f_n(x)),(f_1(y),\ldots,f_n(y)))
    \\
    ={}               & c_g\max_{1\leq i\leq
    n}d_R(f_i(x),f_i(y))
    \\
    \leq{}            & c_g\max_{1\leq i\leq n}c_id(x,y)
    \\
    ={}               & cd(x,y).\qedhere
  \end{align*}
\end{proof}

\begin{restatable}{prop}{prop:lexp-ep-continuous-sigma-lipschitz}\label{prop:lexp-ep-continuous-sigma-lipschitz}
  Let $f\in\LExp$.
  Since $f$ contains variables only in $\Cont$, let $\den{f}$
  have the type
  $\den{f}:\R^+\to\Sigma_\Cont\to\R$.
  Let $d$ be the product metric on $\Sigma_\Cont$ induced by the
  proper metrics
  on the components.
  Then there exists a Lipschitz constant $F$
  such that for all $\ep\in\R^+$
  and all $\sigma_1,\sigma_2\in\Sigma_\Cont$,
  \begin{equation*}
    \abs{\den{f}(\ep,\sigma_1)-\den{f}(\ep,\sigma_2)}\leq
    F\cdot d(\sigma_1,\sigma_2).
  \end{equation*}
\end{restatable}
\begin{proof}
  By induction on the form of $f$.
  \paragraph*{Base Cases}

  \paragraph*{Case $f\triangleq r$}
  Let $F=0$.
  Then for all $\ep\in\R^+$ and all
  $\sigma_1,\sigma_2\in\Sigma_\Cont$,
  \begin{equation*}
    \abs{\den{f}(\ep,\sigma_1)-\den{f}(\ep,\sigma_2)}
    = \abs{r - r}
    = 0
    \leq F\cdot d(\sigma_1,\sigma_2).
  \end{equation*}
  \paragraph*{Case $f\triangleq x$}
  Then $x\in\Cont$.
  Let $F=1$.
  Let $d_x$ be the metric on the component of $\Sigma_\Cont$
  the variable $x$
  ranges over (i.e., $\R$).
  Then for all $\ep\in\R^+$ and all
  $\sigma_1,\sigma_2\in\Sigma_\Cont$,
  \begin{equation*}
    \abs{\den{f}(\ep,\sigma_1)-\den{f}(\ep,\sigma_2)}
    = \abs{\sigma_1[x]-\sigma_2[x]}
    \leq d_x(\sigma_1[x],\sigma_2[x])
    \leq d(\sigma_1,\sigma_2)
    = F\cdot d(\sigma_1,\sigma_2).
  \end{equation*}
  \paragraph*{Case $f\triangleq\dt$}
  Let $F=0$.
  Then for all $\ep\in\R^+$ and all
  $\sigma_1,\sigma_2\in\Sigma_\Cont$,
  \begin{equation*}
    \abs{\den{f}(\ep,\sigma_1)-\den{f}(\ep,\sigma_2)}
    = \abs{\ep - \ep}
    = 0
    \leq F\cdot d(\sigma_1,\sigma_2).
  \end{equation*}

  \paragraph*{Inductive Step}
  For $f_i$, let $c_i$ be the Lipschitz constant for
  $\den{f_i}(\ep):\Sigma_\Cont\to\R$ for $i=1,\ldots,n$.

  \paragraph*{Case $f\triangleq r\cdot f_1$}
  This is a special case of the more general case $f\triangleq
  L(f_1,\ldots,
  f_n)$ below where $L(f_1)\triangleq r\cdot f_1$.
  The Lipschitz constant of $L$ is $|r|$.

  \paragraph*{Case $f\triangleq L(f_1,\ldots,f_n)$}
  Let $c_L$ be the Lipschitz constant of $L:\R^n\to\R$ with respect to the
  maximum metric $d_\infty$ on $\R^n$.
  By \Cref{prop:chebyshev-lipschitz}, $\den{f}$ is Lipschitz
  continuous with
  constant $c_L\cdot\max_{1\leq i\leq n}c_i$ with respect to $d_\infty$.
  Also, by \Cref{prop:chebyshev-product-equivalence}, the
  maximum metric is
  bi-Lipschitz equivalent to the product metric.
  Furthermore, it is well known that for finite products, all $L^p$
  metrics are
  bi-Lipschitz equivalent to each other, and to the product metric $d$ on
  $\Sigma_\Cont$.
  Let $K$ be the bi-Lipschitz constant between $d_\infty$ and $d$.
  Then $\den{f}$ is Lipschitz continuous with constant $K\cdot
  c_L\cdot\max_{1\leq i\leq n}c_i$ with respect to the product metric $d$.
\end{proof}

\begin{restatable}{prop}{prop:lexp-ep-limit}\label{prop:lexp-ep-limit}
  Let $f\in\LExp$.
  Since $f$ only contains variables in $\Cont$, let $\den{f}$
  have the type
  $\den{f}:\R^+\to\Sigma_\Cont\to\R$.
  Let $\dot{f}:\Sigma_\Cont\to\R$ where
  $\dot{f}(\sigma)=\den{f[0/\dt]}(*,\sigma)$.
  Then for any fixed $\sigma\in\Sigma_\Cont$, the limit
  \begin{equation*}
    \lim_{\ep\to 0^+}\den{f}(\ep,\sigma)=\dot f(\sigma)
  \end{equation*}
  exists, and is continuous over $\Sigma_\Cont$.
\end{restatable}
\begin{proof}
  Let $\sigma\in\Sigma_\Cont$ be fixed.
  By induction on the form of $f$.
  \paragraph*{Base Cases}

  \paragraph*{Case $f\triangleq r$}
  Then $\den{f}(\ep,\sigma)=r=\dot f(\sigma)$
  for all $\ep\in\R^+$ and so
  \begin{equation*}
    \lim_{\ep\to0^+}\den{f}(\ep,\sigma)=r=\dot f(\sigma).
  \end{equation*}

  \paragraph*{Case $f\triangleq x$}
  Then $\den{f}(\ep,\sigma)=\sigma[x]=\dot
  f(\sigma)$ for all $\ep\in\R^+$
  and so
  \begin{equation*}
    \lim_{\ep\to0^+}\den{f}(\ep,\sigma)=\sigma[x]=\dot
    f(\sigma).
  \end{equation*}

  \paragraph*{Case $f\triangleq\dt$}
  Then $\den{f}(\ep,\sigma)=\ep$ and $\dot
  f(\sigma)=0$, so
  \begin{equation*}
    \lim_{\ep\to0^+}\den{f}(\ep,\sigma)=0=\dot f(\sigma).
  \end{equation*}

  \paragraph*{Inductive Step}
  For $f_i$, let $\lim_{\ep\to0^+}\den{f_i}(\ep,\sigma)=\dot
  f_i(\sigma)$ for
  $i=1,\ldots,n$.

  \paragraph*{Case $f\triangleq L(f_1,\ldots,f_n)$}
  Since $L$ is Lipschitz continuous, it is also continuous.
  Therefore,
  \begin{align*}
    \lim_{\ep\to0^+}\den{f}(\ep,\sigma)
    ={} & \lim_{\ep\to0^+}
    L(\den{f_1}(\ep,\sigma),\ldots,\den{f_n}(\ep,\sigma)) \\
    ={} &
    L\left(\lim_{\ep\to0^+}\den{f_1}(\ep,\sigma),\ldots,\lim_{\ep\to0^+}\den{f_n}(\ep,\sigma)\right)
    \\
    ={} & L(\dot f_1(\sigma),\ldots,\dot f_n(\sigma))     \\
    ={} & \dot f(\sigma).
    \qedhere
  \end{align*}
\end{proof}

\begin{restatable}{prop}{prop:whiledt-state-norm-lipschitz-bound}\label{prop:whiledt-state-norm-lipschitz-bound}
  Let $p\in\Cmd$.
  Then there exists a nonnegative function
  $f_p:\R^+\to\Sigma_\Cont\to\R^{\geq0}$ such that
  \begin{enumerate}
    \item there exists $F:\R^+\to\R^{\geq0}$
      with $\lim_{\ep\to0^+}
      F(\ep)$ existing such that for all $\ep\in\R^+$, the function
      $f_p(\ep):\Sigma_\Cont\to\R^{\geq0}$ is
      $F(\ep)$-Lipschitz continuous;
    \item for all $\rho\in\Sigma_\Cont$,
      \begin{equation*}
        \lim_{\ep\to 0^+}f_p(\ep,\rho)
      \end{equation*}
      exists, and this limit is Lipschitz continuous over
      $\rho\in\Sigma_\Cont$; and
    \item for all $\ep\in\R^+$ and all $\sigma\in\Sigma$,
      \begin{equation*}
        \norm{\pi_\Cont(\den{p}(\ep,\sigma)-\sigma)}\leq
        \ep\cdot f_p(\ep,\pi_\Cont(\sigma)).
      \end{equation*}
  \end{enumerate}
\end{restatable}
\begin{proof}
  By induction on the structure of $p$.
  \paragraph*{Base Cases}

  \paragraph*{Case $p\triangleq\textsf{skip}$}
  Let $f_p(\ep,\rho)=0$.
  \begin{enumerate}
    \item For all $\ep\in\R^+$, $f_p(\ep)$ is
      $0$-Lipschitz continuous.
    \item For all $\rho\in\Sigma_\Cont$,
      \begin{equation*}
        \lim_{\ep\to0^+}f_p(\ep,\rho)=0,
      \end{equation*}
      which is Lipschitz continuous.
    \item For all
      $\ep\in\R^+$ and all
      $\sigma\in\Sigma$,
      \begin{equation*}
        \norm{\pi_\Cont(\den{p}(\ep,\sigma)-\sigma)}
        = \norm{\pi_\Cont(\sigma-\sigma)}
        = 0
        \leq \ep\cdot f_p(\ep,\pi_\Cont(\sigma)).
      \end{equation*}
  \end{enumerate}

  \paragraph*{Case $p\triangleq x\coloneq a$}
  Then $x\notin\Cont$.
  Let $f_p(\ep,\rho)=0$.
  \begin{enumerate}
    \item For all $\ep\in\R^+$, $f_p(\ep)$
      is $0$-Lipschitz continuous.
    \item For all $\rho\in\Sigma_\Cont$,
      \begin{equation*}
        \lim_{\ep\to0^+}f_p(\ep,\rho)=0,
      \end{equation*}
      which is Lipschitz continuous.
    \item For all
      $\ep\in\R^+$ and all
      $\sigma\in\Sigma$,
      \begin{equation*}
        \norm{\pi_\Cont(\den{p}(\ep,\sigma)-\sigma)}
        = \norm{\pi_\Cont(\sigma-\sigma)}
        = 0
        \leq \ep\cdot f_p(\ep,\pi_\Cont(\sigma)).
      \end{equation*}
  \end{enumerate}

  \paragraph*{Case $p\triangleq x\pluseq f\cdot\dt$}
  Let $F$ be the Lipschitz constant of $\den{f}(\ep)$ for all
  $\ep\in\R^+$.
  By \Cref{prop:lexp-ep-continuous-sigma-lipschitz},
  $\den{f}:\R^+\to\Sigma_\Cont\to\R$ is $F$-Lipschitz continuous.
  Let $f_p(\ep,\rho)=\abs{\den{f}(\ep,\rho)}$.
  \begin{enumerate}
    \item For all $\ep\in\R^+$, $f_p(\ep):\Sigma_\Cont\to\R$
      is $F$-Lipschitz
      continuous since
      absolute value is Lipschitz continuous
      with constant $1$.
    \item For all $\rho\in\Sigma_\Cont$, by
      \Cref{prop:lexp-ep-limit},
      \begin{equation*}
        \lim_{\ep\to0^+}f_p(\ep,\rho)
        = \lim_{\ep\to0^+}\abs{\den{f}(\ep,\rho)}
        = \abs{\lim_{\ep\to0^+}\den{f}(\ep,\rho)}
        = \abs{\dot f(\rho)},
      \end{equation*}
      which is Lipschitz continuous since $\dot f$ from
      \Cref{prop:lexp-ep-limit,prop:lexp-ep-continuous-sigma-lipschitz}
      is
      Lipschitz continuous.
    \item For all
      $\ep\in\R^+$ and all
      $\sigma\in\Sigma$,
      \begin{align*}
        \norm{\pi_\Cont(\den{p}(\ep,\sigma)-\sigma)}
        ={} & \norm{\pi_\Cont(\sigma[\sigma[x]
        +\den{f}(\ep,\pi_\Cont(\sigma))\cdot\ep/x]-\sigma)}
        \\
        ={} & \abs{\den{f}(\ep,\pi_\Cont(\sigma))\cdot\ep}
        \\
        ={} & \abs{\den{f}(\ep,\pi_\Cont(\sigma))}\cdot\ep
        \\
        ={} & f_p(\ep,\pi_\Cont(\sigma))\cdot\ep.
      \end{align*}
  \end{enumerate}

  \paragraph*{Inductive Steps}
  Let $p_1,p_2\in\Cmd$ such that there exist functions
  $f_1,f_2:\R^+\to\Sigma_\Cont\to\R^{\geq 0}$ satisfying the three
  properties in
  the proposition statement for $p_1$ and $p_2$ respectively.
  Let $F_i(\ep)$ be the Lipschitz constant for
  $f_i(\ep):\Sigma_\Cont\to\R$ for
  $i=1,2$.

  \paragraph*{Case $p\triangleq p_1;p_2$}
  Let $f_p(\ep,\rho)=(1+F_2(\ep)\cdot\ep)\cdot f_1(\ep,\rho) +
  f_2(\ep,\rho)$.
  \begin{enumerate}
    \item For all $\ep\in\R^+$, $f_p(\ep):\Sigma_\Cont\to\R$
      is $F(\ep)$-Lipschitz continuous
      for $F(\ep)=(1+F_2(\ep)\cdot\ep)\cdot F_1(\ep)+F_2(\ep)$.
    \item For all $\rho\in\Sigma_\Cont$,
      \begin{align*}
        \lim_{\ep\to0^+}f_p(\ep,\rho)
        ={} &
        \lim_{\ep\to0^+}((1+F_2(\ep)\cdot\ep)\cdot
          f_1(\ep,\rho)
        + f_2(\ep,\rho))
        \\
        ={} & (1+\lim_{\ep\to0^+}F_2(\ep)\cdot 0)\cdot
        \lim_{\ep\to0^+}f_1(\ep,\rho)
        + \lim_{\ep\to0^+}f_2(\ep,\rho)
        \\
        ={} & \lim_{\ep\to0^+}f_1(\ep,\rho)
        + \lim_{\ep\to0^+}f_2(\ep,\rho),
      \end{align*}
      which is Lipschitz continuous.
    \item
      First, since $f_2(\ep)$ is $F_2(\ep)$-Lipschitz and, by
      property (3) for
      $p_1$, $\norm{\pi_\Cont(\den{p_1}(\ep,\sigma)-\sigma)}\leq
      \ep\cdot f_1(\ep,\pi_\Cont(\sigma))$, we have
      \begin{align*}
        & \abs{f_2(\ep,\pi_\Cont(\den{p_1}(\ep,\sigma)))
        -f_2(\ep,\pi_\Cont(\sigma))}
        \\
        \leq{} &
        F_2(\ep)\cdot\norm{\pi_\Cont(\den{p_1}(\ep,\sigma))-\pi_\Cont(\sigma)}
        \\
        \leq{} & F_2(\ep)\cdot \ep\cdot
        f_1(\ep,\pi_\Cont(\sigma)),
      \end{align*}
      and so
      \begin{equation*}
        f_2(\ep,\pi_\Cont(\den{p_1}(\ep,\sigma)))\leq
        f_2(\ep,\pi_\Cont(\sigma)) + F_2(\ep)\cdot \ep\cdot
        f_1(\ep,\pi_\Cont(\sigma)).
      \end{equation*}
      Then for all
      $\ep\in\R^+$ and all
      $\sigma\in\Sigma$,
      \begin{align*}
        & \norm{\pi_\Cont(\den{p}(\ep,\sigma)-\sigma)}
        \\
        ={}    &
        \norm{\pi_\Cont(\den{p_2}(\ep,\den{p_1}(\ep,\sigma))-\sigma)}
        \\
        ={}    &
        \norm{\pi_\Cont(\den{p_2}(\ep,\den{p_1}(\ep,\sigma))-\den{p_1}(\ep,\sigma)
        + \den{p_1}(\ep,\sigma)-\sigma)} \\
        \leq{} &
        \norm{\pi_\Cont(\den{p_2}(\ep,\den{p_1}(\ep,\sigma))-\den{p_1}(\ep,\sigma))}
        + \norm{\pi_\Cont(\den{p_1}(\ep,\sigma)-\sigma)}
        \\
        \leq{} & \ep\cdot
        f_2(\ep,\pi_\Cont(\den{p_1}(\ep,\sigma)))
        + \ep\cdot f_1(\ep,\pi_\Cont(\sigma))
        \\
        \leq{} &
        \ep\cdot(f_2(\ep,\pi_\Cont(\sigma))+
          F_2(\ep)\cdot \ep\cdot
        \abs{f_1(\ep,\pi_\Cont(\sigma))})
        + \ep\cdot f_1(\ep,\pi_\Cont(\sigma))
        \\
        ={}    & \ep\cdot((1+F_2(\ep)\cdot\ep)\cdot
          f_1(\ep,\pi_\Cont(\sigma))
        + f_2(\ep,\pi_\Cont(\sigma)))
        \\
        ={}    & \ep\cdot f_p(\ep,\pi_\Cont(\sigma)).
      \end{align*}
  \end{enumerate}

  \paragraph*{Case $p\triangleq\textsf{if }b\textsf{ then
  }p_1\textsf{ else }p_2$}
  Let $f_p(\ep,\rho)=\max(f_1(\ep,\rho),f_2(\ep,\rho))$.
  \begin{enumerate}
    \item For all $\ep\in\R^+$, $f_p(\ep):\Sigma_\Cont\to\R$
      is $F(\ep)$-Lipschitz continuous
      for $F(\ep)=\max\{F_1(\ep),F_2(\ep)\}$.
    \item For all $\rho\in\Sigma_\Cont$,
      \begin{align*}
        \lim_{\ep\to0^+}f_p(\ep,\rho)
        ={} &
        \lim_{\ep\to0^+}\max(f_1(\ep,\rho),f_2(\ep,\rho))
        \\
        ={} &
        \max\left(\lim_{\ep\to0^+}f_1(\ep,\rho),\lim_{\ep\to0^+}f_2(\ep,\rho)\right),
      \end{align*}
      which is Lipschitz continuous.
    \item For all
      $\ep\in\R^+$ and all
      $\sigma\in\Sigma$,
      \begin{align*}
        \norm{\pi_\Cont(\den{p}(\ep,\sigma)-\sigma)}
        ={}    &
        \begin{cases}
          \norm{\pi_\Cont(\den{p_1}(\ep,\sigma)-\sigma)}
          & \text{if
          } \den{b}(\ep,\sigma)=\top \\
          \norm{\pi_\Cont(\den{p_2}(\ep,\sigma)-\sigma)}
          & \text{if
          } \den{b}(\ep,\sigma)=\bot
        \end{cases}
        \\
        \leq{} &
        \begin{cases}
          \ep\cdot f_1(\ep,\pi_\Cont(\sigma)) & \text{if
          } \den{b}(\ep,\sigma)=\top \\
          \ep\cdot f_2(\ep,\pi_\Cont(\sigma)) & \text{if
          } \den{b}(\ep,\sigma)=\bot
        \end{cases}
        \\
        \leq{} & \ep\cdot f_p(\ep,\pi_\Cont(\sigma)).
        \qedhere
      \end{align*}
  \end{enumerate}
\end{proof}

\begin{restatable}{prop}{prop:norm-bound-infinitely-close-lipschitz}\label{prop:norm-bound-infinitely-close-lipschitz}
  Let $p\in\Cmd$.
  Let $f_p:\R^+\to\Sigma_\Cont\to\R^{\geq 0}$ be defined as in
  \Cref{prop:whiledt-state-norm-lipschitz-bound}.
  That is,
  \begin{enumerate}
    \item there exists an $F:\R^+\to\R^{\geq 0}$ with
      $\lim_{\ep\to0^+}
      F(\ep)$ existing such that for all $\ep\in\R^+$, the function
      $f_p(\ep):\Sigma_\Cont\to\R^{\geq 0}$ is
      $F(\ep)$-Lipschitz continuous;
    \item for all $\rho\in\Sigma_\Cont$,
      \begin{equation*}
        \lim_{\ep\to 0^+}f_p(\ep,\rho)
      \end{equation*}
      exists, and this limit is Lipschitz continuous over
      $\rho\in\Sigma_\Cont$; and
    \item for all $\ep\in\R^+$ and all $\sigma\in\Sigma$,
      \begin{equation*}
        \norm{\pi_\Cont(\den{p}(\ep,\sigma)-\sigma)}\leq
        \ep\cdot f_p(\ep,\pi_\Cont(\sigma)).
      \end{equation*}
  \end{enumerate}
  Let $f:\Sigma_\Cont\to\R^{\geq 0}$ be defined as $f(\rho)=\lim_{\ep\to
  0^+}f_p(\ep,\rho)$, which is Lipschitz continuous by (2).
  Then for all $\ep\in\I^+$ and all
  $\sigma\in\nse\Sigma$ such that
  $\pi_\Cont(\sigma)$ is limited,
  \begin{equation*}
    \nse f_p(\ep,\pi_\Cont(\sigma))\simeq \nse
    f(\pi_\Cont(\sigma)).
  \end{equation*}
\end{restatable}
\begin{proof}
  Let $\sigma\in\nse\Sigma$ such that $\pi_\Cont(\sigma)$ is limited.
  Since $f_p(\ep)$ is Lipschitz continuous for all
  $\ep\in\R^+$, it is also
  continuous.
  Therefore, by transfer, $\nse f_p(\ep)$ is $\nse F(\ep)$-Lipschitz,
  and $\nse F(\ep)$ is limited by \Cref{cor:right-limit}, so $\nse
  f_p(\ep)$ is S-continuous.
  And so by \Cref{cor:right-limit},
  \begin{align*}
    \nse f_p(\ep,\pi_\Cont(\sigma))
    \simeq{} & \nse f_p(\ep,\nse\sh(\pi_\Cont(\sigma)))
    \\
    \simeq{} & \nse \left(\lim_{\ep\to
    0^+}f_p(\ep,\sh(\pi_\Cont(\sigma)))\right) \\
    ={} & \nse \left(f(\sh(\pi_\Cont(\sigma)))\right)
    \\
    ={}      & \nse f(\nse\sh(\pi_\Cont(\sigma)))
    \\
    \simeq{} & \nse f(\pi_\Cont(\sigma)).
    \qedhere
  \end{align*}
\end{proof}

\begin{defiC}[{\cite[Definition 6.3]{V07}, \cite[Theorem 12.5.1]{G12}
  (Hyperfinite internal set)}]
  An internal set $A\subseteq\nse\X$ is
  \emph{hyperfinite} with \emph{internal
  cardinality} $N\in\nse\N$ if there exists an
  internal bijection
  $f:\{1,\ldots,N\}\to A$.
\end{defiC}
\begin{prop}
  \label{prop:internal-subset-hyperfinite}
  Let $A,B\subseteq\nse\X$ be internal sets.
  Suppose $B$ is hyperfinite with internal cardinality $N\in\nse\N$.
  Suppose $A\subseteq B$.
  Then $A$ is hyperfinite.
\end{prop}
\begin{proof}
  First transfer the fact that for standard sets $A\subseteq B$
  there exists an
  injection $g:A\to B$, to deduce that, for any internal sets
  $A\subseteq B$,
  there exists an internal injection (an injection with an internal graph)
  $g:A\to B$.

  Since $B$ is hyperfinite, there exists an internal bijection
  $f:\{1,\ldots,N\}\to B$.
  Then the composition $\inv f\circ g:A\to \{1,\ldots,N\}$ is an internal
  injection.
  Then there exist $N'\leq N$ and an internal injection
  $h:\{1,\ldots,N'\}\to\{1,\ldots,N\}$ such that $\inv g\circ f\circ
  h:\{1,\ldots,N'\}\to A$ is an internal bijection.
  Then $A$ is hyperfinite with internal cardinality $N'$.
\end{proof}
\begin{propC}[{\cite[Proposition 12.4.1]{G12}, \cite[p.~16]{C88}}]
  \label{prop:internal-set-max-min}
  Let $A\subseteq\nse\R$ be a nonempty internal hyperfinite set.
  Then $A$ contains a maximum and a minimum element.
\end{propC}

\getkeytheorem{thm:whiledt-trace-s-continuity}
\begin{proof}
  Let $w\triangleq\lstinline|while $b$ do $p$|$.
  Let $\sigma_0\in\Sigma_\Var$.
  Let $\tau:\R^+\to\N\to\Sigma_\Var$ be defined as
  \begin{equation*}
    \tau(\ep,n)\triangleq\Tr_w(\sigma_0,\ep,n).
  \end{equation*}
  Let $\ep\in\I^+$ be a positive infinitesimal.
  It suffices to show that $\tau$ is $\ep$-S-continuous.
  By definition
  \begin{mathpar}
    \tau(\ep,0)=\sigma_0, \and
    \tau(\ep,n+1)=
    \begin{cases}
      \den{p}(\ep,\tau(\ep,n)) & \text{if
      }\den{b}(\ep,\tau(\ep,n))=\top, \\
      \tau(\ep,n)              & \text{if
      }\den{b}(\ep,\tau(\ep,n))=\bot.
    \end{cases}
  \end{mathpar}
  Then for all $\delta\in\R^+$ and all $n\in\N$,
  \begin{align*}
    & \norm{\pi_\Cont(\tau(\delta,n+1)-\tau(\delta,n))}
    \\
    \leq{} &
    \max(\norm{\pi_\Cont(\den{p}(\delta,\tau(\delta,n))-\tau(\delta,n))},\norm{\pi_\Cont(\tau(\delta,n)-\tau(\delta,n))})
    \\
    ={}    &
    \norm{\pi_\Cont(\den{p}(\delta,\tau(\delta,n))-\tau(\delta,n))}.
  \end{align*}
  By \Cref{prop:whiledt-state-norm-lipschitz-bound},
  there exists a nonnegative function
  $f_p:\R^+\to\Sigma_\Cont\to\R^{\geq 0}$ such
  that for all $\delta\in\R^+$ and all $\sigma\in\Sigma$,
  \begin{equation*}
    \norm{\pi_\Cont(\den{p}(\delta,\sigma)-\sigma )}\leq
    \delta\cdot f_p(\delta,\pi_\Cont(\sigma)).
  \end{equation*}
  Then by transfer, for all $N\in\nse\N$,
  \begin{equation*}
    \norm{\pi_\Cont(\nse\tau(\ep,N+1)-\nse\tau(\ep,N))}\leq
    \ep\cdot \nse f_p(\ep,\pi_\Cont(\nse\tau(\ep,N))).
  \end{equation*}
  Then by
  \Cref{prop:norm-bound-infinitely-close-lipschitz},
  for $f\triangleq\lim_{\ep\to0^+}f_p(\ep)$,
  which is nonnegative and
  Lipschitz continuous,
  \begin{equation*}
    \norm{\pi_\Cont(\nse\tau(\ep,N+1)-\nse\tau(\ep,N))}\leq
    \ep\cdot\nse f_p(\ep,\pi_\Cont(\nse\tau(\ep,N))),\quad \nse
    f_p(\ep,\pi_\Cont(\nse\tau(\ep,N)))\simeq\nse
    f(\pi_\Cont(\nse\tau(\ep,N))).
  \end{equation*}

  Now let $M,N\in\nse\N$ such that $\ep N$ is limited and $\ep
  M\simeq\ep N$.
  Without loss of generality, let $M\leq N$.
  The case $M=N$ is trivial, so assume $M<N$.
  Then
  \begin{align*}
    & \norm{\pi_\Cont(\nse\tau(\ep,N)-\nse\tau(\ep,M))}
    \\
    ={}    &
    \norm{\pi_\Cont\left(\nse\tau(\ep,N)+\left(\sum_{i=M+1}^{N-1}-\nse\tau(\ep,i)+\nse\tau(\ep,i)\right)-\nse\tau(\ep,M)\right)}
    \\
    ={}    &
    \norm{\pi_\Cont\left(\sum_{i=M}^{N-1}\nse\tau(\ep,i+1)-\nse\tau(\ep,i)\right)}
    \\
    \leq{} &
    \sum_{i=M}^{N-1}\norm{\pi_\Cont(\nse\tau(\ep,i+1)-\nse\tau(\ep,i))}
    \\
    \leq{} & \sum_{i=M}^{N-1}\ep\cdot\nse
    f_p(\ep,\pi_\Cont(\nse\tau(\ep,i)))
    \\
    ={} & \ep\cdot\sum_{i=M}^{N-1}\nse
    f_p(\ep,\pi_\Cont(\nse\tau(\ep,i)))
    \\
    \leq{} & \ep(N-M)\cdot\max_{M\leq i<N}\nse
    f_p(\ep,\pi_\Cont(\nse\tau(\ep,i))).
  \end{align*}

  It is straightforward to check that the set
  \begin{equation*}
    A\triangleq\{\nse f_p(\ep,\pi_\Cont(\nse\tau(\ep,i)))\mid M\leq i< N\}
  \end{equation*}
  is an internal subset of $\nse\R$ (e.g.,
  \Cref{prop:internal-set}).
  Since $N-M$ is hypernatural, $\max A$ exists and is attained at some
  $M\leq i^*<N$.
  Treating one iteration as \lstinline|if $b$ then $p$ else skip|,
  \Cref{prop:limited-state} gives that $\pi_\Cont(\nse\tau(\ep,i^*))$ is
  limited, since $\ep i^*<\ep N$ is limited.
  Then $\max A=\nse f_p(\ep,\pi_\Cont(\nse\tau(\ep,i^*)))\simeq\nse
  f(\pi_\Cont(\nse\tau(\ep,i^*)))$, which is limited because $f$ is continuous.
  And so, since $\ep(N-M)=\ep N-\ep M$ is infinitesimal,
  \begin{equation*}
    \norm{\pi_\Cont(\nse\tau(\ep,N)-\nse\tau(\ep,M))}
    \leq\ep(N-M)\cdot\max A
  \end{equation*}
  is also infinitesimal.
\end{proof}

\psubsection{subsec:whiledt-trace-semantics}{thm:whiledt-stroboscopy-lemma}

We now adapt the various formulations of the stroboscopy theorem
in~\cite[Theorem 3.1, Theorem 3.2]{ACH97}, \cite[Theorem 4,
Theorem 6]{S07},
and \cite{L04,LS06,DR97,S95} for our setting.
First, we adapt the definition of the Riemann integral to the nonstandard
world.

\begin{restatable}{defi}{def:hypersequence}\label{def:hypersequence}
  Let $\nse\R$ be a nonstandard extension of $\R$.
  We call $x:\nse\N\to\nse\R^d$ a hypersequence, denoted $x_i$ for
  $i\in\nse\N$.
\end{restatable}

\begin{restatable}[{\cite[Theorem 8.9 and Corollary 8.11]{ACH97},
      \cite[Chapter 9.2]{G12}, \cite[Theorem
  3.5.2]{R96}}]{thmC}{thm:integral-is-nonstandard-sum}\label{thm:integral-is-nonstandard-sum}
  Let $(t_i)$ be an internal hypersequence in $\nse\R$ such that for some
  $N\in\nse\N$, $t_{i+1}-t_i\in\I^+$ for all $0\leq i<N$ and $\nse a\simeq
  t_0<\cdots<t_N\simeq\nse b$ with $\nse a\leq t_0$ and $t_N\leq\nse b$.
  Let $(x_i)$ be an internal hypersequence with $t_i\leq x_i\leq
  t_{i+1}$ for all
  $0\leq i<N$.
  Let $f:\R\to\R$ be Riemann integrable over $[a,b]$.
  Let $F:\nse{[a,b]}\to\nse\R$ be internal with $F(x)\simeq\nse
  f(x)$ for all
  $x\in\nse{[a,b]}$.
  Then
  \begin{equation*}
    \nse\left(\int_a^bf(x)dx\right)\simeq\sum_{i=0}^{N-1}(t_{i+1}-t_i)F(x_i).
  \end{equation*}
\end{restatable}

Note that this theorem can be extended to functions with values
in $\R^d$ and
hence to $\Sigma$ in a straightforward manner.

\begin{restatable}[$(f,\ep)$-Stroboscopic
  Property]{defi}{def:f-stroboscopic-property}\label{def:f-stroboscopic-property}
  Let $\Sigma\cong\R^d$.
  Let $f:\Sigma\to\Sigma$.
  Let $(\sigma_n)$ be a hypersequence in $\nse\Sigma$.
  Let $\ep\in\I^+$.
  We say that $(\sigma_n)$ satisfies the
  $(f,\ep)$-stroboscopic
  property if for
  all $n\in\nse\N$ such that $\ep n$ is limited,
  \begin{equation*}
    \frac{1}{\ep}\left(\sigma_{n+1}-\sigma_n\right)\simeq\nse
    f(\sigma_n).
  \end{equation*}
\end{restatable}

\begin{restatable}[{\cite[Theorem 3.2, p.~162]{ACH97}
  (Stroboscopy)}]{thmC}{thm:benoit-stroboscopy}\label{thm:benoit-stroboscopy}
  Let $D\subseteq\R^d$ be a standard open set.
  Let $f:D\to\R^d$ be a standard continuous function.
  Let $(t_i)_{0\leq i\leq\omega}$ be a sequence in $\nse\R$ with
  $t_0<t_1<\cdots<t_\omega$, $t_i\simeq t_{i+1}$, $t_0$ limited, and
  $t_\omega-t_0\not\simeq 0$.
  Let $(\xi_i)_{0\leq i\leq\omega}$ be a
  sequence in $\nse\R^d$ such that
  $\xi_0$ is nearstandard in $D$ and, for all $i$,
  \begin{equation*}
    \sh(\xi_i)\in D\quad\text{implies}\quad
    \frac{\xi_{i+1}-\xi_i}{t_{i+1}-t_i}\simeq
    \nse f(\xi_i).
  \end{equation*}
  Let $\xi:[t_0,t_\omega)\to\nse\R^d$ be the piecewise constant
  function with
  $\xi(s)=\xi_i$ for $t_i\leq s<t_{i+1}$.
  Then there exist a standard $T>\sh(t_0)$,
  possibly $T=+\infty$, and a
  standard continuous function
  $x:[\sh(t_0),T)\to\R^d$ such that
  \begin{enumerate}[label=(\arabic*)]
    \item $x$ is a solution of the Cauchy
      problem $\frac{dx}{dt}=f(x)$,
      $x(\sh(t_0))=\sh(\xi_0)$, and $\sh(s)<T$ implies
      $\sh(\xi(s))=x(\sh(s))\in D$; and
    \item either $T\geq\sh(t_\omega)$, or there
      is $t_e\simeq\nse T$ such that
      $\xi(s)\simeq\nse x(s)$ for all $s\leq
      t_e$ and $\xi(t_e)$ is not
      nearstandard in $D$.
  \end{enumerate}
\end{restatable}

\begin{restatable}[Stroboscopy for Lipschitz IVPs]{thm}{thm:stroboscopy}\label{thm:stroboscopy}
  Let $\rho_0\in\Sigma$.
  Let $(\sigma_n)$ be an internal hypersequence in $\nse\Sigma$.
  Let $f:\Sigma\to\Sigma$ be Lipschitz continuous.
  Suppose $(\sigma_n)$ satisfies the $(f,\ep)$-stroboscopic property for
  $\ep\in\I^+$.
  Suppose $\sigma_0\simeq\nse\rho_0$.
  Suppose the initial value problem
  \begin{equation*}
    \begin{cases}
      \frac{d\rho}{dt} & =f(\rho) \\
      \rho(0)          & =\rho_0
    \end{cases}
  \end{equation*}
  has a unique continuous solution
  $\rho:\R^{\geq 0}\to\Sigma$.
  Then for all $t\in\R^{\geq 0}$, $\rho(t)=\sh(\sigma_N)$ for
  all $N\in\nse\N$
  such that $\ep N\simeq\nse t$.
\end{restatable}
\begin{proof}
  Let $N\in\nse\N$ such that $\ep N\simeq\nse t$.
  Put $\omega\triangleq\floor{\tfrac{\nse t+1}{\ep}}$ and
  $t_i\triangleq\ep i$ for
  $0\leq i\leq\omega$.
  Then $t_0=0$ is limited, $t_i\simeq t_{i+1}$ because $\ep\in\I^+$, and
  $t_\omega-t_0=\ep\omega\simeq\nse t+1$ is not infinitesimal.
  Take $D\triangleq\Sigma$, a standard open subset of
  $\Sigma\cong\R^d$, and
  $\xi_i\triangleq\sigma_i$.
  Then $\xi_0=\sigma_0\simeq\nse\rho_0$ is
  nearstandard in $D$, and since
  $(\sigma_n)$ satisfies the
  $(f,\ep)$-stroboscopic property,
  \begin{equation*}
    \frac{\xi_{i+1}-\xi_i}{t_{i+1}-t_i}
    =\frac{1}{\ep}\left(\sigma_{i+1}-\sigma_i\right)\simeq\nse
    f(\sigma_i)
  \end{equation*}
  for all $0\leq i<\omega$, which satisfies the
  premises of
  \Cref{thm:benoit-stroboscopy}.

  Let $\xi:[0,\ep\omega)\to\nse\Sigma$ be the piecewise
  constant function with
  $\xi(s)=\sigma_i$ for $t_i\leq s<t_{i+1}$.
  By \Cref{thm:benoit-stroboscopy} there are a standard $T>0$
  and a standard
  continuous $x:[0,T)\to\Sigma$ solving $\frac{dx}{dt}=f(x)$ with
  $x(0)=\sh(\sigma_0)=\rho_0$ and $\sh(\xi(s))=x(\sh(s))$
  whenever $\sh(s)<T$.
  Since the initial value problem has a unique continuous
  solution, $x$ is the
  restriction of $\rho$ to $[0,T)$.

  We claim $T\geq\sh(\ep\omega)=t+1$.
  Suppose not.
  Then by clause~(2) of \Cref{thm:benoit-stroboscopy} there exists
  $t_e\simeq\nse
  T$ with $\xi(s)\simeq\nse x(s)$ for all $s\leq t_e$ and $\xi(t_e)$ not
  nearstandard in $D$.
  Clause~(2) asserts $\xi(s)\simeq\nse x(s)$ at $s=t_e$, so $\nse x(t_e)$ is
  defined, i.e., $t_e\in\nse[0,T)$.  Hence $\xi(t_e)\simeq\nse
  x(t_e)=\nse\rho(t_e)$, and
  $\nse\rho(t_e)\simeq\nse\rho(\nse T)$ is limited because $\rho$
  is continuous
  on $\R^{\geq 0}$ and $T$ is standard.
  So $\xi(t_e)$ is nearstandard in $D=\Sigma$, a contradiction.

  Therefore $t<T$, and since $\xi(\ep
  N)=\sigma_N$ and $\sh(\ep N)=t$,
  \begin{equation*}
    \sh(\sigma_N)=\sh(\xi(\ep N))=x(t)=\rho(t).\qedhere
  \end{equation*}
\end{proof}

We now use \Cref{thm:stroboscopy} to show that \whiledt programs without
branching yield solutions to IVPs.
Another useful fact from our theorem is that given uniqueness
of solutions of
the IVP, the smoothed traces of programs that model the IVP are
infinitesimally
independent, that is, yield a unique smoothed trace regardless of
the choice of
infinitesimal timesteps.
First, we need the following proposition to construct the IVPs \whiledt
programs model.

\begin{restatable}{prop}{prop:lexp-limit}\label{prop:lexp-limit}
  Let $f\in\LExp$.
  Then for all $\sigma\in\Sigma$,
  $\lim_{\ep\to0^+}\den{f}(\ep,\sigma)=\den{f}(0,\sigma)$.
\end{restatable}
\begin{proof}
  By induction on the form of $f$.
  When $f\triangleq x$ for $x\in\Cont$,
  \begin{equation*}
    \lim_{\ep\to0^+}\den{f}(\ep,\sigma)
    =\lim_{\ep\to0^+}\sigma[x]=\sigma[x]
    =\den{f}(0,\sigma).
  \end{equation*}
  When $f\triangleq r$ for $r\in\R$,
  \begin{equation*}
    \lim_{\ep\to0^+}\den{f}(\ep,\sigma)=\lim_{\ep\to0^+}r=r=\den{f}(0,\sigma).
  \end{equation*}
  When $f\triangleq\dt$,
  \begin{equation*}
    \lim_{\ep\to0^+}\den{f}(\ep,\sigma)=\lim_{\ep\to0^+}\ep=0=\den{f}(0,\sigma).
  \end{equation*}

  Suppose $f_1,\ldots,f_n\in\LExp$ such that
  $\lim_{\ep\to0^+}\den{f_i}(\ep,\sigma)=\den{f_i}(0,\sigma)$
  for all $1\leq
  i\leq n$.
  When $f\triangleq r\cdot f_1$ for $r\in\R$,
  \begin{equation*}
    \lim_{\ep\to0^+}\den{f}(\ep,\sigma)
    =\lim_{\ep\to0^+}r\den{f_1}(\ep,\sigma)
    =r\den{f_1}(0,\sigma) =\den{f}(0,\sigma).
  \end{equation*}
  When $f\triangleq L(f_1,\ldots,f_n)$, since
  $\den{L}:\R^n\to\R$
  is continuous, we can
  exchange limits and so
  \begin{align*}
    \lim_{\ep\to0^+}\den{f}(\ep,\sigma)={} &
    \lim_{\ep\to0^+}\den{L}(\den{f_1}(\ep,\sigma),\ldots,\den{f_n}(\ep,\sigma))
    \\
    ={}                                    &
    \den{L}\left(\lim_{\ep\to0^+}\den{f_1}(\ep,\sigma),\ldots,\lim_{\ep\to0^+}\den{f_n}(\ep,\sigma)\right)
    \\
    ={}                                    &
    \den{L}\left(\den{f_1}(0,\sigma),\ldots,\den{f_n}(0,\sigma)\right)=\den{f}(0,\sigma).\qedhere
  \end{align*}
\end{proof}
\begin{restatable}[{\cite[Chapter
  7.3]{G12}}]{thmC}{thm:right-limit}\label{thm:right-limit}
  Let $\X$ be a proper metric space.
  Let $c\in\R$ and $L\in\X$.
  Let $A\subseteq\R$.
  Let $f:A\to\X$.
  Then $\lim_{x\to c^+}f(x)=L$ iff for all $X\in\nse A$ such that
  $X\simeq\nse c$
  and $X>\nse c$, we have $\nse f(X)\simeq \nse L$.
\end{restatable}
\begin{restatable}{cor}{cor:right-limit}\label{cor:right-limit}
  Let $\X$ be a proper metric space.
  Let $L\in\X$.
  Let $f:\R^+\to\X$.
  Then $\lim_{\ep\to 0^+}f(\ep)=L$ iff for all infinitesimals
  $\ep\in\nse\R^+$,
  we have $\nse f(\ep)\simeq \nse L$.
\end{restatable}
\begin{restatable}{cor}{cor:lexp-close-to-limit}\label{cor:lexp-close-to-limit}
  Let $f\in\LExp$.
  Let $\ep\in\I^+$.
  Then for all limited $\sigma\in\nse\Sigma$,
  $\nse\den{f}(\ep,\sigma)\simeq\nse\den{f}(0,\sigma)$.
\end{restatable}
\begin{proof}
  With \Cref{cor:right-limit} we deduce that
  $\nse\den{f}(\ep,\nse\sh(\sigma))\simeq\nse\den{f}(0,\nse\sh(\sigma))$.
  Then since $\den{f}$ is
  continuous with respect to
  $\ep$ and $\sigma$,
  \begin{equation*}
    \nse\den{f}(\ep,\sigma)
    \simeq\nse\den{f}(\ep,\nse\sh(\sigma))
    \simeq\nse\den{f}(0,\nse\sh(\sigma))
    \simeq\nse\den{f}(0,\sigma).
    \qedhere
  \end{equation*}
\end{proof}

\begin{restatable}{cor}{cor:aexp-close}\label{cor:aexp-close}
  Let $a\in\AExp$ with $\den{a}:\R^{\geq 0}\times\Sigma\to\R$ continuous.
  Let $\ep_1,\ep_2\in\I^+\cup\{0\}$.
  Then for all limited $\sigma_1,\sigma_2\in\nse\Sigma$ with
  $\sigma_1\simeq\sigma_2$,
  $\nse\den{a}(\ep_1,\sigma_1)\simeq\nse\den{a}(\ep_2,\sigma_2)$.
\end{restatable}
\begin{proof}
  By assumption, $\den{a}:\R^{\geq 0}\times\Sigma\to\R$ is continuous.
  Then for all limited $\sigma_1,\sigma_2\in\nse\Sigma$ with
  $\sigma_1\simeq\sigma_2$ and nonnegative infinitesimals
  $\ep_1,\ep_2\in\nse\R^{\geq 0}$, we have
  $(\ep_1,\sigma_1)\simeq(\ep_2,\sigma_2)$.
  Then since the nonstandard extension of a continuous function is
  S-continuous
  at limited points, we have
  $\nse\den{a}(\ep_1,\sigma_1)\simeq\nse\den{a}(\ep_2,\sigma_2)$.
\end{proof}

\getkeytheorem{thm:whiledt-stroboscopy-lemma}
\begin{proof}[Proof Sketch]
  We apply a well-known theorem relating the
  Riemann integral to
  the nonstandard
  Riemann sum with infinitesimally fine
  partitions on $\R^d$ (see
    \cite[Theorem
    8.9]{ACH97}, \cite[Chapter 9.2]{G12}, and
    \cite[Theorem
  3.5.2]{R96}) to show that
  $\smash{\nse\left(\int_0^tf(\rho(s))ds\right)}\simeq\ep\sum_{i=0}^{N-1}\nse
  f(\sigma_i)$.
  We then show that for any $t\in\R^{\geq 0}$ and $N\in\nse\N$
  such that $\nse
  t\simeq\ep N$, we have $\sigma_N-\sigma_0\simeq\ep\sum_{i=0}^{N-1}\nse
  f(\sigma_i)$, and so
  $\sh(\sigma_N)=\rho(0)+\smash{\int_0^t}f(\rho(s))ds$,
  which is the solution to the IVP at time $t$.
  Since $f$ is Lipschitz continuous, the Picard--Lindel\"{o}f theorem
  ensures the
  uniqueness of the solution.
\end{proof}

\begin{proof}
  For convenience let $\Sigma\cong\R^d$ be the usual
  $d$-dimensional vector
  space.
  Then $\sigma\in\Sigma\cong\R^d$ is a vector where the $i$-th
  element represents
  the assignment to $x_i$ for $0\leq i<d$.
  In other words, we can freely use the notation
  $\sigma\cong[\sigma[x_0],\ldots,\sigma[x_{d-1}]]$.

  Let $\ep\in\R^+$ and $\sigma\in\Sigma$.
  Let $c_0\triangleq\texttt{skip}$ and $c_{i+1}\triangleq c_i;x_i\pluseq
  f_i\cdot\dt$, so $\den{c_n}=\den{s}$.
  For $0\leq i<n$, let $\Delta_i:\R^+\to\Sigma\to\R$,
  $(\ep,\sigma)\mapsto\ep\cdot\den{f_i}(\ep,\den{c_i}(\ep,\sigma))$.

  Then since
  $\den{c_0}(\ep,\sigma)=\den{\texttt{skip}}(\ep,\sigma)=\sigma$,
  \begin{align*}
    \den{c_n}(\ep,\sigma)-\sigma={} &
    \den{c_n}(\ep,\sigma)-\den{c_0}(\ep,\sigma)
    \displaybreak[0]                                   \\
    ={}                             &
    \den{c_n}(\ep,\sigma)+\left(\sum_{i=1}^{n-1}-\den{c_i}(\ep,\sigma)+\den{c_i}(\ep,\sigma)\right)-\den{c_0}(\ep,\sigma)
    \displaybreak[0]                                   \\
    ={}                             &
    \sum_{i=0}^{n-1}\den{c_{i+1}}(\ep,\sigma)-\den{c_i}(\ep,\sigma)
    \displaybreak[0]                                   \\
    ={}                             &
    \sum_{i=0}^{n-1}\den{c_i;x_i\pluseq
    f_i\cdot\dt}(\ep,\sigma)-\den{c_i}(\ep,\sigma)
    \displaybreak[0]                                   \\
    ={}                             &
    \sum_{i=0}^{n-1}\den{c_i}(\ep,\sigma)[\den{c_i}(\ep,\sigma)[x_i]+\ep\cdot\den{f_i}(\ep,\den{c_i}(\ep,\sigma))/x_i]-\den{c_i}(\ep,\sigma)
    \displaybreak[0]                                   \\
    ={}                             &
    \sum_{i=0}^{n-1}\den{c_i}(\ep,\sigma)[\den{c_i}(\ep,\sigma)[x_i]+\Delta_i(\ep,\sigma)/x_i]-\den{c_i}(\ep,\sigma)
    \displaybreak[0]                                   \\
    ={}                             & \sum_{i=0}^{n-1}
    \begin{array}{r}
      0                \displaybreak[0] \\
      \phantom{\vdots} \displaybreak[0] \\
      i-1              \displaybreak[0] \\
      i                \displaybreak[0] \\
      i+1              \displaybreak[0] \\
      \phantom{\vdots} \displaybreak[0] \\
      d-1
    \end{array}
    \left[
      \begin{array}{c}
        0                    \displaybreak[0] \\
        \vdots               \displaybreak[0] \\
        0                    \displaybreak[0] \\
        \Delta_i(\ep,\sigma) \displaybreak[0] \\
        0                    \displaybreak[0] \\
        \vdots               \displaybreak[0] \\
        0
      \end{array}
    \right]
    ={}
    \begin{array}{r}
      0                \displaybreak[0] \\
      \phantom{\vdots} \displaybreak[0] \\
      n-1              \displaybreak[0] \\
      n                \displaybreak[0] \\
      \phantom{\vdots} \displaybreak[0] \\
      d-1
    \end{array}
    \left[
      \begin{array}{c}
        \Delta_0(\ep,\sigma)     \displaybreak[0] \\
        \vdots                   \displaybreak[0] \\
        \Delta_{n-1}(\ep,\sigma) \displaybreak[0] \\
        0                        \displaybreak[0] \\
        \vdots                   \displaybreak[0] \\
        0
      \end{array}
    \right].
  \end{align*}

  Then by transfer, for all $\ep\in\I^+$ and
  $\sigma\in\nse\Sigma$,
  \begin{equation*}
    \nse\den{c_n}(\ep,\sigma)-\sigma=
    \begin{array}{r}
      0                \\
      \phantom{\vdots} \\
      n-1              \\
      n                \\
      \phantom{\vdots} \\
      d-1
    \end{array}
    \left[
      \begin{array}{c}
        \nse\Delta_0(\ep,\sigma)     \\
        \vdots                       \\
        \nse\Delta_{n-1}(\ep,\sigma) \\
        0                            \\
        \vdots                       \\
        0
      \end{array}
    \right]=
    \begin{array}{r}
      0                \\
      \phantom{\vdots} \\
      n-1              \\
      n                \\
      \phantom{\vdots} \\
      d-1
    \end{array}
    \left[
      \begin{array}{c}
        \ep\cdot\nse\den{f_0}(\ep,\nse\den{c_0}(\ep,\sigma))
        \\
        \vdots
        \\
        \ep\cdot\nse\den{f_{n-1}}(\ep,\nse\den{c_{n-1}}(\ep,\sigma))
        \\
        0
        \\
        \vdots
        \\
        0
      \end{array}
    \right].
  \end{equation*}

  For all $0\leq i<n$, $\ep\in\I^+$, and limited
  $\sigma\in\nse\Sigma$, we show
  that $\nse\den{c_i}(\ep,\sigma)\simeq\sigma$.
  By induction on $i$, if $i=0$, then
  $\nse\den{c_0}(\ep,\sigma)=\nse\den{\texttt{skip}}(\ep,\sigma)=\sigma\simeq\sigma$.
  Suppose $\nse\den{c_i}(\ep,\sigma)\simeq\sigma$.
  Then for all $\ep\in\I^+$,
  \begin{align*}
    \nse\den{c_{i+1}}(\ep,\sigma)={} &
    \nse\den{c_i}(\ep,\sigma)[\nse\den{c_i}(\ep,\sigma)[x_i]+\ep\cdot\nse\den{f_i}(\ep,\nse\den{c_i}(\ep,\sigma))/x_i]
    \\
    \simeq{}                         &
    \nse\den{c_i}(\ep,\sigma)[\nse\den{c_i}(\ep,\sigma)[x_i]/x_i]
    \\
    ={}                &
    \nse\den{c_i}(\ep,\sigma)
    \\
    \simeq{}                         & \sigma.
  \end{align*}

  By \Cref{cor:lexp-close-to-limit}, for all $0\leq i<n$ and limited
  $\sigma\in\nse\Sigma$,
  $\nse\den{f_i}(\ep,\sigma)\simeq\nse\den{f_i}(0,\sigma)$.
  Therefore, since for all $0\leq i<n$,
  $\nse\den{f_i}(\ep):\nse\Sigma\to\nse\R$
  is S-continuous,
  \begin{equation*}
    \nse\den{f_i}(\ep,\nse\den{c_i}(\ep,\sigma))
    \simeq\nse\den{f_i}(\ep,\sigma)
    \simeq\nse\den{f_i}(0,\sigma).
  \end{equation*}

  Therefore for all $0\leq i<n$, $\ep\in\I^+$, and limited
  $\sigma\in\nse\Sigma$,
  \begin{equation*}
    \nse\den{f_i}(\ep,\nse\den{c_i}(\ep,\sigma))\simeq\nse\den{f_i}(0,\sigma).
  \end{equation*}
  Then for all $\ep\in\I^+$ and limited
  $\sigma\in\nse\Sigma$,
  \begin{equation*}
    \frac{1}{\ep}\left(\nse\den{c_n}(\ep,\sigma)-\sigma\right)=
    \begin{array}{r}
      0                \\
      \phantom{\vdots} \\
      n-1              \\
      n                \\
      \phantom{\vdots} \\
      d-1
    \end{array}
    \left[
      \begin{array}{c}
        \nse\den{f_0}(\ep,\nse\den{c_0}(\ep,\sigma))
        \\
        \vdots
        \\
        \nse\den{f_{n-1}}(\ep,\nse\den{c_{n-1}}(\ep,\sigma))
        \\
        0
        \\
        \vdots
        \\
        0
      \end{array}
    \right]\simeq
    \begin{array}{r}
      0                \\
      \phantom{\vdots} \\
      n-1              \\
      n                \\
      \phantom{\vdots} \\
      d-1
    \end{array}
    \left[
      \begin{array}{c}
        \nse\den{f_0}(0,\sigma)     \\
        \vdots                      \\
        \nse\den{f_{n-1}}(0,\sigma) \\
        0                           \\
        \vdots                      \\
        0
      \end{array}
    \right]=\nse f(\sigma).
  \end{equation*}

  We know that for all $\sigma_0\in\Sigma$,
  $\Tr_{w}(\sigma_0,\ep,0)=\sigma_0$
  and for all $m\in\N$,
  $\Tr_{w}(\sigma_0,\ep,m+1)=\den{s}(\ep,\Tr_{w}(\sigma_0,\ep,m))$.

  Let $\ep\in\I^+$.
  By transfer, for all $\sigma_0\in\nse\Sigma$,
  $\nse\Tr_{w}(\sigma_0,\ep,0)=\sigma_0$ and for all $N\in\nse\N$,
  $\nse\Tr_{w}(\sigma_0,\ep,N+1)=\nse\den{c_n}(\ep,\nse\Tr_{w}(\sigma_0,\ep,N))$.
  Since $\pi_\Cont(\nse\Tr_w(\sigma_0,\ep,N))$ is limited whenever $\ep N$ is
  limited (\Cref{prop:limited-state} for standard $\sigma_0$; its proof applies
  verbatim to limited $\sigma_0$), by \Cref{def:f-stroboscopic-property}, for
  all limited $\sigma_0\in\nse\Sigma$,
  $\nse\DTr{w}(\sigma_0,\ep)=\pi_\Cont\circ\nse\Tr_w(\sigma_0,\ep):\nse\N\to\nse\Sigma_\Cont$
  satisfies the $(f,\ep)$-stroboscopic property.

  Since $f:\Sigma\to\Sigma$ is Lipschitz
  continuous, it is continuous, and
  the initial value problem
  \begin{equation*}
    \begin{cases}
      \frac{d\rho}{dt} & =f(\rho(t))    \\
      \rho(0)          & =\sh(\sigma_0)
    \end{cases}
  \end{equation*}
  has a unique solution $\rho:\R^{\geq 0}\to\Sigma$ by the
  Picard--Lindel\"{o}f theorem.

  Now let $\sigma_0\in\Sigma$ be standard, so $\nse\sigma_0$ is limited.
  Then with \Cref{thm:stroboscopy}, for all $t\in\R^{\geq 0}$,
  $\sh(\nse\DTr{w}(\nse\sigma_0,\ep,N))=\rho(t)$ for all
  $N\in\nse\N$ such that
  $\ep N\simeq\nse t$.
  Since $\ep\floor{\frac{\nse t}{\ep}}\simeq\nse t$,
  \begin{equation*}
    \CTr{\ep}{w}(\sigma_0)(t)=\sh\left(\nse\DTr{w}\left(\nse\sigma_0,\ep,\floor{\frac{\nse
    t}{\ep}}\right)\right)=\rho(t).\qedhere
  \end{equation*}
\end{proof}

\psubsection{subsec:guarded-cltl}{thm:program-smoothing-principle}

\getkeytheorem{thm:program-smoothing-principle}
\begin{proof}
  Towards induction on the structure of $\Psi$, if
  $\Psi\triangleq\varphi\to\Phi$, then let $\sigma_0\in\Sigma$ such that
  $\sigma_0\in\den{\varphi}$.
  By definition of $\tau\vDashd\Psi$ we know $\tau(\sigma_0)\vDashd\Phi$.
  Then by \Cref{thm:smoothing-principle} we know
  $\sm_\ep(\tau(\sigma_0))\vDashc\Phi$ and so by
  \Cref{def:program-smoothing},
  $\sm_\ep(\tau)\vDashc\Psi$.

  As inductive hypotheses, let $\Psi_1,\Psi_2\in\gcltl$ such that
  $\tau\vDashd\Psi_1$ implies $\sm_\ep(\tau)\vDashc\Psi_1$ and
  $\tau\vDashd\Psi_2$ implies $\sm_\ep(\tau)\vDashc\Psi_2$.

  If $\Psi\triangleq\Psi_1\land\Psi_2$, then by definition
  $\tau\vDashd\Psi_1$
  and $\tau\vDashd\Psi_2$.
  Then by our inductive hypotheses $\sm_\ep(\tau)\vDashc\Psi_1$ and
  $\sm_\ep(\tau)\vDashc\Psi_2$.
  Then $\sm_\ep(\tau)\vDashc\Psi$ by definition.
\end{proof}

\psubsection{subsec:hoare-triple}{thm:hoare-logic-soundness}
\getkeytheorem{thm:hoare-logic-soundness}
\begin{proof}[Proof Sketch]
  By induction on the derivation of the Hoare triple.
\end{proof}
\begin{proof}
  We use induction on the derivation of the Hoare triple.

  Rule \nameref{rule:skip}: Let $p\equiv\texttt{skip}$.
  Let $\varphi\in\Fml$.
  Let $c\in\R^+$ and $\ep\in(0,c)$.
  Let $\sigma\in\Sigma$ such that $\sigma,\ep\vDash\varphi$.
  Then
  \begin{align*}
    \sigma,\ep\vDash\varphi\text{ iff } &
    \den{\texttt{skip}}(\ep,\sigma),\ep\vDash\varphi \\
    \text{ iff }                        &
    \den{p}(\ep,\sigma),\ep\vDash\varphi.
  \end{align*}
  Therefore $\vDash\hoare{\varphi}{\texttt{skip}}{\varphi}$.

  Rule \nameref{rule:assign}: Let $p\equiv x\coloneq a$.
  Let $\varphi\in\Fml$.
  Let $c\in\R^+$ and $\ep\in(0,c)$.
  Let $\sigma\in\Sigma$ such that $\sigma,\ep\vDash\varphi[a/x]$.
  Then
  \begin{align*}
    \sigma,\ep\vDash\varphi[a/x]\text{ iff } &
    \sigma[\den{a}(\ep,\sigma)/x],\ep\vDash\varphi \\
    \text{ iff }                             &
    \den{x\coloneq
    a}(\ep,\sigma),\ep\vDash\varphi              \\
    \text{ iff }                             &
    \den{p}(\ep,\sigma),\ep\vDash\varphi.
  \end{align*}
  Therefore $\vDash\hoare{\varphi[a/x]}{x\coloneq a}{\varphi}$.
  The same argument with $a\triangleq x+f\cdot\dt$ covers $x\pluseq f\cdot\dt$,
  since $\den{x\pluseq
  f\cdot\dt}(\ep,\sigma)=\sigma[\den{x+f\cdot\dt}(\ep,\sigma)/x]$.

  Rule \nameref{rule:seq}: Let $p\equiv p_1;p_2$.
  Suppose $\vdash\hoare{\varphi}{p_1}{\phi}$ and
  $\vdash\hoare{\phi}{p_2}{\psi}$.
  By the inductive hypothesis $\vDash\hoare{\varphi}{p_1}{\phi}$ and
  $\vDash\hoare{\phi}{p_2}{\psi}$.
  Then there exists $c_1\in\R^+$ such that for all
  $\ep\in(0,c_1)$ and for all
  $\sigma$, we have $\sigma,\ep\vDash\varphi$ implies
  $\den{p_1}(\ep,\sigma),\ep\vDash\phi$.
  Also, there exists $c_2\in\R^+$ such that for all $\ep\in(0,c_2)$
  and for all
  $\sigma$, we have $\sigma,\ep\vDash\phi$ implies
  $\den{p_2}(\ep,\sigma),\ep\vDash\psi$.
  Let $c=\min(c_1,c_2)$ and $\ep\in(0,c)$.
  Let $\sigma\in\Sigma$ such that $\sigma,\ep\vDash\varphi$.
  Then
  \begin{align*}
    \sigma,\ep\vDash\varphi\text{ implies } &
    \den{p_1}(\ep,\sigma),\ep\vDash\phi                \\
    \text{ implies }                        &
    \den{p_2}(\ep,\den{p_1}(\ep,\sigma)),\ep\vDash\psi \\
    \text{ iff }                            &
    \den{p_1;p_2}(\ep,\sigma),\ep\vDash\psi            \\
    \text{ iff }                            &
    \den{p}(\ep,\sigma),\ep\vDash\psi.
  \end{align*}
  Therefore $\vDash\hoare{\varphi}{p_1;p_2}{\psi}$.

  Rule \nameref{rule:if}: Let $p\equiv\texttt{if }b\texttt{ then
  }p_1\texttt{ else }p_2$.
  Suppose $\vdash\hoare{\varphi\land b}{p_1}{\psi}$ and
  $\vdash\hoare{\varphi\land\neg b}{p_2}{\psi}$.
  By the inductive hypothesis $\vDash\hoare{\varphi\land
  b}{p_1}{\psi}$ and
  $\vDash\hoare{\varphi\land\neg b}{p_2}{\psi}$.
  Then there exists $c_1\in\R^+$ such that for all
  $\ep\in(0,c_1)$ and for all
  $\sigma$, we have $\sigma,\ep\vDash(\varphi\land b)$ implies
  $\den{p_1}(\ep,\sigma),\ep\vDash\psi$.
  Also, there exists $c_2\in\R^+$ such that for all $\ep\in(0,c_2)$
  and for all
  $\sigma$, we have $\sigma,\ep\vDash\varphi\land\neg b$ implies
  $\den{p_2}(\ep,\sigma),\ep\vDash\psi$.
  Let $c=\min(c_1,c_2)$, $\ep\in(0,c)$, and $\sigma\in\Sigma$.
  Then
  \begin{align*}
    \sigma,\ep\vDash\varphi\text{ iff } &
    \sigma,\ep\vDash\varphi\land(b\lor\neg b)
    \\
    \text{ iff }                        &
    \sigma,\ep\vDash\varphi\land b\text{ or
    }\sigma,\ep\vDash\varphi\land\neg b        \\
    \text{ iff }                        &
    \begin{cases}
      \sigma,\ep\vDash\varphi\land b
      & \text{if }\den{b}(\ep,\sigma)=\top \\
      \sigma,\ep\vDash\varphi\land\neg b
      & \text{if }\den{b}(\ep,\sigma)=\bot
    \end{cases}
    \\
    \text{ implies }                    &
    \begin{cases}
      \den{p_1}(\ep,\sigma),\ep\vDash\psi
      & \text{if }\den{b}(\ep,\sigma)=\top \\
      \den{p_2}(\ep,\sigma),\ep\vDash\psi
      & \text{if }\den{b}(\ep,\sigma)=\bot
    \end{cases}
    \\
    \text{ implies }                    & \den{\texttt{if
      }b\texttt{ then }p_1\texttt{ else
    }p_2}(\ep,\sigma),\ep\vDash\psi \\
    \text{ iff }                        &
    \den{p}(\ep,\sigma),\ep\vDash\psi.
  \end{align*}
  Therefore $\vDash\hoare{\varphi}{\texttt{if }b\texttt{ then
    }p_1\texttt{ else
  }p_2}{\psi}$.

  Rule \nameref{rule:hconseq}: Suppose $\vDash \varphi\to \varphi'$,
  $\vdash\hoare{\varphi'}{p}{\psi'}$, and
  $\vDash \psi'\to \psi$.
  By the inductive hypothesis $\vDash\hoare{\varphi'}{p}{\psi'}$.
  Then there exists $c'\in\R^+$ such that for all
  $\ep\in(0,c')$ and for all
  $\sigma$, we have $\sigma,\ep\vDash\varphi'$ implies
  $\den{p}(\ep,\sigma),\ep\vDash\psi'$.
  Let $c=\min(c',c_1,c_2)$, where $c_1,c_2\in\R^+$ witness
  $\vDash\varphi\to\varphi'$ and $\vDash\psi'\to\psi$, and let
  $\ep\in(0,c)$
  and $\sigma\in\Sigma$.
  Then
  \begin{align*}
    \sigma,\ep\vDash\varphi\text{ implies } &
    \sigma,\ep\vDash\varphi'                  \\
    \text{ implies }                        &
    \den{p}(\ep,\sigma),\ep\vDash\psi'        \\
    \text{ implies }                        &
    \den{p}(\ep,\sigma),\ep\vDash\psi.
  \end{align*}
  Therefore $\vDash\hoare{\varphi}{p}{\psi}$.
\end{proof}

\psubsection{subsec:temporal-assertion}{thm:whiledt-assertion-topology}

\getkeytheorem{thm:whiledt-assertion-topology}
\begin{proof}[Proof Sketch]
  It suffices to show that $\den{a_1<a_2}$ and
  $\den{a_1\leq
  a_2}$ are open
  and closed respectively.
  Continuity of $a_i$ implies that $\den{a_1<a_2}$ is open;
  $\den{a_1\leq
  a_2}$ is closed by taking complements.
\end{proof}
\begin{proof}
  Let $a_1,a_2\in\AExp$.
  Since $\den{a_i}:\R^{\geq 0}\to\Sigma_\Var\to\R$ is continuous by the
  requirement on atomic formulas (\Cref{subsec:temporal-assertion}), their
  difference $\den{a_1-a_2}:\R^{\geq 0}\to\Sigma_\Var\to\R$ is also
  continuous.
  Then
  \begin{align*}
    \den{a_1<a_2}={} &
    \{(\ep,\sigma):\den{a_1}(\ep,\sigma)<\den{a_2}(\ep,\sigma)\}
    \\
    ={}              &
    \{(\ep,\sigma):\den{a_1}(\ep,\sigma)-\den{a_2}(\ep,\sigma)<0\}
    \\
    ={}              &
    \{(\ep,\sigma):\den{a_1-a_2}(\ep,\sigma)<0\}
    \\
    ={}              &
    \{(\ep,\sigma):\den{a_1-a_2}(\ep,\sigma)\in(-\infty,0)\}
    \\
    ={}              & \inv{\den{a_1-a_2}}((-\infty,0))
  \end{align*}
  is open because $\den{a_1-a_2}$ is continuous
  and $(-\infty,0)$
  is open in $\R$.
  Also, since
  \begin{align*}
    \den{a_1\leq a_2}={} &
    \{(\ep,\sigma):\den{a_1}(\ep,\sigma)\leq\den{a_2}(\ep,\sigma)\}
    \\
    ={}                  & \left(\R^{\geq
    0}\times\Sigma_\Var\right)\setminus\{(\ep,\sigma):\den{a_2}(\ep,\sigma)<\den{a_1}(\ep,\sigma)\}
    \\
    ={}                  & \left(\R^{\geq
    0}\times\Sigma_\Var\right)\setminus\den{a_2<a_1}
  \end{align*}
  is closed because it is a complement of an open set.
\end{proof}

\psubsection{subsec:gcltldt}{thm:temporal-soundness}
\label{apx:temporal-soundness}

\begin{prop}
  \label{prop:whiledt-commands-are-internal-functions}
  Let $p\in\Cmd$.
  Let $\ep\in\I^+$ be an infinitesimal.
  Then $\nse\den{p}(\ep):\nse\Sigma\to\nse\Sigma$ is an internal function.
\end{prop}
\begin{proof}
  Let
  \begin{align*}
    \varphi(\dt,f,\sigma,\sigma')\triangleq[\sigma'=f(\dt,\sigma)].
  \end{align*}
  We know that $\nse \den{p}:\nse\R^+\to\nse\Sigma\to\nse\Sigma$ is
  an internal
  function.
  Then by the internal definition principle
  (\Cref{thm:idp}),
  \begin{align*}
    \Gamma_{\nse\den{p}(\ep)}= &
    \den{\nse\varphi(\ep,\nse\den{p},\sigma,\sigma')}
  \end{align*}
  is an internal set, and therefore
  $\nse\den{p}(\ep)$ is an
  internal function.
\end{proof}
\begin{prop}[Internal Recursion]
  \label{prop:internal-recursion}
  Let $f:\nse\N\times\nse\X\to\nse\X$ be an internal function.
  Let $x\in\nse\X$.
  Then there exists a unique internal function
  $F:\nse\N\to\nse\X$ such that
  $F(0)=x$ and $F(n+1)=f(n+1,F(n))$.
\end{prop}
\begin{proof}
  Let $\cal F=\{\N\times\X\to\X\}$ and $\cal G=\{\N\to\X\}$.
  The principle of recursion states that
  \begin{align*}
    \forall f\in\cal F\,\forall x\in\X\,\exists!
    F\in\cal G\,[F(0)=x\land \forall n\in\N\,[F(n+1)=f(n+1,F(n))]].
  \end{align*}
  Then by transfer
  \begin{align*}
    \forall f\in\nse\cal F\,\forall x\in\nse\X\,\exists!
    F\in\nse\cal G\,[F(0)=x\land \forall
    n\in\nse\N\,[F(n+1)=f(n+1,F(n))]].
  \end{align*}
  Therefore there exists a unique internal function
  $F:\nse\N\to\nse\X$ such that
  $F(0)=x$ and $F(n+1)=f(n+1,F(n))$.
\end{proof}
\begin{prop}
  \label{prop:power-of-internal-function-is-internal}
  Let $f:\nse\X\to\nse\X$ be internal.
  Let $F:\nse\N\times\nse\X\to\nse\X,\,(N,X)\mapsto f^N(X)$.
  Then $F$ is internal.
\end{prop}
\begin{proof}
  Let
  $g:\nse\N\times\nse\{\X\to\X\}\to\nse\{\X\to\X\},\,(N,h)\mapsto
  f\circ h$.
  We know that $g$ is internal because $f$ is internal.
  Let $i:\nse\X\to\nse\X,\,X\mapsto X$, the identity function.
  Then by \Cref{prop:internal-recursion}, there exists a unique
  internal function
  $G:\nse\N\to\nse\{\X\to\X\}$ such that $G(0)=i$ and $G(N+1)=g(N+1,
  G(N))=f\circ
  G(N)$.
  Then $G(N)=f^N$, so $F(N,X)=G(N)(X)$ is internal.
\end{proof}
\begin{prop}
  \label{prop:internal-set}
  Let $p\in\Cmd$.
  Let $\ep\in\I^+$.
  Let $F:\nse\Sigma\to\nse\X$ be internal.
  Let $N\in\nse\N$ with $N\geq 1$ and $\sigma\in\nse\Sigma$.
  Then
  \begin{align*}
    \left\{\norm{F\circ{\nse\den{p}}^i(\ep,\sigma)}:0\leq
    i\leq N-1\right\}
  \end{align*}
  is a nonempty hyperfinite internal set.
\end{prop}
\begin{proof}
  From \Cref{prop:whiledt-commands-are-internal-functions},
  $\nse\den{p}(\ep)$ is
  an internal function.
  Let
  \begin{align*}
    \varphi(f,g,n,\sigma,y)=\exists
    i\in\N\,\left[0\leq
    i\leq n-1\land y=\norm{f\circ g^i(\sigma)}\right].
  \end{align*}
  From \Cref{prop:power-of-internal-function-is-internal}, $i\mapsto
  {\nse\den{p}(\ep)}^i$ is internal.
  Then by \Cref{thm:idp},
  \begin{align*}
    \left\{\norm{F\circ
      {\nse\den{p}}^i(\ep,\sigma)}:0\leq i\leq
    N-1\right\}= & \den{\nse\varphi(F,\nse\den{p}(\ep),N,\sigma)}
  \end{align*}
  is an internal set, which is also hyperfinite
  since $N-1$
  is hypernatural and by
  \Cref{prop:internal-subset-hyperfinite}.
\end{proof}

\begin{lem}
  \label{lem:one-sided-drift}
  Let $p\in\Cmd$ and $\ep\in\I^+$, and denote
  $p(\sigma)\triangleq\nse\den{p}(\ep,\sigma)$.
  Let $\sigma\in\nse\Sigma$ and $N\leq M\in\nse\N$ with $\ep M$
  limited, such
  that $\pi_\Cont(p^k(\sigma))$ is limited for all $k\leq M$.
  Let $F,G:\nse\Sigma\to\nse\R$ be internal functions such that
  $F(p^{k+1}(\sigma))-F(p^k(\sigma))\leq\ep G(p^k(\sigma))$ for all $k<M$,
  $G(\sigma')\geq 0$ for all $\sigma'$, and $G(\sigma')\simeq 0$ whenever
  $\pi_\Cont(\sigma')$ is limited.
  Then there exists $\eta\in\nse\R^{\geq0}$ with $\eta\simeq 0$ and
  $F(p^M(\sigma))-F(p^N(\sigma))\leq\eta$.
\end{lem}
\begin{proof}
  By telescoping,
  $F(p^M(\sigma))-F(p^N(\sigma))\leq\ep\sum_{k=N}^{M-1}G(p^k(\sigma))
  \leq\ep M\cdot G(p^{k'}(\sigma))$ (since $G\geq 0$ and
  $M-N\leq M$), where
  $k'\triangleq\argmax_{0\leq k\leq
  M}G(p^k(\sigma))$, which exists by \Cref{prop:internal-set-max-min}.
  Since $\pi_\Cont(p^{k'}(\sigma))$ is limited,
  $G(p^{k'}(\sigma))\simeq 0$;
  since $\ep M$ is limited, $\eta\triangleq\ep M\cdot
  G(p^{k'}(\sigma))\simeq 0$.
\end{proof}
\begin{lem}
  \label{lem:monotone-shadow}
  Let $w\triangleq\hbox{\zlstinline|while $b$ do $p$|}$ and suppose
  $\vdash\hoare{\psi\land b\land a_1=z_1\land a_2=z_2}{p}{\psi\land
  a_1-z_1\leq z_2\cdot\dt}$ with $z_i$ fresh, $a_1,a_2$ continuous, and
  $\vDash a_2[0/\dt]\leq 0$.
  Let $\ep\in\I^+$ and $\sigma_0\vDash\psi$.
  Then $\den{a_1}(0,\CTr{\ep}{w}(\sigma_0)(t'))\leq
  \den{a_1}(0,\CTr{\ep}{w}(\sigma_0)(t))$ for all $0\leq t\leq t'$.
\end{lem}
\begin{proof}
  As for rule \nameref{rule:global}, $\psi$ holds at
  every step of the
  discrete-time trace; write
  $\sigma_n\triangleq\nse\Tr_w(\nse\sigma_0,\ep,n)$.
  Let $a_2^+\triangleq\max(a_2,0)$, which is continuous with
  $a_2^+[0/\dt]=0$.
  By \Cref{cor:aexp-close}, $\nse\den{a_2^+}(\ep,\sigma)\simeq 0$ whenever
  $\pi_\Cont(\sigma)$ is limited.
  For all sufficiently small $\ep'\in\R^+$, every $\sigma$ with
  $\sigma,\ep'\vDash\psi$ satisfies
  $\den{a_1}(\ep',\sigma')-\den{a_1}(\ep',\sigma)\leq\ep'\den{a_2^+}(\ep',\sigma)$,
  where $\sigma'$ is the next state: if the guard holds this is the Hoare
  premise, and otherwise $\sigma'=\sigma$.
  By transfer this holds at $\ep$ for every $\sigma_k$, since
  $\nse\psi$ holds
  at every step.
  Let $N\triangleq\floor{\nse t/\ep}\leq M\triangleq\floor{\nse t'/\ep}$.
  Then $\ep M\simeq\nse t'$ is limited, and
  $\pi_\Cont(\sigma_k)$ is limited
  for all $k\leq M$ by \Cref{prop:limited-state}.
  By \Cref{lem:one-sided-drift} with
  $F\triangleq\nse\den{a_1}(\ep,\cdot)$ and
  $G\triangleq\nse\den{a_2^+}(\ep,\cdot)$,
  $\nse\den{a_1}(\ep,\sigma_M)\leq\nse\den{a_1}(\ep,\sigma_N)+\eta$ with
  $\eta\simeq 0$.
  Since $a_1$ is continuous, \Cref{cor:aexp-close} gives
  $\nse\den{a_1}(\ep,\sigma_N)\simeq\den{a_1}(0,\CTr{\ep}{w}(\sigma_0)(t))$,
  and likewise for $M$ and $t'$; taking the shadow proves the claim.
\end{proof}

\getkeytheorem{thm:temporal-soundness}
\begin{proof}
  Note that $C$ and $C[0/\dt]$ are interchangeable in
  continuous judgments by
  definition.

  By induction on the proof tree.
  Let $w\triangleq\lstinline|while $b$ do $p$|$.
  We conduct case analysis on the last rule that derives $w \vdash \Psi$.

  Rule \nameref{rule:global}:
  In this case, $\Psi = \varphi\to\modalg_{[0,\infty)} C$,
  (1) $\vdash\hoare{\varphi\land b}{p}{\varphi}$, and (2)
  $\vDash\varphi\to C$.
  We are to prove that $\CTr{\ep}{w}(\sigma_0)\vDashc
  \varphi\to\modalg_{[0,\infty)} C$ for all infinitesimals
  $\ep\in\I^+$ and
  $\sigma_0$.
  Fix $\ep$ and $\sigma_0$ arbitrarily.
  Assume $\sigma_0, \ep \vDash \varphi$.

  We prove $\Tr_w(\sigma_0,\ep,n),\ep \vDash \varphi$ for any
  $n \in \N$ by
  induction on $n$.
  Case $n = 0$ is equivalent to $\sigma_0, \ep \vDash \varphi$ by
  definition, which is the assumption.
  Assume $\Tr_w(\sigma_0,\ep,n - 1),\ep \vDash \varphi$.

  If $\Tr_w(\sigma_0,\ep,n-1),\ep\vDash b$, then
  $\Tr_w(\sigma_0,\ep,n-1),\ep\vDash\varphi\land b$.
  Also, $\Tr_w(\sigma_0,\ep,n)=\den{p}(\ep,\Tr_w(\sigma_0,\ep,n-1))$.
  Then from \Cref{thm:hoare-logic-soundness} and $\hoare{\varphi\land
  b}{p}{\varphi}$
  we have $\Tr_w(\sigma_0,\ep,n),\ep\vDash\varphi$.
  If $\Tr_w(\sigma_0,\ep,n-1),\ep\vDash\neg b$, then
  $\Tr_w(\sigma_0,\ep,n)=\Tr_w(\sigma_0,\ep,n-1)$, and hence
  $\Tr_w(\sigma_0,\ep,n),\ep \vDash \varphi$ as required.

  Then since $\vDash\varphi\to C$, there exists $c\in\R^+$ such that
  \begin{equation*}
    \forall\ep\in(0,c)\,\left[
      \sigma_0,\ep\vDash\varphi\text{ implies
      }\DTr{w}(\sigma_0),0,\ep\vDashd\modalg_{[0,\infty)}
    C\right].
  \end{equation*}
  Also, by \Cref{thm:whiledt-trace-s-continuity}, $\DTr{w}(\sigma_0)$ is
  $\ep$-S-continuous for all infinitesimals $\ep\in\I^+$.
  Then by \Cref{thm:program-smoothing-principle},
  \begin{equation*}
    \CTr{\ep}{w}(\sigma_0)\vDashc
    \varphi\to\modalg_{[0,\infty)}
    C,
  \end{equation*}
  for all infinitesimals $\ep\in\I^+$.
  Therefore $w\vDash \varphi\to\modalg_{[0,\infty)} C$.

  Rule \nameref{rule:monotonic-le}:
  Let $\ep\in\I^+$ and $\sigma_0\vDash\varphi$; the guard $b$
  need not hold
  initially, since a step where $b$ fails leaves the state unchanged.
  Write $\rho\triangleq\CTr{\ep}{w}(\sigma_0)$, and let $t\geq 0$
  and $v\in\R$.
  If $v\leq\den{a_1}(0,\rho(t))$, then $\rho,t\vDashc z\leq
  a_1[0/\dt]$ for
  $z\triangleq v$.
  Otherwise, for every $t'\geq t$, \Cref{lem:monotone-shadow}
  (with invariant
  $\varphi$) gives $\den{a_1}(0,\rho(t'))\leq\den{a_1}(0,\rho(t))<v$, so
  $\rho,t\vDashc\modalg_{[0,\infty)}(a_1[0/\dt]\leq v)$.
  Since $v$ and $t$ were arbitrary,
  $\rho\vDashc\modalg_{[0,\infty)}\bigl(\forall z[z\leq a_1[0/\dt]\lor
  \modalg_{[0,\infty)}(a_1[0/\dt]\leq z)]\bigr)$.

  Rule \nameref{rule:monotonic-ge}:
  Apply the previous case to $-a_1$ and $-a_2$, replacing $z_1$,
  $z_2$, and $z$
  by $-z_1$, $-z_2$, and $-z$.

  Rule \nameref{rule:mrelease}:
  $\Psi = \varphi \to C_1
  \modalm_{\left[0,d_0[0/\dt]\right]}
  C_2$---recall $d_0$ evaluates to the value of $d$ at the
  initial state---and
  \[
    \begin{array}{lc}
      (1) & \vdash \hoare{\psi\land
      b\land d=z}{p}{\psi\land d\leq z-\dt}, \\
      (2) & \vDash (\psi \land b) \to d \ge
      0, \\
      (3) & \vDash (\psi \land \neg b) \to C_1, \\
      (4) & \vDash\psi\to C_2, \\
      (5) & \vDash\varphi_0\to d_0[0/\dt]>0,
      \mbox{ and } \\
      (6) & \vDash\varphi\to\psi,
    \end{array}
  \]
  for some fresh $z$, where $d$ is continuous.
  We are to prove that $\CTr{\ep}{w}(\sigma_0)\vDashc\varphi\to C_1
  \modalm_{\left[0,d_0[0/\dt]\right]} C_2$ for all
  infinitesimals $\ep\in\I^+$
  and $\sigma_0$.
  By \Cref{thm:hoare-logic-soundness} and (1), there exists a
  $c\in\R^+$ such
  that for all $\ep\in(0,c)$ and all $\sigma$ with
  $\sigma,\ep\vDash\psi\land
  b$, we have $\den{p}(\ep,\sigma),\ep\vDash\psi$ and
  $\den{d}(\ep,\den{p}(\ep,\sigma))\leq\den{d}(\ep,\sigma)-\ep$.
  Fix $\sigma_0$ with $\sigma_0\vDash\varphi$; by (6), shrinking $c$,
  $\sigma_0,\ep\vDash\psi$ for all $\ep\in(0,c)$.
  Since $d$ is continuous and
  $\den{d}(0,\sigma_0)=\den{d_0[0/\dt]}>0$ by (5),
  we may shrink $c$ (depending on $\sigma_0$) so that also
  $\den{d}(\ep,\sigma_0)\geq 0$ for all $\ep\in(0,c)$.
  Fix $\ep\in(0,c)$ and write
  $\sigma_m\triangleq\den{p}^m(\ep,\sigma_0)$ and
  $d_m\triangleq\den{d}(\ep,\sigma_m)$.

  We first show that there exists an
  $n\leq\tfrac{\den{d}(\ep,\sigma_0)}\ep+1$ such that
  $\sigma_m,\ep\vDash\psi\land b$ for all $m<n$ and
  $\sigma_n,\ep\vDash\psi\land\neg b$.
  If $\sigma_0,\ep\vDash\neg b$, take $n=0$; this is the case
  where the loop
  is never entered, and $\ep n=0\leq\den{d}(\ep,\sigma_0)+\ep$
  by the choice
  of $c$.
  Otherwise, as long as $\sigma_m,\ep\vDash\psi\land b$, the
  choice of $c$
  gives $\sigma_{m+1},\ep\vDash\psi$ and $d_{m+1}\leq d_m-\ep$, and (2)
  gives $d_m\geq 0$.
  Hence if $\sigma_m,\ep\vDash b$ for all $m<k$, then
  $0\leq d_{k-1}\leq d_0-(k-1)\ep$, i.e.,
  $k\leq\tfrac{\den{d}(\ep,\sigma_0)}\ep+1$.
  So the guard fails at some first step
  $n\leq\tfrac{\den{d}(\ep,\sigma_0)}\ep+1$, and by induction
  $\sigma_m,\ep\vDash\psi\land b$ for all $m<n$ and
  $\sigma_n,\ep\vDash\psi\land\neg b$.
  In particular $\ep n\leq\den{d}(\ep,\sigma_0)+\ep$.
  By (3), $\sigma_n,\ep\vDash C_1$, and by (4), $\sigma_m,\ep\vDash
  C_2$ for all
  $m\leq n$.
  Since $\DTr{w}(\sigma_0,\ep,m)=\pi_\Cont(\sigma_m)$ for
  $m\leq n$, we have
  \begin{equation*}
    \sigma_0,\ep\vDash\varphi\text{ implies
    }\DTr{w}(\sigma_0),0,\ep\vDashd
    C_1\modalm_{\left[0,\den{d}(\ep,\sigma_0)+\ep\right]}
    C_2
  \end{equation*}
  for all $\ep\in(0,c)$.

  Since $d$ is continuous, $\den{d}$ is continuous, so by
  \Cref{cor:right-limit},
  $\nse\den{d}(\ep,\nse\sigma_0)+\ep\simeq\nse\den{d}(0,\nse\sigma_0)=\nse\den{d_0[0/\dt]}$
  for all positive infinitesimals $\ep\in\I^+$.
  Therefore $\sh(\nse\den{d}(\ep,\nse\sigma_0)+\ep)=\den{d_0[0/\dt]}$.
  Also, by \Cref{thm:whiledt-trace-s-continuity}, $\DTr{w}(\sigma_0)$ is
  $\ep$-S-continuous for all infinitesimals $\ep\in\I^+$.
  Then by transfer of the definition of $\modalm$, there exists
  $N_f\in\tfrac{\nse
  [0,\nse\den{d}(\ep,\nse\sigma_0)+\ep]}{\ep}$ such that
  $\nse\DTr{w}(\sigma_0),N_f,\ep\vDashd\nse C_1$ and for all
  $N_f'\in\nse\N$ such
  that $N_f'\in[0,N_f]$, we have
  $\nse\DTr{w}(\sigma_0),N_f',\ep\vDashd\nse C_2$.

  Then by \Cref{prop:temp} with $N\triangleq 0$,
  $J\triangleq\nse[0,\nse\den{d}(\ep,\nse\sigma_0)+\ep]$,
  and
  $I\triangleq[0,d_0[0/\dt]]$, we have
  \begin{equation*}
    \CTr{\ep}{w}(\sigma_0)\vDashc\varphi\to
    C_1\modalm_{[0,d_0[0/\dt]]}
    C_2.
  \end{equation*}

  Rule \nameref{rule:conseq}:
  Then $\vDash\varphi\to\varphi'$, $w\vdash\varphi'\to\Phi'$, and
  $\vDash\Phi'\to\Phi$ (every continuous-time trace satisfying $\Phi'$
  satisfies $\Phi$).
  By the inductive hypothesis, $w\vDash\varphi'\to\Phi'$.
  Let $\sigma_0\in\den{\varphi}\subseteq\den{\varphi'}$; then
  $\CTr{\ep}{w}(\sigma_0)\vDashc\Phi'$, hence
  $\CTr{\ep}{w}(\sigma_0)\vDashc\Phi$.
  Therefore $w\vDash\varphi\to\Phi$.

  Rule \nameref{rule:init}:
  Then $\vDash\varphi\to C[0/\dt]$.
  Let $\sigma_0\in\den{\varphi}$.
  The smoothed trace starts at the initial state,
  $\CTr{\ep}{w}(\sigma_0)(0)=\pi_\Cont(\sigma_0)$, since the
  discrete-time trace
  is constant at step $0$; so
  $(0,\CTr{\ep}{w}(\sigma_0)(0))\in\den{C}$, i.e.,
  $\CTr{\ep}{w}(\sigma_0)\vDashc C$.
  Therefore $w\vDash\varphi\to C$.

  Rule \nameref{rule:combine}:
  By the inductive hypothesis,
  $w\vDash(\varphi_1\to\Phi_1)\land(\varphi_2\to\Phi_2)$, so every
  $\sigma_0\in\den{\varphi_1}\cap\den{\varphi_2}$ has
  $\CTr{\ep}{w}(\sigma_0)\vDashc\Phi_1$ and
  $\CTr{\ep}{w}(\sigma_0)\vDashc\Phi_2$.
  Therefore $w\vDash(\varphi_1\land\varphi_2)\to(\Phi_1\land\Phi_2)$.

  Rules \nameref{rule:and}, \nameref{rule:lor}, and
  \nameref{rule:ror} are routine.
\end{proof}

\psubsection{subsec:infinitesimal-independence}{thm:infinitesimal-independence}
\label{apx:infinitesimal-independence}
\getkeytheorem{def:exact-ranking-function}
\getkeytheorem{def:ii-restrictive}

\begin{restatable}{prop}{prop:exact-ranking-function-time}\label{prop:exact-ranking-function-time}
  Let $s\in\Cmd$ be a straight-line command and $b\in\BExp$.
  Let $\varphi$ be a formula.
  Let $d\in\AExp$ be an exact ranking function supported by
  $\varphi$ for $s$
  guarded by $b$.
  Let $w$ be \lstinline|while\ $b$ do\ $s$| or
  \lstinline|while\ true do\ $s$|.
  Let $\ep\in\I^+$.
  Let $\sigma_0\in\nse\Sigma$ be a nonstandard initial state such that
  $\sigma_0,\ep\vDash\nse\varphi\land\nse b$.
  Let $N_{\max}=\ceil{\tfrac{\nse\den{d}(\ep,\sigma_0)}{\ep}}$.
  Then for all $N\in\nse\N$ with $N\leq N_{\max}$,
  \begin{enumerate*}
  \item
    $\nse\Tr_w(\sigma_0,\ep,N),\ep\vDash\nse\varphi\land\nse
    b$ if $N<N_{\max}$; and
  \item
    $\nse\Tr_w(\sigma_0,\ep,N),\ep\vDash\nse\varphi\land\neg\nse
    b$ if $N=N_{\max}$.
  \end{enumerate*}
\end{restatable}
\begin{proof}
  We first show that there is $c\in\R^+$ such that for all
  $\ep\in(0,c)$ and
  all standard $\sigma_0\in\Sigma$ with
  $\sigma_0,\ep\vDash\varphi\land b$,
  $\Tr_w(\sigma_0,\ep,n),\ep\vDash\varphi\land b$ if
  $n<\ceil{\tfrac{\den{d}(\ep,\sigma_0)}{\ep}}$ and
  $\Tr_w(\sigma_0,\ep,n),\ep\vDash\varphi\land\neg b$ if
  $n=\ceil{\tfrac{\den{d}(\ep,\sigma_0)}{\ep}}$.

  Since $\varphi$ is an invariant of $s$ guarded by $b$, and by
  definition of
  the exact ranking function,
  $\vDash(\varphi\land(d>0))\leftrightarrow(\varphi\land b)$ and
  $\vDash\hoare{\varphi\land b\land z=d}{s}{d=z-\dt}$.
  Take a sufficiently small positive $c\in\R^+$ such that for all
  $\ep\in(0,c)$, we have
  \begin{enumerate}
    \item for all $\sigma\in\Sigma$, we have
      $\sigma,\ep\vDash\varphi\land b$ implies
      $\den{s}(\ep,\sigma),\ep\vDash\varphi$;
    \item for all $\sigma\in\Sigma$, we have
      $\sigma,\ep\vDash(\varphi\land(d>0))\leftrightarrow(\varphi\land
      b)$; and
    \item for all $\sigma\in\Sigma$, we have
      $\sigma,\ep\vDash\varphi\land
      b\land z=d$ implies
      $\den{s}(\ep,\sigma),\ep\vDash d=z-\dt$.
  \end{enumerate}

  Let $\ep\in(0,c)$ and $\sigma_0\in\Sigma$ with
  $\sigma_0,\ep\vDash\varphi\land b$.
  We show that $\den{s}^n(\ep,\sigma_0),\ep\vDash\varphi\land b$ if
  $n<\ceil{\tfrac{\den{d}(\ep,\sigma_0)}{\ep}}$ and
  $\den{s}^{\ceil{\tfrac{\den{d}(\ep,\sigma_0)}{\ep}}}(\ep,\sigma_0),\ep\vDash\varphi\land\neg
  b$.

  Then since $\sigma_0,\ep\vDash\varphi\land b$, we know
  $\sigma_0,\ep\vDash\varphi\land(d>0)$ and so
  $\ceil{\tfrac{\den{d}(\ep,\sigma_0)}{\ep}}\geq 1$.
  Take the sequence $d_i=\den{d}(\ep,\den{s}^i(\ep,\sigma_0))$.
  Since $\vDash\hoare{\varphi\land b\land z=d}{s}{d=z-\dt}$, if
  $\den{s}^i(\ep,\sigma_0),\ep\vDash b$, then $d_{i+1}=d_i-\ep$.
  This means $d_n>0$ for all $n<\ceil{\tfrac{\den{d}(\ep,\sigma_0)}{\ep}}$ and
  $d_{\ceil{\tfrac{\den{d}(\ep,\sigma_0)}{\ep}}}\leq0$.
  Since $\vDash(\varphi\land b)\leftrightarrow (\varphi\land d>0)$,
  $\den{s}^n(\ep,\sigma_0),\ep\vDash\varphi\land b$ for all
  $n<\ceil{\tfrac{\den{d}(\ep,\sigma_0)}{\ep}}$ and
  $\den{s}^{\ceil{\tfrac{\den{d}(\ep,\sigma_0)}{\ep}}}(\ep,\sigma_0),\ep\vDash\neg(\varphi\land
  b)$.
  Since $\varphi$ is an invariant of $s$, we then know
  $\den{s}^{\ceil{\tfrac{\den{d}(\ep,\sigma_0)}{\ep}}}(\ep,\sigma_0),\ep\vDash\varphi\land\neg
  b$.

  Then since $\Tr_w(\sigma_0,\ep,n)=\den{s}^n(\ep,\sigma_0)$ for all
  $n\leq\ceil{\tfrac{\den{d}(\ep,\sigma_0)}{\ep}}$ (for both choices of $w$),
  $\Tr_w(\sigma_0,\ep,n),\ep\vDash\varphi\land b$ if
  $n<\ceil{\tfrac{\den{d}(\ep,\sigma_0)}{\ep}}$ and
  $\Tr_w(\sigma_0,\ep,n),\ep\vDash\varphi\land\neg b$ if
  $n=\ceil{\tfrac{\den{d}(\ep,\sigma_0)}{\ep}}$, which shows the claim.

  Then by transfer, and since every $\ep\in\I^+$ is less than $\nse
  c$, for all
  $\ep\in\I^+$ and all $\sigma_0\in\nse\Sigma$ such that
  $\sigma_0,\ep\vDash\nse\varphi\land\nse b$,
  $\nse\Tr_w(\sigma_0,\ep,N),\ep\vDash\nse\varphi\land\nse b$ if
  $N<\ceil{\tfrac{\nse\den{d}(\ep,\sigma_0)}{\ep}}$ and
  $\nse\Tr_w(\sigma_0,\ep,N),\ep\vDash\nse\varphi\land\neg\nse b$ if
  $N=\ceil{\tfrac{\nse\den{d}(\ep,\sigma_0)}{\ep}}$.
\end{proof}

\begin{restatable}{prop}{prop:infinitely-close-traces}\label{prop:infinitely-close-traces}
  Let $s\in\Cmd$ be a straight-line command.
  Let $w\triangleq\lstinline|while true do\ $s$|$.
  Let $\sigma_0,{\sigma_0}'\in\nse\Sigma$ be initial states with limited
  continuous projections such that
  $\pi_\Cont(\sigma_0)\simeq\pi_\Cont({\sigma_0}')$.
  Let $\ep,\ep'\in\I^+$.
  Then for all $N,N'\in\nse\N$ such that $\ep N\simeq\ep' N'$ is limited,
  $\nse\DTr{w}(\sigma_0,\ep,N)\simeq\nse\DTr{w}({\sigma_0}',\ep',N')$.
\end{restatable}
\begin{proof}
  First observe that \Cref{thm:stroboscopy} holds for nonstandard
  limited initial
  states.
  This then becomes a straightforward generalization of
  \Cref{thm:whiledt-stroboscopy-lemma}, which uses \Cref{thm:stroboscopy}.
  Note that the S-continuous trace $\DTr{w}$ is the continuous
  projection of the
  full trace, and its continuous-time limit
  (\Cref{thm:whiledt-stroboscopy}) is
  the ODE solution determined by $\pi_\Cont(\sigma_0)$ alone; hence
  infinitesimal
  closeness of the continuous projections of the initial states
  suffices for the
  projected traces to be infinitely close.
  The continuous updates of a straight-line command do not read discrete
  variables, so replacing the discrete coordinates of $\sigma_0$ and
  ${\sigma_0}'$ by standard constants does not change the projected traces;
  after this replacement both initial states are limited.
\end{proof}

\begin{prop}
  \label{prop:edf-close}
  Let $d$ be an exact ranking function supported by $\varphi$ for $s$
  guarded by $b$.
  Let $\ep_1,\ep_2\in\I^+$ and $\delta_1,\delta_2\in\I^+\cup\{0\}$.
  Let $\rho_1,\rho_2\in\nse\Sigma$ with
  $\rho_1,\ep_1\vDash\nse\varphi\land\nse b$,
  $\rho_2,\ep_2\vDash\nse\varphi\land\nse b$, and
  $\pi_\Cont(\rho_1)\simeq\pi_\Cont(\rho_2)$.
  Let $\pi_\Cont(\rho_1)$ be limited.
  Then
  $\nse\den{d}(\delta_1,\rho_1)\simeq\nse\den{d}(\delta_2,\rho_2)$, and
  both are limited.
  Moreover,
  $\nse(\lim_{\delta\to0^+}\den{d}(\delta,\rho_1))=\nse\den{d}(0,\rho_1)$.
\end{prop}
\begin{proof}
  Let $c$ and $g$ be as in condition (d) of
  \Cref{def:exact-ranking-function}.
  By conditions (a) and (d) and continuity of $g$,
  $\den{d}(\delta,\sigma)=g(\delta,\pi_\Cont(\sigma))$ for all
  $\sigma,\ep\vDash\varphi\land b$ and $\delta\in[0,c)$.
  By transfer, since $\delta_j<\nse c$, $\nse\den{d}(\delta_j,\rho_j)=\nse
  g(\delta_j,\pi_\Cont(\rho_j))$ for $j=1,2$.
  Since
  $(\delta_1,\pi_\Cont(\rho_1))\simeq(\delta_2,\pi_\Cont(\rho_2))$ are
  limited and the nonstandard extension of the continuous $g$ is
  S-continuous at
  limited points, $\nse g(\delta_1,\pi_\Cont(\rho_1))\simeq\nse
  g(\delta_2,\pi_\Cont(\rho_2))$.
  Both $\nse\den{d}(\delta_1,\rho_1)$ and
  $\nse\den{d}(\delta_2,\rho_2)$ are
  infinitely close to the standard
  $g(0,\sh(\pi_\Cont(\rho_1)))$, hence are
  limited.
  The last claim is the transfer of condition (a).
\end{proof}

\getkeytheorem{thm:infinitesimal-independence}
\begin{proof}
  Let $\ep\triangleq\ep_1$ and $\ep'\triangleq\ep_2$.
  Let $N,N'\in\nse\N$ such that $\ep N\simeq\ep' N'$ is limited.
  We show that
  $\nse\DTr{w}(\nse\sigma_0,\ep,N)\simeq\nse\DTr{w}(\nse\sigma_0,\ep',N')$.
  Let $d_{i}\in\AExp$ be the exact ranking function supported by
  $\varphi_{i}$ for $s_i$ guarded by $b_i$, for $1\leq i\leq n$.
  Although $\den{d_i}$ need not be continuous,
  \Cref{prop:edf-close} gives the
  closeness of its values at the nonstandard states $\rho_i$ below.

  First we define $N_i$, ${N_i}'$, $\rho_i$, ${\rho_i}'$, and the
  branch sequence
  $\alpha:\N\to\{1,\ldots,n\}$ inductively.
  Define $N_0={N_0}'=0$.
  Define $\rho_0\triangleq\nse\sigma_0$ and
  ${\rho_0}'\triangleq\nse\sigma_0$.
  Define $\alpha(0)$ such that
  $\sigma_0,\delta\vDash\varphi_{\alpha(0)}\land
  b_{\alpha(0)}$ for all sufficiently small $\delta\in\R^+$.

  Define
  $N_{i+1}=N_i+\ceil{\tfrac{\nse\den{d_{\alpha(i)}}(\ep,\rho_i)}{\ep}}$ and
  similarly
  ${N_{i+1}}'={N_i}'+\ceil{\tfrac{\nse\den{d_{\alpha(i)}}(\ep',{\rho_i}')}{\ep'}}$.
  Define $\rho_{i+1}=\nse\Tr_w(\nse\sigma_0,\ep,N_{i+1})$, and similarly
  ${\rho_{i+1}}'=\nse\Tr_w(\nse\sigma_0,\ep',{N_{i+1}}')$.
  Note that $\rho_i$ is the \emph{full} nonstandard state
  $\nse\Tr_w(\nse\sigma_0,\ep,N_i)\in\nse\Sigma_\Var$ (not its continuous
  projection $\DTr{w}=\pi_\Cont(\Tr_w)$): it is used both as the
  start state of a
  subsequent trace and inside $\den{d_{\alpha(i)}}$, which reads the
  non-continuous variables.
  Define $\alpha(i+1)$ such that $\vDash(\varphi_{\alpha(i)}\land\neg
  b_{\alpha(i)})\to(\varphi_{\alpha(i+1)}\land b_{\alpha(i+1)})$.
  Let $w_{\alpha(i)}\triangleq\lstinline|while true do $s_{\alpha(i)}$|$.

  We show that for all $i\in\N$,
  \begin{enumerate*}
  \item \emph{Infinitely close limited start times}: $\ep
    N_i\simeq\ep' {N_i}'$ are limited;
  \item \emph{Infinitely close start states}:
    $\pi_\Cont(\rho_i)\simeq\pi_\Cont({\rho_i}')$; and
  \item \emph{Same branches}:
    $\rho_i,\ep\vDash\nse\varphi_{\alpha(i)}\land\nse
    b_{\alpha(i)}$ and
    ${\rho_i}',\ep'\vDash\nse\varphi_{\alpha(i)}\land\nse
    b_{\alpha(i)}$.
  \end{enumerate*}
  By induction on $i$.

  \paragraph*{Base case}
  First, $\ep N_0=0=\ep'{N_0}'$, which is limited.
  Also, $\rho_0=\nse\sigma_0={\rho_0}'$, so in particular
  $\pi_\Cont(\rho_0)=\pi_\Cont({\rho_0}')$.
  Finally, by definition of $\alpha(0)$ and transfer,
  $\rho_0,\ep\vDash\nse\varphi_{\alpha(0)}\land\nse b_{\alpha(0)}$ and
  ${\rho_0}',\ep'\vDash\nse\varphi_{\alpha(0)}\land\nse b_{\alpha(0)}$.

  Suppose (1)--(3) hold for $i$.

  \paragraph*{Inductive step}
  We show (1)--(3) for $i+1$.

  Applying
  \Cref{prop:exact-ranking-function-time} to
  the inductive
  hypothesis gives us that
  \begin{enumerate*}
  \item
    $\nse\Tr_{w_{\alpha(i)}}(\rho_i,\ep,N),\ep\vDash\nse\varphi_{\alpha(i)}\land\nse
    b_{\alpha(i)}$ if
    $N<\ceil{\tfrac{\nse\den{d_{\alpha(i)}}(\ep,\rho_i)}{\ep}}$;
    and
  \item
    $\nse\Tr_{w_{\alpha(i)}}(\rho_i,\ep,N),\ep\vDash\nse\varphi_{\alpha(i)}\land\neg\nse
    b_{\alpha(i)}$ if
    $N=\ceil{\tfrac{\nse\den{d_{\alpha(i)}}(\ep,\rho_i)}{\ep}}$.
  \end{enumerate*}
  Then by definition of $\DTr{w}$, we know
  $\nse\DTr{w}(\nse\sigma_0,\ep,N)=\nse\DTr{w_{\alpha(i)}}(\rho_i,\ep,N-N_i)$
  for
  all $N_i\leq N\leq
  N_i+\ceil{\tfrac{\nse\den{d_{\alpha(i)}}(\ep,\rho_i)}{\ep}}=N_{i+1}$.
  Similarly,
  $\nse\DTr{w}(\nse\sigma_0,\ep',N')=\nse\DTr{w_{\alpha(i)}}({\rho_i}',\ep',N'-{N_i}')$
  for all ${N_i}'\leq N'\leq{N_{i+1}}'$.

  Since $\ep N_i$ is limited,
  $\pi_\Cont(\rho_i)\simeq\pi_\Cont({\rho_i}')$ are
  limited by \Cref{prop:limited-state}.
  Since also $\rho_i,{\rho_i}'$ are in branch $\alpha(i)$ by the inductive
  hypothesis, \Cref{prop:edf-close} gives
  $\nse\den{d_{\alpha(i)}}(\ep,\rho_i)\simeq\nse\den{d_{\alpha(i)}}(\ep',{\rho_i}')$,
  and both are limited.
  Hence $\ep N_{i+1}\simeq\ep N_i+\nse\den{d_{\alpha(i)}}(\ep,\rho_i)$ is
  limited, and so is $\pi_\Cont(\rho_{i+1})$ by \Cref{prop:limited-state}.

  By \Cref{prop:edf-close},
  \begin{align*}
    \ep N_{i+1}\simeq{} &
    \ep\left(N_i+\ceil{\tfrac{\nse\den{d_{\alpha(i)}}(\ep,\rho_i)}{\ep}}\right)
    \displaybreak[0]                      \\
    \simeq{}            & \ep
    N_i+\ep\ceil{\tfrac{\nse\den{d_{\alpha(i)}}(\ep,\rho_i)}{\ep}}
    \displaybreak[0]                      \\
    \simeq{}            & \ep
    N_i+\nse\den{d_{\alpha(i)}}(\ep,\rho_i)
    \displaybreak[0]                      \\
    \simeq{}            & \ep
    N_i+\nse\left(\lim_{\delta\to0^+}\den{d_{\alpha(i)}}(\delta,\rho_i)\right)
    \displaybreak[0]                      \\
    \simeq{}            & \ep'
    {N_i}'+\nse\left(\lim_{\delta\to0^+}\den{d_{\alpha(i)}}(\delta,{\rho_i}')\right)
    \displaybreak[0]                      \\
    \simeq{}            &
    \ep'{N_i}'+\nse\den{d_{\alpha(i)}}(\ep',{\rho_i}')
    \displaybreak[0]                      \\
    \simeq{}            & \ep'{N_{i+1}}'.
  \end{align*}

  This proves (1) for $i+1$.
  For (2), by (1) for $i$ and $i+1$,
  $\ep(N_{i+1}-N_i)\simeq\ep'({N_{i+1}}'-{N_i}')$ is limited, so
  \Cref{prop:infinitely-close-traces} applied to $w_{\alpha(i)}$ from
  $\rho_i$ and ${\rho_i}'$ gives
  $\pi_\Cont(\rho_{i+1})=\nse\DTr{w_{\alpha(i)}}(\rho_i,\ep,N_{i+1}-N_i)
  \simeq\nse\DTr{w_{\alpha(i)}}({\rho_i}',\ep',{N_{i+1}}'-{N_i}')
  =\pi_\Cont({\rho_{i+1}}')$.
  For (3), \Cref{prop:exact-ranking-function-time} gives
  $\rho_{i+1},\ep\vDash\nse\varphi_{\alpha(i)}\land\neg\nse b_{\alpha(i)}$,
  and transferring condition (b) of \Cref{def:ii-restrictive} gives
  $\rho_{i+1},\ep\vDash\nse\varphi_{\alpha(i+1)}\land\nse b_{\alpha(i+1)}$;
  likewise for ${\rho_{i+1}}'$ at $\ep'$.

  \paragraph*{Infinitesimal independence up to $\ep N_i$}
  Let $i\in\N$.
  Then by \Cref{prop:infinitely-close-traces}, for all
  $N,N'\in\nse\N$ such that
  $N_i\leq N<N_{i+1}$, ${N_i}'\leq
  N'<{N_{i+1}}'$, and $\ep
  N\simeq\ep' N'$,
  \begin{equation*}
    \nse\DTr{w}(\rho_0,\ep,N)
    =\nse\DTr{w_{\alpha(i)}}(\rho_i,\ep,N-N_i)
    \simeq\nse\DTr{w_{\alpha(i)}}({\rho_i}',\ep',N'-{N_i}')
    =\nse\DTr{w}(\rho_0,\ep',N').
  \end{equation*}
  If $\ep N\simeq\ep'N'$ but $N$ lies in segment $i$ and $N'$ in a later
  segment $k>i$ (the other order is symmetric), then
  $\ep N<\ep N_{i+1}\simeq\ep'{N_{i+1}}'\leq\ep'N'\simeq\ep N$, so both are
  infinitely close to the common boundary
  $\ep N_j\simeq\ep' {N_j}'$ with $j\triangleq i+1$.
  Since $\DTr{w}$ is $\ep$-S-continuous
  (\Cref{thm:whiledt-trace-s-continuity})
  in both systems,
  $\nse\DTr{w}(\rho_0,\ep,N)\simeq\pi_\Cont(\rho_j)\simeq\pi_\Cont({\rho_j}')\simeq\nse\DTr{w}(\rho_0,\ep',N')$.
  We have shown infinitesimal independence up to $t\in\R^{\geq
  0}$ such that
  $\nse t\simeq\ep N_{i+1}\simeq\ep'{N_{i+1}}'$.

  \paragraph*{Divergence of $\ep N_i$}
  We now show that for all $t\in\R^{\geq 0}$, there exists
  $i\in\N$ such that
  $\ep N_i\leq\nse t<\ep N_{i+1}$.
  It suffices to show that $\sh(\ep N_i)\in\R^{\geq 0}$ diverges to
  $\infty$ as
  $i\to\infty$.
  Suppose not.
  Since $\ep N_i$ is monotonic, $\sh(\ep N_i)$ is monotonic, and so
  there exists
  a least upper bound $u\in\R^{\geq 0}$ such that $\sh(\ep
  N_i)\leq u$ for all
  $i\in\N$.
  Also, since all bounded monotonically increasing sequences
  converge to their
  least upper bound in $\R$, $\sh(\ep N_i)$ converges to $u$.
  Let $r>0$ be the minimum of the finitely many bounds $r_i$ from (c) and
  $r_j'$ from (d).
  By definition of convergence, there exists $i\in\N$ such that
  for all $j\geq
  i$, $\sh(\ep N_j)>u-r$.

  We now show that for all $i\in\N$, one of the following
  holds: (1) $\sh(\ep
  N_{i+2}-\ep N_{i+1})\geq r$, or (2) $\ep N_{i+1}\simeq\ep N_{i+2}$
  and $\sh(\ep
  N_{i+3}-\ep N_{i+2})\geq r$.

  From \Cref{prop:exact-ranking-function-time} and arguments
  made previously,
  we know that $\rho_{i+1},\ep\vDash\nse\varphi_{\alpha(i)}\land\neg\nse
  b_{\alpha(i)}$ for all $i\in\N$.
  By condition (c) of \Cref{def:ii-restrictive}, either
  $\vDash(\varphi_{\alpha(i)}\land\neg b_{\alpha(i)})\to
  d_{\alpha(i+1)}[0/\dt]>r_{\alpha(i)}$ or
  $\vDash(\varphi_{\alpha(i)}\land\neg
  b_{\alpha(i)})\to d_{\alpha(i+1)}[0/\dt]=0$.
  Write $\Theta$ for whichever consequent holds.
  Unfolding $\vDash$, that validity reads
  \begin{equation*}
    \exists
    c\in\R^+\,\forall\delta\in(0,c)\,\forall\sigma\in\Sigma\,[\sigma,\delta\vDash(\varphi_{\alpha(i)}\land\neg
    b_{\alpha(i)})\to\Theta].
  \end{equation*}
  Then by transfer, substituting $\delta$ with
  $\ep$ and $\sigma$ with
  $\rho_{i+1}$,
  \begin{equation*}
    \rho_{i+1},\ep\vDash(\nse\varphi_{\alpha(i)}\land\neg
      \nse
    b_{\alpha(i)})\to\nse\Theta.
  \end{equation*}
  We also know that
  $\rho_{i+1},\ep\vDash\nse\varphi_{\alpha(i+1)}\land \nse
  b_{\alpha(i+1)}$.
  Then since
  $\nse\den{d_{\alpha(i+1)}}(\ep,\rho_{i+1})\simeq\nse\den{d_{\alpha(i+1)}}(0,\rho
  _{i+1})$ by \Cref{prop:edf-close}, we deduce that
  \begin{equation*}
    \rho_{i+1},\ep\vDash(\nse\varphi_{\alpha(i)}\land\neg
    \nse b_{\alpha(i)})\to(\nse d_{\alpha(i+1)}\gtrsim\nse
      r_{\alpha(i)}\lor
    \nse d_{\alpha(i+1)}\simeq0)
  \end{equation*}
  where $A\gtrsim B$ means $A>B$ or $A\simeq B$.
  Then since $\rho_{i+1},\ep\vDash\nse\varphi_{\alpha(i)}\land\neg\nse
  b_{\alpha(i)}$, we know $\rho_{i+1},\ep\vDash\nse
  d_{\alpha(i+1)}\gtrsim\nse
  r_{\alpha(i)}\lor\nse d_{\alpha(i+1)}\simeq0$.
  Then by definition
  $N_{i+2}=N_{i+1}+\ceil{\tfrac{\nse\den{d_{\alpha(i+1)}}(\ep,\rho_{i+1})}{\ep}}$.
  And so $\ep N_{i+2}-\ep N_{i+1}=\ep
  N_{i+1}+\ep\ceil{\tfrac{\nse\den{d_{\alpha(i+1)}}(\ep,\rho_{i+1})}{\ep}}-\ep
  N_{i+1}\simeq\nse\den{d_{\alpha(i+1)}}(\ep,\rho_{i+1})$.
  So either $\sh(\ep N_{i+2}-\ep N_{i+1})\geq r_{\alpha(i)}\geq
  r$ or $\sh(\ep
  N_{i+2}-\ep N_{i+1})=0$.

  In the second case, $\vDash(\varphi_{\alpha(i)}\land\neg
  b_{\alpha(i)})\to(d_{\alpha(i+1)}[0/\dt]=0)$ holds, which satisfies
  the premise
  of condition (d) of \Cref{def:ii-restrictive}.
  Applying it and transferring,
  $\rho_{i+2},\ep\vDash(\nse\varphi_{\alpha(i+1)}\land\neg \nse
  b_{\alpha(i+1)})\to(\nse d_{\alpha(i+2)}[0/\dt]>\nse r'_{\alpha(i+1)})$.
  Then $\sh(\ep N_{i+3}-\ep N_{i+2})\geq r'_{\alpha(i+1)}\geq r$.

  Then either $\sh(\ep N_{i+2}-\ep N_{i+1})\geq r$ or $\sh(\ep N_{i+3}-\ep
  N_{i+2})\geq r$, and so $\sh(\ep N_{i+3}-\ep N_{i+1})\geq r$.
  By linearity of the shadow operation and the monotonicity of
  $\sh(\ep N_i)$,
  $\sh(\ep N_{i+3})\geq\sh(\ep N_{i+1})+r\geq\sh(\ep N_i)+r$.
  Finally, we previously showed that there exists $i\in\N$ such
  that for all
  $j\geq i$, $\sh(\ep N_j)>u-r$.
  Then $\sh(\ep N_{i+3})\geq\sh(\ep N_i)+r>u-r+r=u$, which is a
  contradiction to
  the least upper bound $u$.

  Hence $\sh(\ep N_i)$ diverges, which proves infinitesimal independence for
  all $t\in\R^{\geq 0}$.
\end{proof}

\printbibliography[segment=1]
\fi

\end{document}